\documentclass[11pt, reqno]{amsart}
\usepackage{extremal-RN-dS}
\pgfplotsset{compat=1.18}
\usepackage{bookmark}
\usepackage{amsaddr}
\usepackage{silence}
\AddToHook{env/proposition/begin}{\zcsetup{countertype={theorem=proposition}}}
\AddToHook{env/lemma/begin}{\zcsetup{countertype={theorem=lemma}}}
\AddToHook{env/remark/begin}{\zcsetup{countertype={theorem=remark}}}
\AddToHook{env/corollary/begin}{\zcsetup{countertype={theorem=corollary}}}
\AddToHook{env/definition/begin}{\zcsetup{countertype={theorem=definition}}}

\newtheorem{theorem}{Theorem}[section]
\newtheorem{proposition}[theorem]{Proposition}
\newtheorem{lemma}[theorem]{Lemma}
\newtheorem{remark}[theorem]{Remark}
\newtheorem{definition}[theorem]{Definition}
\newtheorem{corollary}[theorem]{Corollary}

\DeclarePairedDelimiter{\bangle}{\langle}{\rangle}
\DeclarePairedDelimiter{\abs}{\lvert}{\rvert}
\DeclarePairedDelimiter{\norm}{\lVert}{\rVert}

\DeclarePairedDelimiter{\curlyBrace}{\{}{\}}

\DeclarePairedDelimiter{\evalAt}{.}{\vert}
\DeclarePairedDelimiter{\bfloor}{\lfloor}{\rfloor}
\DeclarePairedDelimiter{\bceil}{\lceil}{\rceil}

\newcommand{\sing}{\operatorname{sing}}
\newcommand{\reg}{\operatorname{reg}}

\newcommand{\Horizon}{\mathcal{H}}
\newcommand{\CosmologicalHorizon}{\overline{\Horizon}}
\newcommand{\CosmologicalHorizonFuture}{\overline{\Horizon}^+}

\newcommand{\EventHorizon}{\Horizon}
\newcommand{\EventHorizonFuture}{\Horizon^+}

\newcommand{\Metric}{\mathbf{g}}

\newcommand{\Manifold}{\mathcal{M}}

\newcommand{\SigmaStar}{\Sigma_{*}}

\newcommand{\renormLapse}{\mathfrak{H}}

\newcommand{\Real}{\mathbb{R}}
\newcommand{\Complex}{\mathbb{C}}
\newcommand{\Integer}{\mathbb{Z}}
\newcommand{\Natural}{\mathbb{N}}
\newcommand{\Sphere}{\mathbb{S}}
\newcommand{\Laplacian}{\bigtriangleup}
\newcommand{\LaplacianAngular}{\Laplacian_{\mathbb{S}^2}}

\newcommand{\slas}[1]{\slashed{#1}}
\newcommand{\supp}{\operatorname{supp}}

\newcommand{\ImagUnit}{\mathbbm{i}}
\newcommand{\RHS}{right-hand side}
\newcommand{\LHS}{left-hand side}
\newcommand{\ns}{\slas{\nabla}}

\newcommand{\conformalWaveOp}{\tensor[^{(c)}]{\Box}{}}

\newcommand{\DeformationTensor}[2][]{
  \ifthenelse{\equal{#1}{}}
  {\tensor[^{({#2})}]{\pi}{}}
  {\tensor[^{({#2})}]{\pi}{#1}}
}

\newcommand{\HprVF}{\widehat{R}}

\newcommand{\Lagrangian}{\mathcal{L}}

\newcommand{\RNdS}{Reissner--Nordstr\"om--de Sitter}
\newcommand{\eRNdS}{extremal \RNdS}
\newcommand{\eRN}{extremal Reissner--Nordstr\"om}
\newcommand{\rTrap}{\mathring{r}}

\newcommand{\MorNorm}{\operatorname{Mor}}
\newcommand{\MorrNorm}{\operatorname{Morr}}

\newcommand{\MorDualNorm}[1]{\MorNorm^{*}}
\newcommand{\MorrDualNorm}[1]{\MorrNorm^{*}}

\newcommand{\bDiff}{\operatorname{Diff}_{\operatorname{b}}}

\newcommand{\conormalSpace}[1]{\mathcal{A}^{#1}}
\newcommand{\conormalSpaceExt}[1]{\overline{\mathcal{A}}^{#1}}
\newcommand{\conormalSpaceSupp}[1]{\dot{\mathcal{A}}^{#1}}
\newcommand{\bSobolev}[1]{H_{\operatorname{b}}^{#1}}
\newcommand{\semiclassicalSobolev}[2]{H_{\operatorname{b},#2}^{#1}}
\newcommand{\semiclassicalSobolevExt}[2]{\overline{H}_{\operatorname{b},#2}^{#1}}
\newcommand{\semiclassicalSobolevSupp}[2]{\dot{H}_{\operatorname{b},#2}^{#1}}
\newcommand{\bSobolevExt}[1]{\overline{H}_{\operatorname{b}}^{#1}}
\newcommand{\bSobolevSupp}[1]{\dot{H}_{\operatorname{b}}^{#1}}
\newcommand{\resolvedSpace}{\Sigma_{\operatorname{res}}^+}
\newcommand{\resolvedSpaceTotal}{\Sigma_{\operatorname{res}}}
\newcommand{\bfResSpace}{\operatorname{bf}}
\newcommand{\tfResSpace}{\operatorname{tf}}
\newcommand{\zfResSpace}{\operatorname{zf}}

\newcommand{\bRange}{\beta_{*}}
\newcommand{\Span}{\operatorname{span}}
\newcommand{\ThresholdIteration}{k_{*}}
\newcommand{\vol}{\operatorname{vol}}

\newcommand{\vanishingStationarySol}{\omega}
\newcommand{\blowingupStationarySol}{w}

\newcommand{\Cpsi}{\widecheck{\psi}_0}

\usepackage[sortcites,
backend=biber,
date=year,
style=alphabetic,
doi=false,
isbn=false,
url=false,
eprint=true]{biblatex}

\makeatletter
\def\subsection{\@startsection{subsection}{2}\z@{.5\linespacing\@plus.7\linespacing}
{.5\baselineskip}{\normalfont\centering\scshape}}
\makeatother

\makeatletter
\def\paragraph{\@startsection{paragraph}{4}\z@\z@{-\fontdimen2\font}{\normalfont\bfseries}}
\makeatother

\makeatletter
\def\@tocline#1#2#3#4#5#6#7{\relax
  \ifnum #1>\c@tocdepth \else
    \par \addpenalty\@secpenalty\addvspace{#2}\begingroup \hyphenpenalty\@M
    \@ifempty{#4}{\@tempdima\csname r@tocindent\number#1\endcsname\relax
    }{\@tempdima#4\relax
    }\parindent\z@ \leftskip#3\relax \advance\leftskip\@tempdima\relax
    \rightskip\@pnumwidth plus4em \parfillskip-\@pnumwidth
    #5\leavevmode\hskip-\@tempdima
      \ifcase #1
       \or\or \hskip 1em \or \hskip 2em \else \hskip 3em \fi #6\nobreak\relax
    \dotfill\hbox to\@pnumwidth{\@tocpagenum{#7}}\par
    \nobreak
    \endgroup
  \fi}
\makeatother

\DeclareNameAlias{author}{family-given}
\AtEveryBibitem{
  \clearfield{month}
  \clearfield{url}
  \clearfield{urlyear}
  \clearfield{urlmonth} 
  \ifentrytype{online}{
      \clearfield{year}}
    {
      \clearfield{eprint}}
  }
\renewbibmacro*{volume+number+eid}{\printfield{volume}\setunit*{\addnbspace}\printfield{number}\setunit{\addcomma\space}\printfield{eid}}
\DeclareFieldFormat[article]{volume}{\textbf{#1}}
\DeclareFieldFormat[article]{number}{\mkbibparens{#1}}
\DeclareFieldFormat*{title}{\textit{#1}}
\DeclareFieldFormat{journaltitle}{#1\isdot}
\renewbibmacro{in:}{}
\numberwithin{equation}{section}

\title{Late-time asymptotics for cold extremal Reissner--Nordstr\"om--de Sitter}

\author{Allen Juntao Fang\textsuperscript{1} \and Marios Antonios Apetroaie\textsuperscript{2}}
\address{\textsuperscript{1}CNRS and CMLS, \'Ecole Polytechnique, Paris}
\address{\textsuperscript{2}CMLS, \'Ecole Polytechnique, Paris}
\email{\href{mailto:allen.fang@polytechnique.edu}{allen.fang@polytechnique.edu}, \href{mailto:marios-antonios.apetroaie@polytechnique.edu}{marios-antonios.apetroaie@polytechnique.edu}}

\begin{document}

\begin{abstract}
  We describe the polynomially decaying in time asymptotic
  tails for solutions to the conformal wave equation on the cold
  \eRNdS{} black hole spacetime, which admits a degenerate event horizon
  $\EventHorizon$, and a non-degenerate cosmological horizon
  $\CosmologicalHorizon$. We obtain the sharp decay profiles in terms
  of the black hole parameters along $r$-constant hypersurfaces,
  $r\geq r_{\EventHorizon}$, including  the event horizon. We subsequently show that higher-order transversal,
  translation-invariant derivatives grow polynomially in time along
  the event horizon $\EventHorizon.$ We first derive energy estimates
  for appropriately renormalized quantities using a stationary
  solution analogous to \cite{gajicLatetimeAsymptoticsGeometric2023}
  in order to derive suitably horizon-weighted low-frequency resolvent
  estimates. Then, we use a partial expansion for the resolvent near
  the zero frequency, following \cite{hintzSharpVersionPrices2022}, to
  capture the precise late-time tail of the solution.
\end{abstract}

\maketitle
\tableofcontents

\section{Introduction}

In this paper, we characterize the (generic) sharp time-decay of solutions to
the conformal wave equation on cold \eRNdS{}
\begin{equation}
  \label{eq:intro:conformal-wave-eq}
  \conformalWaveOp_{\Metric}\psi = \left( \Box_{\Metric} - \frac{2\Lambda}{3} \right)\psi = f,
\end{equation}
where $f$ is some sufficiently regular forcing term and 
$\Box_{\Metric}$ represents the scalar d'Alembertian associated to the cold
\eRNdS{} $\Metric$, which in standard Boyer-Lindquist coordinates
$(t,r,\omega)$, takes the form
\begin{equation}
  \label{eq:RN-dS:Boyer-Lindquist}
  \Metric = - \Upsilon dt^2 + \Upsilon^{-1}dr^2 + r^2\Metric_{\Sphere^2}, \qquad \Upsilon = 1 - \frac{2M}{r} - \frac{\Lambda}{3}r^2 + \frac{Q^2}{r^2}, 
\end{equation}
where $M, Q$ represent the mass and the charge of the black hole
respectively, and $\Lambda>0$ represents the cosmological
constant. The study of the conformal wave equation is motivated by its
relevance in understanding black hole stability for spacetimes with
positive cosmological constant $\Lambda$.

The leading-order late-time behavior of solutions to geometric wave
equations with a potential of the form
\begin{equation}
  \label{eq:intro:general-eqn}
  (\Box_{\Metric} - V)\psi = f, 
\end{equation}
depends strongly on both the geometry of the metric $\Metric$ as well
as the nature of the scalar potential $V$. As a basic example, in the
case where $\Metric$ represents the Schwarzschild metric and $V=0$,
the decay rates are dictated by inverse-polynomial decaying tails, a
phenomenon generally referred to as Price's law
\cite{priceNonsphericalPerturbationsRelativistic1972}. While Price's
law has been the subject of an immense amount of mathematical study,
leading to its recent eventual resolution
\cite{donningerProofPricesLaw2011,hintzSharpVersionPrices2022}, these
inverse-polynomially decaying tails hold for solutions to
\zcref{eq:intro:general-eqn} with a wider range of choices for
$(\Metric,V)$, including the scalar wave equation for other
asymptotically flat spacetimes
\cite{angelopoulosLatetimeTailsMode2023} as well as waves with
inverse-square potentials
\cite{gajicLatetimeAsymptoticsGeometric2023}. In fact, in the
asymptotically flat setting, these tails can even
be proven for more general (potentially nonlinear, or
nonscalar) wave equations
\cite{maSharpDecayTeukolsky2023,milletOptimalDecaySolutions2023,lukLateTimeTail2024},
including the Einstein equations themselves
\cite{hintzNonlinearStabilitySubextremal2026,szeftelKerrStabilityFull2026,lukStabilityMinkowskiSpacetime2026}.

While the inverse polynomial tail is typical of asymptotically flat
spacetimes, which solve the Einstein vacuum equations when the
cosmological constant $\Lambda=0$, they are not for solutions
with a positive $\Lambda$. In this case, one usually expects to see
\emph{exponential} decay for solutions to wave-type equations
\cite{hintzGlobalAnalysisQuasilinear2016,mavrogiannisRelativelyNondegenerateIntegrated2025,mavrogiannisQuasilinearWaveEquations2024,petersenWaveEquationsKerrde2024,fangLinearStabilitySlowlyRotating2026,hintzGlobalNonLinearStability2018,hintzGlobalAnalysisQuasilinear2016a,vegagonzalezIntegratedLocalEnergy2024}. Physically,
this can be attributed to the presence of spatial expansion on
$\Lambda>0$ spacetimes, and the formation of a cosmological horizon
with positive surface gravity. This is absent in asymptotically flat
spacetimes, which terminate at null infinity.

The previously discussed results only concern the behavior of
subextremal black holes, which have non-degenerate event horizons,
i.e. positive surface gravity, where the redshift effect induces local
exponential decay on waves near the event horizon, as shown by
Dafermos and Rodnianski in \cite{dafermosRedshiftEffectRadiation2009}.
For extremal black holes, the event horizon surface gravity is zero
and the redshift effect vanishes. The effect this has on waves has
been studied extensively in the asymptotically flat setting by
Angelopoulos, Aretakis and Gajic, who showed that with initial data
compactly supported away from the horizon, waves on subextremal
Reissner--Nordstr\"om decay as $t^{-3}$ along the horizon
\cite{angelopoulosPricesLawPrecise2023}, but only as $t^{-2}$ along
the horizon on extremal Reissner--Nordstr\"om
\cite{angelopoulosLatetimeAsymptoticsWave2020}.

In this paper, we turn our attention to the most basic extremal black
hole in the $\Lambda>0$ setting, cold \eRNdS, a family of
spherically symmetric charged black hole solutions to the
Einstein-Maxwell equations with $\Lambda>0$. In the cold extremal
case,
\begin{equation*}
  \Upsilon = 
  -\frac{(r-r_{\EventHorizon})^2(-3 + r^2\Lambda + 2r r_{\EventHorizon}\Lambda + 3r_{\EventHorizon}^2\Lambda)}{3r^2}, \qquad r_{\EventHorizon}^2\Lambda \in \left(0, \frac{1}{2}\right),
\end{equation*}
where $r_{\EventHorizon}$ represents the radius of the event
horizon.  We note that the condition 
$r_{\EventHorizon}^2\Lambda < \frac{1}{2}$ ensures that in cold \eRNdS{} the non-degenerate cosmological horizon remains distinct from the event horizon. This represents the extremal scenario
where the Cauchy horizon and the event horizon coincide, which is
similar to the type of extremality usually considered for
asymptotically flat black holes such as \eRN{} and extremal
Kerr. Other extremal variations of \RNdS{} are possible, such as
charged Nariai, although outside of the scope of the current paper.

In the $\Lambda=0$ setting, the degeneracy of the event horizon
changes the quantitative rate of decay of the polynomial tail.  On the
other hand, in the $\Lambda>0$ setting, the degeneracy of the event
horizon fundamentally changes the decay of the tail from inverse
exponential to inverse polynomial.

\begin{theorem}[Decay away from the horizon, see \zcref{thm:away-from-horizon-sharp-decay}]
  \label{thm:main:timelike-infinity:rough}
  Let $\Metric$ be a (cold) \eRNdS{} metric with parameters
  $M, Q, \Lambda$ that induce the condition
  $\sqrt{1 + 4G}\not\in\mathbb{Z}$, where\footnote{Recall that for cold \eRNdS, $2\Lambda r_{\EventHorizon}^2 \in (0,1)$}
  \begin{equation}
    \label{eq:intro:G-def}
	      G \vcentcolon =  \frac{2\Lambda r_{\EventHorizon}^2}{3(1-2\Lambda r_{\EventHorizon}^2)}\in (0,\infty).
  \end{equation}
  Consider compactly supported initial data
  $\psi_0, \psi_1 \in C^{\infty}_c(\Sigma_0^{\circ})$, posed on the
  spacelike hypersurface $\Sigma_0 = \{\tau=0\}$, where $\tau$ is an
  appropriately renormalized time coordinate\footnote{See
    \zcref{eq:global-time-coordinate:def} for an exact definition of
    $\tau$.}. Then, the solution of the Cauchy problem
  \begin{equation*}
    \conformalWaveOp_{\Metric}\vcentcolon=\left( \Box_{\Metric}- \frac{2\Lambda}{3} \right)\psi = 0,
    \qquad
    \evalAt*{(\psi, \partial_\tau\psi)}_{\tau=0} = (\psi_0, \psi_1),
  \end{equation*}
  has leading-order behavior
  \begin{equation*}
    \abs*{\psi(\tau, x) - c w(r, \omega)\tau^{-1 - \sqrt{1+4G}}} \lesssim \tau^{-1-\sqrt{1+4G}-1+},
  \end{equation*}
  for $x\in K\Subset \Sigma$, where $w(r, \omega)$ is a stationary
  solution to $\conformalWaveOp_{\Metric}w = 0$, and the constant $c$,
  which is generically non-zero, can be explicitly computed as an
  integral of the initial data $(\psi_0, \psi_1)$ over $\Sigma_0$. 
          
    Moreover, for any $j,k\in \mathbb{N}$ we have that
  \begin{equation*}
    \abs*{\partial_{\tau}^j\partial_r^k\left(\psi(\tau, x) - cw(r, \omega)\tau^{-1 - \sqrt{1+4G}}\right)} \lesssim \tau^{-1-\sqrt{1+4G}-1-j+}.
  \end{equation*}
\end{theorem}
\begin{remark}
  As $r_{\EventHorizon}^2\Lambda$ increases, so does $G$, reflecting the growing dominance of the cosmological horizon's redshift effect. At the same time, the \eRNdS{} family approaches the ultra-cold limit, in which the Cauchy, event, and cosmological horizons coincide. Accordingly, solutions to the conformal wave equation exhibit arbitrarily fast polynomial decay.
                  \end{remark}

\begin{figure}[ht]
  \centering
  \begin{subfigure}{0.3\textwidth}
    \centering
    \begin{tikzpicture}[scale=1,every node/.style={scale=1.0}]
  \def \s{2}

  \coordinate (bifurcationSphereEvent) at (-\s, 0);
  \coordinate (bifurcationSphereCosmo) at (\s, 0);
  \coordinate (timelikeInf) at (0, \s);

  \coordinate (pastNullInfinity) at (0.8*\s, 0.6*\s);
  \coordinate (horizonLimit) at (-0.6*\s, 0.4*\s);
  \draw[dashed,olive] (horizonLimit) to[bend right=25] node[below]{$\tau=\tau_0\ $} (pastNullInfinity) -- (timelikeInf);

  \coordinate (rayToKPlus) at (0.5*\s, 0);
  \coordinate (rayToIPlus) at (-0.5*\s, 0);

  \draw[blue] (rayToKPlus) node[below]{$\rho=\rho_0$} to[bend right = 10] (timelikeInf);
  \draw[red] (rayToIPlus) node[below]{$\rho\tau=\nu_0$} to[bend left = 10] (timelikeInf);

  \draw (bifurcationSphereEvent) -- node[pos=0.3,left]{$\EventHorizonFuture$} node[pos=1.0,circle, draw=black, fill=white,inner sep=2pt, label={$i^+$}]{} (timelikeInf) -- node[pos=0.7,right,outer sep=6pt]{$\CosmologicalHorizonFuture$}(bifurcationSphereCosmo);

  \def \offset{0.2*\s}
  \coordinate (arrowStartCosmo) at (pastNullInfinity);
  \coordinate (arrowStartEvent) at (-0.5*\s, 0.5*\s);

    \draw[->, shorten <= 0.5cm] ($(arrowStartCosmo) + (\offset, 0) $) -- node[anchor=south west]{$\tau\to \infty$}($(timelikeInf) + (\offset,0)$);

  \draw[->, shorten <=0.3cm] ($(arrowStartEvent)-(\offset, 0)$) -- node[anchor=south east]{$\tau\to \infty$} ($(timelikeInf) - (\offset,0)$);

\end{tikzpicture}
   \end{subfigure}\hspace{2cm}  \begin{subfigure}{0.4\textwidth}
    \centering
    \begin{tikzpicture}[scale=1,every node/.style={scale=1.0}]
  \def \s{2}

  \def \blowupLength{\s}
    \def \blowupRad{0.4*\s}
  \coordinate (bifurcationSphereEvent) at (-\s-\blowupLength - \blowupRad, 0);
  \coordinate (timelikeInf) at (0, \s);
  \coordinate (timelikeInfLeft) at ($(bifurcationSphereEvent) + (\s, \s)$);
  \coordinate (timelikeInfRight) at ($(timelikeInf) + (-45:\blowupRad)$);
  \coordinate (bifurcationSphereCosmo) at ($(timelikeInfRight) + (0.8*\s, -0.8*\s)$);

  \draw (bifurcationSphereEvent)
  -- node[pos=0.3,left]{$\EventHorizonFuture$}
  coordinate[pos=0.4] (eventTauLabel)
  coordinate[pos=0.6](horizonLimit)
  (timelikeInfLeft)
  -- node[pos=0.5,above]{$I^+$}
  coordinate[pos=0.5](IEndPoint)
  ($(timelikeInf) - (\blowupRad, 0)$)
  arc[start angle = -180, end angle = -45, radius = \blowupRad] node[pos=0.6,anchor=south, outer sep=5pt]{$\mathcal{K}^+$}
  coordinate[pos=0.5](KEndPoint)
  (timelikeInfRight) 
  -- node[pos=0.7,right,outer sep=6pt]{$\CosmologicalHorizonFuture$}
  coordinate[pos=0.3](cosmoHorizonLimit)
  (bifurcationSphereCosmo);

  \def \horOffsetX{0.2*\s}
  \def \horOffsetY{0.2*\s}
  \coordinate (pastNullInfinity) at ($(cosmoHorizonLimit) + (\horOffsetX, \horOffsetY)$);

  \draw[dashed,olive] ([xshift=-2mm,yshift=-2mm]horizonLimit)
  to[bend right=25] node[pos=0.4,above]{$\tau=\tau_0$} ([yshift=-2mm]pastNullInfinity);

  \coordinate (rayToKPlus) at (-0.4*\s, 0);
  \coordinate (rayToIPlus) at (-1.2*\s, 0);

  \draw[blue] ([xshift=0.3cm]rayToKPlus) node[below]{$\rho=\rho_0$} to[bend right = 15] (KEndPoint);
  \draw[red] ([xshift=-0.6cm]rayToIPlus) node[below]{$\rho\tau=\nu_0$} to[bend left = 15] ([xshift=-0.5cm]IEndPoint);

   \def \offset{0.2*\s}
\coordinate (arrowStartEvent) at (eventTauLabel);

   \draw[->, shorten <=0.3cm] ($(arrowStartEvent)-(\offset, 0)$) -- node[anchor=south east]{$\tau\to \infty$} ($(timelikeInfLeft) - (\offset,0)$);

\end{tikzpicture}
   \end{subfigure}
  
  \caption{\emph{On the left:} A Penrose diagram of \eRNdS{} with
    timelike infinity $i^{\mathrm{+}}$, the event horizon
    $\EventHorizon$, and the cosmological horizon
    $\CosmologicalHorizon$, with level sets of $\tau$ (green),
      $\rho$ (blue), and
    $\tau\rho$ (red). \emph{On the right:} A resolution of
    the Penrose diagram obtained by first blowing up $i^+$ to obtain
    $\mathcal{K}^+$, and then the lift of the future boundary of
    $\EventHorizon^+$ to obtain $I^+$. }
\end{figure}

\begin{theorem}[Decay along $\rho\tau=\nu_0$ curves, see \zcref{thm:global-sharp-decay}]
  \label{thm:main:horizon-infinity:rough}
  We denote $\rho\vcentcolon= r-r_{\EventHorizon}$ the boundary defining function
  of the degenerate event horizon.  Then, under the same assumptions of
  \zcref{thm:away-from-horizon-sharp-decay}, there exists some
  function
  $W(\nu, \omega)\in C^{\infty}(\Real_+\times \Sphere^2)$ such
  that for $\rho\tau = \nu_0$ fixed,
  \begin{equation*}
    \abs*{\psi- W\tau^{-\frac{1}{2}(1+\sqrt{1+4G})}}(\tau, \rho\tau = \nu_0, \omega)
    \lesssim \tau^{-\frac{1}{2}(1+\sqrt{1+4G})-1+}.
          \end{equation*}
  Moreover, denote $k_{G} \vcentcolon = \bfloor{\frac{1}{2}  + \frac{1}{2}\sqrt{1+4G}}$, then for $j\in \mathbb{N}$, and  $0\leq k \leq k_{G}$,
  there exists some profile $W_k(\nu, \omega)\in C^{\infty}(\Real_+\times \Sphere^2)$ such that
  \begin{equation*}
    \abs*{\partial_{\tau}^j\partial_{\rho}^k\psi - W_k\tau^{-\frac{1}{2}(1+\sqrt{1+4G}) + k - j }}(\tau, \rho\tau=\nu_0, \omega)
    \lesssim \tau^{-\frac{1}{2}(1+\sqrt{1+4G}) + k - j -1 + }.   \end{equation*}
\end{theorem}

In particular, the event horizon itself is a constant-$\rho\tau$
hypersurface where $\rho\tau=0$. Using the sharp estimates of 
\zcref{thm:main:horizon-infinity:rough}, we show that higher-order horizon-transversal derivatives   pass from decay to growth asymptotically along the event horizon of the \eRNdS{} family. 
\begin{corollary}[Decay and growth along $\EventHorizon$, see \zcref{coro:instability}]
  \label{coro:instability:rough}
  Let $\psi$ be as in \zcref{thm:main:horizon-infinity:rough},  then for any $0\leq k \leq k_{G}$, we have 
  \begin{align*}
  \abs*{\partial_{r}^{k}\psi - W_{k}\tau^{-\frac{1}{2}-\frac{1}{2}\sqrt{1+4G}+k}} (\tau,r_{\EventHorizon},\omega) \lesssim \tau^{-\frac{1}{2}-\frac{1}{2}\sqrt{1+4G}+k-1+}.
  \end{align*}
Furthermore, denote 
  by $d_{G}\vcentcolon = \frac{1}{2}+ \frac{1}{2}\sqrt{1+4G}\mod 1$,
  its fractional part $d_{G}\in (0,1)$, then for $n\in \mathbb{N}$
  \begin{equation*}
    \abs*{\partial_r^{k_{G} + n}\psi} (\tau,r_{\EventHorizon},\omega) \gtrsim \tau^{n-d_{G}}.
  \end{equation*}
\end{corollary}

\begin{remark}
    For $\Lambda r_{\EventHorizon}^2 \ll 1$, i.e. $G\ll 1$, we obtain decay for $\psi$ and $\partial_r\psi$ along the event horizon, whereas $d_G = -\frac{1}{2} + \frac{1}{2}\sqrt{1+4G}\in(0,1)$, so \begin{align*}
      \abs*{\partial_r^2\psi}(\tau,r_{\EventHorizon},\omega) \gtrsim \tau^{\frac{3}{2}-\frac{1}{2}\sqrt{1+4G}}.
  \end{align*}
\end{remark}

\begin{remark}\label{remark: Intro decay association with Dejan}
  Observe that the decay rates shown below differ by a factor of two
  \begin{align*}
     \evalAt*{\psi}_{r=r_{\EventHorizon}} &\sim \tau^{-\frac{1}{2}\left(1+ \sqrt{1+4G}\right)}\qquad
    \evalAt*{\psi}_{r=r_0} \sim \tau^{-(1+\sqrt{1+4G})}, \quad r_0 > r_{\EventHorizon},
  \end{align*}	
  which is analogous to the behavior in
  \cite{gajicLatetimeAsymptoticsGeometric2023} for the inverse square
  potential wave equation in Schwarzschild, with the roles of
  $\EventHorizon^{+}$ and $\mathcal{I}^{+} $ flipped.
\end{remark}

\begin{remark}
  In \cite{angelopoulosLatetimeAsymptoticsWave2020}, it is shown that
  solutions to the wave equation in \eRN, with initial data compactly
  supported away from the event horizon (referred to in
  \cite{angelopoulosLatetimeAsymptoticsWave2020} Type B initial data),
  have the following sharp  decay rates
\begin{align*}
     \evalAt*{\psi}_{r=r_{\EventHorizon}} \sim \tau^{-2}, \hspace*{2cm}
    \evalAt*{\psi}_{r=r_0} \sim \tau^{-3}, \quad r_0 > r_{\EventHorizon}. 
  \end{align*}
  Compare this to \zcref{remark: Intro decay association with Dejan},
  in the vanishing $\Lambda$ limit, as $G\to 0$, where the sharp decay
  rates for the conformal wave equation are \underline{worse},
  i.e. $\tau^{-1}$ and $\tau^{-2}$, on and away from the event horizon
  respectively.
                This stems from the fact that the profiles in
  \cite{angelopoulosLatetimeAsymptoticsWave2020} depend on the
  Aretakis and Newman--Penrose constants, which vanish for Type B
  data, leading to improved decay. For $\Lambda >0$, on the other
  hand, the profiles in
  \zcref{thm:main:timelike-infinity:rough,thm:main:horizon-infinity:rough}
  depend on the constant $c$, obtained as an integral over $\Sigma_0$,
  which is generically nonzero.
      \end{remark}

\subsection{The horizon instability}

Stationary black holes whose surface gravity vanishes at the event horizon are called \textit{extremal}. As a direct consequence, the redshift effect degenerates in the extremal case; a key mechanism driving decay in the dynamics of subextremal black holes \cite{dafermosRedshiftEffectRadiation2009}. This degeneracy signals a form of instability along the event horizon $\EventHorizon$, and it was first discovered by
Aretakis
\cite{aretakisStabilityInstabilityExtreme2011,aretakisStabilityInstabilityExtreme2011a},
for solutions to the wave equation in extremal
Reissner--Nordstr\"om. The key observation was
that a hierarchy of conservation laws holds for expressions of
translation-invariant horizon-transversal derivatives of such solution, namely the \emph{Aretakis
  constants}. Establishing even marginal decay for the solution naturally implies that higher-order derivatives fail to decay and  grow asymptotically.

On \eRN, this result was extended to linear perturbations \cite{apetroaieInstabilityGravitationalElectromagnetic2023}, to spherically symmetric nonlinear perturbations (in an asymptotic sense)\cite{angelopoulosNonlinearStabilityExtremal2026}, and to a class of semilinear wave equations \cite{angelopoulosAsymptoticBlowupClass2018,angelopoulosSemilinearWaveEquations2025}. It was also extended to axisymmetric solutions of the wave equation on extremal Kerr \cite{aretakisDecayAxisymmetricSolutions2012, aretakisHorizonInstabilityExtremal2015}. See also the numeric results \cite{luciettiHorizonInstabilityExtreme2013,murataWhatHappensHorizons2013}.

\textit{Aretakis-type} conservation laws for wave equations, however,  break down generically under small perturbations, addition
of potential functions, or the presence of a cosmological constant
$\Lambda\neq 0$. 
For example,  spherically symmetric solutions to the conformal wave equation $\conformalWaveOp_{\Metric} \psi_{0} = 0 $, evaluated on the event  horizon,  reduce to
\begin{align*}
  2\partial_{\tau} \left( r \partial_{r}(r\psi_{0}) \right)  =  \frac{2\Lambda r_{\EventHorizon}^2}{3} \psi_{0}.
\end{align*}	
In \eRN $\ (\Lambda =0 )$, the right-hand side vanishes, and  we already obtain a conservation law along $\EventHorizon$. To that end, for $\Lambda>0$,  we consider  commutations $[\partial_r^{k},\conformalWaveOp_{\Metric}]\psi_{0} = 0$ for $k\in \mathbb{N}$, and (using \eqref{eq:Xk-T-relation})  we obtain 
\begin{align*}
  2\partial_{\tau} \left( r\partial_{r}^{k+1}(r\psi_{0}) + \partial_{r}^{\leq k} \psi_{0}\right)\ \Big|_{r=r_\EventHorizon}  = \frac{2\Lambda r_{\EventHorizon}^{2}}{3G}(G-k(k+1))\partial_{r}^{k}\psi_{0} \
  \Big|_{r=r_\EventHorizon}.
\end{align*} 
We can write
$G = \nu (\nu + 1),$ for
$\nu \vcentcolon = -\frac{1}{2} + \frac{1}{2}\sqrt{1 +
  4G}$, so the right-hand side vanishes if  $\nu=k  \in \mathbb{N}$.
In \zcref{sec:stationary-operator} we see that
$\left\{\nu, -(1+\nu)\right\}$ are the event-horizon
indicial-roots of the conformal stationary operator, corresponding to $\beta_{\pm}$ in the discussion of \zcref{sec: Role of stationary operator} below, and the
existence of a conservation law amounts to their difference being an odd integer, i.e. $\sqrt{1 + 4G} = 2\nu +1 \in \mathbb{N}.$ 
This  happens only for a set
of fine-tuned $M,Q,\Lambda$ parameters within extremality, given that
$G \in (0,\infty),$ and in general, \textit{the presence of
  $\Lambda\neq0$ precludes the existence of Aretakis-type conservation
  laws.}

Nevertheless, a horizon-instability is still present when $\Lambda>0$,
and can be derived by leveraging the horizon late-time tails. In
particular, let $d_{G}$ as in \zcref{coro:instability:rough}, then we integrate in $\tau$ the horizon identity above for $ k =  \bfloor{\frac{1}{2} + \frac{1}{2}\sqrt{1+4G}} $, and using the   sharp
tails in \zcref{thm:main:horizon-infinity:rough} we obtain
asymptotically on $\EventHorizon$
\begin{align}
  \abs*{\partial_r^{\bceil{\frac{1}{2}+\frac{1}{2}\sqrt{1+4G}}}\psi_{0} } (\tau,r_{\EventHorizon},\omega) \gtrsim \tau^{1-d_{G}}  + \mathcal{O}(\tau^{1-d_{G}-}).
\end{align} 

In the absence of conservation laws, the idea of deriving the horizon instability by formally establishing the sharp decay
rates appeared in the works of
Gajic in the study of non-axisymmetric azimuthal modes in extremal
Kerr \cite{gajicAzimuthalInstabilitiesExtremal2023}, and charged
scalar field on near-extremal Reissner--Nordstr\"om
\cite{gajicChargedScalarFields2026a}. See also works in the physics
literature
\cite{zimmermanHorizonInstabilityExtremal2017,casalsHorizonInstabilityExtremal2016,casalsPerturbationsExtremalKerr2019}.

\subsection{The role of the stationary operator}
\label{sec: Role of stationary operator}

The sharp decay uncovered in
\zcref{thm:main:timelike-infinity:rough,thm:main:horizon-infinity:rough}
is dominated by the low-frequency behavior of the solution $\psi$. It
is unsurprising then that the stationary part of the conformal wave
operator, denoted $\widehat{\conformalWaveOp}_{\Metric}(0)$ plays an
important role in what follows.

The stationary part of the conformal wave operator can be written as
\begin{equation*}
  r^2\widehat{\conformalWaveOp}_{\Metric}(0)
  =  \renormLapse(r_{\EventHorizon})\left( \rho\partial_{\rho} \right)^2
  + \renormLapse(r_{\EventHorizon})\rho\partial_{\rho}
  + \LaplacianAngular
  - \frac{2\Lambda}{3}r_{\EventHorizon}^2, \qquad
  3 \renormLapse(r) =  3 - r^2\Lambda - 2r r_{\EventHorizon}\Lambda - 3r_{\EventHorizon}^2\Lambda,
\end{equation*}
up to lower-order terms\footnote{i.e. more rapidly decaying at $\rho=0$ terms.}. 
Notably, 
$\widehat{\conformalWaveOp}_{\Metric}(0)$ is an elliptic
$b$-differential operator\footnote{Recall that $b$-differential
  operators are composed of the $b$-vectorfields
  $\{\rho\partial_{\rho}, \partial_{x_i}\}$, where $\rho$ is the
  boundary defining function, and $\partial_{x^i}$ are tangential to
  the boundary.} at the event horizon. This ensures that
$\widehat{\conformalWaveOp}_{\Metric}(0)$ is invertible as a map between the conormal
spaces $\conormalSpace{\alpha}(\Sigma)$ ($\rho^{\alpha}$-weighted $L^{\infty}$-type spaces, see
\zcref{def:conormal-mfd-with-corners:def} for a precise definition), i.e.
\begin{equation*}
  \widehat{\conformalWaveOp}_{\Metric}(0)^{-1}: \conormalSpace{\alpha}(\Sigma) \to \conormalSpace{\alpha}(\Sigma), \qquad \alpha\in (\beta_-, \beta_+),
\end{equation*}
where $\beta_-, \beta_+$ are the indicial roots of the radial ODE
\begin{equation*}
  \left( \rho\partial_{\rho} \right)^2w
  + \rho\partial_{\rho}w
  - \frac{2\Lambda r_{\EventHorizon}^2}{3\renormLapse(r_{\EventHorizon})}w = 0,
\end{equation*}
and can be explicitly expressed in terms of the black hole parameters as
\begin{equation*}
  \beta_{\pm}\vcentcolon= -\frac{1}{2} \pm \frac{\sqrt{1+4G}}{2},
\end{equation*}
where $G$ is as in \zcref{eq:intro:G-def}.  The indicial roots
as such do not just determine the range of invertibility of the
stationary operator. They also play a critical role in the analysis of
sharp decay. The decay rate along a $\rho$-constant hypersurface is
given by $\beta_+-\beta_-+1$, and the decay rate along a
$\rho\tau$-constant hypersurface is given by $-\beta_-$. In addition,
the stationary solution corresponding to the indicial roots determines
the spatial profile at infinity of the solution at hand (see
\zcref{thm:global-sharp-decay,thm:away-from-horizon-sharp-decay}).

The indicial roots of the stationary operator have played important
roles in the analysis of the sharp decay of waves on asymptotically
flat spacetimes, where the decay is also dominated by low-frequency
phenomena
\cite{angelopoulosLatetimeAsymptoticsWave2020,lukLateTimeTail2024,gajicLatetimeAsymptoticsGeometric2023,hintzSharpVersionPrices2022,milletOptimalDecaySolutions2023,maSharpDecayTeukolsky2023,donningerProofPricesLaw2011}.
For instance, in \cite{gajicLatetimeAsymptoticsGeometric2023} and
\cite{hintzSharpVersionPrices2022}, they play a crucial role in the elliptic theory
involved in time-inversion and the iterative scheme to extract a
partial resolvent expansion respectively.  The fact that they would also
play an important role in the analysis of waves on extremal black hole
spacetimes is not altogether surprising given the similar structures
of null infinity, which dominates the decay of waves on asymptotically
flat spacetimes, and the degenerate horizon. The Couch-Torrence
transform, for example, gives an explicit conformal isometry on \eRN{}
between null infinity and its event horizon.  Even outside of this
explicit isometry, the stationary wave operator on
asymptotically flat spacetimes is a weighted elliptic $b$-operator
with respect to the boundary at null infinity, and thus displays
similar properties at null infinity to the stationary wave operator on
extremal black hole spacetimes at the event horizon. We refer the
reader to
\cite{angelopoulosLatetimeAsymptoticsWave2020,fangWaveDecayHorizon2026}
for examples of where this association was used to prove analogous
horizon-weighted and infinity-weighted hierarchies of integrated local
energy decay estimates\footnote{See also
  \cite{fangTeukolskySlowlyrotatingKerrde2026} for an explicit example
  of where null infinity is treated as an extremal cosmological
  horizon.}. This similarity was also noted in a series of works by
Gajic in
\cite{gajicAzimuthalInstabilitiesExtremal2023,gajicLatetimeAsymptoticsGeometric2023},
where inverse-square potentials on asymptotically flat backgrounds
were used as a toy model for studying the wave equation on extremal Kerr.

\subsection{Sketch of the proof}

We provide a brief outline of the proof and  remarks on the key
components.  We prove \zcref{thm:main:timelike-infinity:rough,
  thm:main:horizon-infinity:rough} by constructing a partial expansion
of the resolvent $\widehat{\conformalWaveOp}_{\Metric}(\sigma)^{-1}$
near $\sigma=0$, similar to the approach taken in
\cite{hintzSharpVersionPrices2022}, but prove the necessary estimates
to do so by using a variation of the stationary-renormalized 
method in \cite{gajicLatetimeAsymptoticsGeometric2023}, adapting both
the necessary estimates and the resolvent expansion to the extremal
black hole case. The proof can largely be broken into two distinct parts.

 First, we are
interested in proving three main properties of the resolvent of
$\conformalWaveOp_{\Metric}$: mode stability, suitable high-frequency
resolvent estimates, and a family of low-frequency resolvent estimates
between suitable boundary-weighted $b$-Sobolev spaces. This parallels
the definition of spectral admissibility in Definition 2.9\footnote{We
  have decided to include the contents of Theorem 2.11 of
  \cite{hintzSharpVersionPrices2022} into the definition of spectral
  admissibility for the sake of condensing the definition.} of in
\cite{hintzSharpVersionPrices2022}.  Mode stability and high-frequency
resolvent estimates are closely related to questions of energy
boundedness, and integrated local energy decay and Morawetz estimates,
which have been extensively studied on black hole spacetimes in recent
decades
\cite{dafermosDecaySolutionsWave2010,dafermosDecaySolutionsWave2016,anderssonHiddenSymmetriesDecay2015,blueSemilinearWaveEquations2003,hintzModeStabilityKleinGordon2026,dafermosRedshiftEffectRadiation2009}.

The low-frequency resolvent estimates play a role of highlighted
importance in the analysis of solutions to
\zcref{eq:intro:conformal-wave-eq} due to the dominant role of the low
frequency component of the solutions in determining the sharp decay
rate.  In the extremal black hole setting, these low-frequency
resolvent estimates are closely related to the $(r-M)^{-p}$-weighted
estimates on extremal Reissner--Nordstr\"om first introduced in
\cite{angelopoulosLatetimeAsymptoticsWave2020}. These in turn, are
analogous to the acclaimed $r^p$-weighted estimates of Dafermos and
Rodnianski \cite{dafermosNewPhysicalSpaceApproach2010} that have seen
broad application for deriving integrated local energy decay and
pointwise decay across a variety of black hole spacetimes (see
\cite{moschidis$r^p$WeightedEnergyMethod2016} for an in-depth review
of the $r^p$-method). In the context of analyzing the sharp decay of
waves, Vasy
\cite{vasyLimitingAbsorptionPrinciple2021,vasyResolventZeroEnergy2021}
provided a precise description of the low-frequency resolvent across a
wide class of general operators, which played a critical role in the
proof of Price's law in \cite{hintzSharpVersionPrices2022}. We provide
a self-contained proof of the family of low-frequency estimates,
through a hybrid of geometric singular analysis and the vectorfield
method.

Second, we use the estimates proven in an iterative scheme to
establish a partial expansion of the resolvent around $\sigma=0$.  On
asymptotically flat non-black hole spacetimes, analyses of the
low-energy resolvent have been used to prove sharp decay, and even
polyhomogeneous expansions of waves
\cite{guillarmouResolventLowEnergy2008,guillarmouResolventLowEnergy2009,guillarmouResolventLowEnergy2013,baskinAsymptoticsRadiationFields2015,baskinAsymptoticsScalarWaves2018}.
Our iterative scheme adapts the approach made in
\cite{hintzSharpVersionPrices2022,vasyResolventZeroEnergy2021a,vasyLimitingAbsorptionPrinciple2021}
to the case of \eRNdS, from which the decay of the solutions at
infinity follows by taking an inverse Fourier transform.

\subsubsection{Iterating the resolvent}

The proof of
\zcref{thm:main:timelike-infinity:rough,thm:main:horizon-infinity:rough}
relies on having a partial expansion of the resolvent
$\widehat{\conformalWaveOp}_{\Metric}(\sigma)^{-1}$. We provide an
outline of the method, and refer the reader to
\cite{hintzSharpVersionPrices2022} for a more in-depth discussion of
the method.  On \eRNdS, the Laplace-transformed operator
$\widehat{\conformalWaveOp}_{\Metric}(\sigma)$ can be written as (up
to lower-order terms that will not affect the ensuing argument),
\begin{equation*}
  \widehat{\conformalWaveOp}_{\Metric}(\sigma)
  = -2\ImagUnit \sigma \rho^{-1}(\rho\partial_{\rho})
    + \widehat{\conformalWaveOp}_{\Metric}(0), \qquad
    \widehat{\conformalWaveOp}_{\Metric}(0)
    =r^{-2}\partial_\rho(r^2\Upsilon\partial_{\rho}\psi)
    + r^{-2}\LaplacianAngular \psi
    - \frac{2\Lambda}{3}\psi.
\end{equation*}
We then see that the first term in
$\widehat{\conformalWaveOp}_{\Metric}(\sigma)$ loses an order of
$\rho$-decay (in the sense that it maps $\rho^{\alpha}$ to
$\rho^{\alpha-1}$), while $\widehat{\conformalWaveOp}_{\Metric}(0)$
does not alter the $\rho$-decay. We can now approximate the resolvent
at low frequencies by writing that
\begin{equation*}
  \widehat{\conformalWaveOp}_{\Metric}(\sigma)^{-1}f
  = u_0 + \sigma \widehat{\conformalWaveOp}_{\Metric}(\sigma)^{-1}f_1,
\end{equation*}
where
\begin{equation*}
u_0 = \widehat{\conformalWaveOp}_{\Metric}(0)^{-1}f, \qquad
  f_1 = -\sigma^{-1}\left( \widehat{\conformalWaveOp}_{\Metric}(\sigma) - \widehat{\conformalWaveOp}_{\Metric}(0) \right)u_0. 
\end{equation*}
We see that understanding $u_0$ reduces to an analysis of the
invertibility of the stationary operator
$\widehat{\conformalWaveOp}_{\Metric}(0)$ and is independent of
$\sigma$. On the other hand,
$\widehat{\conformalWaveOp}_{\Metric}(\sigma) -
\widehat{\conformalWaveOp}_{\Metric}(0)$ allows us to exchange an order of
$\rho$ for an order of $\sigma$ i.e. that it maps
$\rho^{\alpha}\to \sigma\rho^{\alpha-1}$. We can then iterate this
procedure with
\begin{equation*}
  f_i = -\sigma^{-1}\left( \widehat{\conformalWaveOp}_{\Metric}(\sigma) - \widehat{\conformalWaveOp}_{\Metric}(0)\right)u_{i-1},\qquad
  u_i = \widehat{\conformalWaveOp}_{\Metric}(0)^{-1}f_i,
\end{equation*}
as often as possible while one remains in the invertible range of
weights of the stationary operator,
i.e. $\conormalSpace{\alpha}(\Sigma), \alpha\in (\beta_-,
\beta_+)$. In other words, the iteration breaks down once $f_i$ only
has $\rho^{\beta_-}$ decay or less, or after roughly
$2\bRange = \beta_+-\beta_-$ iterations. In this case, it
can be shown that $\widehat{\conformalWaveOp}_{\Metric}(\sigma)^{-1}$
has a singularity in $\sigma$, which upon taking an inverse Fourier
transform, yields the $\tau^{-2\bRange-1}$ leading-order decay rate of
the solution to $\conformalWaveOp_{\Metric}\psi = f$.

\subsubsection{Low-frequency resolvent analysis}

In the last step of the iterative scheme outlined in the previous
section it becomes necessary to understand the behavior of
\begin{equation*}
  \widehat{\conformalWaveOp}_{\Metric}(\sigma)^{-1}\rho^{\alpha}, \qquad \alpha\in (\beta_--1, \beta_-). 
\end{equation*}
This analysis is predicated on having a weighted hierarchy of
low-frequency resolvent estimates roughly of the form\footnote{For a
  complete description, including the full set of conditions on
  $s, \ell, \nu$ see \zcref{prop:low-freq-resolvent}. }
\begin{equation}
  \label{eq:intro:low-freq-estimate}
  \norm*{(\rho+\abs*{\sigma})^{\nu}u}_{\bSobolev{s, \ell}(\Sigma)} \lesssim \norm*{(\rho+\abs*{\sigma})^{\nu-1}\widehat{\conformalWaveOp}_{\Metric}(\sigma)u}_{\bSobolev{s, \ell-1}(\Sigma)}, \qquad
  \ell-\nu\in (-\bRange, \bRange), \qquad \abs*{\sigma} \ll1.
\end{equation}
We remark that in the case of extremal Reissner--Nordstr\"om, the
estimates in \zcref{eq:intro:low-freq-estimate} correspond to a
low-frequency version of the Fourier-transformed version of the
$(r-M)^{-p}$-weighted estimates of
\cite{angelopoulosLatetimeAsymptoticsWave2020}.  We also remark that
the estimates in \zcref{eq:intro:low-freq-estimate} correspond 
to those achieved in
\cite{vasyLimitingAbsorptionPrinciple2021,vasyResolventZeroEnergy2021},
using the scattering-$b$-calculus\footnote{While the proofs in
  \cite{vasyLimitingAbsorptionPrinciple2021,vasyResolventZeroEnergy2021}
  are primarily concerned with a metric structure that is more
  directly applied to the study of asymptotically flat metrics, one
  can easily adapt the analysis to studying extremal black holes by
  instead considering $\rho^2\conformalWaveOp_{\Metric}$ in the place
  of $\Box_{\Metric}$. }.  The main feature of these estimates is
their weights near the degenerate event horizon $\rho=0$, which encode
behavior towards two distinct singularities, $\rho=0$ and
$\sigma=0$. To produce the desired estimates, we analyze the resolvent
$\widehat{\conformalWaveOp}_{\Metric}(\sigma)^{-1}$ on a resolution
$\resolvedSpace$ of the total space
$[0,1)_{\sigma}\times [0,1)_{\rho}\times \Sphere^2$ by blowing up the
corner $\sigma=\rho=0$, allowing us to separate the regimes
$\frac{\sigma}{\rho}\lesssim 1$ and $\frac{\rho}{\sigma}\lesssim 1$
(see \zcref{fig:resolved-Sigma}). The resolved space $\resolvedSpace$
also played a critical role in
\cite{hintzSharpVersionPrices2022,vasyResolventZeroEnergy2021,vasyLimitingAbsorptionPrinciple2021}.

We prove the estimates in \zcref{eq:intro:low-freq-estimate} by
combining methods inspired by the physical space analysis
\cite{gajicLatetimeAsymptoticsGeometric2023} with the blow-up picture
inspired by the geometric singular analysis of
\cite{hintzSharpVersionPrices2022,vasyResolventZeroEnergy2021,vasyLimitingAbsorptionPrinciple2021}. In
particular, similar to \cite{gajicLatetimeAsymptoticsGeometric2023},
we construct $\rho$-weighted multipliers that we use to multiply the
(conformal) wave equation satisfied by
$\check{\psi} =\frac{\psi}{\vanishingStationarySol_0}$, where
$\vanishingStationarySol_0$ is a stationary and spherically symmetric
solution to $\conformalWaveOp_{\Metric}\vanishingStationarySol_0=0$ (see also \cite{vegagonzalezIntegratedLocalEnergy2024} where similar methods were used to prove Morawetz estimates). We
remark that the structure of the commutator
$[\Box_{\Metric},\rho\partial_{\rho}]$ (in other words, the radial
point structure) plays an important role in the proof of
\zcref{eq:intro:low-freq-estimate}. This is notably reminiscent of the
redshift effect, suggesting that although the true redshift effect
degenerates in extremality, a degenerate form of it persists in the
extremal black hole case.

While the blowup of the $\sigma=\rho=0$ corner allows us to produce
the correct weighted estimates in a neighborhood of the event horizon,
we nonetheless still need to achieve the global estimates in
\zcref{eq:intro:low-freq-estimate}.
To this end, we supplement the near-horizon estimate with Morawetz and
redshift estimates. Redshift estimates, the subextremal counterpart of
the aforementioned horizon-weighted estimates, capture the physical
redshift effect observed by observers near a subextremal Killing
horizon \cite{dafermosRedshiftEffectRadiation2009}, and reflect the
sink-source structure of the radial point at the cosmological horizon
\cite{vasyMicrolocalAnalysisAsymptotically2013}. In the low-frequency
regime, the Morawetz estimates, which are a particular type of
integrated local energy decay estimates, do not see trapping,
substantially simplifying their proof. In fact, in the low-frequency
regime, it is possible to prove Morawetz estimates that feature
arbitrary decay at the event horizon
\cite{aretakisStabilityInstabilityExtreme2011}.

\subsubsection{High-frequency resolvent analysis}

The prior discussion focuses on the analysis of the low-frequency
resolvent, which plays a dominant role in understanding the long-time
asymptotics of $\psi$ a solution of
\zcref{eq:intro:general-eqn}. Nonetheless, it is still necessary to
show that the component of $\psi$ away from the low-frequency regime
contributes only more rapidly-decaying behavior at infinity. To this
end, the analysis of the high-frequency resolvent is the most delicate
part of the analysis of the resolvent away from the low-frequency
regime in what follows. 

While the analysis near the degenerate event horizon of the
high-frequency resolvent turns out to be a straightforward
generalization of \zcref{eq:intro:low-freq-estimate}, the global
high-frequency analysis is complicated by the appearance of trapped
null geodesics and the corresponding complications in the Morawetz
estimates.  Fortunately, the trapped set on black hole geometries is
typically normally hyperbolic
\cite{wunschResolventEstimatesNormally2011,dyatlovSpectralGapsNormally2016,vasyMicrolocalAnalysisAsymptotically2013},
allowing Morawetz estimates to be proven by using a vectorfield
multiplier with a symbol that is doubling vanishing at the trapped
set. This has been extensively explored in black hole settings
\cite{blueSemilinearWaveEquations2003,dafermosDecaySolutionsWave2016,dafermosDecaySolutionsWave2010,tataruLocalEnergyEstimate2011,anderssonHiddenSymmetriesDecay2015,holzegelNoteIntegratedLocal2026,giorgiBoundednessDecayTeukolsky2020,vegagonzalezIntegratedLocalEnergy2024}. Normal
hyperbolicity is a local property of the trapped set and thus only
ensures a Morawetz estimate with positive control near the trapped
set. It is nonetheless often possible to prove a Morawetz estimate
that is not only positive locally at the trapped set, but also
positive globally, by choosing a vectorfield of the form
$f \Upsilon\partial_r$ such that\footnote{These are the coefficients
  of the radial derivative and the angular derivatives in the bulk
  term produced by the Morawetz vectorfield multiplier
  $f\Upsilon\partial_r$.}
\begin{equation}
  \label{eq:intro:global-morawetz-conditions}
  \left(\frac{f}{r^2} \right)'>0, \qquad (r-\rTrap) f \ge 0,
\end{equation}
where $\rTrap$ is the radius of the photon sphere.  In the context of
our high-frequency analysis, we would like to choose $f$ so that the
conditions in \zcref{eq:intro:global-morawetz-conditions} are
verified. We also need, however, that the resulting Morawetz estimate
is compatible with the near-horizon control of
\zcref{eq:intro:low-freq-estimate} i.e. that $f$ degenerates at the
event horizon. Unfortunately, on \eRNdS{} it is impossible to
simultaneously satisfy \zcref{eq:intro:global-morawetz-conditions} and
that $f$ degenerates at the event horizon. To remedy this, we prove
Morawetz estimates which are non-coercive in a neighborhood of the
event horizon, with the critical caveat being that these errors are
controllable by the high-frequency version of the aforementioned
horizon-weighted estimates in \zcref{eq:intro:low-freq-estimate}.

\subsection{Outline of the paper}

In \S \ref{sec:preliminaries}, we establish the geometric and
functional analytic preliminaries necessary for the paper. \S
\ref{sec:wave-operator} reviews properties of the wave operator, our
notion of spectral admissibility and its consequences, and the main
integration-by-parts identities we will use to prove subsequent
estimates. \S \ref{sec:main-estimates} covers the main non-low
frequency estimates, including the energy estimates, and Morawetz
estimates. It also contains a proof of the invertibility of the
stationary operator. \S \ref{sec:low-freq} contains the proof of the
weighted low-frequency estimates, and is the most technical. \S
\ref{sec:non-zero-resolvent} is devoted to analyzing the properties
of the resolvent away from zero-frequency by piecing together the
estimates proved in previous sections. \S \ref{sec:sharp-decay}
finally uses the previous estimates to establish the partial resolvent
expansion and subsequently sharp decay.

\paragraph{Acknowledgments}

A.J.F and M.A.A acknowledge support from the Deutsche
Forschungsgemeinschaft (DFG, German Research Foundation) through
Germany’s Excellence Strategy EXC 2044/2 390685587, Mathematics
M\"{u}nster: Dynamics–Geometry–Structure, from the Alexander von
Humboldt Foundation in the framework of the Alexander von Humboldt
Professorship endowed by the Federal Ministry of Education and
Research. A.J.F also acknowledges support from NSF award DMS-2303241. 

\paragraph{AI Declaration}

The mathematical arguments of the paper were developed by the authors
without the use of AI tools. The paper was first written by the
authors without the use of generative AI.  Mistral Large 4 was
subsequently used in the editing phase for correcting typos and fixing
inconsistent notation.

\section{Preliminaries}
\label{sec:preliminaries}

\subsection{The (cold extremal) Reissner--Nordstrom--de Sitter family}

The \RNdS{} family of spherically symmetric stationary black holes are
a family of solutions to the Einstein-Maxwell equations with a
positive cosmological constant $\Lambda$. In Boyer-Lindquist coordinates, the
\RNdS{} metric takes the form
\begin{equation*}
  \Metric=  -\Upsilon dt^2 + \Upsilon^{-1}dr^2 + r^2d\omega^2,\qquad
  \Upsilon = 1- \frac{2M}{r} - \frac{\Lambda}{3}r^2 + \frac{Q^2}{r^2},
\end{equation*}
where $M$ is the black hole mass and $Q$ is the black hole charge.
The inverse metric can thus be written as
\begin{equation}
  \label{eq:RN-dS:inverse:Boyer Lindquist}
  \Metric^{\alpha\beta} = - \frac{1}{\Upsilon}\partial_t^{\alpha}\partial_t^{\beta}
  + \Upsilon \partial_r^{\alpha}\partial_r^{\beta}
  + r^{-2}\Metric_{\Sphere^2}^{-1}.
\end{equation}
We introduce the following vectorfield
\begin{equation}
  \label{eq:HprVF-def}
  \HprVF\vcentcolon={} \Upsilon\partial_r, 
\end{equation}
which we note is regular at both the event and the cosmological
horizon, so that the inverse metric can be represented as
\begin{equation*}
  \Metric^{\alpha\beta}
  = \frac{1}{\Upsilon}\left( T^{\alpha}T^{\beta}
    + \HprVF^{\alpha}\HprVF^{\beta} \right)
  + r^{-2}\Metric_{\Sphere^2}^{-1}, \qquad T\vcentcolon= \partial_t. 
\end{equation*}
Observe that $r^2\Upsilon$ is a fourth-order polynomial with three
positive roots and one negative root. We write the roots as
\begin{equation*}
  r_- < r_+ < r_{\EventHorizon} < r_{\CosmologicalHorizon}, 
\end{equation*}
noting that the three positive roots determine the locations of the
Killing horizons of the spacetime, with $r_+$ determining the location
of the inner (Cauchy) horizon, $r_{\EventHorizon}$ determining the location of the
event horizon, and $r_{\CosmologicalHorizon}$ determining the location
of the cosmological horizon.

We say that a given \RNdS{} black hole is subextremal if the four
roots of $\Upsilon$, and thus the three Killing horizons are distinct,
and we say that a \RNdS{} black hole is \emph{extremal} if this is not
the case. In this paper, we will only be interested in one form of
extremality, namely, the case of the \emph{cold extremal} \RNdS{} black hole.

\begin{definition}
  A given \RNdS{} black hole, is \emph{cold extremal} if
  \begin{equation}
    \label{eq:cold-extremal:root-condition}
    r_- < r_+= r_{\EventHorizon} < r_{\CosmologicalHorizon}.
  \end{equation}
\end{definition}
Since we are only interested in the cold extremal \RNdS{} family, we
will always have a distinct event horizon $\EventHorizon$ and
cosmological horizon $\CosmologicalHorizon$, which bound the static
region of the \RNdS{} spacetime under consideration. We will also
henceforth use \eRNdS{} to always refer to cold \eRNdS, unless
explicitly stated otherwise.

Note that in cold extremal \RNdS, we can also characterize
\begin{equation}
  \label{eq:Upsilon:eRNdS:only-rH-Lambda}
  \Upsilon = -\frac{(r-r_{\EventHorizon})^2(-3 + r^2\Lambda + 2r r_{\EventHorizon}\Lambda + 3r_{\EventHorizon}^2\Lambda)}{3r^2}.
\end{equation}
Since we can also decompose
\begin{equation*}
  \Upsilon = -\frac{\Lambda}{3r^2}(r-r_{\EventHorizon})^2(r-r_{\CosmologicalHorizon})(r-r_-),
\end{equation*}
we obtain the constraints
\begin{align*} r_{-} = - (2r_{\EventHorizon}
  + r_{\CosmologicalHorizon}), \qquad
  Q^2 =- \frac{\Lambda}{3}r_{\EventHorizon}^2 r_{\CosmologicalHorizon} r_-
\end{align*} 
Additionally, we have 
\begin{equation}
  \label{eq:renorm-lapse:rH-Lambda-expression}
  (r-r_{\CosmologicalHorizon})(r-r_-) = \frac{-3 + r^2\Lambda + 2r r_{\EventHorizon}\Lambda + 3r_{\EventHorizon}^2\Lambda}{\Lambda},\qquad
  (r_{\EventHorizon}-r_{\CosmologicalHorizon})(r_{\EventHorizon}-r_-) = \frac{-3 + 6r_{\EventHorizon}^2\Lambda}{\Lambda}.
\end{equation}
This also implies that
\begin{equation}
  \label{eq:subextremality consequence:Lambda vs r2}
  \frac{\Lambda}{3}<\frac{1}{r^2},\qquad
  r_{\EventHorizon}^2\Lambda < \frac{1}{2},
\end{equation}
and
\begin{equation}
  \label{eq:rC-in-terms-of-rH}
  r_{\CosmologicalHorizon} = -r_{\EventHorizon} + \sqrt{\frac{3-2r_{\EventHorizon}^2\Lambda}{\Lambda}}.
\end{equation}
We denote by \(\rho \vcentcolon= (r-r_\EventHorizon)\) and define the
renormalized lapse function \(\renormLapse\) by the relation
\(\frac{\Upsilon}{\rho^2}= \frac{\renormLapse}{r^2}\),
i.e.
\begin{equation}
  \label{def:renormalized-lapse-function}
  \renormLapse \vcentcolon= - \frac{\Lambda}{3} (r-r_{\CosmologicalHorizon})(r-r_-). 
\end{equation}
Notice that using \zcref{eq:renorm-lapse:rH-Lambda-expression} and the
fact that $2r_{\EventHorizon}^2\Lambda\in (0, 1)$ for the cold
\eRNdS{} family, we have in particular that
\begin{equation}
  \label{def:renormalized-lapse-bounds}
  \renormLapse(r_{\EventHorizon}) \in (0, 1).
\end{equation}

\subsubsection{Smooth coordinate extension}
\label{sec:smooth-coordinate-extension}

The apparent singularities at the event horizon $\EventHorizon$ and
the cosmological horizon $\CosmologicalHorizon$ in the \RNdS{} metric
in \eqref{eq:RN-dS:Boyer-Lindquist} are in fact only coordinate
singularities, and can be removed by a good choice of coordinates.

We construct below a set of coordinates which is well-defined globally
on $\Manifold$ (see \cite{hintzGlobalNonLinearStability2018} for a
similar construction on Kerr--de Sitter).
\begin{lemma}
  \label{lemma:eRNdS:smooth-coordinate}
  Denote by $r_{\operatorname{crit}}$ the unique critical point of
  $\Upsilon$ in $(r_{\EventHorizon}, r_{\CosmologicalHorizon})$, and let
  \begin{equation*}
    c_{*} = \Upsilon(r_{\operatorname{crit}})^{-\frac{1}{2}}.
  \end{equation*}
  Then, letting
  \begin{equation*}
    F'(r) =
    \begin{cases}
      -\Upsilon^{-1}\sqrt{1-c_{*}^2\Upsilon}, &\qquad  r < r_{\operatorname{crit}},\\
      \Upsilon^{-1}\sqrt{1-c_{*}^2\Upsilon}, &\qquad  r > r_{\operatorname{crit}},
    \end{cases}
  \end{equation*}
  defines a smooth function $F$ on $\Manifold$ up to an additive constant. Then, if
  \begin{equation}
    \label{eq:global-time-coordinate:def}
    \tau = t-F(r), 
  \end{equation}
  then the metric and its inverse are given by
  \begin{equation*}
    \begin{split}
      \Metric_{Q, M, \Lambda} ={}& -\Upsilon \,d\tau^2
                                   \mp 2\sqrt{1-c_{*}^2\Upsilon}\,d\tau dr
                                   + c_{*}^2\,dr^2
                                   + r^2\Metric_{\Sphere^2},\\
      \Metric^{-1}_{Q, M, \Lambda}={}& -c_{*}^2\,\partial_{\tau}^2
                                       \mp 2\sqrt{1-c_{*}^2\Upsilon}\,\partial_{\tau}\partial_r
                                       + \Upsilon\partial_r^2
                                       + r^{-2}\Metric_{\Sphere^2}^{-1},
    \end{split}
  \end{equation*}
  for $\pm (r-r_{\operatorname{crit}}) \ge 0$.
\end{lemma}
\begin{proof}
  Direct computation. 
\end{proof}
We will denote $\tau$-constant hypersurfaces by
\begin{equation}
  \label{eq:Sigma:def}
  \Sigma = \Sigma(\tau).
\end{equation}
Observe that denoting $X=\partial_r$, $T=\partial_\tau$ in the global
coordinates of \zcref{lemma:eRNdS:smooth-coordinate}, we have that
\begin{align}
  \label{eq:Morawetz-R-def}
  \HprVF = \Upsilon
  X \mp \sqrt{1-c_{\star}^2\Upsilon}T,
\end{align}
where $\HprVF$ is as defined in \zcref{eq:HprVF-def}. For notational convenience, for the rest of the paper we denote \begin{equation}
	h_{\mp} \vcentcolon = \mp \sqrt{1-c_{\star}^{2}\Upsilon}.
\end{equation} 

\RNdS{} black holes contain trapped null
geodesics that live on a photon sphere.
\begin{lemma}
  \label{lemma:trapping}
  The only trapped null geodesics on \eRNdS{} spacetimes live on the photon sphere
  \begin{equation}
    \label{eq:trapping-radius-value}
    \rTrap = 2r_{\EventHorizon} - 2r_{\EventHorizon}^3\Lambda.
  \end{equation}
\end{lemma}
\begin{proof}
  In order to locate the photon sphere we   study the geodesic flow in the
  \RNdS{} background for null geodesics confined at constant radius. We use the Hamiltonian formulation, and Boyer-Lindquist coordinates
                \((\vec{x},\vec{p})=(t,r,\theta,\phi,\sigma,\xi,\eta_\theta,\eta_\phi)\)
  for the cotangent bundle \(T^{*}M\). Let
  \(H(x,p) = \frac{1}{2}g^{ab}p_ap_b\) be the kinetic-energy
  Hamiltonian, then the  Hamiltonian vector field is uniquely determined
  by
  \(X_H = \frac{\partial H }{\partial_{p_i}}\frac{\partial}{\partial
    x^i} - \frac{\partial H}{\partial_{x_i}}\frac{\partial}{\partial
    p_{i}}\). Note, \begin{align*} H(x,p) = \frac{1}{2} \left(
      -\frac{1}{\Upsilon} \right)\sigma^2 + \frac{1}{2}\Upsilon \xi^2
      +\frac{1}{2} r^{-2} \gamma^{AB} \eta_A\eta_B
    \end{align*}
    and we readily have \begin{align*}
      X_H & = -\frac{\sigma}{\Upsilon}\partial_t + \Upsilon\xi \partial_r + r^{-2}\eta_\theta \partial_\theta + \frac{1}{r^2\sin\theta^2}\eta_\phi \partial_\phi  \\
          & \quad - \left( \frac{\Upsilon'}{2\Upsilon^2} + \frac{1}{2}\Upsilon' - \frac{1}{r^3}|\eta|^2_\gamma \right)\partial_\xi + \frac{1}{r^2}\frac{\cos\theta}{\sin\theta^3}\eta_\phi^2 \partial_{\eta_\theta}.
    \end{align*}
    Therefore, given a curve \(\gamma: I \to T^{*}M\), 
    \(\gamma(s) = (\vec{x}(s), \vec{p}(s))\), which is an integral curve to
    the Hamiltonian vectorfield \(X_H\), yields

    \begin{align*}
  \dot{t} &= - \frac{\sigma}{\Upsilon}, &
  \dot{r} &= \Upsilon\xi, &
  \dot{\theta} &= r^{-2}\eta_\theta, &
  \dot{\phi} &= \frac{1}{r^2\sin^2\theta}\eta_\phi \\
  \dot{\sigma} &= 0, &
  \dot{\xi} &= -\frac{\Upsilon'}{2\Upsilon^2} -\frac{1}{2}\Upsilon' + r^{-3} |\eta|^2, &
  \dot{\eta_\theta} &= r^{-2}\frac{\cos\theta}{\sin^3\theta}\eta_\phi^{2}, &
  \dot{\eta_\phi} &= 0.
\end{align*}
    Observe that conservation of energy and conservation of angular momentum imply
    \begin{align*}
      \dot{t} \vcentcolon= \frac{E}{\Upsilon}, \qquad \dot{\phi} \vcentcolon= \frac{L_z}{r^2\sin\theta^2}. 
    \end{align*}
                    For simplicity, fix $\theta = \frac{\pi}{2}$, then for null geodesics,
     \(g(\dot{\gamma},\dot{\gamma})=0\),  we obtain the constraint
    \begin{align*}
      -\Upsilon \dot{t}^2 +\frac{1}{\Upsilon}\dot{r}^2 + r^2 \dot{\phi}^2 =0 \hspace{1cm}
      \text{or}\qquad \dot{r}^2 = E^2 - \Upsilon \frac{L_z^2}{r^2}
    \end{align*}
    For circular orbits we have \(\dot{r}=0\), and for the motion to be
    sustained (no external force) we require
    \(\frac{d}{dr} \left( \frac{\Upsilon}{r^2} \right) =0\),
    i.e. \(r\Upsilon' -2\Upsilon =0 \). Then, using the expression for
    $\Upsilon$ in \zcref{eq:Upsilon:eRNdS:only-rH-Lambda}, we have that
    \begin{equation*}
      \label{eq:Trapping-relation}
      r\Upsilon' -2\Upsilon
                        = -\frac{2(r-r_{\EventHorizon})}{r^2}(r-(2r_{\EventHorizon} - 2\Lambda r_{\EventHorizon}^3)). 
    \end{equation*}
    This implies that the photon sphere is precisely $\rTrap = 2r_{\EventHorizon} - 2\Lambda r_{\EventHorizon}^3$, as desired.

  \end{proof}

\subsubsection{Domain of integration and conventions}
\label{sec:domain-of-integration}

In this section, we define the main spacetime domains of integration
and conventions of integration on boundary hypersurfaces that will be
used throughout the paper.

For $\tau$ as defined in
\zcref[noname]{eq:global-time-coordinate:def}, and the Boyer-Lindquist
$r$ coordinate, let
\begin{equation*}
  \mathcal{M}\vcentcolon= \Real^+_\tau\times \left(
    r_{\EventHorizon},
    r_{\CosmologicalHorizon} \right)_r\times
  \Sphere^2.
\end{equation*}

In what follows $\mathcal{M}(\tau_1,\tau_2)$ will denote
$\mathcal{M}\cap \curlyBrace*{\tau\in [\tau_1, \tau_2]}$. Similarly, for $I$
an interval in $\Real$, $\mathcal{M}_{r\in I}(\tau_1,\tau_2)$ will
denote
$\mathcal{M}\cap \curlyBrace*{\tau\in [\tau_1, \tau_2]}\cap \{r\in
I\}$, and $\Sigma_{r\in I}(\tau)$ will denote
$\Sigma(\tau)\cap \curlyBrace*{r\in I}$, where we recall
$\Sigma(\tau)$ are the level sets of the coordinate $\tau$ as defined in \zcref{eq:global-time-coordinate:def}.

\begin{definition}[Boundaries of $\mathcal{M}$]
  The \emph{boundary of $\Manifold(\tau_1,\tau_2)$} is
  given by
  \begin{equation*}
    \partial \Manifold(\tau_1,\tau_2)
    = \Sigma(\tau_1)
    \cup \Sigma(\tau_2)
    \cup \EventHorizon(\tau_1,\tau_2)
    \cup \CosmologicalHorizon(\tau_1,\tau_2),
  \end{equation*}
  where 
  \begin{gather}
    \label{eq:doi-boundary:boundary-defs}
    \CosmologicalHorizon(\tau_1,\tau_2) \vcentcolon= \CosmologicalHorizon\bigcap\Manifold(\tau_1,\tau_2),
    \qquad
    \EventHorizon(\tau_1,\tau_2) \vcentcolon= \EventHorizon\bigcap\Manifold(\tau_1,\tau_2).
  \end{gather}
\end{definition}
Our convention for integrals on $\mathcal{A}$, $\SigmaStar$, and
$\Sigma(\tau)$ is that for $f$ a scalar function on $\mathcal{M}$
\begin{equation*}
  \begin{split}
    \int_{\EventHorizon(\tau_1,\tau_2)}f ={} \int_{\Sphere^2}\int_{\tau_1}^{\tau_2}f\,r^2d \tau d\mathring{\gamma},\qquad
    \int_{\CosmologicalHorizon(\tau_1,\tau_2)}f ={} \int_{\Sphere^2}\int_{\tau_1}^{\tau_2}f\,r^2d \tau d\mathring{\gamma},\qquad
    \int_{\Sigma(\tau)}f ={} \int_{\Sphere^2}\int_{r_{\EventHorizon}}^{r_{\CosmologicalHorizon}}f\,r^2drd\mathring{\gamma}.
  \end{split}  
\end{equation*}

\subsection{Hardy}

\begin{lemma}
  \label{lemma:Hardy:general}
  Let $f\in C^1([a,b])$ with $a, b\in \Real_{\ge0}$ and $a<b$. Then
  for $q\in \Real\backslash\{-1\}$,
  \begin{equation}
    \label{eq:Hardy:general}
    \int_a^bx^q\abs*{f}^2(x)\,dx
    \le \frac{2}{q+1}\left( b^{q+1}\abs*{f}^2(b) - a^{q+1}\abs*{f}^2(a)\right)
    + \frac{4}{(q+1)^2}\int_a^bx^q\abs*{x\partial_xf(x)}^2\,dx.
  \end{equation}
\end{lemma}
\begin{proof}
  See the proof of Lemma 2.2 in \cite{gajicLatetimeAsymptoticsGeometric2023}. 
\end{proof}

A direct application leads to the following corollary.
\begin{lemma}[Hardy inequality in one dimension]
  \label{lem:Hardy1D}
  Let $\beta > -1$ and $f \in C_c^\infty([0,R))$. Then
  \begin{equation}
    \label{eq:Hardy1D}
    \int_0^R \rho^{\beta} f(\rho)^2   d\rho
    \le\frac{4}{(\beta+1)^2}\int_0^R \rho^{\beta+2} |f'(\rho)|^2   d\rho .
  \end{equation}
  
            \end{lemma}

\subsection{Weighted spaces}
\begin{definition}
  \label{def:bSobolev}
  For $\Sigma$ as defined in \zcref{eq:Sigma:def}, we define
  the following function spaces, where $\rho= r-r_{\EventHorizon}$ is
  the boundary-defining function for the event horizon. 
  \begin{enumerate}
  \item For $s\in \mathbb{N}_0$, $\ell\in \Real$, we define the
    \emph{weighted $b$-Sobolev space}
    $\bSobolev{s,\ell}(\Sigma) = \rho^{\ell}\bSobolev{s}(\Sigma)$,
    where for $\ell=s=0$,
    $\bSobolev{0,0}(\Sigma) = \bSobolev{0}(\Sigma) = L^2(\Sigma)$,
    while for $s\in \mathbb{N}$, the $b$-Sobolev space
    $\bSobolev{s}(\Sigma)$ consists of all $u\in L^{2}(\Sigma)$ such
    that $Au\in L^2(\Sigma)$ for all $A\in \bDiff^s(\Sigma)$. In
    particular, $\bSobolev{s, \ell}(\Sigma)$ is a Hilbert space with
    norm
    \begin{equation*}
      \norm*{u}^2_{\bSobolev{s,\ell}(\Sigma)}
      \vcentcolon = \sum_{j=0}^s\sum_k\norm*{A_{jk}u}^2_{L^2(\Sigma)},
    \end{equation*}
    where the inner sum is taken over a finite set of $A_{jk}$
    spanning $\bDiff^j(\Sigma)$ over $C^{\infty}(\Sigma)$. 
    
  \item For $s, \ell\in \Real$ and $h>0$, the \emph{semiclassical
      $b$-Sobolev space}
    $\semiclassicalSobolev{s,\ell}{h}(\Sigma) =
    \rho^{\ell}\semiclassicalSobolev{s}{h}(\Sigma)$ is equal to
    $\bSobolev{s,\ell}(\Sigma)$ as a vector space, but with norm given by
    \begin{equation*}
      \norm*{u}^2_{\semiclassicalSobolev{s,\ell}{h}(\Sigma)}
      \vcentcolon=\sum_{j=0}^s\sum_{k}\norm*{h^jA_{jk}u}_{L^2(\Sigma)}^2,
    \end{equation*}
    where the inner sum is taken over a finite set of $A_{jk}$
    spanning $\bDiff^j(\Sigma)$ over $C^{\infty}(\Sigma)$. 
  \item For $\alpha\in \Real$, we define the \emph{conormal space}
    $\conormalSpace{\alpha}(\Sigma) =
    \rho^{\alpha}\conormalSpace{0}(\Sigma)$ to consist of all
    $u\in \rho^{\alpha}L^{\infty}(\Sigma)$ so that
    $Au\in \rho^{\alpha}L^{\infty}(\Sigma)$ for all $A\in \bDiff(\Sigma)$.
  \item We define the spaces
    \begin{equation*}
      \bSobolev{s, \ell-}(\Sigma)\vcentcolon= \bigcup_{\varepsilon>0}\bSobolev{s, \ell-\varepsilon}(\Sigma),\qquad
      \conormalSpace{\alpha-}(\Sigma)\vcentcolon = \bigcup_{\varepsilon>0}\conormalSpace{\alpha-\varepsilon}(\Sigma).
    \end{equation*}
  \end{enumerate}
\end{definition}

In the context of studying the wave operator on \eRNdS, the correct
notion of regularity across the cosmological horizon is given in terms
of extendible distributions, and their duals, the supported
distributions.
\begin{definition}
  Let $s, \ell, \alpha\in \Real$. 
  \begin{enumerate}
  \item The space
    $\bSobolevExt{s, \ell}(\Sigma) =
    \rho^{\ell}\bSobolevExt{s}(\Sigma)$, of weighted \emph{extendible
      distributions} is the space of restrictions of elements of
    $\bSobolev{s, \ell}(\Real^+_{\rho}\times \Sphere^2)$ to
    $\Sigma$. The semiclassical space
    $\semiclassicalSobolevExt{s, \ell}{h}(\Sigma)$ is defined
    similarly.
\item  The space 
    $\bSobolevSupp{s, \ell}(\Sigma) =
    \rho^{\ell}\bSobolevSupp{s}(\Sigma)$, of weighted \emph{supported
      distributions} is the subset of
    $\bSobolev{s, \ell}(\Real^+_{\rho}\times \Sphere^2)$ with support in
    $\Sigma$. The semiclassical space
    $\semiclassicalSobolevSupp{s, \ell}{h}(\Sigma)$ is defined
    similarly.
  \item The space
    $\conormalSpaceExt{\alpha}(\Sigma) =
    \rho^{\alpha}\conormalSpaceExt{0}(\Sigma)$ as the space of
    restrictions of elements of
    $\conormalSpace{\alpha}(\Real^+_{\rho}\times \Sphere^2)$ to
    $\Sigma^{\circ}$.
  \end{enumerate}
  
\end{definition}
\begin{remark}
  We will often abuse the notation and use
  $\bSobolev{s, \ell}(\Sigma)$ and $\conormalSpaceExt{\alpha}(\Sigma)$
  to denote the space of extendible distributions
  $\bSobolevExt{s, \ell}(\Sigma)$ and $\conormalSpace{\alpha}(\Sigma)$
  respectively.
\end{remark}
Noting that $r^2dr\abs*{d\Metric_{\Sphere^2}} =
r^2(\rho^{\frac{1}{2}})^2\frac{d\rho}{\rho}\abs*{d\Metric_{\Sphere^2}}$
is a weighted $b$-density, Sobolev embedding implies
\begin{equation}
  \label{eq:Sobolev-embedding}
  \bSobolev{\infty,\ell}(\Sigma)\subset \conormalSpace{\ell-\frac{1}{2}}(\Sigma)\subset \bSobolev{\infty, \ell-}(\Sigma).
\end{equation}

It will also be convenient for the purpose of this paper to consider
Sobolev spaces which encode some vanishing not only at the event
horizon, but also at the cosmological horizon, which we will write as
\begin{equation}
  \label{eq:bSobolev-including-cosmological-horizon:def}
  \bSobolev{s, \ell, \ell'}(\Sigma)\vcentcolon (r-r_{\CosmologicalHorizon})^{\ell'}\bSobolev{s, \ell}(\Sigma). 
\end{equation}

\begin{definition}
  We define the \emph{resolved space} (for positive frequencies)
  $\resolvedSpace$ as the blow up
  \begin{equation*}
    \resolvedSpace\vcentcolon= \curlyBrace*{\Sigma\times [0, 1)_{\sigma}; \partial\Sigma\times \{0\}}.
  \end{equation*}
  We will denote the blow-down map by
  $\beta: \resolvedSpace\to [0,1)\times \Sigma$. We denote the
  boundary hypersurfaces by
  \begin{itemize}
  \item $\tfResSpace$: the \emph{front face};
  \item $\bfResSpace$: the \emph{$b$-face}, the lift of $[0,1)\times \partial\Sigma$. i.e. the closure of $\beta^{-1}((0,1)\times \partial\Sigma)$; 
  \item $\zfResSpace$: the \emph{zero face}, the lift of $\{0\} \times \Sigma$, i.e. the closure of $\beta^{-1}(\{0\}\times \Sigma^{\circ})$. 
  \end{itemize}
\end{definition}

\begin{figure}[ht]
  \centering
  \begin{tikzpicture}[scale=1,every node/.style={scale=1.0}]
  \def \s{2}
  \coordinate (cornerblowupN) at (0, \s);
  \coordinate (cornerblowupE) at (\s, 0);
  \coordinate (limitN) at (0, 2*\s);
  \coordinate (limitE) at (2*\s, 0);

  \draw (limitN) -- node[pos=0.5,anchor=east]{bf} (cornerblowupN);
  \draw (cornerblowupN) arc (90:0:\s) node[midway,anchor=north east]{tf};
  \draw (cornerblowupE) -- node[pos=0.5,anchor=north]{zf} (limitE);

  \def \offset{0.2*\s}
  \coordinate (cornerbFtF) at ($(cornerblowupN) + (\offset,\offset)$);
  \coordinate (cornertFzF) at ($(cornerblowupE) + (\offset,\offset)$);

  \def \len{0.6*\s}
  \draw[->] (cornerbFtF) -- ++ (0, \len) node[anchor=south]{$\sigma$};
  \draw[->] (cornerbFtF) arc (90:60:\s) node[anchor=south west]{$\widehat{\rho} =\rho/\sigma$};

  \draw[->] (cornertFzF) -- ++ (\len,0) node[anchor=south west]{$\rho$};
  \draw[->] (cornertFzF) arc (0:30:\s) node[anchor = west]{$\widehat{\sigma} = \sigma/\rho$};
\end{tikzpicture}
   \caption{The resolved space $\resolvedSpace$ with local coordinates.}
  \label{fig:resolved-Sigma}
\end{figure}
Observe that in $\rho<1$, the functions
\begin{equation*}
  \rho_{\bfResSpace}\vcentcolon= \frac{\rho}{\rho+\sigma},\qquad
  \rho_{\tfResSpace}\vcentcolon= \rho+\sigma,\qquad
  \rho_{\zfResSpace}\vcentcolon= \frac{\sigma}{\rho+\sigma},
\end{equation*}
are smooth boundary-defining hypersurfaces of
$\bfResSpace, \tfResSpace, \zfResSpace$ respectively. Away from
$\zfResSpace$, we will typically use
$\widehat{\rho} = \frac{\rho}{\sigma}$ and $\sigma$, and away from
$\bfResSpace$, it will be more convenient to use $\rho$ and
$\widehat{\sigma} = \frac{\sigma}{\rho}$.

\begin{definition}
  \label{def:conormal-mfd-with-corners:def}
  On the manifold with corners $\resolvedSpace$, we consider conormal spaces
  \begin{equation*}
    \conormalSpace{\alpha,\beta,\gamma}(\resolvedSpace)
    = \rho_{\bfResSpace}^{\alpha}\rho_{\tfResSpace}^{\beta}\rho_{\zfResSpace}^{\gamma}\conormalSpace{0,0,0}(\resolvedSpace),
  \end{equation*}
  where $\conormalSpace{0,0,0}(\resolvedSpace)$ consists of all locally
  bounded functions that remain such upon application of any finite
  number of vector fields tangent to all boundary hypersurfaces of
  $\resolvedSpace$. 
\end{definition}

To capture partial polyhomogeneous expansions, we will also make the
following definitions. 
\begin{definition}
  \label{def:index-set}
  A subset $\mathcal{E}\subset \Complex\times \Natural_0$ is called an
  \emph{index set} if the number of $(z, k)\in \mathcal{E}$ with
  $\Re z< C$ is finite for any fixed $C\in \Real$ and moreover,
  $(z,k)\in \mathcal{E}$ implies that $(z+1,k)\in \mathcal{E}$ and if
  $k\ge 1$, also $z, k-1)\in \mathcal{E}$. We let
  $\inf \Re \mathcal{E}$ denote the smallest value of $\Re z$ among
  all $(z,k)\in \mathcal{E}$.

  A typical index set is
  \begin{equation*}
    (z_0, k_0) \vcentcolon= \curlyBrace*{(z, k)\in \Complex \times \Natural_0: k\le k_0, z-z_0\in \Natural_0}. 
  \end{equation*}
\end{definition}

\begin{definition} 
  Let $\mathcal{E}$ be an index set as defined in
  \zcref[cap]{def:index-set},
  $\alpha_0\vcentcolon= \inf\Re\mathcal{E}$, $\alpha\in \Real$, and
  define $\beta= \min (\alpha_0, \alpha)$. Then we define the space
  $ \conormalSpace{(\mathcal{E}, \alpha)}(\Sigma)\subset
  \mathcal{A}^{\beta-}(\Sigma)$ to be the set of functions $u$ which
  are smooth in $\Sigma^{\circ}$ and which near $\partial \Sigma$ have
  a partial expansion
  \begin{equation*}
    u - \sum_{\substack{(z, k)\in \mathcal{E} \\ \Re z\le \alpha}}u_{z,k}(\omega)\rho^z(\log\rho)^k\in \conormalSpace{\alpha}(\Sigma)
  \end{equation*}
  for some $u_{z,k}\in C^{\infty}(\partial \Sigma)$.
\end{definition}

\begin{definition}
  Let
  $\mathcal{E}_{\bfResSpace}, \mathcal{E}_{\tfResSpace},
  \mathcal{E}_{\zfResSpace}$ be three index sets, with
  $\alpha_{0,\bfResSpace} = \inf\Re \mathcal{E}_{\bfResSpace}$,
  $\alpha_{0,\tfResSpace} = \inf\Re \mathcal{E}_{\tfResSpace}$,
  $\alpha_{0,\zfResSpace} = \inf\Re
  \mathcal{E}_{\zfResSpace}$. Defining
  $\beta_{\bfResSpace} = \min(\alpha_{0, \bfResSpace},
  \alpha_{\bfResSpace})$,
  $\beta_{\tfResSpace} = \min(\alpha_{0, \tfResSpace},
  \alpha_{\tfResSpace})$,
  $\beta_{\zfResSpace} = \min(\alpha_{0, \zfResSpace},
  \alpha_{\zfResSpace})$, we define
  \begin{equation*}
    \conormalSpace{(\mathcal{E}_{\bfResSpace}, \alpha_{\bfResSpace}), (\mathcal{E}_{\tfResSpace}, \alpha_{\tfResSpace}), (\mathcal{E}_{\zfResSpace}, \alpha_{\zfResSpace})}(\resolvedSpace)
  \end{equation*}
  to consist of all
  $u\in
  \conormalSpace{\beta_{\bfResSpace}-,\beta_{\tfResSpace}-,\beta_{\zfResSpace}-}(\resolvedSpace)
  $ which have partial expansions with conormal remainders at all
  boundary hypersurfaces in the sense that in a collar neighborhood
  $[0, \varepsilon)_{\rho_{\zfResSpace}}\times \zfResSpace$ of the
  zero face $\zfResSpace\simeq \Sigma$, there exists
  $u_{\zfResSpace,(z,k)}\in \conormalSpace{(\mathcal{E}_{\tfResSpace},
    \alpha_{\tfResSpace})}(\zfResSpace)$ such that
  \begin{equation*}
    u - \sum_{\substack{(z,k)\in \mathcal{E}_{\zfResSpace}\\ \Re z\le \alpha_{\zfResSpace}}} u_{\zfResSpace, (z,k)}(x)\rho_{\zfResSpace}^z(\log\rho_{\zfResSpace})^k \in \conormalSpace{\beta_{\tfResSpace}-, \alpha_{\zfResSpace}}([0, \varepsilon)\times \zfResSpace),
  \end{equation*}
  where the exponents on the right are the weights at
  $[0,\epsilon)\times \partial\zfResSpace$ and
  $\{0\}\times \zfResSpace$ respectively, with similar partial
  expansions for $u$ at $\tfResSpace$ and $\bfResSpace$.
\end{definition}

\begin{definition}
  \label{def:partially-polyhomogeneous-spaces}
  \emph{Partially polyhomogeneous spaces} such as
  $\conormalSpace{\alpha_{\bfResSpace}, \alpha_{\tfResSpace},
    (\mathcal{E}_{\zfResSpace},
    \alpha_{\zfResSpace})}(\resolvedSpace)$ have partial expansions
  only at the boundary hypersurfaces at which an index set is given.
\end{definition}

We also define some weighted spaces that will capture the asymptotic
behavior of solutions to the conformal wave equation.

\begin{definition}
  \label{def:compactified-M-def}
  Consider $\uptau = \tau^{-1}$. Then the compactification of the
  causal future of $\tau=0$ inside of $\Manifold$ is defined by
  \begin{equation*}
    \Manifold_+ \vcentcolon \left[[0,\infty]_{\tau}\times \Sigma; \{\infty\}\times \partial\Sigma\right]
  \end{equation*}
  and has five boundary hypersurfaces (although we will only analyze
  the behavior of the solution on the first four)
  \begin{enumerate}
  \item The Cauchy surface $\Sigma_0 = \tau^{-1}(0)$,
  \item The event horizon $\EventHorizonFuture$, 
  \item The front face at the event horizon $I^+$,
  \item Spatially compact future infinity $\mathcal{K}^+$: the lift of $\uptau^{-1}(0)$
  \item The cosmological horizon
    . 
  \end{enumerate}
\end{definition}

\begin{figure}[ht]
  \label{fig:resolved-infinity}
  \centering
  \begin{tikzpicture}[scale=1,every node/.style={scale=1.0}]
  \def \s{2}
  \coordinate (mainblowup) at (0,1.5*\s);
  \coordinate (mainblowupE) at ($(mainblowup) + (0.5*\s,0)$);
  \coordinate (mainblowupW) at ($(mainblowup) - (0.5*\s,0)$);
  \coordinate (limitE) at (2*\s, 1.5*\s);
  \coordinate (limitW) at (-2*\s, 1.5*\s);
  \coordinate (SigmaE) at (2*\s, 0);
  \coordinate (SigmaW) at (-2*\s, 0);

  \draw (limitW) -- node[midway,anchor=south]{$I^+$} (mainblowupW)
  arc (-180:0:0.5*\s) node[midway,anchor=south]{$\mathcal{K}^+$}
-- node[midway,anchor=south west]{$\CosmologicalHorizon^+$}
  (SigmaE)
  -- node[midway,anchor=north]{$\Sigma$}
  (SigmaW) -- node[midway,anchor=east]{$\EventHorizon^+$} cycle ;

   \def \offset{0.1*\s}
   \coordinate (cornerHI) at ($(limitW) + (\offset,-\offset)$);
   \coordinate (cornerIK) at ($(mainblowupW) + (-\offset,-\offset)$);
   \coordinate (cornerK) at ($(mainblowup) - (0,0.5*\s) + (0, -\offset)$);
   
   \def \len{0.4*\s}
   \draw[->,blue] (cornerHI) -- ++ (\len, 0) node[anchor=north]{$\tau\rho$};
   \draw[->,blue] (cornerHI) -- ++ (0, -\len) node[anchor=west]{$\tau^{-1}$};

   \draw[->,red] (cornerIK) -- ++ (-\len,0) node[anchor=north]{$(\rho\tau)^{-1}$};
   \draw[->,red] (cornerIK) arc (-180:-145:0.5*\s) node[anchor=north east]{$\rho$};

   \draw[->,black] (cornerK) arc (-90:-55:0.5*\s) node[anchor=north]{$x$};
   \draw[-,black] (cornerK) arc (-90:-125:0.5*\s);
   \draw[->, black] (cornerK) -- ++ (0, -\len)node[anchor=west]{$\uptau$};

\end{tikzpicture}

   \caption{The compactification $\Manifold^+$ in
    \zcref{def:compactified-M-def} with local coordinates near on
    boundaries near the degenerate event horizon.}
\end{figure}

\begin{definition}
  Denoting by
  $\rho_{\EventHorizon^+}, \rho_{I^+}, \rho_{\mathcal{K}^+}\in
  C^{\infty}(\Manifold_+)$ the boundary defining functions of
  $\EventHorizon^+, I^+$, and $\mathcal{K}^+$ respectively, we define
  the space of conormal functions
  \begin{equation*}
    \conormalSpace{\alpha,\beta,\gamma}(\Manifold_+)
    \vcentcolon = \rho_{\EventHorizon^+}^{\alpha}\rho_{I^+}^{\beta}\rho_{\mathcal{K}^+}^{\gamma}\conormalSpace{0,0,0}(\Manifold_+),
  \end{equation*}
  which are smooth at $\Sigma_0$.  Function spaces with partial
  polyhomogeneous expansions at some of the boundary hypersurfaces are
  denoted as usual.
\end{definition}

Note that away from $\mathcal{K}^+$,
\begin{equation*}
  \rho_{\EventHorizon^+, 1} \vcentcolon= \frac{\rho}{\uptau} = \rho\tau\vcentcolon= \nu, \qquad \rho_{I^+,1} \vcentcolon \uptau  = \tau^{-1}
\end{equation*}
are defining functions of $\EventHorizon^+$ and $I^+$, respectively.
Away from $\EventHorizon$ on the other hand,
\begin{equation*}
  \rho_{\mathcal{K}^+, - } \vcentcolon= \frac{\uptau}{\rho} = (\rho\tau)^{-1} , \qquad
  \rho_{I^+, 0}\vcentcolon = \rho
\end{equation*}
are defining functions of $\mathcal{K}^+$ and $I^+$ respectively. In particular,
\begin{equation*}
  I^+ = [0, \infty]_{\rho_{\EventHorizon^+, 1}}\times \partial\Sigma, 
\end{equation*}
with $I^+\cap \rho_{\EventHorizon^+,1}^{-1}(0)$ being the future boundary of $\EventHorizon^+$.

\begin{definition}
  We define
  \begin{equation*}
    \resolvedSpaceTotal\vcentcolon = \left[ (-1,1)_{\sigma}\times \Sigma;  \{0\}\times \partial\Sigma \right],
  \end{equation*}
  which glues together the submanifolds with corners
  \begin{equation*}
    \resolvedSpaceTotal^{\pm}\vcentcolon = \left[ \pm[0,1)_{\sigma}\times \Sigma;  \{0\}\times \partial\Sigma \right].
  \end{equation*}
\end{definition}

\section{The wave operator}
\label{sec:wave-operator}

In $(\tau, r, \omega)$ coordinates, we can compute that
\begin{equation}
  \label{eq:wave-operator:global-coordinate-decomposition}
  \begin{split}
    \Box_{\Metric}
    ={}& -c_{*}^2\partial_{\tau}^2
         \mp 2\sqrt{1-c_{*}^2\Upsilon}\partial_{\tau}\partial_\rho
         \pm \sqrt{1-c_{*}^2\Upsilon}\left(\frac{2}{r}  - \frac{c_{*}\partial_r\Upsilon}{2(1-c_{*}^2\Upsilon)} \right)\partial_{\tau}\\
       & + \frac{\renormLapse}{r^2} \left((\rho\partial_{\rho})^2
         + \rho\partial_{\rho}\right)
         + \frac{\rho^2}{r^2}\partial_{\rho}\renormLapse\partial_{\rho}
         + r^{-2}\LaplacianAngular.
  \end{split}
\end{equation}
We will detail several properties of the wave operator in what follows.

\subsection{$b$-structure of the wave operator}

We now study the behavior of the wave operator near the boundaries of
$\Sigma$.
\begin{lemma}
  \label{lemma:wave-operator:b-decomposition}
  We have that
  \begin{equation}
    \begin{split}
      \conformalWaveOp_{\Metric}
      =  - c_{*}^2\partial^2_{\tau}
      -2\rho^{-1}\ImagUnit\sigma Q
      + \widehat{\conformalWaveOp}_{\Metric}(0),
    \end{split}
  \end{equation}
  where
  \begin{equation*}
    \begin{split}
      Q ={}& Q_0+ \widetilde{Q},\qquad \widetilde{Q}\in \rho\bDiff^1(\Sigma),\\
      r^2\widehat{\Box}_{\Metric}(0)={}& L_0 + \rho L_1 + \widetilde{L},\qquad \widetilde{L}\in \rho^2\bDiff^2(\Sigma),
    \end{split}    
  \end{equation*}
  where the dilation invariant (in $\rho$) operators $Q_0, L_0, L_1$
  are given by
  \begin{equation*}
    \begin{split}
      Q_0 ={}& -\rho\partial_{\rho}                ,\\
      L_0 ={}& \renormLapse\left( \rho\partial_{\rho} \right)^2
               + \renormLapse\rho\partial_{\rho}
               + \LaplacianAngular
               - r^2V
               ,\\
      L_1 ={}& \partial_r\renormLapse\rho\partial_{\rho}
               .
    \end{split}
  \end{equation*}
  We will also define
  \begin{equation}
    \label{eq:renorm-L0:def}
    \mathcal{L}_0 = \frac{1}{\renormLapse}L_0
    .
  \end{equation}
\end{lemma}
\begin{proof}
  Direct computation. 
\end{proof}
In particular we observe that
\zcref{lemma:wave-operator:b-decomposition} implies that 
\begin{equation}
  \label{eq:wave-operator:low-freq-approximation}
  -\sigma^{-1}\left( \widehat{\conformalWaveOp}_{\Metric}(\sigma) -   \widehat{\conformalWaveOp}_{\Metric}(0)\right) = -2\ImagUnit \rho^{-1} (Q_0+\widetilde{Q}). 
\end{equation}

\begin{definition}
  \label{def:Laplace-transform:def}
  We denote the \emph{spectral family}, or the Laplace transform, of
  $\conformalWaveOp_{\Metric}$ as
  \begin{equation}
    \label{eq:Laplace-transform:def}
    \widehat{\conformalWaveOp}_{\Metric}(\sigma)
    \vcentcolon= e^{\ImagUnit\sigma \tau} \conformalWaveOp_{\Metric} e^{-\ImagUnit\sigma \tau}
    = -2\rho^{-1}\ImagUnit\sigma Q
    + \widehat{\conformalWaveOp}_{\Metric}(0)
    \in \rho^{-1}\bDiff^2(\Sigma). 
  \end{equation}

\end{definition}

To analyze $\conformalWaveOp_{\Metric}$ near $\tfResSpace$, we make
the following definition.
\begin{definition}
  \label{def:model-operator}
  We define the following \emph{model operator}
  \begin{equation}
    \label{eq:model-operator:near-bf-coordinates}
    \widetilde{\conformalWaveOp}_{\Metric}
    \vcentcolon= 2\ImagUnit\widehat{\rho}^{-1}\left( \widehat{\rho}\partial_{\widehat{\rho}} \right)
    + \frac{1}{r^2} \left(
      \left( \renormLapse\widehat{\rho}\partial_{\widehat{\rho}} \right)^2
      +\renormLapse \widehat{\rho}\partial_{\widehat{\rho}}
      + \LaplacianAngular
      - r^2V
    \right).
  \end{equation}  
  We will regard $\widetilde{\conformalWaveOp}_{\Metric}$ as a
  differential operator on $\tfResSpace$ away from
  $\zfResSpace$. Changing variables, we see that away from $\bfResSpace$,
  \begin{equation}
    \label{eq:model-operator:near-zf-coordinates}
    \widetilde{\conformalWaveOp}_{\Metric}
    = -2\ImagUnit \widehat{\sigma} \left( \widehat{\sigma}\partial_{\widehat{\sigma}} \right)
    + \frac{1}{r^2} \left(
      \renormLapse\left( \widehat{\sigma}\partial_{\widehat{\sigma}} \right)^2
      - \renormLapse\widehat{\sigma}\partial_{\widehat{\sigma}}
      + \LaplacianAngular
      - r^2V
    \right).
  \end{equation}
  We thus see that
  $\widetilde{\conformalWaveOp}_{\Metric}\in
  \rho_{\bfResSpace}^{-1}\rho_{\zfResSpace}^0\bDiff^2(\tfResSpace)$.
\end{definition}

The model operator $\widetilde{\conformalWaveOp}_{\Metric}$ now
enables us to capture the model behavior of the conformal wave
operator at all boundaries on the resolved space.
\begin{lemma}
  \label{lemma:b-normal-operators}
  The operator $\widehat{\conformalWaveOp}_{\Metric}(\sigma)$ as a
  second order differential operator on $\resolvedSpace$ is a
  $b$-differential order of class
  $\widehat{\conformalWaveOp}_{\Metric}(\sigma)\in
  \rho_{\bfResSpace}^{-1}\bDiff^2 $. Its $b$-normal operators are:
  \begin{itemize}
  \item
    $2\ImagUnit \widehat{\sigma} \left(
      \widehat{\rho}\partial_{\widehat{\rho}} \right)$ at
    $\bfResSpace$, that is
    \begin{equation*}
      \widehat{\conformalWaveOp}_{\Metric}(\sigma) - 2\ImagUnit \widehat{\rho}^{-1} \left(
        \widehat{\rho}\partial_{\widehat{\rho}} \right)\in \bDiff^2.
    \end{equation*}
  \item $\widetilde{\conformalWaveOp}_{\Metric}$ at $\tfResSpace$, that is
    \begin{equation*}
      \widehat{\conformalWaveOp}_{\Metric}(\sigma) - \widetilde{\conformalWaveOp}_{\Metric}
      \in \rho_{\tfResSpace}\bDiff^2.
    \end{equation*}
  \item $\widehat{\conformalWaveOp}_{\Metric}(0)$ at $\zfResSpace$, that is
    \begin{equation*}
      \widehat{\conformalWaveOp}_{\Metric}(\sigma)- \widehat{\conformalWaveOp}_{\Metric}(0)\in \rho_{\bfResSpace}^{-1}\rho_{\tfResSpace}^0\rho_{\zfResSpace}\bDiff^2.
    \end{equation*}
  \end{itemize}
\end{lemma}
\begin{proof}
  Working near $\bfResSpace\subset \resolvedSpace$ in
  $(\sigma, \widehat{\rho})$ coordinates (which are smooth since we
  are far away from $\zfResSpace$), we see, using the notation
  introduced in \zcref{lemma:wave-operator:b-decomposition} that
  \begin{equation*}
    2\rho^{-1}\sigma Q_0 = 2\widehat{\rho}^{-1}\widehat{\rho}\partial_{\widehat{\rho}},\qquad
    2\widehat{\sigma}\widetilde{Q} \in \rho_{\tfResSpace}\rho_{\zfResSpace}\bDiff.
  \end{equation*}
  We also have that
  \begin{equation*}    
    L_0 =  \renormLapse\left( \widehat{\rho}\partial_{\widehat{\rho}} \right)^2
    + \renormLapse\widehat{\rho}\partial_{\widehat{\rho}}
    + \LaplacianAngular
    - r^2V,\qquad
    L_1 = \renormLapse'  \left( \widehat{\rho}\partial_{\widehat{\rho}}  \right).
  \end{equation*}
  As a result, we see from the coordinate description of 
  \zcref{eq:model-operator:near-bf-coordinates},
  \begin{equation*}
    2\rho^{-1}\sigma Q + r^{-2}L_0
    = \widetilde{\conformalWaveOp}_{\Metric}. 
  \end{equation*}
  The remainder terms
  \begin{equation*}
    2\rho^{-1}\sigma \widetilde{Q} + r^{-2}\rho L_1 + \widetilde{L}
    \in \rho_{\tfResSpace}\rho_{\zfResSpace}\bDiff
    + \rho_{\bfResSpace}\rho_{\tfResSpace}\bDiff^2.
  \end{equation*}
  On the other hand, we can calculate directly that 
  \begin{equation*}
    2\rho^{-1}\sigma Q_0 + \widetilde{Q} \in \widehat{\sigma}\rho\partial_{\rho} \in \rho_{\bfResSpace}^{-1}\rho_{\tfResSpace}^0\rho_{\zfResSpace}\bDiff,
  \end{equation*}
  leading to the model $b$-operators as stated.
\end{proof}

\subsection{The stationary operator}
\label{sec:stationary-operator}

In this section, we prove properties of stationary solutions to the
conformal wave equation on \eRNdS.
We begin with a definition of the relevant indicial roots for \eRNdS.
\begin{definition}
  \label{def:indicial-roots}
  Given a cold \eRNdS{} metric, we define
  \begin{equation}
    \label{eq:stationary-operator:G-ell:def}
    G_\ell \vcentcolon=   G \left(1 + \frac{3}{2\Lambda r_{\EventHorizon}^{2}}\ell(\ell+1)\right).
\end{equation}
where
\begin{equation}
     G \vcentcolon= \frac{2r_{\EventHorizon}^2}{\left( r_{\EventHorizon} - r_- \right) \left( r_{\CosmologicalHorizon} - r_{\EventHorizon} \right)}
  	\label{eq:stationary-operator:G:def}
  \end{equation}
  Then, we define the $\ell$-indicial roots
  \begin{equation}
    \label{eq:decay:beta0-definition}
    \beta_{\ell, \pm} \vcentcolon= \frac{1}{2}(1\pm 2 \beta_{*,\ell}),\qquad
    \beta_{*,\ell} = \frac{1}{2}\sqrt{1+4G_{\ell}}. 
  \end{equation}
  For simplicity, we will use $(\bRange, \beta_+, \beta_-)$ to denote
  $(\beta_{0,*}, \beta_{0,+}, \beta_{0,-})$.
\end{definition}
\begin{remark}
  We can express $G$ relatively simply in terms of scale-invariant
  quantities. Recalling \zcref{eq:rC-in-terms-of-rH}, we see that
  \begin{equation*}
    r_{\CosmologicalHorizon} - r_{\EventHorizon} = -2r_{\EventHorizon} + \sqrt{\frac{3-2r_{\EventHorizon}^2\Lambda}{\Lambda}},\qquad
    r_{\EventHorizon} - r_- = 2r_{\EventHorizon} + \sqrt{\frac{3-2r_{\EventHorizon}^2\Lambda}{\Lambda}},
  \end{equation*}
  so that
  \begin{equation}
    \label{eq:G-in-scale-invariant}
    G = \frac{2r_{\EventHorizon}^2}{\left( r_{\EventHorizon} - r_- \right) \left( r_{\CosmologicalHorizon} - r_{\EventHorizon} \right)}
    = \frac{2\Lambda r_{\EventHorizon}^2}{3 - 6\Lambda r_{\EventHorizon}^2}, \hspace{1cm} \text{and} \hspace{1cm} 2\Lambda r_{\EventHorizon}^{2} = \frac{3G}{1+3G}
  \end{equation}
\end{remark}
We now give a description of the stationary solutions to the conformal
wave equation on \eRNdS.
\begin{lemma}
  \label{lemma:stationary-solution-properties}  
  There exist unique (up to scaling), non-zero, smooth solutions
  $\blowingupStationarySol_\ell,\vanishingStationarySol_\ell$, to
  \begin{equation}
    \label{eq:stationary-operator}
    \left( \widehat{\Box}_{\Metric, \ell}(0) - \frac{2\Lambda}{3} \right)w_{\ell} = 0,
  \end{equation}
  in $r_\EventHorizon< r\leq r_{\CosmologicalHorizon}$,
  such that the following asymptotics hold true
  \begin{align}
    \label{eq:vanishingStationarySol:def}
    \vanishingStationarySol_\ell(r)
    &= (r-r_\EventHorizon)^{\frac{1}{2}(-1+\sqrt{1+4G_\ell})} +
    \mathcal{O}\left((r-r_\EventHorizon)^{\frac{1}{2}+\frac{1}{2}\sqrt{1+4G_\ell}}\right), \qquad \text{as} \quad r\to r_\EventHorizon,
  \end{align}
  and \begin{align}
    \label{eq:blowingupStationarySol:def}
    \blowingupStationarySol_\ell(r) = 
    (r-r_\EventHorizon)^{-\frac{1}{2}(1+\sqrt{1+4G_\ell})} + \mathcal{O}\left((r-r_\EventHorizon)^{\frac{1}{2}-\frac{1}{2}\sqrt{1+4G_\ell}}\right), \qquad \text{as} \quad r\to r_\EventHorizon.
  \end{align} 
\end{lemma}

To find the stationary solutions of interest, we first write the
zero-frequency wave operator as
\begin{equation*}
  \widehat{\Box}_\Metric(0)
  = \Upsilon\partial_r^2
  + \Upsilon'\partial_r
  + \frac{2}{r}\Upsilon\partial_r
  + r^{-2}\LaplacianAngular
  .
\end{equation*}
Projecting onto spherical harmonics, we recover the radial ODE
\begin{equation*}
  \widehat{\Box}_{\Metric,\ell}(0)
  =\Upsilon\partial_r^2
  + \Upsilon'\partial_r
  + \frac{2}{r}\Upsilon\partial_r
  - r^{-2}\ell(\ell+1).
\end{equation*}
We can renormalize this, writing that 
\begin{equation*}
  \frac{1}{\Upsilon}\widehat{\Box}_{\Metric,\ell}(0)
  =
  \partial_r^2
  + \frac{\Upsilon'}{\Upsilon}\partial_r
  + \frac{2}{r}\partial_r
  - \frac{1}{r^2\Upsilon}\ell(\ell+1).
\end{equation*}
We recall that we can write
\begin{align*}
  -\frac{3}{\Lambda}\Upsilon ={}& \frac{1}{r^2}(r-r_-)(r-r_{\EventHorizon})^2(r-r_{\CosmologicalHorizon}),\\
  -\frac{3}{\Lambda}\Upsilon' ={}& \frac{1}{r^2}(r-r_{\EventHorizon})^2(r-r_{\CosmologicalHorizon})
                                   + \frac{1}{r^2}(r-r_-)(r-r_{\EventHorizon})^2\\
                                & + \frac{2}{r^2}(r-r_-)(r-r_{\EventHorizon})(r-r_{\CosmologicalHorizon})
                                  - \frac{2}{r^3}(r-r_-)(r-r_{\EventHorizon})^2(r-r_{\CosmologicalHorizon})
                                  .
\end{align*}
Thus,
\begin{equation*}
  \frac{\Upsilon'}{\Upsilon}
  = \frac{1}{r-r_-}
  + \frac{1}{r-r_{\CosmologicalHorizon}}
  + \frac{2}{r-r_{\EventHorizon}}
  - \frac{2}{r}.
\end{equation*}
Thus, we have that
\begin{equation*}
  \frac{1}{\Upsilon}\widehat{\Box}_{\Metric,\ell}(0)
  = \partial_r^2
  + \left(
    \frac{1}{r-r_-}
    + \frac{1}{r-r_{\CosmologicalHorizon}}
    + \frac{2}{r-r_{\EventHorizon}}
  \right)\partial_r
  + \frac{3}{\Lambda(r-r_-)(r-r_{\EventHorizon})^2(r-r_{\CosmologicalHorizon})}\ell(\ell+1).
\end{equation*}
Now let us define the ODE operator.
\begin{equation*}
  L := \frac{1}{\Upsilon}\left(\widehat{\Box}_{\Metric,\ell}(0)-\frac{2\Lambda}{3}\right).
\end{equation*}
Using the preceding computations, we have that the projection onto the
$\ell$-th spherical harmonic,
\begin{equation*}
  \begin{split}
    L_{\ell} ={}& \partial_r^2
                  + \left(
                  \frac{1}{r-r_-}
                  + \frac{1}{r-r_{\CosmologicalHorizon}}
                  + \frac{2}{r-r_{\EventHorizon}}
                  \right)\partial_r\\
                & + \frac{3}{\Lambda(r-r_-)(r-r_{\EventHorizon})^2(r-r_{\CosmologicalHorizon})}\ell(\ell+1)
                  + \frac{2r^2}{(r-r_-)(r-r_{\EventHorizon})^2(r-r_{\CosmologicalHorizon})}.
  \end{split}  
\end{equation*}
We now consider the M\"obius transformation given by
\begin{equation*}
  s = \frac{(r-r_-)(r_{\CosmologicalHorizon}-r_{\EventHorizon})}{\left( r-r_{\EventHorizon} \right)(r_{\CosmologicalHorizon}-r_-)},
\end{equation*}
so that
\begin{align*}
  r &= \frac{s r_{\EventHorizon}(r_{\CosmologicalHorizon}-r_-) - r_-(r_{\CosmologicalHorizon}-r_{\EventHorizon})}{s(r_{\CosmologicalHorizon}-r_-) - (r_{\CosmologicalHorizon}-r_{\EventHorizon})}.
\end{align*}
Observe that this transformation takes
\begin{equation*}
  (0,1,s_{\infty},\infty) \mapsto
  ( r_-,r_{\CosmologicalHorizon}, \infty, r_{\EventHorizon}),
\end{equation*}
and that
\begin{equation*}
  \partial_rs = \frac{(r_{\EventHorizon}-r_{\CosmologicalHorizon})(r_{\EventHorizon}-r_-)}{(r-r_{\EventHorizon})^2(r_{\CosmologicalHorizon}-r_-)}.
\end{equation*}
Then, we have that
\begin{equation*}
  \begin{split}
    L_{\ell}={}& \left( \partial_rs \right)^2\partial_s^2
                 + \partial_r^2s \partial_s
                 + \left(
                 \frac{1}{r-r_-}
                 + \frac{1}{r-r_{\CosmologicalHorizon}}
                 + \frac{2}{r-r_{\EventHorizon}}
                 \right)\partial_rs \partial_s \\
                 & + \frac{3}{\Lambda(r-r_-)(r-r_{\EventHorizon})^2(r-r_{\CosmologicalHorizon})}\ell(\ell+1)
                + \frac{2r^2}{(r-r_-)(r-r_{\EventHorizon})^2(r-r_{\CosmologicalHorizon})}\\
    ={}& \left( \partial_rs \right)^2\partial_s^2
         + \left( \partial_r^2s
         + \left(
         \frac{1}{r-r_-}
         + \frac{1}{r-r_{\CosmologicalHorizon}}
         + \frac{2}{r-r_{\EventHorizon}}
         \right)\partial_rs \right) \partial_s\\
         & + \frac{3}{\Lambda(r-r_-)(r-r_{\EventHorizon})^2(r-r_{\CosmologicalHorizon})}\ell(\ell+1)
                + \frac{2r^2}{(r-r_-)(r-r_{\EventHorizon})^2(r-r_{\CosmologicalHorizon})}.
  \end{split}
\end{equation*}
Let us now consider $v_\ell(s)$ such that 
\begin{equation*}
  L_{\ell}\left( (s-s_{\infty})v_\ell \right)=0,\qquad
  s_{\infty} = \frac{r_{\CosmologicalHorizon}-r_{\EventHorizon}}{r_{\CosmologicalHorizon}-r_-}.
\end{equation*}
As a result, we have that 
\begin{align*}
  L_{\ell}\left( (s-s_{\infty})v_\ell(s) \right)
  ={}& (s-s_{\infty})L_{\ell}w_\ell(s)
       + 2 \left( \partial_rs \right)^2\partial_sv_\ell(s)
  \\
     &+ \left( \partial_r^2s + \left(\frac{1}{r-r_-}+\frac{1}{r-r_{\CosmologicalHorizon}}+\frac{2}{r-r_{\EventHorizon}}\right)\partial_rs \right)v_\ell(s).
\end{align*}
Then, denote
\begin{equation*}
  \mathbf{L}_{\ell}
  = \partial_s^2
  + \left( \frac{1}{s} + \frac{1}{s-1} \right)\partial_s
  -  \frac{1}{s(s-1)(r_{\CosmologicalHorizon} -r_{\EventHorizon})(r_{\EventHorizon}-r_-)}\left(  2r_{\EventHorizon}^2+\frac{3\ell(\ell+1)}{\Lambda}
  \right),
\end{equation*}
and observe that general solutions $w_\ell = (s-s_\infty)v_\ell$ to
our initial stationary ODE, give a solution to
$\bm{L}_\ell(v_\ell)=0,$ and vice versa.  We rewrite the latter ODE in
the following form\begin{align*}
  s(1-s) \partial_s^2 +
  (1-2s)\partial_s + G_\ell = 0
\end{align*}
where $G_{\ell}$ is as defined in
\zcref{eq:stationary-operator:G-ell:def}, and one last transformation,
$x\vcentcolon= 2s- 1$, brings us to
\begin{align}\label{eq:Legendre-eq}
  (1-x^2)\partial^2_x -2x\partial_x + \nu(\nu+1) =0. 
\end{align}
where $\nu = -\frac{1}{2}+\frac{1}{2}\sqrt{1+4G_\ell}$, such that
$G_\ell=\nu(\nu+1).$ This is the standard Legendre differential
equation, with regular singularities at $x=-1,1$, and at $x=\infty$.

From standard literature, the two fundamental solutions to \zcref{eq:Legendre-eq}, in
$1\leq x<\infty$, is a Legendre function of the first
kind
\begin{align*}
    \bm{P}_\nu(x) =
  \bm{F}\left(\nu+1,-\nu;1;\frac{1}{2}-\frac{1}{2}x\right),
\end{align*}
and a Legendre function of the second kind 
\begin{align*}
  \bm{Q}_\nu(x) = \frac{\sqrt{\pi}}{(2x)^{\nu+1}}\bm{F}\left(\frac{1}{2}\nu+1,\frac{1}{2}\nu; \nu + \frac{3}{2};\frac{1}{x^2}\right),
\end{align*}
where $\nu = -\frac{1}{2}+\frac{1}{2}\sqrt{1+4G_\ell}$, and
$\bm{F}(a,b;c;x) = \frac{F(a,b;c;x)}{\Gamma(c)}$ is the hypergeometric
function over the Gamma function. They amount to the two linearly
independent solutions, with $\bm{P}_\nu(x)$ regular at $x=1$
($r=r_{\CosmologicalHorizon}$), and $\bm{Q}_\nu(x) $ regular at
$x=\infty$ ($r=r_\EventHorizon$). Moreover,
$\bm{Q}_\nu(x)$ diverges
logarithmically at $x=1$,
\begin{align*}
  \bm{Q}_\nu(x) \sim - \frac{\ln(x-1)}{2\Gamma(\nu+1)}+ \frac{\frac{1}{2}\ln2-\gamma-\psi(\nu+1)}{\Gamma(\nu+1)} + \mathcal{O}\left( (x-1)\ln(x-1) \right),
\end{align*}
whereas it vanishes at \(x=\infty\), i.e. \((r=r_\EventHorizon)\),
according to
\begin{align*}
  \bm{Q}_{\nu}(x) \sim \frac{\pi^{1/2}}{\Gamma(\nu+\frac{3}{2})(2x)^{\nu+1}}, \qquad \text{as} \ x \to \infty.
\end{align*}
On the other hand, $\bm{P}_\nu(x)$ diverges at $x=\infty$
\begin{align*}
  \bm{P}_\nu(x) \sim \frac{\Gamma(\nu+1/2)}{\sqrt{\pi}\Gamma(\nu+1)}(2x)^{-\frac{1}{2}+\frac{1}{2}\sqrt{1+4G_{\ell}}}, \qquad \text{as} \ x \to \infty,
\end{align*}
and is regular at \(x=1\) with \(\bm{P}_\nu(x=1)\neq 0.\)

Finally, we mention that \(\bm{P}_\nu(x),\bm{Q}_\nu(x) \) admit no
zeros for any \(x\in [1,\infty)\). The two fundamental solutions are
used to express general solutions to the stationary operator.

We now prove \zcref{lemma:stationary-solution-properties}.

\begin{proof}[Proof of \zcref{lemma:stationary-solution-properties}]
  Following the analysis earlier, general solutions to
  \zcref{eq:stationary-operator} are of the form
  \(w = (s-s_\infty)v(s)\), where \(v(s)\) satisfies the Legendre
  differential equation \zcref{eq:Legendre-eq}. For the diverging
  branch at the horizon \(\EventHorizon\) we pick
  \(v_\ell = \bm{P}_{\nu}\), and \(v_\ell = \bm{Q}_\nu\) for the
  decaying branch. Notice, \(r\to r_\EventHorizon\) as \(x\to\infty\),
  and in view of
  \(s-s_\infty =
  \frac{(r_\EventHorizon-r_-)(r_\EventHorizon-r_{\CosmologicalHorizon})}{(r-r_\EventHorizon)(r_{\CosmologicalHorizon}-r_-)}\),
  we pick the asymptotics of the assumption.

  Uniqueness, smoothness, and non-vanishing of the stationary
  solutions
  \(\blowingupStationarySol_\ell,\vanishingStationarySol_\ell\) follow
  from the properties of the fundamental solutions.
\end{proof}

\begin{remark} 
  For $\Lambda=0$, the above stationary solution corresponds to the
  standard Legendre polynomial $P_\ell(r-r_\EventHorizon),$
  $\ell \in \mathbb{N}.$
\end{remark}

\begin{corollary}
  Both stationary solutions
  \(\blowingupStationarySol_\ell,\vanishingStationarySol_\ell\) have
  no zeros, and are strictly monotonic in
  \( (r_\EventHorizon,r_{\CosmologicalHorizon})\).
\end{corollary}
\begin{proof}
  Solutions to the stationary operator
  \(r^2\Upsilon L_\ell[\cdot] = 0 \) satisfy
  \begin{align*}
    \partial_r
    \left( r^2\Upsilon \partial_rw \right) = \left( \ell(\ell+1) +
      \frac{2\Lambda}{3}r^2 \right) w.
  \end{align*}
  Given that
  \(\blowingupStationarySol_\ell, \vanishingStationarySol_\ell\) have
  no zeros we can assume that they are positive, thus the \RHS{} above is
  positive definite. In particular, integrating from \(r\) to
  \(r_{\CosmologicalHorizon}\) for \(\blowingupStationarySol_\ell\),
  and since \(\Upsilon(r_{\CosmologicalHorizon})=0\) we
  find
  \begin{align*} r^2\Upsilon \partial_r
    \blowingupStationarySol_\ell(r) = -
    \int_r^{r_{\CosmologicalHorizon}} \left( \ell(\ell+1) +
      \frac{2\Lambda}{3} (r')^2 \right) \blowingupStationarySol_{\ell}(r') dr' < 0,
  \end{align*}
  thus, \(\blowingupStationarySol_\ell(r)\) is strictly decreasing.
  Similarly, for \(\vanishingStationarySol_\ell\) we integrate from
  \(r_\EventHorizon \) to \(r\), and given the asymptotics above we
  have
  \((\Upsilon \partial_r
  \vanishingStationarySol_\ell)(r=r_\EventHorizon)=0,\) thus
  \begin{align*}
    r^2\Upsilon \partial_r
    \vanishingStationarySol_\ell (r) = \int_{r_\EventHorizon}^{r}
    \left( \ell(\ell+1) + \frac{2\Lambda}{3}(r')^2 \right) \vanishingStationarySol_{\ell}(r')
    dr' > 0.
  \end{align*}
  Hence, \(\vanishingStationarySol_\ell\) is strictly increasing in
  \((r_\EventHorizon, r_{\CosmologicalHorizon})\).
\end{proof}

We can also characterize the stationary solutions of the dual
stationary wave operator.
\begin{lemma}
  \label{lemma:stationary-solution:dual}
  $\widehat{\conformalWaveOp}_{\Metric}(0)^{*}$ has solutions in
  $\conormalSpaceSupp{\beta_{\ell, +}^{*}}(\Sigma)$ and
  $\conormalSpaceSupp{\beta_{\ell, -}^{*}}(\Sigma)$, where
  \begin{equation*}
    \beta_{\ell,\pm}^{*} = -\beta_{\ell,\pm} - 1.
  \end{equation*}
  We denote these solutions by $u_{(\beta_{\ell,\pm}^{*})}^{*}$. 
\end{lemma}
\begin{proof}
  The proof follows a similar proof to that of
  \zcref{lemma:stationary-solution-properties}, noting that the
  indicial roots of $\widehat{\conformalWaveOp}_{\Metric}(0)^{*}$
  occur at $\beta_{\ell, \pm}^{*}$ instead of at $\beta_{\ell, \pm}$. 
\end{proof}

\subsection{Spectral admissibility}

From \zcref[cap]{lemma:wave-operator:b-decomposition}, we have that
\begin{equation*}
  \widehat{\Box}_{\Metric}(\sigma): \conormalSpace{\alpha}(\Sigma)\to \conormalSpace{\alpha-1}(\Sigma),\qquad
  \widehat{\Box}_{\Metric}(0): \conormalSpace{\alpha}(\Sigma)\to \conormalSpace{\alpha}(\Sigma).
\end{equation*}

\begin{definition}
  \label{def:spectrally-admissible}
  The \eRNdS{} conformal wave operator is \emph{spectrally admissible} if the
  following conditions are satisfied:
  \begin{enumerate}
  \item \emph{Mode stability}. The nullspace of
    $\widehat{\conformalWaveOp}_{\Metric}(\sigma)$ on
    $\conormalSpace{\beta_+}(\Sigma)$ is trivial for all
    $\sigma\in \Complex$, $\Im\sigma\ge0$.
  \item \emph{High energy estimates}. There exists
    $\delta\in\Real$ such that for
    \begin{equation*}
      \ell < \frac{1}{2},\qquad
        \beta_+ + \renormLapse(r_{\EventHorizon}) s+ \ell > -\frac{1}{2}, 
    \end{equation*}
    there exists some $C>0$ sufficiently large such that
    \begin{equation*}
      \norm*{u}_{\semiclassicalSobolev{s,\ell}{\abs*{\sigma}^{-1}}(\Sigma)}
      \lesssim \abs*{\sigma}^{-1+\delta}\norm*{\widehat{\conformalWaveOp}_{\Metric}(\sigma)u}_{\semiclassicalSobolev{s,\ell+1}{\abs*{\sigma}^{-1}}(\Sigma)},\qquad
      \Im \sigma\in [0,1), \quad \abs*{\Re\sigma}\ge C.
    \end{equation*}
    holds for all $u$ such that both sides of the inequality are
    finite. In practice, for us, we will use $\delta=1$, although we
    remark that since the trapped set on extremal \RNdS{} remains
    normally hyperbolic, one should only need to take $\delta>0$
    arbitrarily small.

  \item \emph{Bounded low-energy resolvent}. For $s, \ell, \nu\in \Real$ with
    \begin{equation}
      \label{eq:low-energy-resolvent-estimate:parameter-conditions}
        \ell < \frac{1}{2},\qquad
        \beta_+ + \renormLapse(r_{\EventHorizon}) s+ \ell > -\frac{1}{2}, \qquad
        \ell-\nu\in \left(-\bRange, \bRange\right),
      \end{equation}
    where we recall that $\bRange = \frac{1}{2}\sqrt{1+4G}$, 
    the bound
    \begin{equation}
      \label{eq:low-energy-resolvent-estimate}
      \norm*{(\rho+\abs*{\sigma})^{\nu}u}_{\bSobolev{s,\ell}(\Sigma)}
      \lesssim \norm*{(\rho+\abs*{\sigma})^{\nu-1} \widehat{\conformalWaveOp}_{\Metric}(\sigma)u}_{\bSobolev{s,\ell-1}(\Sigma)}
    \end{equation}
    holds for $\Im\sigma\ge 0$ with $\abs*{\sigma}\le \sigma_0\ll1$.
  \end{enumerate}
  \begin{remark}
    The low energy resolvent behavior in
    \zcref{eq:low-energy-resolvent-estimate} is more restrictive in the allowed
    bounds on $s, \ell$ than the low-energy resolvent behavior in
    \cite{vasyLimitingAbsorptionPrinciple2021,vasyResolventZeroEnergy2021}. 
  \end{remark}
        \end{definition}

A critical property of \eRNdS{} is that they are indeed spectrally admissible.
\begin{proposition}
  \label{prop:spectral-admissibility}
  The cold extremal \RNdS{} metric is spectrally admissible.
\end{proposition}
\begin{proof}
  The proof of \zcref{prop:spectral-admissibility} follows by combining
  the results in
  \zcref{lemma:mode-stability,prop:hf-spectral-admissibility,prop:low-freq-resolvent}.
\end{proof}

Observe that using the Sobolev embedding \zcref{eq:Sobolev-embedding}
and \zcref{eq:low-energy-resolvent-estimate}, we see that for
$\nu, \ell$ as in
\zcref{eq:low-energy-resolvent-estimate:parameter-conditions},
\begin{equation}
  \label{eq:low-energy-resolvent-estimate:conormal-space-version}
  \widehat{\conformalWaveOp}_{\Metric}(\sigma)^{-1}:
  \left( \rho + \abs*{\sigma} \right)^{-\nu+1}\conormalSpace{\ell - \frac{3}{2}-}(\Sigma)
  \to
  \left( \rho + \abs*{\sigma} \right)^{-\nu}\conormalSpace{\ell - \frac{1}{2}}(\Sigma)
  .
\end{equation}

A consequence of spectral admissibility is also the following version
of the limiting absorption principle.
\begin{proposition}
  \label{prop:limiting-absorption-principle}
  For $s, \ell, \nu$ such that
  \begin{equation*}
    \ell < \frac{1}{2},\qquad
    \beta_+ + \renormLapse(r_{\EventHorizon}) s+ \ell > -\frac{1}{2}, \qquad
    \ell-\nu\in \left(-\bRange, \bRange\right),
  \end{equation*}
  the operator
  \begin{equation*}
    \widetilde{\conformalWaveOp}_{\Metric}: \curlyBrace*{u\in \bSobolev{s,\ell, \nu}(\tfResSpace):
      \widetilde{\conformalWaveOp}_{\Metric}u\in \bSobolev{s,\ell, \nu}(\tfResSpace)}
    \to \bSobolev{s,\ell-1, \nu}(\tfResSpace)
  \end{equation*}
  is invertible. In particular, the operator
  \begin{equation*}
    \widetilde{\conformalWaveOp}_{\Metric}: \conormalSpace{\beta, \gamma}(\tfResSpace)
    \to \conormalSpace{\beta-1, \gamma}(\tfResSpace),
  \end{equation*}
  is an isomorphism for $\beta<0$ and $\gamma\in -\frac{1}{2} + (-\beta_{*}, \beta_{*})$. 
\end{proposition}
Note that since we are assuming that $\Lambda>0$, $\bRange > \frac{1}{2}$.
\begin{proof}
  We begin with \zcref{eq:low-energy-resolvent-estimate}, and
  substitute \zcref{lemma:b-normal-operators}, to see that
  \begin{align*}
    \norm*{(\rho+\abs*{\sigma})^{\nu}u}_{\bSobolev{s,\ell}(\Sigma)}
    \lesssim \norm*{(\rho+\abs*{\sigma})^{\nu-1} \widetilde{\conformalWaveOp}_{\Metric}u}_{\bSobolev{s,\ell-1}(\Sigma)}
    + \norm*{(\rho+\abs*{\sigma})^{\nu}u}_{\bSobolev{s, \ell-1}(\Sigma)}.
  \end{align*}
  For $\rho\le \rho_0\ll1$, we can absorb the second term on the right-hand side back onto the left-hand side to get that
  \begin{align*}
    \norm*{(\rho+\abs*{\sigma})^{\nu}u}_{\bSobolev{s,\ell}(\Sigma)}
    \lesssim \norm*{(\rho+\abs*{\sigma})^{\nu-1} \widetilde{\conformalWaveOp}_{\Metric}u}_{\bSobolev{s,\ell-1}(\Sigma)}
  \end{align*}
  We can rewrite this as
  \begin{align*}
    \norm*{(\rho+\abs*{\sigma})^{\nu-\ell}\rho_{\bfResSpace}^{-\ell}u}_{\bSobolev{s}(\Sigma)}
    \lesssim \norm*{(\rho+\abs*{\sigma})^{\nu-\ell}\rho_{\bfResSpace}^{-\ell+1} \widetilde{\conformalWaveOp}_{\Metric}u}_{\bSobolev{s}(\Sigma)}
  \end{align*}
  which implies
  \begin{align*}
    \norm*{\rho_{\zfResSpace}^{\ell-\nu}\rho_{\bfResSpace}^{-\ell}u}_{\bSobolev{s}(\Sigma)}
    \lesssim \norm*{\rho_{\zfResSpace}^{\ell-\nu}\rho_{\bfResSpace}^{-\ell+1} \widetilde{\conformalWaveOp}_{\Metric}u}_{\bSobolev{s}(\Sigma)}
  \end{align*}
  Restricting to $\tfResSpace$ then yields the desired result.
\end{proof}

We then have the following regularity for the low-energy resolvent on the blown up manifold $\resolvedSpace$.
\begin{proposition}
  \label{prop:low-energy-resolvent:regularity}
  Let $\alpha\in \beta_- + \widetilde{\alpha},$
  $\widetilde{\alpha}\in (0, 2\bRange)$ and
  $f\in \conormalSpace{\alpha}(\Sigma)$. Then
  \begin{equation}
    \label{eq:low-energy-resolvent:regularity:sigma-independent}
    \widehat{\conformalWaveOp}_{\Metric}(\sigma)^{-1}f\in \conormalSpace{\alpha-,\alpha-,((0,0),\alpha-)}(\resolvedSpace). 
  \end{equation}
  For $\sigma$-dependent inputs
  $f\in
  \conormalSpace{\beta}([0,1)_{\sigma};\conormalSpace{\alpha}(\Sigma))$
  with $\beta\in \Real$, we have
  \begin{equation}
    \label{eq:low-energy-resolvent:regularity:sigma-dependent}
    \widehat{\conformalWaveOp}_{\Metric}(\sigma)^{-1}f\in \conormalSpace{\alpha-,\alpha+\beta-,\beta}(\resolvedSpace). 
  \end{equation}
\end{proposition}
\begin{proof}
  From \zcref{eq:low-energy-resolvent-estimate} with $\nu=1$, 
  $\ell = \alpha + \frac{1}{2}$, and the Sobolev embedding in
  \zcref{eq:Sobolev-embedding}, we have that
  \begin{equation}
    \label{eq:low-energy-resolvent-estimate:aux1}
    \widehat{\conformalWaveOp}_{\Metric}(\sigma)^{-1}:
    \conormalSpace{\alpha}(\Sigma)
    \to \conormalSpace{\alpha-}(\Sigma),
  \end{equation}
  is a bounded operator in $\sigma$ with values in
  $\conormalSpace{\alpha-}(\Sigma)$. To prove conormality of $u$ at
  $\sigma=0$, we first observe that applying
  \zcref{eq:low-energy-resolvent-estimate} with
                  $(\ell,\nu) = \left( \alpha+ \frac{1}{2}-\delta, 0 \right)$ for any
  $0<\delta\le \abs*{\alpha}$, we have that 
  \begin{equation}
    \label{eq:low-energy-resolvent:regularity:application-of-ILED}
    \norm*{u}_{\bSobolev{s,\alpha + \frac{1}{2}-\delta}(\Sigma)}
    \lesssim
    \norm*{(\rho+\abs*{\sigma})^{-1}\widehat{\conformalWaveOp}_{\Metric}(\sigma)u}_{\bSobolev{s,\alpha - \frac{1}{2}-\delta}(\Sigma)}.
  \end{equation}
  Then, using the fact that
  $(\rho+\abs*{\sigma})^{-1} \le \abs*{\sigma}^{-1}$,
  and applying the
  Sobolev embedding in \zcref{eq:Sobolev-embedding}, we immediately see
  that
  \begin{equation}
        \label{eq:low-energy-resolvent-estimate:final-mapping}
    \widehat{\conformalWaveOp}_{\Metric}(\sigma)^{-1}: \abs*{\sigma}\conormalSpace{\alpha-1-}(\Sigma)
    \to
    \conormalSpace{\alpha}(\Sigma).
  \end{equation}
  Then, we observe that
  \begin{equation}
    \label{eq:low-energy-regularity:resolvent-eq1}
    \sigma\partial_{\sigma}\widehat{\conformalWaveOp}_{\Metric}(\sigma)^{-1}
    = -\widehat{\conformalWaveOp}_{\Metric}(\sigma)^{-1}\circ \sigma\partial_{\sigma}\widehat{\conformalWaveOp}_{\Metric}(\sigma)\circ \widehat{\conformalWaveOp}_{\Metric}(\sigma)^{-1},
  \end{equation}
  so we have that
  \begin{equation}
    \label{eq:low-energy-resolvent:regularity:map1}
    \conormalSpace{\alpha}(\Sigma)
    \xrightarrow{\widehat{\conformalWaveOp}_{\Metric}(\sigma)^{-1}}
    \conormalSpace{\alpha-}(\Sigma)
    \xrightarrow{\sigma\partial_{\sigma}\widehat{\conformalWaveOp}_{\Metric}(\sigma)}
    \abs*{\sigma}\conormalSpace{-1+\alpha-}(\Sigma)
    \xrightarrow{\widehat{\conformalWaveOp}_{\Metric}(\sigma)^{-1}}
    \conormalSpace{\alpha-}(\Sigma),
  \end{equation}
  where the first mapping step comes from
  \zcref{eq:low-energy-resolvent-estimate:aux1}, the second from the
  explicit form of $\widehat{\conformalWaveOp}_{\Metric}(\sigma)$ in
  \zcref{eq:Laplace-transform:def}, and in the final mapping step, we
  use
  \zcref{eq:low-energy-resolvent-estimate:final-mapping}. Higher-order
  derivatives along $\sigma\partial_{\sigma}$ are handled
  iteratively. Thus,
  \begin{equation}
    \label{eq:low-energy-regularity:aux1}
    u\in \conormalSpace{0}\left([0,1)_{\sigma}; \conormalSpace{\alpha-}(\Sigma)\right)\subset
    \conormalSpace{\alpha-,\alpha-,0}(\resolvedSpace).
  \end{equation}

  To improve the regularity at $\zfResSpace$, we again apply
  \zcref{eq:low-energy-resolvent:regularity:application-of-ILED} and
  use the Sobolev embedding in \zcref{eq:Sobolev-embedding} (or
  equivalently, use
  \zcref{eq:low-energy-resolvent-estimate:conormal-space-version})
  again.
  This time, we use the fact that
  $\rho^{\alpha-\delta}\abs*{\sigma}^{1-\alpha+\delta}< (\rho+\abs*{\sigma})$
      to see that
  \begin{equation}
    \label{eq:eq:low-energy-resolvent-estimate:final-mapping:2}
    \widehat{\conformalWaveOp}_{\Metric}(\sigma)^{-1}:
    \abs*{\sigma}\conormalSpace{\alpha-1-}(\Sigma)
    \to
    \abs*{\sigma}^{\alpha-\delta}\conormalSpace{\delta-}(\Sigma).
  \end{equation}
  Again using \zcref{eq:low-energy-regularity:resolvent-eq1}, we have that 
  \begin{equation}
    \label{eq:low-energy-resolvent:regularity:map2}
    \conormalSpace{\alpha}(\Sigma)
    \xrightarrow{\widehat{\conformalWaveOp}_{\Metric}(\sigma)^{-1}}
    \conormalSpace{\alpha-}(\Sigma)
    \xrightarrow{\sigma\partial_{\sigma}\widehat{\conformalWaveOp}_{\Metric}(\sigma)}
    \abs*{\sigma}\conormalSpace{-1+\alpha-}(\Sigma)
    \xrightarrow{\widehat{\conformalWaveOp}_{\Metric}(\sigma)^{-1}}
    \abs*{\sigma}^{\alpha-\delta}\conormalSpace{\delta-}(\Sigma),
  \end{equation}
  where in the final mapping, we use
  \zcref{eq:eq:low-energy-resolvent-estimate:final-mapping:2}.

  Applying further $\sigma\partial_{\sigma}$ derivatives using
  \zcref{eq:low-energy-resolvent:regularity:map1} shows that
  \begin{equation}
    \label{eq:low-energy-regularity:aux2}
    \sigma\partial_{\sigma}u \in \conormalSpace{\alpha-\delta}\left([0,1)_{\sigma}; \conormalSpace{\delta-}(\Sigma)\right)\subset \conormalSpace{\delta-, \alpha-,\alpha-\delta}(\resolvedSpace). 
  \end{equation}
  Inverting the regular singular ODE
  $\sigma\partial_{\sigma}u\in
  \rho_{\zfResSpace}^{\alpha-\delta}\conormalSpace{\alpha-}(\zfResSpace)$
  near $\zfResSpace$ then yields
  \[
	  u\in \conormalSpace{\alpha-,((0,0),\alpha-)}([0,
	  \varepsilon)_{\rho_{\zfResSpace}}\times \zfResSpace),
  \]
  near
  $\zfResSpace$. Combined with \zcref{eq:low-energy-regularity:aux2},
  this yields
  \zcref{eq:low-energy-resolvent:regularity:sigma-independent}. 
  To prove
  \zcref{eq:low-energy-resolvent:regularity:sigma-dependent},
  we first observe that for
  $f\in \conormalSpace{\beta}\left([0,1)_{\sigma};
  \conormalSpace{\alpha}(\Sigma)\right)$ with $\beta\in\Real$,
  \begin{equation*}
    \widehat{\conformalWaveOp}_{\Metric}(\sigma)^{-1}f
    \in \conormalSpace{\beta}\left( [0,1); \conormalSpace{\alpha-}(\Sigma) \right).
  \end{equation*}

  Using \zcref{eq:low-energy-regularity:resolvent-eq1}, we then have that
  \begin{equation*}
    \begin{split}
      \conormalSpace{\beta}\left( [0,1); \conormalSpace{\alpha}(\Sigma) \right)
    \xrightarrow{\widehat{\conformalWaveOp}_{\Metric}(\sigma)^{-1}}
    \conormalSpace{\beta}\left( [0,1); \conormalSpace{\alpha-}(\Sigma) \right)
    &\xrightarrow{\sigma\partial_{\sigma}\widehat{\conformalWaveOp}_{\Metric}(\sigma)}
    \conormalSpace{\beta+1}\left( [0,1); \conormalSpace{-1+\alpha-}(\Sigma) \right)\\
    &\xrightarrow{\widehat{\conformalWaveOp}_{\Metric}(\sigma)^{-1}}
    \conormalSpace{\beta}\left( [0,1); \conormalSpace{\alpha-}(\Sigma) \right),
    \end{split}   
  \end{equation*}
  which directly implies the conclusion in
  \zcref{eq:low-energy-resolvent:regularity:sigma-dependent},
  concluding the proof of
  \zcref{prop:low-energy-resolvent:regularity}. 
\end{proof}

We now consider inputs on the resolved space. 
\begin{lemma}
  \label{lemma:inverse-conf-wave-acting-on-resolved-space}
  Let $\alpha\in -\frac{1}{2} -\bRange + \widetilde{\alpha},$
  $\widetilde{\alpha}\in (0, 2\bRange) $ and
  $f\in
  \conormalSpace{\alpha-,\alpha-,\alpha-}(\resolvedSpace)$. Then, as a
  function of $\sigma$,
  \begin{equation}
    \label{eq:inverse-conf-wave-acting-on-resolved-space:sigma}
    \widehat{\conformalWaveOp}_{\Metric}(\sigma)^{-1}f(\sigma)
    \in \conormalSpace{\alpha-,\alpha-,\alpha-}(\resolvedSpace)
  \end{equation}
  for $\sigma\neq 0$.  For $\sigma=0$, we have for the
  $\sigma$-independent operator
  $\widehat{\conformalWaveOp}_{\Metric}(0),$
  \begin{equation}
    \label{eq:inverse-conf-wave-acting-on-resolved-space:zero}
    \widehat{\conformalWaveOp}_{\Metric}(0)^{-1}f(\sigma)
    \in \conormalSpace{\alpha-,\alpha-,\alpha-}(\resolvedSpace).
  \end{equation}
\end{lemma}
\begin{proof}
  Observe that for all $0<\delta<\alpha$, we have that 
  \begin{equation*}
    \begin{split}
      \conormalSpace{\alpha-,\alpha-,\alpha-}(\resolvedSpace)
      \subset{}& \conormalSpace{0}\left(
                 [0,1)_{\sigma};\conormalSpace{\alpha}(\Sigma)
                 \right) 
                 \bigcap \conormalSpace{\alpha-\delta}\left(
                 [0,1)_{\sigma};\conormalSpace{\delta}(\Sigma)
                 \right)
      .
    \end{split}    
  \end{equation*}
  Then, from \zcref{prop:low-energy-resolvent:regularity}, we have
  that
  \begin{equation*}
    \begin{split}
      \widehat{\conformalWaveOp}_{\Metric}(\sigma)^{-1}f
      &\in \conormalSpace{0}\left(
      [0,1); \conormalSpace{\alpha-}(\Sigma)
      \right)\bigcap
      \conormalSpace{\alpha-\delta}\left([0,1); \conormalSpace{\delta-}(\Sigma)\right)\\
      &\subset \conormalSpace{\alpha-,\alpha-,0}(\resolvedSpace) \cap \conormalSpace{\delta-,\alpha-,\alpha-\delta}(\resolvedSpace),
    \end{split}    
  \end{equation*}
  proving \zcref{eq:inverse-conf-wave-acting-on-resolved-space:sigma}.
  A similar proof suffices to prove
  \zcref{eq:inverse-conf-wave-acting-on-resolved-space:zero}, in view
  of \zcref{eq:inverse-conformal-wave-mapping:zero-freq}. 
\end{proof}

We now record a simple estimate for less decaying inputs which will be
used to estimate error terms in the resolvent expansions.
\begin{lemma}
  \label{lemma:resolvent-on-A-alpha}
  Let $\alpha = \beta_- + \gamma, \gamma\in (0,2\bRange)$. Then,
  \begin{equation*}
    \widehat{\conformalWaveOp}_{\Metric}(\sigma)^{-1}:
    \conormalSpace{\alpha-1}(\Sigma) \to \conormalSpace{\alpha-,\alpha-1-,-1+\gamma-}(\resolvedSpace),
  \end{equation*}
  and
  \begin{equation*}
    \widehat{\conformalWaveOp}_{\Metric}(\sigma)^{-1}:
    \conormalSpace{0}\left([0,1); \conormalSpace{\alpha-1}(\Sigma)\right) \to \conormalSpace{\alpha-,\alpha-1-,-1+ \gamma-}(\resolvedSpace).
  \end{equation*}

\end{lemma}

\begin{proof}
  Taking
  \zcref{eq:low-energy-resolvent-estimate:conormal-space-version}
    with
  $\ell=\alpha$ and $\nu=0$, we have that
  $\widehat{\conformalWaveOp}_{\Metric}(\sigma)^{-1}:
  \conormalSpace{\alpha-1}(\Sigma)\to \conormalSpace{\alpha-}(\Sigma)$
  is bounded by $\abs*{\sigma}^{-1}$. Proving conormal regularity in
  $\sigma$ as in
  \zcref{lemma:inverse-conf-wave-acting-on-resolved-space,prop:low-energy-resolvent:regularity},
  we have that
  \begin{equation*}
    \widehat{\conformalWaveOp}_{\Metric}(\sigma)^{-1}:
    \conormalSpace{\alpha-1}(\Sigma)\to
    \conormalSpace{-1}\left(
      [0,1)_{\sigma};
      \conormalSpace{\alpha-}(\Sigma)\right).
  \end{equation*}

  On the other hand, applying
  \zcref{eq:low-energy-resolvent-estimate:conormal-space-version} with
  $\ell = -\beta_{*}+2\delta$ and $\nu = \delta$ for small
  $0<\delta\ll\gamma$, we have that
  \begin{align*}
    \norm*{u}_{\bSobolev{s, -\beta_{*}-\delta}(\Sigma)}
    <{}& \norm*{(\rho+\abs*{\sigma})^{\delta}u}_{\bSobolev{s, -\beta_{*}+2\delta}(\Sigma)}\\
    \lesssim{}& \norm*{(\rho+\sigma)^{\delta-1}\widehat{\conformalWaveOp}_{\Metric}(\sigma)u}_{\bSobolev{s, -\beta_{*}-1+2\delta}(\Sigma)}\\
    \lesssim{}& \norm*{(\rho+\sigma)^{-\delta-1+\gamma}\widehat{\conformalWaveOp}_{\Metric}(\sigma)u}_{\bSobolev{s, -\beta_{*}-1+\gamma}(\Sigma)}\\
    \lesssim{}&  \abs*{\sigma}^{-1+\gamma-\delta}\norm*{\widehat{\conformalWaveOp}_{\Metric}(\sigma)u}_{\bSobolev{s, -1-\beta_{*}+\gamma}(\Sigma)}.
  \end{align*}
              Then, increasing $\gamma$ by any small amount,
  $\abs*{\sigma}^{1-\gamma+\delta+}\widehat{\conformalWaveOp}_{\Metric}(\sigma)^{-1}f$
  is bounded in $\conormalSpace{\beta_--\delta}(\Sigma)$. Proving
  conormality in $\sigma$ as usual, we thus have that
  \begin{equation*}
    \widehat{\conformalWaveOp}_{\Metric}(\sigma)^{-1}: \conormalSpace{\alpha-1}(\Sigma)
    \to \conormalSpace{-1+\gamma-}([0,1)_{\sigma}; \conormalSpace{\beta_--}(\Sigma)).
  \end{equation*}
  This yields the desired improvement at $\zfResSpace$ and concludes
  the proof of \zcref{lemma:resolvent-on-A-alpha}. 
\end{proof}

\subsection{The model problem}
\label{sec:model-problem}

We now study the model problem
$\widetilde{\conformalWaveOp}_{\Metric}\widetilde{u} =
\widehat{\rho}^{\beta_- - \gamma}\widetilde{f}$, where $\gamma\in (0,1)$. 
\begin{lemma}
  \label{lemma:model-problem:non-log}
  Let $\widetilde{f}\in C^{\infty}(\partial\Sigma)$ and fix $\gamma\in (0,1)$. The unique
  solution
  $\widetilde{u}\in \conormalSpace{\beta_--\gamma +1-,-\beta_-+\gamma-}(\tfResSpace)$ of
  \begin{equation*}
    \widetilde{\conformalWaveOp}_{\Metric}\widetilde{u} = \widehat{\rho}^{\beta_-}\widetilde{f}\in \conormalSpace{\beta_--\gamma, -\beta_-+\gamma}(\tfResSpace)
  \end{equation*}
  lies in the space
  $\conormalSpace{\beta_--\gamma +1-,((-\beta_-+\gamma, 0),
    -\beta_-1+\gamma-)}(\tfResSpace)$, with leading order term at
  $\zfResSpace$ given by $c(f)\widehat{\sigma}^{-\beta_-}$ for some
  $c(f)\in \Real$.
\end{lemma}
\begin{proof}
  We only need to analyze $\widetilde{u}$ at
  $\tfResSpace\cap\zfResSpace$. Thus, throughout this proof, we will
  abuse the notation $\conormalSpace{\alpha}(\tfResSpace)$ to denote
  the conormal space on $\tfResSpace$ with $\alpha$ measuring the
  decay at $\zfResSpace$.
  Let
  $\chi=\chi(\widehat{\sigma})\in
  C^{\infty}_c\left(\left[0,\frac{1}{2}\right]\right)$ be identically
  $1$ near $\widehat{\sigma}=0$ and let us define
  $v=\chi\widetilde{u}$. Then, on
  $[0,1)_{\widehat{\sigma}}\times \partial\Sigma$ we have that
  \begin{equation*}
    \widetilde{\conformalWaveOp}_{\Metric}v
    = \chi \widehat{\rho}^{\beta_- - \gamma}\widetilde{f} + \left[ \widetilde{\conformalWaveOp}_{\Metric}, \chi \right]\widetilde{u}\in \widehat{\sigma}^{-\beta_-+\gamma}C^{\infty}(\partial\Sigma).
  \end{equation*}
  Observe that the $b$-normal operator of
  $\widetilde{\conformalWaveOp}_{\Metric}$ at $\widehat{\sigma}=0$ is in
  fact just $r_{\EventHorizon}^2L_0$. Then, from
  \zcref{prop:limiting-absorption-principle},
  $v\in \conormalSpace{\beta_--\gamma+1-, -\beta_-+\gamma-1-}(\tfResSpace)$ solves
  \begin{equation}
    \label{eq:model-problem:L0-eqn:non-log}
    L_0v = h, \qquad
    h\in r_{\EventHorizon}^2\chi \widehat{\rho}^{\beta_-\gamma-}\widetilde{f} + \conormalSpace{-\beta_-+\gamma+1-}(\tfResSpace).
  \end{equation}  
  We can analyze this using a standard contour deformation argument
  utilizing the Mellin transform in $\widehat{\sigma}$. Recall that
  the Mellin transform of $v$ is given by
  \begin{equation*}
    \widehat{v}(\xi) = \int_{\Real^+}\widehat{\sigma}^{-\ImagUnit \xi}v(\widehat{\sigma})\frac{d\widehat{\sigma}}{\widehat{\sigma}},
  \end{equation*}
  where we have dropped the dependencies of the variables on
  $\partial\Sigma$. Recall that
  $\mathcal{M}(\widehat{\sigma}\partial_{\widehat{\sigma}}v)(\xi) =
  \ImagUnit \xi \widehat{v}(\xi)$, so that the
  \zcref{eq:model-problem:L0-eqn:non-log} is Mellin-transformed into
  \begin{equation}
    \label{eq:model-problem:L0-eqn:Mellin-transform:non-log}
    \widehat{L_0}(\xi)\widehat{v}(\xi) = \widehat{h}(\xi),\qquad
    \widehat{L_0}(\xi)
    = \renormLapse(r_{\EventHorizon})(\ImagUnit\xi)^2
    - \renormLapse(r_{\EventHorizon})\ImagUnit\xi
    + \LaplacianAngular
    - r_{\EventHorizon}^2V.
  \end{equation}
  At this point, since
  $v\in\conormalSpace{-\beta_-+\gamma-}(\tfResSpace)$, we only know
  that $\widehat{v}(\xi)$ is holomorphic in $\Im\xi>\beta_--\gamma$
  and satisfies the estimates
  \begin{equation}
    \label{eq:model-problem:preliminary-v-estimate:non-log}
    \norm*{\widehat{v}(\xi)}_{H^s(\partial\Sigma)}\lesssim_{s, N, \varepsilon}\bangle*{\xi}^{-N},\qquad
     \varepsilon+\beta_--\gamma<\Im\xi<1+\beta_--\gamma
  \end{equation}
  for all $s, N\in\Real$ and $\varepsilon>0$. 
  Similarly, we have that
  \begin{equation}
    \label{eq:model-problem:preliminary-h-estimate:non-log}
    \norm*{\widehat{h}(\xi)}_{H^s(\partial\Sigma)}\lesssim_{s, N, \varepsilon}\bangle*{\xi}^{-N},\qquad
    -1+\beta_--\gamma<\Im\xi<1+\beta_--\gamma, \qquad \abs*{\xi-\ImagUnit(\beta_--\gamma)}>\varepsilon,
  \end{equation}
  where we note that $\widehat{h}(\xi)$ has a simple pole at $\xi=\ImagUnit(\beta_--\gamma)$.

  Expanding $v$ and $h$ into spherical harmonics
  $Y_{\ell m}, \ell=0,1,2,\cdots,\abs*{m}\le \ell$, with
  $\LaplacianAngular = -\ell(\ell+1)$, and let
  \begin{equation*}
    \mathcal{Y}_{\ell}\vcentcolon=\Span\curlyBrace*{Y_{\ell m}: m=-\ell,\cdots, \ell}.
  \end{equation*}
  Restricted to $\mathcal{Y}_{\ell}$, the inverse of
  $\evalAt*{\widehat{L_0}(\xi)^{-1}}_{\mathcal{Y}_{\ell}}=\left(
    \renormLapse(r_{\EventHorizon})(\ImagUnit\xi)^2 
    -\renormLapse(r_{\EventHorizon})\ImagUnit\xi - \ell(\ell+1) -
    r_{\EventHorizon}^2V \right)^{-1}$ is meromorphic with simple
  poles precisely at
  \begin{equation*}
    \ImagUnit\xi = \frac{1}{2}\left(
      1 \pm \sqrt{1 + \frac{4 \left( \ell(\ell+1) + r_{\EventHorizon}^2V\right)}{\renormLapse(r_{\EventHorizon})} } \right)
    = \beta_{\pm, \ell}
    .
  \end{equation*}  
  Thus, decomposing $h = h_0 + h^{\perp}$, where $h^{\perp}$ is
  orthogonal to $Y_0$ (in particular, that it has vanishing spherical
  mean), then $\widehat{L_0}(\xi)^{-1}\widehat{h_0}(\xi)$ and
  $\widehat{L_0}(\xi)^{-1}\widehat{h^{\perp}}(\xi)$ respectively are
  meromorphic in $\Im\xi> \beta_--\gamma$ with simple roots at
  $\xi=\ImagUnit \beta_-, \ImagUnit(\beta_- -\gamma)$, and a simple
  root at $\xi = \ImagUnit(\beta_--\gamma)$ respectively.  In the
  inverse Mellin transform,
  \begin{equation*}
    v(\widehat{\sigma}) = \frac{1}{2\pi}\int_{\Im\xi = \varepsilon}
    \widehat{\sigma}^{\ImagUnit\xi}\widehat{L_0}(\xi)^{-1}\widehat{h}(\xi)\,d\xi,
  \end{equation*}
  we can then shift the contour to
  $\Im\xi = \beta_- - 1 + \varepsilon$. The residue theorem then
  yields the expansion
  \begin{equation*}
    v(\widehat{\sigma}) = c\widehat{\sigma}^{-\beta_-}
    + \widetilde{v}\widehat{\sigma}^{-\beta_- + \gamma}
    + \conormalSpace{-\beta_-+1-}(\tfResSpace), 
  \end{equation*}
  where $c\in Y_0=\Complex, \widetilde{v}\in C^{\infty}(\partial\Sigma)$.
  \end{proof}

We can now also precisely describe the behavior of
$\widehat{\conformalWaveOp}_{\Metric}(\sigma)^{-1}$ on spherically
symmetric inputs in
$\rho^{\beta_- - \gamma}C^{\infty}(\partial\Sigma)$. Observe that this
in particular sharpens the result in
\zcref{lemma:resolvent-on-A-alpha}.

\begin{proposition}
  \label{prop:critical-inverse-wave:non-log}
  Let $\blowingupStationarySol_0\in \conormalSpace{\beta_-}(\Sigma)$
  with $\conformalWaveOp_{\Metric}(0)\blowingupStationarySol_0=0$ be
  as in \zcref{eq:blowingupStationarySol:def}. Then
  \begin{equation*}
    \widehat{\conformalWaveOp}_{\Metric}(\sigma)^{-1}\rho^{\beta_--\gamma}
    \in
    \conormalSpace{\beta_-+1-, ((\beta_--\gamma, 0), \beta_-+1-), ((0, 0), 1-)}(\resolvedSpace).
  \end{equation*}
  Then the leading-order term at $\zfResSpace$ is
  $-\blowingupStationarySol_0\widehat{\sigma}^{-\gamma}$, and the
  leading-order term at $\tfResSpace$ is
  $\sigma^{\beta_-}\widetilde{u}$, where $\widetilde{u}$ is as defined
  in \zcref{lemma:model-problem:non-log}.
  \end{proposition}

\begin{proof}
  Let $\chi_{\partial}\in C^{\infty}(\Sigma)$ be a smooth cutoff
  function that is identically $1$ near $\partial\Sigma$.  We decompose
  \begin{equation}
    \label{eq:critical-inverse-wave:initial-decomp:non-log}
    \widehat{\conformalWaveOp}_{\Metric}(\sigma)^{-1}\rho^{\beta_--\gamma}
    ={} \chi_{\partial}\widetilde{u}
    + \widehat{\conformalWaveOp}_{\Metric}(\sigma)^{-1}\widetilde{e},\qquad
    (\widetilde{u}, \widetilde{e}) = \left(  \sigma^{\beta_--\gamma}\widetilde{u}', \sigma^{\beta_--\gamma}\widetilde{e}'\right),
  \end{equation}
  where $\widetilde{u}$ is the unique solution identified in
  \zcref{lemma:model-problem:non-log}, and
  \begin{equation*}
    \widetilde{e} \vcentcolon= \rho^{\beta_--\gamma} - \widehat{\conformalWaveOp}_{\Metric}(\sigma)(\chi_{\partial}\widetilde{u}).
  \end{equation*}
  Thus, using \zcref{lemma:model-problem:non-log}, we see that 
  \begin{equation*}
    \chi_{\partial}\widetilde{u}\in \conormalSpace{\beta_--\gamma-, ((\beta_--\gamma, 0), \beta_--), ((-\gamma, 0), 0)}(\resolvedSpace),\qquad
    \widetilde{e}\in \conormalSpace{\beta_- - \gamma +1-, \beta_- - \gamma +1-, ((-\gamma, 0), 0-)}(\resolvedSpace),
  \end{equation*}
  where the leading term in $\widetilde{e}$ at $\zfResSpace$ is given by
  $\widehat{\sigma}^{-\gamma}\widehat{\conformalWaveOp}_{\Metric}(0)(\chi_{\partial}\rho^{\beta_-})$. We
  can then expand
  \begin{equation}
    \label{eq:critical-inverse-wave:resolvent-expansion:non-log}
    \widehat{\conformalWaveOp}_{\Metric}(\sigma)^{-1}\widetilde{e}
    ={} \widetilde{v} - \sigma\widehat{\conformalWaveOp}_{\Metric}(\sigma)^{-1}\left[
      \sigma^{-1}\left(
        \widehat{\conformalWaveOp}_{\Metric}(\sigma) - \widehat{\conformalWaveOp}_{\Metric}(0)
      \right)
    \right]\widetilde{v},\qquad
    \widetilde{v}\vcentcolon=\widehat{\conformalWaveOp}_{\Metric}(0)^{-1}\widetilde{e}.
  \end{equation}
  We postpone for now the explicit computation of the leading-order
  term, which stems from $\widetilde{v}$, and first show that the second
  term on the \RHS{} only contributes an error term in
  $\conormalSpace{\beta_-+1-, \beta_-+1-, 1-}(\resolvedSpace)$.  Using
  \zcref{lemma:wave-operator:b-decomposition} we deduce that
  \begin{equation*}
    \sigma^{-1}\left(\widehat{\conformalWaveOp}_{\Metric}(\sigma) - \widehat{\conformalWaveOp}_{\Metric}(0)\right): \conormalSpace{\beta_-+1, \beta_-+1, 0-}(\resolvedSpace)
    \to \conormalSpace{\beta_--, \beta_--, 0-}(\resolvedSpace)
    \subset \abs*{\sigma}^{-\delta}\conormalSpace{0}\left([0,1)_{\sigma}, \conormalSpace{\beta_--\delta-}(\Sigma)\right)    
  \end{equation*}
  for any $\delta>0$.  Then, applying
  \zcref{lemma:resolvent-on-A-alpha} with $\alpha= \beta_- + 1 - \delta$
  (i.e. $\gamma=1-\delta$), yields that
  \begin{equation*}
    \widehat{\conformalWaveOp}_{\Metric}(\sigma)^{-1}\left(\sigma^{-1}\left(\widehat{\conformalWaveOp}_{\Metric}(\sigma) - \widehat{\conformalWaveOp}_{\Metric}(0)\right)\right)
    : \conormalSpace{\beta_-+1, \beta_-+1, 0-}(\resolvedSpace)
    \to \abs*{\sigma}^{-\delta}\conormalSpace{\beta_-+1-\delta-, \beta_--\delta-, -\delta-}(\resolvedSpace).
  \end{equation*}
  Since $\delta>0$ was arbitrary, multiplying by $\sigma$ then yields the conclusion. 

  We now move to computing the leading-order contribution
  in~\zcref{eq:critical-inverse-wave:resolvent-expansion:non-log}.  We can
  explicitly compute that
  $(\sigma\partial_{\sigma})^2\widetilde{e}\in
  \conormalSpace{\beta_--\gamma+1-, \beta_--\gamma+1-, -\gamma}(\resolvedSpace)$. As a
  result, \zcref{lemma:inverse-conf-wave-acting-on-resolved-space}
  implies that
  \begin{equation}
    \label{eq:critical-inverse-wave:sigma-d-sigma-v-eqn:non-log}
    (\sigma\partial_{\sigma})^2\widetilde{v} \in \conormalSpace{\beta_--\gamma+1-,\beta_--\gamma+1-, -\gamma-}(\resolvedSpace).
  \end{equation}
  On the other hand, if we use the fact that
  \begin{equation*}
    \widetilde{e}\in \conormalSpace{\beta_--\gamma+1-, \beta_--\gamma+1-, ((-\gamma,0),0-)}(\resolvedSpace)
    \subset \conormalSpace{-\gamma}\left( [0,1)_{\sigma}; \conormalSpace{\beta_--\gamma+1-}(\Sigma) \right), 
  \end{equation*}
  then \zcref{prop:low-energy-resolvent:regularity} implies that
  \begin{equation*}
    \widetilde{v}\in \conormalSpace{-\gamma}([0,1)_{\sigma}; \conormalSpace{\beta_--\gamma+1}(\Sigma))\subset \conormalSpace{\beta_--\gamma+1-, \beta_--\gamma+1-, -\gamma}(\resolvedSpace).
  \end{equation*}
  As a result, integrating \zcref{eq:critical-inverse-wave:sigma-d-sigma-v-eqn:non-log} yields that
  \begin{equation*}
    \widetilde{v}\in \conormalSpace{\beta_-+1-\gamma-, \beta_-+1-\gamma-, ((-\gamma,0),0-)}(\resolvedSpace). 
  \end{equation*}
  Then, since the leading-order term at $\zfResSpace$ of
  $\widetilde{e}$ is
  $\widehat{\sigma}^{-\gamma}\widehat{\conformalWaveOp}_{\Metric}(0)(\chi_{\partial}\rho^{\beta_-})$,
  we have that the leading-order term of $\widetilde{v}$ at
  $\zfResSpace$ is
  $\widehat{\sigma}^{-\gamma}\widehat{\conformalWaveOp}_{\Metric}(0)^{-1}\left(
    \widehat{\conformalWaveOp}_{\Metric}(0)(\chi_{\partial}\rho^{\beta_-})\right)$,
  where $\widehat{\conformalWaveOp}_{\Metric}(0)^{-1}$ maps from
  $\conormalSpace{\beta_--\gamma+1}(\Sigma)\to
  \conormalSpace{\beta_--\gamma+1-}(\Sigma)$.
  However, observe that
  \begin{equation}
    \label{eq:critical-inverse-wave:aux-wave-eqn-chi}
    \widehat{\conformalWaveOp}_{\Metric}(0)\left(\rho^{\beta_-}\chi_{\partial}-u_{(\beta_-)}\right)
    = \widehat{\conformalWaveOp}_{\Metric}(0)(\chi_{\partial}),\qquad
    \rho^{\beta_-}\chi_{\partial}-\blowingupStationarySol_0 \in \conormalSpace{\beta_--\gamma+1}(\Sigma),
  \end{equation}
  so $\chi_{\partial}-\blowingupStationarySol_0$ is the unique solution in
  $\conormalSpace{\beta_--\gamma+1}(\Sigma)$ to
  \zcref{eq:critical-inverse-wave:aux-wave-eqn-chi}.  Using the
  decomposition \zcref{eq:critical-inverse-wave:initial-decomp:non-log}, we
  then have that the total leading-order term of
  $\widehat{\conformalWaveOp}_{\Metric}(\sigma)^{-1}\rho^{\beta_-}$ at
  $\zfResSpace$ is
  \begin{equation*}
    -\rho^{\beta_-}\chi_{\partial}\widehat{\sigma}^{-\gamma} +  \left(\rho^{\beta_-}\chi_{\partial} - \blowingupStationarySol_0\right)\widehat{\sigma}^{-\gamma}
    = -\blowingupStationarySol_0\widehat{\sigma}^{-\gamma},
  \end{equation*}
  as desired, concluding the proof of \zcref{prop:critical-inverse-wave:non-log}.
\end{proof}

\subsection{Renormalized wave quantity}

In what follows, it will be sometimes be convenient to recover
estimates for $\psi$ via its renormalization by a stationary
solution. We remark that this idea played a critical role in
\cite{gajicLatetimeAsymptoticsGeometric2023}, and is a natural
generalization of the concept of the radiation field on asymptotically
flat geometries. 

\begin{definition}
  \label{def:renormalized-solution}
  Let $w_\ell=w_\ell(r)$ be a stationary solution supported on the $\ell$-th spherical harmonic to 
  \begin{equation*}
    \widehat{\conformalWaveOp}_{\Metric}(0) w_\ell = 0.
  \end{equation*}
  Then, if $\psi$ solves
  \begin{equation}
    \label{eq:conformal-wave-equation}
    \left( \Box_{\Metric}-\frac{2\Lambda}{3} \right)\psi = f,
  \end{equation}
  we will denote by
  $\check{\psi}_{\ell}\vcentcolon= \frac{\psi_{\ell}}{w_\ell}$, the
  \emph{renormalized solution (projected to the $\ell$-th spherical
    harmonic)}. In the case that $w_{\ell}=w_0$ is spherically
  symmetric, we denote by
  $\check{\psi} \vcentcolon= \frac{\psi}{w_0}$.

  We remark that although this definition does not distinguish between
  the normalization with respect to $\vanishingStationarySol_{\ell}$
  and $\blowingupStationarySol_{\ell}$. From context, we will always
  specify which normalization is being taken.
\end{definition}

We first show that
$\check{\psi} = \frac{\psi}{\blowingupStationarySol}$ itself satisfies
a useful wave equation. Note that the subsequent lemmas,
i.e. \zcref{lemma:Wave-eq-of-check-psi,lemma:renormalized-wave-eqn,lemma:wave-eqn:psi-check:RHat-T}
hold with $\vanishingStationarySol_0$ in place of
$\blowingupStationarySol_0$.
\begin{lemma}
  \label{lemma:Wave-eq-of-check-psi}
  
  Let $\psi$ be a solution to
  \zcref{eq:conformal-wave-equation}, then $\check{\psi}$
  satisfies
  \begin{align}
    \label{eq:wave-eqn:psi-renormalized}
    \conformalWaveOp_{\Metric}\check{\psi}
    = -2 \frac{\partial_rw_0}{w_0} \HprVF\check{\psi}
    + \frac{f}{w_0}
    .
  \end{align}
\end{lemma}

\begin{proof}
  We compute
  \begin{align*}
    \Box_\Metric\check{\psi}
    &= \nabla^\alpha \nabla_\alpha  \left( \frac{\psi}{\blowingupStationarySol_0}\right)\\
    &= \nabla^\alpha \left( \frac{\nabla_\alpha \psi}{\blowingupStationarySol_0} - \frac{\psi}{\blowingupStationarySol_0^2}\nabla_\alpha \blowingupStationarySol_0\right) \\
    &= \frac{1}{\blowingupStationarySol_0} \nabla^\alpha \nabla_\alpha \psi \
      - \frac{1}{\blowingupStationarySol_0^2}\nabla_\alpha \psi\cdot \nabla^\alpha \blowingupStationarySol_0
      - \frac{\psi}{\blowingupStationarySol_0^2}\nabla^\alpha \nabla_\alpha \blowingupStationarySol_0
      - \nabla^\alpha \left( \frac{\psi}{\blowingupStationarySol_0^2}\right) \cdot \nabla_\alpha \blowingupStationarySol_0 \\
    &= \frac{1}{\blowingupStationarySol_0}\Box_\Metric\psi
      - \frac{\psi}{\blowingupStationarySol_0^2} \Box_\Metric \blowingupStationarySol_0
      - \frac{1}{\blowingupStationarySol_0^2}\nabla^\alpha \blowingupStationarySol_0  \nabla_\alpha \left(\check{\psi} \blowingupStationarySol_0\right)
      - \nabla^\alpha \left( \check{\psi} \frac{1}{\blowingupStationarySol_0}\right)  \nabla_\alpha \blowingupStationarySol_0.
  \end{align*}
  We can thus use the fact that $\psi$ satisfies
  \zcref{eq:conformal-wave-equation}, and $\blowingupStationarySol_0$ satisfies
  the homogeneous version of 
  \zcref{eq:conformal-wave-equation} to see that 
  \begin{equation*}
    \conformalWaveOp_{\Metric}\check{\psi}
    = \frac{1}{\blowingupStationarySol_0}f
    - \frac{1}{\blowingupStationarySol_0^2}\nabla^\alpha \blowingupStationarySol_0 \cdot \nabla_\alpha \left(\Cpsi \blowingupStationarySol_0\right)
      - \nabla^\alpha \left( \Cpsi \frac{1}{\blowingupStationarySol_0}\right) \cdot \nabla_\alpha \blowingupStationarySol_0.
  \end{equation*}
  A simple product rule for the last two terms leaves us
  with    
  \begin{align*}
    \conformalWaveOp_{\Metric}\check{\psi} =
    -2\frac{\nabla_\alpha \blowingupStationarySol_0}{\blowingupStationarySol_0}\nabla^\alpha\check{\psi} + \frac{f}{\blowingupStationarySol_0} 
          ,
  \end{align*}
  from which the conclusion follows, using the fact that $\blowingupStationarySol_0$ is a function of $r$ alone.
\end{proof}

Using the global coordinates introduced in
\zcref{eq:global-time-coordinate:def},  we denote by
\begin{equation*}
  X\vcentcolon = \partial_r, \qquad T \vcentcolon = \partial_{\tau}.
\end{equation*}
With respect to this coordinate system, equation
\zcref{eq:conformal-wave-equation} takes the form
\begin{equation}
    \label{eq:Conformal-wave-eq-T-X-coord}
  -c_*^2\ T^2\psi + h_{\mp}\
  TX\psi + \frac{\left(r^2 h_{\mp}\right)'}{r^2}T
  \psi + \Upsilon X^2\psi+ \frac{(r^2\Upsilon)'}{r^2} X\psi +
  r^{-2}\LaplacianAngular \psi -\frac{2\Lambda}{3} \psi = f,
\end{equation}
where we remind $ h_{\mp} = \mp \sqrt{1- c_{\star}^{2}\Upsilon}. $ Alternatively, we multiply by $r^2$ and write
\begin{align}
  X \left( r^2 \Upsilon X\psi \right) - c_{\star}^2 r^2 T^2\psi + 2r^2 h_{\mp}TX\psi+\left( r^2 h_{\mp} \right)' T\psi  + \LaplacianAngular	\psi - \frac{2\Lambda}{3}r^2\psi = r^2 f.
  \label{eq:Conformal-wave-eq-T-X-coord-v2}
\end{align}

We can also write the wave equation for $\check{\psi}$ in a more compact fashion. 
\begin{lemma}
  \label{lemma:renormalized-wave-eqn}
  Let $\psi$ be a solution to \zcref{eq:conformal-wave-equation} and
  $\check{\psi} \vcentcolon = \frac{\psi}{w_0}$, where $w_0$
  is a stationary spherically symmetric solution to
  \zcref{eq:conformal-wave-equation}.  Then
  \begin{equation}
    \label{eq:renormalized-wave-eqn:good-form}
    \begin{split}
      r^2w_0\conformalWaveOp_{\Metric}{\psi} ={}&
      X\left( w_0^2 r^2 \Upsilon X\check{\psi} \right)
      - c_*^2r^2w_0 ^2 T^2\check{\psi}
      + 2r^2w_0^2h_{\mp}\ TX\check{\psi}\\
      & + \left(  w_0^2 r^2 h_{\mp} \right)' T\check{\psi}
      + w_0^2\LaplacianAngular\check{\psi}
     .
    \end{split}
  \end{equation}
    
                                            \end{lemma}
\begin{proof}
  We first observe that $\check{\psi}$ itself satisfies the wave
  equation in \zcref{eq:wave-eqn:psi-renormalized}.  Multiplying both
  sides by \(r^2w_0^2\), and given that
  \(2r^2w_0\nabla^{\mu}{w_0} \nabla_{\mu} \check{\psi} = 
  r^2(w_0')^2 h_{\mp} T\check{\psi} + \Upsilon r^2
  (w_0')^2 X\check{\psi}\), we
  obtain
  \begin{align*}
    -c_*^2\ r^2w_0^2T^2\check{\psi} + 2r^2w_0^2h_{\mp}\
    TX\check{\psi} + \left(r^2 w_0^2 h_{\mp} \right)'\ T
    \check{\psi} + X(r^2w_0^2\Upsilon X\check{\psi})  +
    r^2w_0^2 r^{-2}\LaplacianAngular\check{\psi}=   r^2w_0 f,
  \end{align*}
  as desired.
\end{proof}

It will be convenient to rewrite the wave equation using $  \HprVF = \Upsilon
X + h_{\mp}T. $ 
\begin{lemma}
  \label{lemma:wave-eqn:psi-check:RHat-T}
  With respect to the global frame $X,T $, 
          the equation for \zcref{eq:Conformal-wave-eq-T-X-coord}, and
  \zcref{eq:wave-eqn:psi-renormalized} for $\check{\psi}$ can be expressed as
  \begin{align}
    \label{eq: unchecked wave eq wrt R vf}
    \Upsilon \conformalWaveOp_{\Metric}\psi
    & = \HprVF^2\psi + \frac{(r^2)'}{r^2}\Upsilon \HprVF\psi  - T^2\psi +\Upsilon r^{-2}\LaplacianAngular \psi - \Upsilon\frac{2\Lambda}{3}\psi , \\
    \Upsilon\frac{\conformalWaveOp_{\Metric}{\psi}}{w_0}
    &=  \HprVF^2\check{\psi} + \frac{(r^2w_0^2)'}{r^2w_0^2}\Upsilon \HprVF\check{\psi} - T^2 \check{\psi} + \Upsilon r^{-2}\LaplacianAngular \check{\psi}  .
      \label{eq:Checked-wave-equation-wrt-R-vf}
    \\
    \Upsilon\frac{\conformalWaveOp_{\Metric}{\psi}_{\ell}}{w_\ell}
    &=  \HprVF^2\check{\psi}_\ell + \frac{(r^2w_\ell^2)'}{r^2w_\ell^2}\Upsilon \HprVF\check{\psi}_{\ell} - T^2 \check{\psi}_{\ell}.
      \label{eq:Checked-ell-wave-eq-wrt-R-vf}
  \end{align}
\end{lemma}

\begin{proof}
  Direct calculations by expressing
  \zcref{eq:Conformal-wave-eq-T-X-coord,eq:wave-eqn:psi-renormalized}
  in terms of $\HprVF$.
\end{proof}

\subsection{Integration by parts with the wave operator}

We now outline several integration by parts procedures we will use in
what follows to prove the necessary energy estimates\footnote{These
  are closely related to the vectorfield method and can be formulated
  equivalently within the vectorfield multiplier framework. }.
\begin{proposition}
  \label{prop:low-freq:ibp:for-vanishing-renormalization}
  Let $\check{\psi} = \frac{\psi}{\vanishingStationarySol_0}$,
  where $\psi$ is a solution to \zcref{eq:conformal-wave-equation},
  and $\vanishingStationarySol_0$ is as defined in
  \zcref{eq:vanishingStationarySol:def}.

  Then we have that for any $\alpha, \beta, \gamma\in \Real$, $\sigma\in \Complex$,
  \begin{align}
    \begin{aligned}
      \label{eq:X-T-multiplier-estimate-for-checked}
      &\Re\bangle*{-(- \rho^{\alpha} X\check{\psi} + \abs*{\sigma}^{\gamma}\rho^{\beta}T\check{\psi}) , r^2\vanishingStationarySol_0 \conformalWaveOp_{\Metric}\check{\psi}}_{L^2(\Sphere^2)}\\
      ={}& \int_{\Sphere}-X\left(
           -\frac{1}{2}\rho^{\alpha+2}\vanishingStationarySol_0^2\renormLapse |X\check{\psi}|^2
           +  \left( -\frac{1}{2}\rho^{\alpha}c_*^2r^2\vanishingStationarySol_0^2 + \abs*{\sigma}^{\gamma}\rho^{\beta} r^2\vanishingStationarySol_0^2h_{\mp} \right)|T\check{\psi}|^2
           + \frac{r^2}{2}\rho^{\alpha}\vanishingStationarySol_0^2\abs*{\ns\check{\psi}}^2
           \right)
      \\
      & + \Re\int_{\Sphere}- X\left(
           \abs*{\sigma}^{\gamma}\rho^{\beta}\vanishingStationarySol_0^2\renormLapse \ T\check{\psi} \overline{X\check{\psi}}
        \right)
        + \int_{\Sphere}T\left(        
        - \rho^{\alpha}c_*^2r^2\vanishingStationarySol_0^2 X\check{\psi} T\check{\psi} \right) \\
      &+ \int_{\Sphere}T\left(
        \left( \frac{1}{2} \abs*{\sigma}^{\gamma}\rho^{\beta+2}\vanishingStationarySol_0^2 \renormLapse
        + \rho^{\alpha}r^2\vanishingStationarySol_0^2h_{\mp} \right) |X\check{\psi}|^2
        + \frac{1}{2}\abs*{\sigma}^{\gamma}\rho^{\beta}c_*^2r^2\vanishingStationarySol_0^2 |T\check{\psi}|^2
        + \frac{r^2}{2}\abs*{\sigma}^{\gamma}\rho^{\beta}\vanishingStationarySol_0^2\abs*{\ns\check{\psi}}^2
        \right)\\
      &+ \int_{\Sphere}\rho^{\alpha+1}\vanishingStationarySol_0^2\renormLapse\left( 1+\rho \frac{X\vanishingStationarySol_0}{\vanishingStationarySol_0} -\frac{\alpha}{2} \right)|X\check{\psi}|^2
        - \left(
         \frac{1}{2}(\rho^{\alpha}c_*^2r^2\vanishingStationarySol_0^2)' - \beta\abs*{\sigma}^{\gamma}\rho^{\beta-1}r^2\vanishingStationarySol_0^2h_{\mp}
        \right)|T\check{\psi}|^2  \\
      & +\Re\bangle*{ \left(   \beta\abs*{\sigma}^{\gamma}\rho^{\beta+1}\vanishingStationarySol_0^2\renormLapse + \rho^{\alpha}\left( \vanishingStationarySol_0^2r^2h_{\mp} \right)' \right)  T\check{\psi} , X\check{\psi}}_{L^2(\Sphere^2)}
        + {\color{black} \int_{\Sphere}\frac{r^2}{2}(\rho^{\alpha}\vanishingStationarySol_0^2)'\abs*{\ns\check{\psi}}^2}.
    \end{aligned}
  \end{align}
                                                        
\end{proposition}
\begin{proof}
  We first observe that
  \begin{align*}
    -\Re\rho^{\alpha} X\overline{\check{\psi}} \cdot X\left( \vanishingStationarySol_0^2\rho^2 \renormLapse X\check{\psi}\right)
    & = -\Re\rho^{\alpha+2}\vanishingStationarySol_0^2 \renormLapse X\overline{\check{\psi}} X^2\check{\psi}
      - \rho^{\alpha}\left( \rho^2\vanishingStationarySol_0^2\renormLapse \right)'|X\check{\psi}|^2 \\
    & = -\rho^{\alpha+2}\vanishingStationarySol_0^2\renormLapse X\left( \frac{1}{2}|X\check{\psi}|^2 \right)
      - \rho^{\alpha}\left( \rho^2\vanishingStationarySol_0^2\renormLapse \right)' |X\check{\psi}|^2\\
    & = -X\left( \frac{1}{2}\rho^{\alpha+2}\vanishingStationarySol_0^2\renormLapse |X\check{\psi}|^2 \right) + \rho^{\alpha+1}\vanishingStationarySol_0^2\renormLapse\left( \frac{\alpha}{2}-1-\rho \frac{\vanishingStationarySol_0'}{\vanishingStationarySol_0} + \conormalSpace{1}(\Sigma) \right)|X\check{\psi}|^2.
  \end{align*}
  In addition, by \zcref{eq:renormalized-wave-eqn:good-form}, we have that
  \begin{align*}
    & \Re\bangle*{-\rho^{\alpha}X\check{\psi}, X\left( \vanishingStationarySol_0^2\rho^2 \renormLapse X\check{\psi}\right)}_{L^2(\Sphere^2)}
          \\
    ={}& \Re\bangle*{-\rho^{\alpha}X\check{\psi},
         c_*^2r^2\vanishingStationarySol_0^2 T^2\check{\psi}
         - 2 r^2\vanishingStationarySol_0^2h_{\mp}TX\check{\psi}
         - \left( \vanishingStationarySol_0^2r^2h_{\mp}\right)'T\check{\psi}
         - \vanishingStationarySol_0^2\LaplacianAngular\check{\psi}
         + r^2w_0\conformalWaveOp_{\Metric}{\psi}}_{L^2(\Sphere^2)}\\
    ={}& -\Re T\left( \bangle*{\rho^{\alpha}c_*^2r^2\vanishingStationarySol_0^2 X\check{\psi}, T\check{\psi}}_{L^2(\Sphere^2)}
     -    \int_{\Sphere^2}\rho^{\alpha}r^2\vanishingStationarySol_0^2h_{\mp} |X\check{\psi}|^2 \right)\\
    & + \int_{\Sphere^2}X\left(
         {\color{black}\frac{1}{2}}\rho^{\alpha}c_*^2r^2\vanishingStationarySol_0^2|T\check{\psi}|^2
         {\color{black}-  \frac{1}{2}r^2\rho^{\alpha}\vanishingStationarySol_0^2\abs*{\ns \check{\psi}}^2}
         \right)
       - \int_{\Sphere^2}\frac{1}{2}(\rho^{\alpha}c_*^2r^2\vanishingStationarySol_0^2)' |T\check{\psi}|^2
      + \frac{r^2}{2}X\left(\rho^{\alpha}\vanishingStationarySol_0^2\right) \abs*{\ns \check{\psi}}^2\\
    &  + \Re\bangle*{\rho^{\alpha}\left( \vanishingStationarySol_0^2r^2h_{\mp} \right)' T\check{\psi}, \ X\check{\psi}}_{L^2(\Sphere^2)}
      -\Re \bangle*{ \rho^{\alpha} X\check{\psi}, r^2\vanishingStationarySol_0\conformalWaveOp_{\Metric}{\psi}}_{L^2(\Sphere^2)}.
  \end{align*}
  Therefore, we combine the estimates to get 
  \begin{align}
    \label{eq:X-T-multiplier-estimate-for-checked:X}
    \begin{aligned}
      \Re\bangle*{- \rho^{\alpha} X\check{\psi}, r^2\vanishingStationarySol_0\conformalWaveOp_{\Metric}{\psi}
}_{L^2(\Sphere^2)}
      ={}& -\int_{\Sphere^2}X\left( \frac{1}{2}\rho^{\alpha+2}r^2\vanishingStationarySol_0^2\renormLapse |X\check{\psi}|^2
           + \int_{\Sphere^2} \frac{1}{2}\rho^{\alpha}c_*^2r^2\vanishingStationarySol_0^2|T\check{\psi}|^2
           -\frac{r^2}{2}\rho^{\alpha}\vanishingStationarySol_0^2\abs*{\ns\check{\psi}}^2
           \right)  \\
         &+\Re T\left( \bangle*{ \rho^{\alpha}c_*^2r^2\vanishingStationarySol_0^2 X\check{\psi}, T\check{\psi}}_{L^2(\Sphere^2)}
         -  \int_{\Sphere^2}\rho^{\alpha}r^2\vanishingStationarySol_0^2h_{\mp} |X\check{\psi}|^2 \right)\\
         &+ \int_{\Sphere^2}\rho^{\alpha+1}\vanishingStationarySol_0^2\renormLapse\left( \frac{\alpha}{2}-1-\rho \frac{X\vanishingStationarySol_0}{\vanishingStationarySol_0} \right)|X\check{\psi}|^2
           + \frac{1}{2}(\rho^{\alpha}c_*^2r^2\vanishingStationarySol_0^2)' |T\check{\psi}|^2  \\
         &- \Re\bangle*{\rho^{\alpha}\left( \vanishingStationarySol_0^2r^2h_{\mp} \right)' T\check{\psi} , X\check{\psi}}_{L^2(\Sphere^2)}
           - \int_{\Sphere^2}\frac{r^2}{2}(\rho^{\alpha}\vanishingStationarySol_0^2)'\abs*{\ns\check{\psi}}^2.
    \end{aligned}
  \end{align}

  Let us now contract  with a multiple of \(-\rho^{\beta}T\check{\psi}\),
  then
  \begin{align*}
    & -\Re\bangle*{\rho^{\beta}T\check{\psi}, X\left( \vanishingStationarySol_0^2\rho^2 \renormLapse X\check{\psi}\right)}\\
    ={}& -\Re\bangle*{\rho^{\beta}T\check{\psi} , r^2\vanishingStationarySol_0 \conformalWaveOp_{\Metric}\check{\psi}                 -\left( c_*^2r^2\vanishingStationarySol_0^2 T^2\check{\psi}
         - 2r^2\vanishingStationarySol_0^2 h_{\mp}\ TX\check{\psi}
         - (\vanishingStationarySol_0^2r^2h_{\mp})'T\check{\psi}
         - \vanishingStationarySol_0^2\LaplacianAngular \check{\psi} \right)}_{L^2(\Sphere^2)}\\
    ={}& -\Re\bangle*{\rho^{\beta}T\check{\psi} , r^2\vanishingStationarySol_0 \conformalWaveOp_{\Metric}{\psi}}_{L^2(\Sphere^2)}
         - \int_{\Sphere^2}T\left(
         \frac{1}{2}\rho^{\beta}c_*^2r^2\vanishingStationarySol_0^2 |T\check{\psi}|^2
         {\color{black}+ \frac{r^2}{2}\rho^{\beta}\vanishingStationarySol_0^2\abs*{\ns\check{\psi}}^2}
         \right)\\
       & - \int_{\Sphere^2}X\left( - \rho^{\beta} r^2\vanishingStationarySol_0^2h_{\mp}|T\check{\psi}|^2\right) 
         -\beta\rho^{\beta-1}r^2\vanishingStationarySol_0^2h_{\mp}\ |T\check{\psi}|^2
  \end{align*} 
  However,
  \begin{align*}
    \begin{aligned}
      -\Re\bangle*{\rho^{\beta} T\check{\psi} , X\left( r^2\vanishingStationarySol_0^2 \Upsilon X\check{\psi} \right)}_{L^2(\Sphere^2)}
    ={} & \int_{\Sphere^2}X\left( -\rho^{\beta}\vanishingStationarySol_0^2\renormLapse \ T\check{\psi} \ X\check{\psi} \right) 
          + \Re\bangle*{\beta\rho^{\beta+1}\vanishingStationarySol_0^2\renormLapse  T\check{\psi} , X\check{\psi}}_{L^2(\Sphere^2)}\\
         & + \int_{\Sphere^2}T\left( \frac{1}{2} \rho^{\beta+2}\vanishingStationarySol_0^2 \renormLapse |X\check{\psi}|^2 \right),
    \end{aligned}    
  \end{align*}
  which leads to
  \begin{align}
    \label{eq:X T multiplier estimate for checked:T}
    \begin{aligned}
      -\Re\bangle*{\rho^{\beta}T\check{\psi} , r^2\vanishingStationarySol_0 \conformalWaveOp_{\Metric}{\psi}}_{L^2(\Sphere^2)}
      ={}& \int_{\Sphere^2}T\left( \frac{1}{2}\rho^{\beta}c_*^2r^2\vanishingStationarySol_0^2 |T\check{\psi}|^2
           +  \frac{1}{2} \rho^{\beta+2}\vanishingStationarySol_0^2 \renormLapse |X\check{\psi}|^2
           + \frac{r^2}{2}\rho^{\beta}\vanishingStationarySol_0^2\abs*{\ns\check{\psi}}^2
           \right) \\
         &+ \Re\int_{\Sphere^2} X\left( - \rho^{\beta} r^2\vanishingStationarySol_0^2h_{\mp}|T\check{\psi}|^2 -\rho^{\beta}\vanishingStationarySol_0^2\renormLapse T\overline{\check{\psi}} X\check{\psi}\right) \\
         &- \int_{\Sphere^2}  -\beta\rho^{\beta-1}r^2\vanishingStationarySol_0^2h_{\mp}\ |T\check{\psi}|^2  \\ 
         & + \bangle*{  \beta\rho^{\beta+1}r^2\vanishingStationarySol_0^2\renormLapse  T\check{\psi} ,X\check{\psi} }_{L^2(\Sphere^2)}
    \end{aligned}
  \end{align}
  Combining \zcref{eq:X-T-multiplier-estimate-for-checked:X,eq:X T
    multiplier estimate for checked:T} yields the desired equality. 
\end{proof}

\begin{proposition}        \label{prop:Morawetz:IbP:unchecked}
  For any $\psi$ satisfying \zcref{eq: unchecked wave eq wrt R vf} we have
  \begin{align}
    \begin{aligned}
      \int_{\mathbb{S}^2}&  f\HprVF\psi \cdot  \conformalWaveOp_{\Metric}\psi
  +   \frac{1}{2}f' \psi \cdot \Upsilon \conformalWaveOp_{\Metric}\psi
 \\
      ={} & \int_{\mathbb{S}^2} X\left( \frac{f}{2}|\HprVF\psi|^2+ \frac{f}{2}|T\psi|^2 - \frac{1}{2} f \Upsilon \abs*{\ns\psi}^2 - \frac{1}{2} \frac{2\Lambda}{3}\Upsilon f \abs*{\psi}^2	 +  \frac{1}{2}\Upsilon f'\psi \HprVF\psi -  \frac{\Upsilon r^2}{4} \left( \frac{\Upsilon f'}{r^2}\right)' \abs*{\psi}^2  \right)\\
                         &+ \int_{\mathbb{S}^2} T\left(\frac{h_{\mp}}{2}f\left(
                           \Upsilon|X\psi|^2 - c_* ^{2}|T\psi|^2 -   \abs*{\ns\psi}^2 - \frac{2\Lambda}{3} \abs*{\psi}^2 \right)- c_* ^{2}\Upsilon f
                           T\psi X\psi 
                           \right)\\
                         &  + \int_{\mathbb{S}^2} T \left( - \frac{1}{2}f'\psi T\psi + h_{\mp}\left[ \frac{1}{2}f'\psi \HprVF\psi - \frac{r^{2}}{2}  \left( \frac{h}{r^2}\right)'\abs*{\psi}^2   \right] \right) \\
                         & + \int_{\mathbb{S}^2} - r^2 \left( \frac{f}{r^2} \right)'|\HprVF\psi|^2    + \frac{r^2}{2}\left( \frac{\Upsilon}{r^2} \right)' f \abs*{\ns\psi}^2   +\frac{1}{2} \left[ \frac{2\Lambda}{3} f \Upsilon' + \frac{1}{2} \frac{d}{dr} \left( \Upsilon r^{2} \left(\frac{h}{r^2}\right)'  \right)   \right]  \abs*{\psi}^2  
                           \label{eq:IBP-Morawetz-1}
    \end{aligned}
  \end{align}  
  where $h = \frac{1}{2}\Upsilon f'(r)$. Furthermore, for any $v=v(r)$ we have
  \begin{align}
    \label{eq:Morawetz:IbP:one-form}
    \int_{\Sphere^2}X \left( \Upsilon v \abs*{\psi}^2  \right)
    + \int_{\Sphere^2}T \left(h_{\mp} v \abs*{\psi}^2 \right)
    = \int_{\Sphere^2}\left( ( \HprVF v + \Upsilon' v ) \abs*{\psi}^2 + 2v \psi \HprVF \psi \right).
  \end{align}
\end{proposition}
\begin{proof}
  As an abbreviation, we introduce $=_{\mathbb{S}}$ to denote equalities that
  hold only after we integrate on the sphere $\mathbb{S}^2$.  We
  multiply \zcref{eq: unchecked wave eq wrt R vf} by $\frac{f}{\Upsilon}\HprVF\psi$ and
  using the Leibniz rule we gather
  \begin{align}
    \begin{aligned}
      \label{eq: Morawetz Rpsi multiplier unchecked}
      f(r)\HprVF\psi \cdot \conformalWaveOp_{\Metric}\psi
 =_{\mathbb{S}}{}& X\left( \frac{f}{2}|\HprVF\psi|^2+ \frac{f}{2}|T\psi|^2 - \frac{1}{2} f \Upsilon \abs*{\ns\psi}^2 - \frac{1}{2} \frac{2\Lambda}{3}\Upsilon f \abs*{\psi}^2	 \right)\\
                                         &+ T\left( h_{\mp}\frac{f}{2\Upsilon}\left( |\HprVF\psi|^2 + |T\psi|^2 - \Upsilon \abs*{\ns\psi}^2 - \frac{2\Lambda}{3} \Upsilon \abs*{\psi}^2 \right) - fT\psi \frac{1}{\Upsilon}\HprVF\psi\right)\\
                                         & + \left[ \frac{2}{r}f -  \frac{1}{2}\frac{df}{dr}   \right]|\HprVF\psi|^2 - \frac{1}{2} f'|T\psi|^2 + \frac{r^2}{2\Upsilon}\HprVF \left( \frac{\Upsilon}{r^2}f \right)\abs*{\ns\psi}^2 +\frac{1}{2} \frac{2\Lambda}{3}\frac{1}{\Upsilon} \HprVF \left( f\Upsilon \right)\abs*{\psi}^2.
					     \end{aligned}
  \end{align}
  Furthermore, we multiply \zcref{eq: unchecked wave eq wrt R vf} with
  $ h \psi$ for a function $h$ to be determined later, and we arrive
  at
  \begin{align*}
    \Upsilon \conformalWaveOp_{\Metric}\psi
 \cdot h \psi
    =_{\mathbb{S}}{} & \HprVF  \left( h\psi \HprVF\psi + \frac{1}{2} \left( \frac{2}{r}\Upsilon h - \Upsilon h' \right) \abs*{\psi}^2 \right) - T \left( h\psi T\psi \right) \\ 
                     & - h \abs*{\HprVF\psi}^2 + h \abs*{T\psi}^2  - \Upsilon h \abs*{\ns\psi}^2 - \frac{1}{2} \HprVF \left( \frac{2}{r}\Upsilon h - \Upsilon h' \right) \abs*{\psi}^2 - \frac{2\Lambda}{3}\Upsilon h \abs*{\psi}^2.
  \end{align*} 
  Once again, we express the boundary terms using the $X,T$
  vectorfields and  divide by $\Upsilon$
  \begin{align}
    \begin{aligned}
      \label{eq: Morawetz Lagrangian correction}
     \conformalWaveOp_{\Metric}\psi
 \cdot h \psi =_{\mathbb{S}}{} & X \left(  h\psi \HprVF\psi -  \frac{\Upsilon r^{2}}{2} \left( \frac{h}{r^2}\right)' \abs*{\psi}^2  \right) \\
                                      & + T \left( - \frac{h}{\Upsilon}\psi T\psi + h_{\mp}\left(   \frac{h}{\Upsilon}\psi \HprVF\psi - \frac{r^{2}}{2}  \left( \frac{h}{r^2}\right)'\abs*{\psi}^2   \right)\right)\\
                                      &- \frac{h}{\Upsilon} \abs*{\HprVF\psi}^2 + \frac{h}{\Upsilon}  \abs*{T\psi}^2  -  h \abs*{\ns\psi}^2 - \frac{1}{2\Upsilon	} \HprVF \left( \frac{2}{r}\Upsilon h - \Upsilon h' \right) \abs*{\psi}^2 - \frac{2\Lambda}{3}  h \abs*{\psi}^2	. 
				          \end{aligned}
  \end{align}
  Note, in \zcref{eq: Morawetz Rpsi multiplier unchecked} the $T\psi$ and
  the $\ns\psi$ terms expand to
  \begin{align*}
    -\frac{1}{2} f' \abs*{T\psi}^2 + \frac{r^2}{2} \left( \frac{\Upsilon}{r^2} \right)'f \abs*{\ns\psi}^2 + \frac{1}{2}\Upsilon f' \abs*{\ns\psi}^2, 
  \end{align*} 	  
  thus, we make the choice of $ h(r)\vcentcolon= \frac{1}{2}\Upsilon f'(r)$
  and adding \zcref{eq: Morawetz Rpsi multiplier unchecked} and
  \zcref{eq: Morawetz Lagrangian correction} yields
  \begin{align*}
    f\HprVF\psi \cdot \conformalWaveOp_{\Metric}\psi
 & +   \frac{1}{2}f' \psi \cdot \Upsilon \conformalWaveOp_{\Metric}\psi
 \  \\
    =_{\mathbb{S}}{} & X\left( \frac{f}{2}|\HprVF\psi|^2+ \frac{f}{2}|T\psi|^2 - \frac{1}{2} f \Upsilon \abs*{\ns\psi}^2 - \frac{1}{2} \frac{2\Lambda}{3}\Upsilon f \abs*{\psi}^2	 +  \frac{1}{2}\Upsilon f'\psi \HprVF\psi -  \frac{\Upsilon r^{2}}{4} \left( \frac{\Upsilon f'}{r^2}\right)' \abs*{\psi}^2  \right)\\
                    &+ T\left( \frac{h_{\mp}f}{2\Upsilon}\left( |\HprVF\psi|^2 + |T\psi|^2 - \Upsilon \abs*{\ns\psi}^2 - \frac{2\Lambda}{3} \Upsilon \abs*{\psi}^2 \right) - fT\psi \frac{1}{\Upsilon}\HprVF\psi\right)\\
                    &  + T \left( - \frac{1}{2}f'\psi T\psi + h_{\mp} \left( \frac{1}{2}f'\psi \HprVF\psi - \frac{r^{2}}{2}  \left( \frac{h}{r^2}\right)'\abs*{\psi}^2   \right)\right) \\
                    & + \left( \frac{2}{r}f -  \frac{df}{dr}   \right)|\HprVF\psi|^2    + \frac{r^2}{2}\left( \frac{\Upsilon}{r^2} \right)' f \abs*{\ns\psi}^2   +\frac{1}{2} \left[ \frac{2\Lambda}{3} f \Upsilon' + \frac{1}{2} \frac{d}{dr} \left( \Upsilon r^{2} \left(\frac{h}{r^2}\right)'  \right)   \right]  \abs*{\psi}^2  .
  \end{align*}
  For the total $T$-derivative,  we further expand the $ \HprVF $ derivative and compute
  \begin{align*}
    &  \mp\sqrt{1-c_* ^{2}\Upsilon}\frac{1}{2\Upsilon}\left( |\HprVF\psi|^2 + |T\psi|^2 \right) - T\psi\frac{1}{\Upsilon}\HprVF\psi  \\
    & =\frac{h_{\mp}}{2}\left(
      \Upsilon|X\psi|^2 - c_*
      ^{2}|T\psi|^2 \right) - c_* ^{2}\Upsilon
      T\psi X\psi.
        \end{align*}
  To prove \zcref{eq:Morawetz:IbP:one-form}, we write
  \begin{align*}
    \HprVF \left( v \abs*{\psi}^2 \right) = \HprVF v \abs*{\psi}^2 + 2v \psi \HprVF \psi,
  \end{align*}
  or \begin{align*}
    X \left( \Upsilon v \abs*{\psi}^2  \right)  + T \left( h_{\mp} v \abs*{\psi}^2 \right)
    - \Upsilon' v \abs*{\psi}^2 ={}& \HprVF v \abs*{\psi}^2 + 2v \psi \HprVF \psi\\
    X \left( \Upsilon v \abs*{\psi}^2  \right)  + T \left( h_{\mp} v \abs*{\psi}^2 \right)
    ={}&  ( \HprVF v +   \Upsilon' v ) \abs*{\psi}^2+ 2v \psi \HprVF \psi
  \end{align*}
  Lastly, we repeat the same multipliers for equation
  \zcref{eq:Checked-wave-equation-wrt-R-vf} and we arrive at the
  estimate for $\check{\psi}$.
\end{proof}

\begin{corollary}
For any solutions $\check{\psi}$ to \zcref{eq:Checked-wave-equation-wrt-R-vf}, and $ f=f(r),$ we have 
\begin{align}
    \begin{aligned}
      \int_{\mathbb{S}^2}&  f\HprVF\check{\psi} \cdot   w_0^{-1}\conformalWaveOp_{\Metric}\psi
 +   \frac{1}{2}f' \check{\psi} \cdot \Upsilon w_0^{-1} \conformalWaveOp_{\Metric}\psi
\\
      ={} & \int_{\mathbb{S}^2} X\left( \frac{f}{2}|\HprVF\check{\psi}|^2+ \frac{f}{2}|T\check{\psi}|^2 - \frac{1}{2} f \Upsilon \abs*{\ns\check{\psi}}^2  +  \frac{1}{2}\Upsilon f'\check{\psi} \HprVF\check{\psi} -  \frac{\Upsilon r^2}{4} \left( \frac{\Upsilon f'}{r^2}\right)' \abs*{\check{\psi}}^2  \right)\\
                         &+ \int_{\mathbb{S}^2} T\left(\frac{h_{\mp}}{2}f\left(
                           \Upsilon|X\check{\psi}|^2 - c_* ^{2}|T\check{\psi}|^2 -   \abs*{\ns\check{\psi}}^2 \right)- c_* ^{2}\Upsilon f
                           T\check{\psi} X\check{\psi} 
                           \right)\\
                         &  + \int_{\mathbb{S}^2} T \left( - \frac{1}{2}f'\check{\psi} T\check{\psi} + h_{\mp}\left[ \frac{1}{2}f'\check{\psi} \HprVF\check{\psi} - \frac{r^{2}}{2}  \left( \frac{h}{r^2}\right)'\abs*{\check{\psi}}^2   \right] \right) \\
                         & + \int_{\mathbb{S}^2} - r^2w_0^2 \left( \frac{f}{r^2w_0^2} \right)'|\HprVF\check{\psi}|^2    + \frac{r^2}{2}\left( \frac{\Upsilon}{r^2} \right)' f \abs*{\ns\check{\psi}}^2   +\frac{1}{2} \left[  \frac{1}{2} \frac{d}{dr} \left( \Upsilon r^{2} \left(\frac{h}{r^2}\right)'  \right)   \right]  \abs*{\check{\psi}}^2.
    \label{eq:Morawetz:IbP:checked}
    \end{aligned}
  \end{align}
\end{corollary}

\subsection{Commutation with the wave operator}

In this section we collect several commutation properties of the wave operator that will be useful in what follows.
Let us denote by
\begin{align}
  \label{eq:Model-equation-for-normalized-check-psi-complete}
  \mathcal{W}[\psi] \vcentcolon= X(z^2 \Upsilon X \psi)- c_{\star}^{2}z^2 T^2 \psi  + 2 z^2 h_{\mp} TX\psi + (z^2h_{\mp})' T\psi  + z^2 r^{-2} \LaplacianAngular\psi  + Vz^2\psi  
\end{align}
Notice, the conformal wave equation \eqref{eq:Conformal-wave-eq-T-X-coord-v2} for $ \psi $, and equation \eqref{eq:renormalized-wave-eqn:good-form} for $ \check{\psi} $, satisfy the above equation for $ V=\frac{2\Lambda}{3}r^{2}, \ z^{2}=r^{2} $, and $ V=0, z^{2}=r^{2}w_0^2, $	respectively.	
  Our aim is to compute the commutation
\([\mathcal{W},(\rho X)]\psi\).
\begin{lemma}
  \label{lemma:First-order-commutation-psi}
  The following identity holds
  \begin{equation} \label{eq:First-commutation-Higher-order-estimates:uncheck-psi}
    \begin{split}
    \left( \mathcal{W} + z^2 \left( \frac{\Upsilon}{\rho} \right)' \rho X \right) (\rho X \psi)
    ={}  &  \rho X\left( \mathcal{W}[\psi] \right) + \left( 1- \rho \frac{(z^2h_{\mp})'}{z^2h_{\mp}} \right)\mathcal{W}[\psi] \ - \frac{z^{2}}{r^{2}}\rho X (r^{2}V)\psi \\
         & - z^2 \frac{d}{dr}\left[ \left( \frac{z^2\Upsilon}{\rho} \right)' \frac{\rho}{z^2}  \right] \rho X\psi  - z^2h_{\mp} \left( \frac{(z^2h_{\mp})'}{z^2h_{\mp}}\rho \right)' T\psi,
	 \\ 
	 & + \left(\frac{\rho}{h_{\mp}}\right)' z^{2}h_{\mp} c_{\star}^{2}T^{2}\psi - \left(\frac{\rho}{r^{2}h_{\mp}}\right)' z^{2}h_{\mp} \left(\LaplacianAngular + r^{2}V\right)\psi  
    \end{split}    
  \end{equation}
\end{lemma}
\begin{proof}
  We begin by multiplying
  \zcref{eq:Model-equation-for-normalized-check-psi-complete} by
  \(\rho\):
  \begin{align*}
    X(z^2\Upsilon \rho X\psi) - z^2\Upsilon X\psi- c_{\star}^2 \rho z^2 T^2\psi + 2 z^2 h_{\mp}T(\rho X\psi) + (z^2h_{\mp})' \rho T\psi + \frac{z^{2}}{r^{2}}\rho \left( \LaplacianAngular + r^{2}V\right)\psi  = \rho \mathcal{W}[\psi]
  \end{align*}
  and we expand the first derivative to arrive at
  \begin{align*}
    \rho\mathcal{W}[\psi]  
    ={}&  z^2\Upsilon X\left( \rho X\psi \right) +\left( \frac{z^2\Upsilon}{\rho} \right)' \rho \cdot \rho X\psi +  2 z^2h_{\mp} T(\rho X\psi)+ (z^2h_{\mp})' \rho T\psi 
    \\
       &  - c_{\star}^{2} \rho z^{2}T^{2}\psi + \frac{z^{2}}{r^{2}} \left( \LaplacianAngular + r^{2}V\right)\rho\psi.
  \end{align*}
  We now take an $X$-derivative and we obtain
  \begin{align*}
	  &X\left( \rho \mathcal{W}[\psi]  \right) \\ 
    ={}& \ X\left( z^2\Upsilon X(\rho X\psi) \right) - c_{\star}^{2}z^{2}T^{2}(\rho X\psi)  + 2 z^2h_{\mp} T X(\rho X\psi) + (z^2h_{\mp})' T (\rho X\psi)  
       + \frac{z^{2}}{r^{2}} \left( \LaplacianAngular + r^{2}V\right)\rho X\psi  \\
           & + \left( \frac{z^2\Upsilon}{\rho} \right)' \rho X\left( \rho X\psi \right)
             + \left[ \left( \frac{z^2\Upsilon}{\rho} \right)' \rho \right]' \rho X\psi
             +  X \left(\frac{z^{2}}{r^{2}}\rho \right) \left(\LaplacianAngular + r^{2}V\right) + \frac{z^{2}}{r^{2}}\rho X(r^{2}V) \psi \\
      & +   ((z^2h_{\mp})'\rho) ' T\psi + 2(z^2h_{\mp})' T(\rho X\psi) - c_{\star}^{2}X(\rho z^{2})T^{2}\psi.
  \end{align*}
However, the first line is precisely \(\mathcal{W}[\rho X\psi]\), thus we have  
  \begin{align}
    \begin{aligned}
      \label{Appx:Misc-1}
      \left( \mathcal{W} + \left( \frac{z^2 \Upsilon}{\rho} \right)' \rho X \right) (\rho X \psi)
      ={} &  X\left( \rho \mathcal{W}[\psi] \right) - \left[ \left( \frac{z^2\Upsilon}{\rho} \right)' \rho \right]' \rho X\psi
            - ((z^2h_{\mp})'\rho) ' T\psi - 2(z^2h_{\mp})' T(\rho X\psi)\\ 
          & + c_{\star}^{2}X(\rho z^{2})T^{2}\psi -    X \left(\frac{z^{2}}{r^{2}}\rho \right) \left(\LaplacianAngular + r^{2}V\right) - \frac{z^{2}}{r^{2}}\rho X(r^{2}V) \psi .
    \end{aligned}
  \end{align}
  Rewriting the equation, we have that
  \begin{align*}
    ((z^2h_{\mp})'\rho) ' T\psi + 2(z^2h_{\mp})' T(\rho X\psi)
    ={}&\rho \frac{(z^2h_{\mp})'}{z^2h_{\mp}} \left(  2z^2h_{\mp} TX\psi + (z^2h_{\mp})' T\psi \right)  
    \\ &
    + \frac{d}{dr}\left( (z^2h_{\mp})'\rho \right) T\psi -  \frac{(z^2h_{\mp})'\rho (z^2h_{\mp})'}{z^2h_{\mp}} T\psi \\
    ={} & \rho \frac{(z^2h_{\mp})'}{z^2h_{\mp}}\left( \mathcal{W}[\psi] - X\left( z^2
          \Upsilon X\psi \right) + c_{\star}^{2}z^{2}T^{2}\psi - \frac{z^{2}}{r^{2}}\left(\LaplacianAngular + r^{2}V\right)\psi\right) \\
       &+ z^2h_{\mp} \left(
        \frac{(z^2h_{\mp})'\rho}{z^2h_{\mp}} \right)' T\psi.
  \end{align*}
  Also, we compute
  \begin{align*}
    \rho \frac{(z^2)'}{z^2} X(z^2 \Upsilon X\psi)
    ={} &  \rho \frac{(z^2)'}{z^2}\left( \frac{z^2\Upsilon}{\rho}  X(\rho X\psi) + \left( \frac{z^2\Upsilon}{\rho} \right)' \rho X\psi\right) \\
    ={} & \frac{(z^2)'\Upsilon}{\rho} \rho X (\rho X \psi)+  \rho \frac{(z^2)'}{z^2} \left( \frac{z^2\Upsilon}{\rho} \right)' \rho X \psi.
  \end{align*}
  We therefore combine the above with \eqref{Appx:Misc-1} and we
  gather the terms to arrive at
  \begin{align*}
    \left( \mathcal{W} + z^2 \left( \frac{\Upsilon}{\rho} \right)' \rho X \right) (\rho X \psi)
    ={}  &  \rho X\left( \mathcal{W}[\psi] \right) + \left( 1- \rho \frac{(z^2h_{\mp})'}{z^2h_{\mp}} \right)\mathcal{W}[\psi] \ - \frac{z^{2}}{r^{2}}\rho X (r^{2}V)\psi \\
         & - z^2 \frac{d}{dr}\left[ \left( \frac{z^2\Upsilon}{\rho} \right)' \frac{\rho}{z^2}  \right] \rho X\psi  - z^2h_{\mp} \left( \frac{(z^2h_{\mp})'}{z^2h_{\mp}}\rho \right)' T\psi,
	 \\ 
	 & + \left(\frac{\rho}{h_{\mp}}\right)' z^{2}h_{\mp} c_{\star}^{2}T^{2}\psi - \left(\frac{\rho}{r^{2}h_{\mp}}\right)' z^{2}h_{\mp} \left(\LaplacianAngular + r^{2}V\right)\psi, 
  \end{align*}
  where we used the quotient rule for the coefficients of
  \(\rho X\psi,\) \(T\psi\), and the terms of the last line.
\end{proof}

\begin{corollary}
  Let $ \check{\psi} $ be a solution to
  \eqref{eq:renormalized-wave-eqn:good-form} then we have
  $ z^2 = r^2w_0^2 $ and $ V=0 $, thus we obtain
            \begin{equation}
    \label{eq:First-commutation-Higher-order-estimates}
    \begin{split}
      \left( \mathcal{W} + z^2 \left( \frac{\Upsilon}{\rho} \right)' \rho X \right) [\rho X \check{\psi}]
      ={} & - z^2 \frac{d}{dr}\left[ \left( \frac{z^2\Upsilon}{\rho} \right)' \frac{\rho}{z^2}  \right] \rho X\check{\psi} - z^2h_{\mp} \left( \frac{(z^2h_{\mp})'}{z^2h_{\mp}}\rho \right)' T\check{\psi}  \\
        - \left(\frac{\rho}{r^{2}h_{\mp}}\right)' z^{2}h_{\mp} \LaplacianAngular \check{\psi}  & + \left(\frac{\rho}{h_{\mp}}\right)' z^{2}h_{\mp} c_{\star}^{2}T^{2}\check{\psi}+\rho X\left( \mathcal{W}[\check{\psi}] \right) + \left( 1- \frac{(z^2h_{\mp})'}{z^2h_{\mp}} \rho\right)\mathcal{W}[\check{\psi}]. 
    \end{split}    
  \end{equation}
\end{corollary}

It will be convenient to write
\zcref{eq:First-commutation-Higher-order-estimates} schematically.
\begin{corollary}
  \label{coro:commuted-W-equation:first-commutation}
  We have that 
  \begin{equation}
    \label{eq:commuted-W-equation:first-commutation}
    \begin{split}
      & [\mathcal{W}  + \renormLapse(r_{\EventHorizon}) w_{\ell}^2 \rho X]  [\rho X \check{\psi}]\\
      ={}& \rho X(z^2F) + (1-2\beta_+ + \conormalSpace{1}(\Sigma))z^2 F    
           -  \renormLapse(r_{\EventHorizon}) w_\ell^2 \rho X\check{\psi}
           + \conormalSpace{\beta_+}(\Sigma) T\psi
           + \conormalSpace{\beta_+}(\Sigma) T^2\psi\\
           & - w_{\ell}\LaplacianAngular\psi
           + \conormalSpace{\beta_+ +1}(\Sigma)  \bDiff^2\psi
    \end{split}
  \end{equation}
\end{corollary}
\begin{proof}
  We simply evaluate the commutation identity in
  \zcref{eq:First-commutation-Higher-order-estimates}, given that for
  \(z^2 = r^2 w_\ell^2\) we have
  \begin{align*}
    (z^2)' &= 2(r w_\ell^2 + r^2 w_\ell' w_\ell) = 2r^2w_\ell^2 \left( \frac{1}{r} + \frac{w_{\ell}'}{w_{\ell}}\right) \\
           & = z^2 \rho^{-1}\left( 2\beta_+ + \conormalSpace{1}(\Sigma) \right),
  \end{align*}
  and
  \begin{align*}
    \left( \frac{z^2\Upsilon}{\rho} \right)' = \left( z^2\rho \frac{\renormLapse}{r^2} \right)'&= z^2 \frac{\renormLapse}{r^2}\left( 1+  2\beta_+ + \conormalSpace{1}(\Sigma) \right).
  \end{align*}
  Note that the coefficient of \(T\psi\) can be computed precisely from
  the exact expansion of the stationary solution to second order, but
  we will not need it for our purposes.
\end{proof}

We now show a higher order analogue of the previous corollary. 
\begin{proposition}
  \label{prop:rho-d-rho-commutation:general}
  Let \(\check{\psi}\) be a solution to
  \(\mathcal{W}[\check{\psi_\ell}]= r^2 w_\ell^2 F\), then for any
  \(N\in \mathbb{N}\) we have
  \begin{align*}
    [\mathcal{W}  +  N \renormLapse(r_{\EventHorizon}) w_{\ell}^2 \rho X]  [(\rho X )^{N}\check{\psi}]
    = &{} \conormalSpace{2\beta_+}(\Sigma) \bDiff^{N}\psi
        + \conormalSpace{2\beta_+ +1}(\Sigma)  \bDiff^{N+1}\psi  \\
      & + (\rho X)^N (z^2 F)
        + \bDiff^{\le N-1}(z^2F).
                  \end{align*}
\end{proposition}
\begin{proof}
    We proceed by induction. The base case \(N=1\) is given by
  \zcref{coro:commuted-W-equation:first-commutation}. For the inductive
  step, we assume the statement holds for \(N\) and we show it holds
  for \(N+1\). In particular,
  \begin{align*} \mathcal{W}[(\rho X
    )^{N-1}\check{\psi}] ={} &  - (N-1) \renormLapse(r_{\EventHorizon}) w_{\ell}^2 \rho X [(\rho X )^{N-1}\check{\psi}]
                               + \conormalSpace{2\beta_+}(\Sigma) \bDiff^{N-1}\psi
                               + \conormalSpace{2\beta_+ +1}(\Sigma) \bDiff^{N}\psi \\
                             & + (\rho X)^{N-1} (z^2 F)
                               + \bDiff^{\le N-2}(z^2F).
                                                                \end{align*}
  We treat the \RHS{} as an inhomogeneity \(\tilde{F}\), and
  thus our model equation is
  \begin{equation*}
    \mathcal{W}[(\rho X )^{N-1}\check{\psi}] = \tilde{F},
  \end{equation*}
  where the operator \(\mathcal{W}[\cdot]\) is defined in
  \zcref{eq:Model-equation-for-normalized-check-psi-complete}. Hence,
  we may apply \zcref{lemma:First-order-commutation-psi}, and
  after we group all terms we increase by one the top order term
  \(\rho X\left[ (\rho X)^{N} \check{\psi} \right]\), leading to the
  \(N\) factor gain, and similarly for the coefficient of
  \( (\rho X)^{N-1}(z^2 F)\) in the final result.    \end{proof}

Finally, we obtain an identity for $k-$many $X$-derivatives of
$\mathcal{W}$ on the event horizon, in order to motivate the
horizon-instability for solutions to the conformal wave equation. For
simplicity, we use the incoming coordinates corresponding to
$c_{\star}=0$ for \eqref{eq:Conformal-wave-eq-T-X-coord-v2}.
\begin{corollary}
  Let $\psi$ be a solution to the homogeneous equation
  \eqref{eq:Conformal-wave-eq-T-X-coord-v2}, for $c_{\star} =0 $,
  supported on the fixed spherical harmonic $\ell \in \mathbb{N}$,
  then for any $k\in \mathbb{N}$, we have on $\EventHorizon$
  \begin{equation}
    \begin{split}
      T \left( 2 X^{k}(rX(r\psi))\right)
      = \frac{2\Lambda r_{\EventHorizon}^{2}}{3G}\left( G_{\ell}- k(k+1)\right) X^{k}\psi + \frac{\Lambda}{3} k^{2}\left( 4k r X^{k-1}\psi + (k-1)^{2}X^{k-2}\psi\right)
      \label{eq:Xk-horizon identity}
    \end{split}
  \end{equation}
  Consequently, for any $k\in \mathbb{N}$, there exists an
  expression of derivatives $X^{\leq k}\psi$ with coefficients
  depending on
  $\Lambda r_{\EventHorizon}^{2}, r_{\EventHorizon}, \ell$, such
  that
  \begin{equation}
    T \left( 2 X^{k}(rX(r\psi)) +  X^{\leq k}\psi\right) = \frac{2\Lambda r_{\EventHorizon}^{2}}{3G}\left( G_{\ell}- k(k+1)\right) X^{k}\psi	
    \label{eq:Xk-T-relation}
  \end{equation}
\end{corollary}
\begin{proof}
  We use induction on the number of derivatives $k\in \mathbb{N}$.
  Given the above assumptions, equation
  \eqref{eq:Conformal-wave-eq-T-X-coord-v2} can be expressed
  as
  \begin{align} X \left(r^{2}\Upsilon X\psi\right) + T
    \left(2rX(r\psi)\right) - \left(\ell(\ell+1) + \frac{2\Lambda
    r^{2}}{3}\right)\psi = 0,
    \label{eq: Commutation Misc c = 0 }
  \end{align}
  and when evaluated on the horizon we show the $ k= 0$ case:
  \begin{align*}
    T(2r(X(r\psi))) = \frac{2\Lambda r_{\EventHorizon}^{2}}{3G} G_{\ell}\  \psi.
  \end{align*}
  Assume statement \eqref{eq:Xk-T-relation} holds for $k-1$.  In view
  of
  $r^{2}\Upsilon =
  \frac{\Lambda}{3}(r-r_{\EventHorizon})^{2}(r_{\CosmologicalHorizon}-r)(r-r_{-}),$
  we have
  $(r^{2}\Upsilon)(r_{\EventHorizon})=(r^{2}\Upsilon)'(r_{\EventHorizon})=
  0$, while
  $(r^{2}\Upsilon)''(r_{\EventHorizon}) = \frac{2\Lambda
    r_{\EventHorizon}^{2}}{3} \frac{2}{G}$, and
  $(r^{2}\Upsilon)^{(k)} = 0$, for any $k\geq 5.$ Then, using the
  identity
  $(f\cdot g)^{(k)} = \sum_{m=0}^{k} \binom{k}{m} f^{(m)} \cdot
  g^{(k-m)}$, and taking $X^{k}-$ many derivatives of \eqref{eq:
    Commutation Misc c = 0 }, it reduces on the horizon
  to
  \begin{align*}
    \left[ \frac{k(k+1)}{2}(r^{2}\Upsilon)'' - \ell(\ell+1) - \frac{2\Lambda r_{\EventHorizon}^{2}}{3}\right] X^{k}\psi - \frac{4\Lambda}{3} k^{3} r X^{k-1}\psi - \frac{\Lambda}{3} k^{2}(k-1)^{2}X^{k-2}\psi \\
    + T \left(2 X^{k}(rX(r\psi))\right) \ = \ 0.
  \end{align*} 
  Given that
  $G_\ell = G \frac{3}{2\Lambda r_{\EventHorizon}^{2}}\left(
    \frac{2\Lambda r_{\EventHorizon}^{2}}{3} + \ell(\ell+1)\right), $
  we show the first identity of the statement, and using the inductive
  hypothesis we rewrite the $X^{k-1}\psi, X^{k-2}\psi$ terms to
  conclude the second identity.
\end{proof}

\section{Main energy estimate}
\label{sec:main-estimates}

We now prove the main energy estimates we will use in what follows.

\subsection{Energy boundedness and mode stability}
 
The main goal of this section is to prove the mode stability of
$\conformalWaveOp_{\Metric}$. We will do so by first proving the
following energy inequality.
\begin{proposition}[Degenerate energy boundedness]
  \label{prop:Killing-energy-estimate}
  For $\Im\sigma\ge 0$, we have that 
  \begin{equation}
    \label{eq:Killing-energy-estimate}
    \Im\sigma \norm*{u}_{\bSobolev{1, 0, \frac{1}{2}}(\Sigma)}^2
    + \norm*{\sigma u}_{L^2(\partial \Sigma)}^2
    \lesssim \norm*{\widehat{\conformalWaveOp}_{\Metric}(\sigma)u}_{L^2(\Sigma)}\norm*{\sigma u}_{L^2(\Sigma)}.
  \end{equation}
                                    \end{proposition}

\begin{proof}
  We multiply our conformal equation
  \zcref{eq:Conformal-wave-eq-T-X-coord-v2} with $-T\psi$ and by
  Leibniz rule we gather
  \begin{align*}
    &\Re\bangle*{-r^2 \conformalWaveOp_{\Metric}\psi, T\psi}_{L^2(\Sigma)}\\
    ={}&  \Re\int_{\Sigma}\left( -X \left(  r^2 \Upsilon X\psi \overline{T\psi}  \right)
         +  T \left(  \frac{1}{2} r^2\Upsilon \abs*{X\psi}^2 \right)
         + T \left(  \frac{1}{2}c_{\star}^2 r^2 \abs*{T\psi}^2 \right)
         - X \left( r^2 h_{\mp}\abs*{T\psi}^2 \right) \right)\\
    & + \int_{\Sigma}\left(
      - X(r^2 h_{\mp}) \abs*{T\psi}^2
      \mp X(r^2 \sqrt{1-c_{\star}^2\Upsilon}) \abs*{T\psi}^2
      + T \left( \frac{1}{2} r^2 \abs*{\ns \psi}^2
      + \frac{\Lambda}{3}r^2  \abs*{\psi}^2 \right) \right).
  \end{align*} 
  Thus,
  \begin{align*}
    \bangle*{-r^2 \conformalWaveOp_{\Metric}\psi,  T\psi}_{L^2(\Sigma)}
    ={}&\frac{1}{2}\Re\int_{\Sigma}T\left( r^2\Upsilon \abs*{X\psi}^2 + c_{\star}^2 r^2 \abs*{T\psi}^2 + r^2 \abs*{\ns \psi}^2 + \frac{2\Lambda}{3} r^2 \abs*{\psi}^2 \right) \\ 
       & - \Re\int_{\Sigma} X \left( \mp r^2 \sqrt{1-c_{\star}^2 \Upsilon} \abs*{T\psi}^2 + r^2 \Upsilon T\psi X\psi \right),
  \end{align*}
  which directly implies the estimate in
  \zcref{eq:Killing-energy-estimate} after setting
  $\psi = e^{-\ImagUnit\sigma\tau}u(x)$. 
\end{proof}

We have the following immediate corollary which will be more useful
for us in what follows.
\begin{corollary}
  \label{coro:energy-estimate:cutoff}
  Let
  $r_\EventHorizon<R_1<R_2<r_{\CosmologicalHorizon}$. Then
  we have that
  \begin{equation}
    \label{eq:energy-estimate:cutoff}
    \Im\sigma \norm*{u}_{\bSobolev{1, 0, \frac{1}{2}}(\Sigma_{r \ge R_2})}^2
    + \norm*{\sigma u}_{L^2(\partial \Sigma)}^2
    \lesssim \norm*{\widehat{\conformalWaveOp}_{\Metric}(\sigma)u}_{L^2(\supp \chi)}
    \norm*{u}_{L^2(\supp \chi)}
         + \norm*{u}_{L^2_{comp}(\Sigma)}^2
    .
  \end{equation}
\end{corollary}
\begin{proof}
  Let $\chi = \chi(r)$ be a smooth cutoff function such that
  $\chi([R_2,r_{\CosmologicalHorizon}]) = 1$ and $\chi([r_{\EventHorizon}, R_1]=0$. Then we note letting $\psi=e^{-\ImagUnit\sigma\tau}u$, 
  \begin{align*}
    \bangle*{\conformalWaveOp_{\Metric}(\chi\psi), T(\chi\psi)}_{L^2(\Sigma)}
    ={}&  \bangle*{[\conformalWaveOp, \chi]\psi, \chi T \psi}_{L^2(\Sigma)}\\
    ={}& \bangle*{[r^{-2}\renormLapse (\rho\partial_{\rho})^2, \chi]\psi, \chi T\psi}_{L^2(\Sigma)}
         + O\left(\norm*{\psi}_{L^2(\supp \chi')}\norm*{T\psi}_{L^2(\supp \chi')}\right)\\
    ={}& \bangle*{r^{-2}\renormLapse \rho\partial_{\rho} \chi)\rho\partial_{\rho}\psi, \chi T\psi}_{L^2(\Sigma)}
         + O\left(\norm*{\psi}_{L^2(\supp \chi')}\norm*{T\psi}_{L^2(\supp \chi')}\right).
  \end{align*}
  We can then calculate that
  \begin{align*}
    \Re\bangle*{r^{-2}\renormLapse \rho\partial_{\rho} \chi\rho\partial_{\rho}\psi, \chi T\psi}_{L^2(\Sigma)}
    ={}& \Re\bangle*{r^{-2}\renormLapse \rho\partial_{\rho} \chi\rho\partial_{\rho}\psi, \chi (-\ImagUnit\sigma)\psi}_{L^2(\Sigma)}\\
    ={}& \Im\sigma \bangle*{r^{-2}\renormLapse \rho\partial_{\rho} \chi\rho\partial_{\rho}\psi, \chi \psi}_{L^2(\Sigma)}\\
    ={}& \Im\sigma\left(
         \int_{\Sigma}\partial_{\rho}\left(
         r^{-2} \chi\HprVF \chi\abs*{\psi}^2
         \right)
         - \bangle*{\partial_{\rho}\left(
         r^{-2} \chi\HprVF \chi
         \right)\psi, \psi}_{L^2(\Sigma)} 
         \right)
  \end{align*}

  Reapplying the proof of \zcref{prop:Killing-energy-estimate} to
  $\chi\psi$, we then have that
  \begin{equation*}
    \Im\sigma \norm*{\chi u}_{\bSobolev{1, 0, \frac{1}{2}}(\Sigma)}^2
    + \norm*{\sigma u}_{L^2(\partial \Sigma)}^2
    \lesssim \norm*{\widehat{\conformalWaveOp}_{\Metric}(\sigma)u}_{L^2(\supp \chi)}
    \norm*{u}_{L^2(\supp \chi)}
        + \norm*{u}_{L^2_{comp}(\Sigma)}^2,
  \end{equation*}
  as desired. 
\end{proof}

We also prove an auxiliary energy estimate for renormalized solutions. 
\begin{proposition}
  \label{prop:Killing-energy-estimate:checked}
  Let $\psi = e^{-\ImagUnit\sigma\tau}u(x)$, for  $\Im\sigma \ge 0$, we have that 
  \begin{equation}
    \label{eq:Killing-energy-estimate:checked}
    \Im\sigma \norm*{u}_{\semiclassicalSobolev{1, \beta_-, \frac{1}{2}}{\abs*{\sigma}^{-1}}(\Sigma)}
    + \norm*{\sigma u}_{L^2(\partial \Sigma)}
    \lesssim \norm*{\widehat{\conformalWaveOp}_{\Metric}(\sigma)u}_{\semiclassicalSobolev{0, \beta_-, \frac{1}{2}}{\abs*{\sigma}^{-1}}(\Sigma)}^{\frac{1}{2}}\norm*{\sigma u}_{\semiclassicalSobolev{0, \beta_-, \frac{1}{2}}{\abs*{\sigma}^{-1}}(\Sigma)}^{\frac{1}{2}}
    + \norm*{\rho^{-1}\HprVF u}_{\bSobolev{0,\beta_-}(\Sigma)}^{\frac{1}{2}}
    \norm*{Tu}_{\bSobolev{0,\beta_-}(\Sigma)}^{\frac{1}{2}}
    ,
  \end{equation}
  
\end{proposition}
\begin{proof}
  Denoting $\check{\psi} = \frac{\psi}{\blowingupStationarySol_0}$,
  and $\check{u} = \frac{u}{\blowingupStationarySol_0}$, where
  $\blowingupStationarySol_0$ is as defined in
  \zcref{eq:blowingupStationarySol:def}, and repeating
  the proof of \zcref{prop:Killing-energy-estimate} with
  \zcref{eq:Checked-wave-equation-wrt-R-vf}, we see that
  \begin{align*}
    &\bangle*{-r^2\blowingupStationarySol_0^{-1}\conformalWaveOp_{\Metric}\psi,  T\check{\psi}}_{L^2(\Sigma)}
    + \bangle*{2r^2\frac{\blowingupStationarySol_0'}{\blowingupStationarySol_0}\HprVF\check{\psi},  T\check{\psi}}_{L^2(\Sigma)}\\
    ={}&\frac{1}{2}\int_{\Sigma}T\left( r^2\Upsilon \abs*{X\check{\psi}}^2 + c_{\star}^2 r^2 \abs*{T\check{\psi}}^2 + r^2 \abs*{\ns \check{\psi}}^2  \right) \\ 
    & - \int_{\Sigma} X \left( \mp r^2 \sqrt{1-c_{\star}^2 \Upsilon} \abs*{T\check{\psi}}^2
      + \Re r^2 \Upsilon T\check{\psi} \overline{X\check{\psi}} \right),
  \end{align*}
  which directly implies the desired estimate. 
\end{proof}

We can also localize the energy estimate in
\zcref{prop:Killing-energy-estimate:checked} to the extremal horizon.
\begin{proposition}
  \label{prop:Killing-energy-estimate:checked:horizon}
  Let $\delta_{\Horizon}>0$ be sufficiently small such that
  $r_{\CosmologicalHorizon}-2\delta_{\Horizon}>\rTrap$, and let
  $\chi=\chi(r)$ be a smooth cutoff such that
  $\chi([r_{\CosmologicalHorizon}-\delta_{\Horizon},
  r_{\CosmologicalHorizon}]) = 1$, and
  $\supp\chi \subset [r_{\CosmologicalHorizon}-2\delta_{\Horizon},
  r_{\CosmologicalHorizon}+\delta_{\Horizon}]$.  Let
  $\psi = e^{-\ImagUnit\sigma\tau}u(x)$, for $\Im\sigma \ge 0$, we
  have that
  \begin{equation}
    \label{eq:Killing-energy-estimate:checked:horizon}
    \begin{split}
      &\Im\sigma \norm*{u}_{\semiclassicalSobolev{1, \beta_-, \frac{1}{2}}{\abs*{\sigma}^{-1}}(\chi^{-1}(1))}^2
        + \norm*{\sigma u}_{L^2(\Sigma\cap\EventHorizon)}^2\\
      \lesssim{}& \norm*{\widehat{\conformalWaveOp}_{\Metric}(\sigma)u}_{\bSobolev{0, \beta_{-}}(\supp\chi)}^2
                  + \norm*{\rho^{-1}\HprVF u}_{\bSobolev{0,\beta_-}(\supp \chi)}
                  \norm*{Tu}_{\bSobolev{0,\beta_-}(\supp \chi)}
                  + \Im\sigma\norm*{u}_{\bSobolev{0,\beta_-}(\supp \chi)}^2
                  ,
    \end{split}    
  \end{equation}
  where $\check{\psi} = \frac{\psi}{\blowingupStationarySol_0}$, and
  $\blowingupStationarySol_0$ is as defined in
  \zcref{eq:blowingupStationarySol:def}. 
\end{proposition}
\begin{proof}
  Repeating the proof of \zcref{prop:Killing-energy-estimate} with
  \zcref{eq:Checked-wave-equation-wrt-R-vf}, we see that
  \begin{align*}
    &\Re\bangle*{-r^2\blowingupStationarySol_0^{-1}\conformalWaveOp_{\Metric}(\chi\psi),  \chi T\check{\psi}}_{L^2(\Sigma)}
    + \Re\bangle*{ 2r^2\frac{\blowingupStationarySol_0'}{\blowingupStationarySol_0}\HprVF(\chi\check{\psi}), \chi T\check{\psi}}_{L^2(\Sigma)}\\
    ={}&\frac{1}{2}\int_{\Sigma}T\left( r^2\Upsilon \abs*{X(\chi\check{\psi})}^2 + c_{\star}^2 r^2 \abs*{\chi T\check{\psi}}^2 + r^2 \abs*{\chi\ns \check{\psi}}^2  \right) \\ 
    & - \int_{\Sigma} X \left( \mp r^2 \sqrt{1-c_{\star}^2 \Upsilon} \abs*{\chi T\check{\psi}}^2
      + r^2 \Upsilon \chi \Re T\check{\psi} \overline{X(\chi\check{\psi})} \right).
  \end{align*}
  We then observe that
  \begin{align*}
    & \Re\bangle*{-r^2\blowingupStationarySol_0^{-1}\conformalWaveOp_{\Metric}(\chi\psi),  \chi T\check{\psi}}_{L^2(\Sigma)}\\
    ={}& \Re \bangle*{-r^2\blowingupStationarySol_0^{-2}\chi^2\conformalWaveOp_{\Metric}\psi, T\psi}_{L^2(\Sigma)}
         + \int_{\Sigma}-r^2\renormLapse\rho\partial_{\rho}\check{\chi}\rho\partial_{\rho}\psi, T\check{\psi}\\
    & + \Re\bangle*{\mp r^2\sqrt{1-c_{*}^2\Upsilon}\partial_r\chi\partial_{\tau}\check{\psi}, \chi T\check{\psi}}_{L^2(\Sigma)}
         + \int_{\supp \chi}T\left(  \conormalSpace{0}(\Sigma)\abs*{\check{\psi}}^2\right),
  \end{align*}
  which directly implies the desired estimate. 
\end{proof}

We are now ready to prove the main mode stability statement. 
\begin{lemma}
  \label{lemma:mode-stability}
  The nullspace of $\widehat{\conformalWaveOp}_{\Metric}(\sigma)$ on
  $\conormalSpaceExt{\beta_{+}}(\Sigma)$ is trivial for all
  $\sigma\in \Complex, \Im\sigma\ge 0$.
\end{lemma}
\begin{proof}
  We first consider $\Im\sigma=0, \sigma\neq 0$. The $\sigma=0$ case
  is already handled in \zcref{sec:stationary-operator}.  We begin by
  considering a mode solution of the form $e^{-\ImagUnit\sigma
    t}$. Restricting to any spherical harmonic, we see that the wave
  equation is equivalent to the radial ODE
  \begin{equation}
    \label{eq:mode-stability:radial-ODE}
    \partial_r(r^2\Upsilon \partial_ru)
    + r^2\Upsilon^{-1}\sigma^2u - \left( \ell(\ell+1) + \frac{2\Lambda r^2}{3} \right)u = 0. 
  \end{equation}
  The outgoing condition specifies that           \begin{equation*}
    \psi = e^{-\ImagUnit\sigma\tau}\mathcal{S}(\theta)\widetilde{u}(r), \qquad \widetilde{u}(r)\in C^{\infty}((r_{\EventHorizon}, r_{\CosmologicalHorizon}]). 
  \end{equation*}
  In particular, we would have that
  \begin{equation*}
    u = e^{-\ImagUnit \sigma F(r)}\widetilde{u}\in e^{-\ImagUnit \sigma F(r)} C^{\infty}((r_{\EventHorizon}, r_{\CosmologicalHorizon}]). 
  \end{equation*}
  First recall that
  \begin{equation*}
    \Upsilon = - (r-r_{\CosmologicalHorizon})\abs*{\partial_r\Upsilon(r_{\CosmologicalHorizon})} \mod (r-r_{\CosmologicalHorizon})^2C^{\infty}((r_{\EventHorizon}, r_{\CosmologicalHorizon}])
    = (r-r_{\EventHorizon})^2\renormLapse(r_{\EventHorizon}) + (r-r_{\EventHorizon})^3C^{\infty}([r_{\EventHorizon}, r_{\CosmologicalHorizon})),
  \end{equation*}
  so then using  \zcref{eq:global-time-coordinate:def}, we derive that
  \begin{equation}
    \label{eq:smooth-coordinate:F-horizon-behavior}
    \begin{split}
      F(r) &= - \frac{r_{\CosmologicalHorizon}^2}{\abs*{\partial_r(r^2\Upsilon)(r_{\CosmologicalHorizon})}}\log(r_{\CosmologicalHorizon}-r)\mod C^{\infty}((r_{\EventHorizon}, r_{\CosmologicalHorizon}]), \\
    F(r) &= \frac{r_{\EventHorizon}^2}{\renormLapse(r_{\EventHorizon})(r-r_{\EventHorizon})} \mod C^{\infty}([r_{\EventHorizon}, r_{\CosmologicalHorizon})).
    \end{split}    
  \end{equation}
  Note that due to the non-degeneracy condition on the cosmological
  horizon, we have that
  $\abs*{\partial_r(r^2\Upsilon)(r_{\CosmologicalHorizon})} =
  -\partial_r(r^2\Upsilon)(r_{\CosmologicalHorizon}) > 0$.

  We can thus deduce that the outgoing condition is equivalent to
  \begin{equation*}
    u(r)\in (r_{\CosmologicalHorizon}-r)^{\ImagUnit \frac{ r_{\CosmologicalHorizon}^2\sigma}{\abs*{\partial_r(r^2\Upsilon)(r_{\CosmologicalHorizon})}}}C^{\infty}((r_{\EventHorizon}, r_{\CosmologicalHorizon}])
    \cap
    e^{-\ImagUnit \frac{r_{\EventHorizon}^2\sigma}{\renormLapse(r_{\EventHorizon})(r-r_{\EventHorizon})}}\conormalSpace{\beta_{+}}(\Sigma).
  \end{equation*}
  In particular, this implies that
  \begin{align*}
    B_{\CosmologicalHorizon}
    \vcentcolon ={}& \lim_{r\to r_{\CosmologicalHorizon}} (r_{\CosmologicalHorizon}-r)^{-\ImagUnit \frac{ r_{\CosmologicalHorizon}^2\sigma}{\abs*{\partial_r(r^2\Upsilon)(r_{\CosmologicalHorizon})}}}u, \\
    B_{\EventHorizon} \vcentcolon={}& \lim_{r\to r_{\EventHorizon}}(r-r_{\EventHorizon})^{-\beta_+}e^{\ImagUnit \frac{r_{\EventHorizon}^2\sigma}{\renormLapse(r_{\EventHorizon})(r-r_{\EventHorizon})}}u
  \end{align*}
  are well-defined.

  Observe that if $u$ satisfies \zcref{eq:mode-stability:radial-ODE},
  then so does $\overline{u}$, except with the complex-conjugated
  boundary conditions. We can then directly check that their Wronskian
  \begin{equation*}
    W(r) \vcentcolon= r^2\Upsilon\Im\left( u'(r) \overline{u(r)} \right) 
  \end{equation*}
  satisfies $W'(r)=0$. We would then have that
  \begin{equation*}
    \lim_{r\to r_{\CosmologicalHorizon}}W(r)
    = -r_{\CosmologicalHorizon}^2\sigma \abs*{B_{\CosmologicalHorizon}}^2
    = r_{\EventHorizon}^2\sigma(r-r_{\EventHorizon})^{2\beta_+}\abs*{B_{\EventHorizon}}^2
    = \lim_{r\to r_{\EventHorizon}}W(r). 
  \end{equation*}
  This then implies that $B_{\EventHorizon} = B_{\CosmologicalHorizon} = 0$.

  But then, we observe that \zcref{eq:mode-stability:radial-ODE} is a
  regular-singular ODE at $r=r_{\CosmologicalHorizon}$ and moreover,
  its indicial roots are given by
  $\pm \ImagUnit
  \frac{r_{\CosmologicalHorizon}^2\sigma}{\partial_r(r^2\Upsilon)(r_{\CosmologicalHorizon})}$
  and thus differ by a nonzero non-integer. Frobenius theory then
  implies that every solution of \zcref{eq:mode-stability:radial-ODE}
  is a unique linear combination of
  \begin{equation*}
    (r-r_{\CosmologicalHorizon})^{\pm \ImagUnit \frac{r_{\CosmologicalHorizon}^2\sigma}{\partial_r(r^2\Upsilon)(r_{\CosmologicalHorizon})}}(1+(r-r_{\CosmologicalHorizon})C^{\infty}((r_{\EventHorizon}, r_{\CosmologicalHorizon}]). 
  \end{equation*}
  This outgoing condition rules out the ``$-$'' branch and 
  $B_{\CosmologicalHorizon}=0$ rules out the ``$+$'' branch. As a
  result, we have that $u$ is identically zero.

  Next, we consider the case where $\Im\sigma>0$. Assume for the sake
  of contradiction that there exists a mode
  $\psi=e^{-\ImagUnit\sigma\tau}u(x)$,
  $\conformalWaveOp_{\Metric}\psi=0$,
  $u(x)\in \conormalSpace{\beta_+}(\Sigma)$. We first define
  \begin{equation*}
    v = e^{\ImagUnit\sigma F(r)}u(x),\qquad v\in \conormalSpace{\beta_+}(\Sigma),
  \end{equation*}
  so that $e^{-\ImagUnit\sigma\tau}u(x) = e^{-\ImagUnit\sigma t}v(x)$.

  We thus have that
  \begin{equation*}
    \conformalWaveOp_{\Metric}(\sigma)v = 0,
  \end{equation*}
  which can be written in Boyer-Lindquist coordinates as
  \begin{equation*}
    \frac{1}{\Upsilon}\sigma^2v + \frac{1}{r^2}\partial_r(r^2\Upsilon\partial_rv) + r^{-2}\LaplacianAngular v  - \frac{2\Lambda}{3} v= 0. 
  \end{equation*}
  Multiplying by $-\overline{v}$ and integrating by parts over $\Sigma$, we have that
  \begin{equation}
    \label{eq:mode-stability:main-aux}
    \int_{\Sphere^2}\int_{r_{\EventHorizon}}^{r_{\CosmologicalHorizon}}\left( \abs*{\nabla v}^2  + \Upsilon\abs*{\partial_rv}^2 - \frac{\sigma^2}{\Upsilon}\abs*{v}^2
    + \frac{2\Lambda}{3}\abs*{v}^2 \right)\,r^2drd\omega
    + \int_{\Sphere^2}\int_{r_{\EventHorizon}}^{r_{\CosmologicalHorizon}}\partial_r(r^2\Upsilon\partial_rv \overline{v})\,drd\omega
    =0. 
  \end{equation}
  We now observe from \zcref{eq:smooth-coordinate:F-horizon-behavior}
  that since $u\in \conormalSpace{\beta_+}(\Sigma)$, we must have that
  \begin{align*}
    v={}& (r_{\CosmologicalHorizon}-r)^{c_{\CosmologicalHorizon}\Im\sigma}
          C^{\infty}((r_{\EventHorizon}, r_{\CosmologicalHorizon}]), \qquad
          c_{\CosmologicalHorizon} = \evalAt*{\frac{\Upsilon}{r_{\CosmologicalHorizon}-r}}_{r=r_{\CosmologicalHorizon}} > 0.
    \\
    v={}& \rho^{\beta_+}e^{-r_{\EventHorizon^2}\rho^{-1}\renormLapse(r_{\EventHorizon})\Im\sigma}
          C^{\infty}([r_{\EventHorizon}, r_{\CosmologicalHorizon})),
  \end{align*}
  so we must in fact have that
  \begin{equation*}
    \int_{\Sphere^2}\int_{r_{\EventHorizon}}^{r_{\CosmologicalHorizon}}\partial_r(r^2\Upsilon\partial_rv \overline{v})\,drd\omega
    =0.
  \end{equation*}
  Observe that since $v\in \conormalSpace{\beta_{+}}(\Sigma)$ and
  $\beta_+>0$,
  $\evalAt*{r^2\Upsilon\partial_rv}_{\EventHorizon} =
  \evalAt*{r^2\Upsilon\partial_rv}_{\CosmologicalHorizon}=0$, so the
  boundary term vanishes entirely, so we in fact have that 
  \begin{equation}
    \label{eq:mode-stability:aux1}
    \int_{\Sphere^2}\int_{r_{\EventHorizon}}^{r_{\CosmologicalHorizon}}\left( \abs*{\nabla v}^2  + \Upsilon\abs*{\partial_rv}^2 + \frac{2\Lambda}{3}\abs*{v}^2
    - \frac{\sigma^2}{\Upsilon}\abs*{v}^2 \right) \,r^2drd\omega
    =0. 
  \end{equation}
  In order for the imaginary part of \zcref{eq:mode-stability:aux1} to
  vanish, we need that $\Re\sigma=0$ (since we have already assumed
  that $\Im\sigma\neq 0$). However, if $\sigma\in \ImagUnit\Real_+$,
  then the first term in \zcref{eq:mode-stability:main-aux} is a sum
  of squares, and \zcref{eq:mode-stability:main-aux} then implies that
  $v=0$, which is a contradiction.
                        \end{proof}

\subsection{Redshift estimate}

In this section, we will prove a redshift estimate near the
cosmological horizon. Working with the null frame
$\underline{L}, L$ given by \footnote{These correspond to
  $ L = \partial_{v},$ and $ \underline{L} = \partial_{u}$ in double
  null coordinates.}
\begin{align} \underline{L} \vcentcolon= (1-
  h_{\mp})T - \Upsilon X, \qquad L \vcentcolon= (1+
  h_{\mp})T + \Upsilon X,
\end{align}
where $ h_{-} $, i.e. the top sign, corresponds near
$ \CosmologicalHorizon $.  The conformal wave equation then takes the
form
\begin{equation}
  \label{eq:wave-eq-in-L-barL-frame}
  L\underline{L} (r\psi)
  + \Upsilon \left( \frac{2\Lambda}{3} +\frac{\Upsilon'}{r} \right) (r\psi)
  - \Upsilon r^{-2}\Laplacian_{\Sphere^2}(r\psi) = r\Upsilon \conformalWaveOp_{\Metric}\psi.
\end{equation}

\begin{proposition}
  \label{prop:redshift:without-e3}
        Let $\psi = e^{-\ImagUnit\sigma\tau}u(x)$, where $u$ has support
  sufficiently close to the cosmological horizon. Then, for $\Im\sigma\ge 0$,
  \begin{equation}
    \label{eq:redshift:without-e3}
    \begin{split}
      \norm*{\left( \left( c_{\star}^{2}\sigma	 + X \right), \ns \right) u}_{L^2(\Sigma)}
      + \norm*{u}_{L^2(\Sigma)}
      + \norm*{\ns u}_{L^2(\Sigma\cap \CosmologicalHorizon)}
      + \norm*{u}_{L^2(\Sigma\cap \CosmologicalHorizon)}
      \lesssim \norm*{\widehat{\conformalWaveOp}_{\Metric}(\sigma)u}_{L^2(\Sigma)},
    \end{split}
  \end{equation}
                     
                  \end{proposition}

\begin{proof}
  We begin by multiplying \zcref{eq:wave-eq-in-L-barL-frame} with
  $ \frac{1}{\Upsilon^2}L(r\psi)$
  \begin{align*}
    \frac{1}{\Upsilon^2} L (r\psi) L \underline{L}(r\psi) + \Upsilon \left( \frac{2\Lambda}{3}+\frac{\Upsilon'}{r} \right)r\psi \frac{1}{\Upsilon^2}L(r\psi) - \Upsilon  \slas{\Delta}(r\psi) \frac{1}{\Upsilon^2}  {L}(r\psi)  = r\Upsilon F \frac{1}{\Upsilon^2}L(r\psi).
  \end{align*}
  Integrating by parts, we have that 
  \begin{align*}
    rF  \Upsilon^{-1}L(r\psi)
    =_{\Sphere^2}{}&  \underline{L}\left( \frac{1}{2} \abs*	 {\Upsilon^{-1}L(r\psi)}^2 \right) - \Upsilon' \abs*{\Upsilon^{-1}L(r\psi)}^2  \\
     & +   \left( \frac{2\Lambda}{3} + \frac{\Upsilon'}{r} \right)\frac{1}{2\Upsilon} L\abs*{r\psi}^2 + \frac{1}{2\Upsilon}L \left(\abs*{\ns r\psi}^2 \right) + \frac{1}{r}\abs*{\ns (r\psi) } ^2  .
  \end{align*}
  We can rewrite this as
  \begin{equation}
    \begin{split}
      rF  \Upsilon^{-1}L(r\psi)
      =_{\Sphere^2}{}&  \underline{L} \left( \frac{1}{2} \abs*{\Upsilon^{-1}L(r\psi)}^2 \right) + \frac{1}{2\Upsilon} L \left(\left( \frac{2\Lambda}{3} + \frac{\Upsilon'}{r} \right)(r\psi)^2 + \abs*{\ns(r\psi)}^2 \right) 
      \\
         &  -\Upsilon' \abs*{\frac{1}{\Upsilon }L(r\psi)}^2 +  \frac{1}{r}\abs*{\ns (r\psi) } ^2 - \frac{1}{2\Upsilon} L \left( \frac{\Upsilon'}{r} \right)(r\psi)^2 .
    \end{split}    
  \end{equation}
  We now express the boundary terms with respect to the $ X,T $ vectorfields to obtain
  \begin{equation}
    \label{eq:redshift:main-ibp}
    \begin{split}
      &rF\Upsilon^{-1}L(r\psi)\\
      =_{\Sphere^2}{}& \frac{1}{2}X \left(- \Upsilon\abs*{\Upsilon^{-1}L(r\psi)}^2 +    \left( \frac{2\Lambda}{3} + \frac{\Upsilon'}{r} \right)(r\psi)^2 + \abs*{\ns(r\psi)}^2   \right) \\
      & + \frac{1}{2} T \left( (1 - h_{\mp})\abs*{ \Upsilon^{-1}L(r\psi) }^2 + \frac{1+ h_{\mp}}{\Upsilon}  \left( 	\left( \frac{2\Lambda}{3} + \frac{\Upsilon'}{r} \right)(r\psi)^2 + \abs*{\ns(r\psi)}^2  \right) \right) \\
      &   - \frac{1}{2} \Upsilon' \abs*{\Upsilon^{-1}L(r\psi)}^2  
        +  \frac{1}{r}\abs*{\ns (r\psi) } ^2 - \frac{1}{2\Upsilon} L \left( \frac{\Upsilon'}{r} \right)(r\psi)^2 .
    \end{split}
  \end{equation}
  Notice, the $T$-boundary term, i.e. the second term in
  \zcref{eq:redshift:main-ibp}, is well defined near the cosmological
  horizon since
  $ \frac{1-\sqrt{1-c_*^2\Upsilon}}{\Upsilon} =
  \frac{c_*^2}{1+\sqrt{1-c_*^2\Upsilon}}$.  Moreover,
  $\Upsilon' <0$ near $\CosmologicalHorizon$, and we
  also have that
  \begin{align*} \frac{\Upsilon'}{r} +
    \frac{2\Lambda}{3} & = -\frac{\Lambda}{3r^3}
    (r-r_{\EventHorizon})^2(r-r_-) + \frac{2\Lambda}{3} +
    \mathcal{O}\left((r-r_{\CosmologicalHorizon})\right),
  \end{align*}
  so using the fact that
  $r_- = -(2r_{\EventHorizon} + r_{\CosmologicalHorizon}) $, near
  $\CosmologicalHorizon$ we find
  \begin{align}
    \frac{\Upsilon'}{r} + \frac{2\Lambda}{3}
    & =  \frac{\Lambda}{3} \left(  2 - \frac{(r_{ \CosmologicalHorizon }- r_\EventHorizon)^2(r_{ \CosmologicalHorizon }-r_-)}{r_{ \CosmologicalHorizon }^3} \right) \notag \\
    & = \frac{2\Lambda}{3} \left(  1- \left( 1 - \frac{r_{\EventHorizon}}{r_{\CosmologicalHorizon}} \right)^2 \left( 1 + \frac{r_{\EventHorizon}}{r_{\CosmologicalHorizon}}  \right) \right)>0,
      \label{eq:redshift:bulk-aux}
          \end{align}
  where we use the fact that for cold \eRNdS{} spacetimes,
  $r_{\EventHorizon} < r_{\CosmologicalHorizon}$.
  
  We thus have that
  \begin{equation}
    \label{eq:redshift:boundary-estimate}
    \begin{split}
	    (1 - h_{\mp})&\abs*{ \Upsilon^{-1}L(r\psi) }^2 + \frac{(1+ h_{\mp})}{\Upsilon}  \left( 	\left( \frac{2\Lambda}{3} + \frac{\Upsilon'}{r} \right)(r\psi)^2 + \abs*{\ns(r\psi)}^2  \right)\\
      \gtrsim_{\Sphere^2}{}& \abs*{\Upsilon^{-1}L\psi}^2
                 + \abs*{\psi}^2
                 + \abs*{\ns \psi}^2. 
    \end{split}
  \end{equation}  
  Next, observe that
  \begin{equation*}
    \Upsilon^{-1}L \left( - \frac{\Upsilon'}{r}  \right) = X \left( -\frac{\Upsilon'}{r}  \right) = \frac{6M}{r^4} - \frac{8Q^2}{r^5} = \frac{3}{r} \left( \frac{\Upsilon'}{r} + \frac{2\Lambda}{3}  \right)- \frac{2Q^2}{r^5},
  \end{equation*}
  so given that
  $Q^2 = - \frac{\Lambda}{3}r_{\EventHorizon}^2
  r_{\CosmologicalHorizon} r_-$, and using
  \zcref{eq:redshift:bulk-aux}, we evaluate on $\CosmologicalHorizon$
  \begin{align*}
    \Upsilon^{-1}L \left( - \frac{\Upsilon'}{r} \right)
    & = \frac{2\Lambda}{3} \frac{1}{r_{\CosmologicalHorizon}^4} \left[ 3 r_{\EventHorizon} (r_{\CosmologicalHorizon}^2 + r_{\EventHorizon}r_{\CosmologicalHorizon} - r_{\EventHorizon}^2 ) - r_{\EventHorizon}^2 (2r_{\EventHorizon} +r_{\CosmologicalHorizon}) \right] \\
    & =
      \frac{2\Lambda}{3}
      \frac{r_{\EventHorizon}}{r_{\CosmologicalHorizon}^2}
      \left(
      3 + 2
      x- 5
      x^2
      \right)
      > 0,
      \qquad
      \text{for}
      \quad x
      =
      \frac{r_{\EventHorizon}}{r_{\CosmologicalHorizon}
      } < 1.
  \end{align*}
    Thus, for the bulk term we have that
  \begin{equation}
    \label{eq:redshift:bulk}
    - \frac{1}{2}\Upsilon'\abs*{\Upsilon^{-1}L(r\psi)}^2
    + \frac{1}{r}\abs*{\ns (r\psi)}^2
    - \frac{1}{2\Upsilon}L\left( \frac{\Upsilon'}{r} \right)(r\psi)^2
    \gtrsim_{\Sphere^2} \abs*{\Upsilon^{-1}L(\psi)}^{2} + \abs*{\ns \psi}^2
    + \abs*{\psi}^2.
  \end{equation}
  We now express $\psi=e^{-\ImagUnit\sigma\tau}u(x)$, and in view of
  its support, after we integrate on $ \Sigma $ we obtain the estimate
  of the assumption.
  
\end{proof}

We now show how to recover the $ \underline{L}\psi $ derivative near
the cosmological horizon.

\begin{proposition}  \label{prop:redshift-main}
  Under the same assumption of \zcref{prop:redshift:without-e3},
  \begin{equation}
    \label{eq:redshift-main}
    \begin{split}
      \abs*{\sigma}\norm*{u}_{\semiclassicalSobolev{1, 0}{\abs*{\sigma}^{-1}}(\Sigma)}
      + \norm*{u}_{L^2(\Sigma)}
      + \norm*{\ns u}_{L^2(\Sigma\cap \CosmologicalHorizon)}
      + \norm*{u}_{L^2(\Sigma\cap \CosmologicalHorizon)}
      + \norm*{\sigma u}_{L^2(\Sigma\cap \CosmologicalHorizon)}
      \lesssim \norm*{r \widehat{\conformalWaveOp}_{\Metric}(\sigma)u}_{L^2(\Sigma)},
    \end{split}
  \end{equation}
  where we note that since $u$ has support near the cosmological
  horizon, the $b$-Sobolev norms are equivalent to the standard Sobolev
  norms. 

                                                \end{proposition}
\begin{proof}
  We multiply \eqref{eq:wave-eq-in-L-barL-frame} by
  $ f \underline{L}(r\psi) $ and obtain
  \begin{align*}
    \frac{f}{2} L & \left( \left|\underline{L}r\psi\right|^2\right) + \frac{1}{2} f \Upsilon V \underline{L}(r\psi)^{2} + \frac{f\Upsilon}{2r^{2}} \underline{L} \left|r\ns r\psi \right|^2 \ =_{\Sphere^2} \ r \Upsilon F \cdot f \underline{L}(r\psi) 
  \end{align*}    
  where $ V =_{\Sphere^2} \frac{2\Lambda}{3} +
  \frac{\Upsilon'}{r}$. We can then write that
  \begin{align*}
    L& \left( \frac{1}{2}f \left|\underline{L}r\psi\right|^2  \right) + \underline{L} \left(\frac{\Upsilon f V}{2}(r\psi)^2 + \frac{f\Upsilon}{2}\left|\ns r\psi \right|^2\right) - \frac{1}{2}Lf \left| \underline{L}r\psi\right|^2 - \underline{L} \left( \frac{\Upsilon f V}{2}\right)|r\psi|^2
    \\&
    - r^2 \underline{L} \left( \frac{f\Upsilon}{2r^2}\right)\left|\ns r\psi\right|^2 =_{\Sphere^2} r\Upsilon F\cdot f \underline{L}(r\psi)
  \end{align*}
  Expanding the boundary terms with respect to the $ X,T$ vectorfields
  we obtain
  \begin{align*} X &\left( \frac{\Upsilon f}{2}
                     \left|\underline{L}r\psi\right|^2 - \Upsilon
                     \frac{(f\Upsilon)V}{2} |r\psi|^2 - \Upsilon
                     \frac{f\Upsilon}{2}\left|\ns r\psi\right|^2 \right)
                     - \frac{1}{2}(\Upsilon f )' \left|\underline{L}(r\psi)\right|^2 \\
                   &
                     T \left( \frac{1}{2}f\Upsilon \frac{h_{\mp}}{\Upsilon} \left|\underline{L}(r\psi)\right|^2
                     + h_{\pm} \frac{\Upsilon f V}{2}(r\psi)^2
                     + h_{\pm}\frac{f\Upsilon}{2}\left|\ns (r\psi) \right|^2 \right)
    \\
                   & +  \left(\Upsilon' \frac{f\Upsilon V}{2} + \frac{X(\Upsilon fV)}{2}\right)\left|r\psi\right|^2
    + \left(r^2X \left(\frac{f\Upsilon}{2r^2}\right) + \Upsilon' \frac{f\Upsilon}{2}\right)\left|\ns(r\psi)\right|^2
                     =_{\Sphere^2} r F \cdot \Upsilon f
                     \underline{L}(r\psi).
  \end{align*}
  Thus, if we make the choice $ f \Upsilon = r^{-1} $, we see that
        since $\underline{L}=T$ on $\CosmologicalHorizon$, 
  \begin{equation*}
    \int_{\Sigma\cap \CosmologicalHorizon} \abs*{T\psi}^2
    + \int_{\Sigma}\abs*{\underline{L}\psi}^2
    + \int_{\Sigma}T\left(\underline{L}(r\psi)^2 + \abs*{\psi}^2 + \abs*{\ns\psi}^2 \right)
    \lesssim \int_{\Sigma} \abs*{\psi}^2 + \abs*{\ns\psi}^2
    + \int_{\Sigma\cap\CosmologicalHorizon} \abs*{\psi}^2 + \abs*{\ns\psi}^2
    + \int_{\Sigma}\abs*{F}^2.
  \end{equation*}
  Using \zcref{prop:redshift:without-e3} to estimate the terms on the
  \RHS{} then allows us to conclude the proof of
  \zcref{prop:redshift-main}.      \end{proof}

We can prove a simple corollary to generalize
\zcref{prop:redshift-main} to the case where $\psi$ is not compactly
supported near the cosmological horizon.
\begin{corollary}
  \label{coro:redshift:horizon}
  Let $\chi=\chi(r)$ be a smooth cutoff such that
  $\chi([r_{\CosmologicalHorizon}-\delta_{\Horizon},
  r_{\CosmologicalHorizon}]) = 1$, and $\supp\chi \subset [r_{\CosmologicalHorizon}-2\delta_{\Horizon}, r_{\CosmologicalHorizon}+\delta_{\Horizon}]$. Then for $\psi=e^{-\ImagUnit\sigma\tau}u(x)$, we have that
  \begin{equation}
    \label{eq:redshift:horizon}
    \begin{split}
      & \norm*{u}_{\semiclassicalSobolev{1, 0}{\abs*{\sigma}^{-1}}(\chi^{-1}(1))}
                              + \norm*{u}_{L^2(\Sigma\cap \CosmologicalHorizon)} + \norm*{\sigma u}_{L^2(\Sigma\cap \CosmologicalHorizon)}\\      
      \lesssim{}& \norm*{r\widehat{\conformalWaveOp}_{\Metric}(\sigma)u}_{L^2(\Sigma)}^{\frac{1}{2}} + \norm*{\HprVF u}_{L^2_c(\Sigma^{\circ})}^{\frac{1}{2}} 
                  + \norm*{u}_{L^2_c(\Sigma^{\circ})}
                  ,
    \end{split}
  \end{equation}
\end{corollary}
\begin{proof}
  We apply \zcref{prop:redshift-main}, to obtain 
  \begin{equation*}
    \begin{split}
      & \norm*{X u}_{L^2(\chi^{-1}(1))} + 
        \norm*{\sigma u}_{L^2(\chi^{-1}(1))}
        + \norm*{\ns u}_{L^2(\chi^{-1}(1))}
        + \norm*{u}_{L^2(\chi^{-1}(1))}
        + \norm*{u}_{L^2(\Sigma\cap \CosmologicalHorizon)} + \norm*{\sigma u}_{L^2(\Sigma\cap \CosmologicalHorizon)}\\      
      \lesssim{}& \norm*{r \widehat{\conformalWaveOp}_{\Metric}(\sigma)(\chi u)}_{L^2(\Sigma)}.
    \end{split}
  \end{equation*}
  Then, using the fact that
  \begin{equation*}
    [\widehat{\conformalWaveOp}_{\Metric}(\sigma), \chi]
    = 2\Upsilon \partial_r\chi\partial_ru + \frac{1}{2}\partial_r(\Upsilon r^2\partial_r\chi)u 
  \end{equation*}
  is a first-order differential operator with coefficients supported
  on the support of $\chi'$, we see that
  \begin{equation*}
    \begin{split}
      &\norm*{X u}_{L^2(\chi^{-1}(1))} + 
        \norm*{\sigma u}_{L^2(\chi^{-1}(1))}
        + \norm*{\ns u}_{L^2(\chi^{-1}(1))}
        + \norm*{u}_{L^2(\chi^{-1}(1))}
        + \norm*{u}_{L^2(\Sigma\cap \CosmologicalHorizon)}\\      
      \lesssim{}& \norm*{ \widehat{\conformalWaveOp}_{\Metric}(\sigma)u}_{L^2(\Sigma)}
                  + \norm*{\HprVF u}_{L^2_c(\Sigma^{\circ})}
                  + \norm*{u}_{L^2_c(\Sigma^{\circ})}
                  ,
    \end{split}
  \end{equation*}
  as desired. 
\end{proof}

We now consider proving higher-order redshift estimates. These are
often referred to throughout the literature as the enhanced redshift
estimates.

\begin{proposition}
  \label{prop:redshift:commutation}
  Defining $\rho_{\CosmologicalHorizon} = r-r_{\CosmologicalHorizon}$, 
  for any $ N\in \mathbb{N} $ we have
  \begin{equation}
    \label{eq:redshift:commutation}
    \begin{split}
      \Upsilon^{-1}L(r \conformalWaveOp_{\Metric}\psi)
      ={}& r\conformalWaveOp_{\Metric}\left( (r\Upsilon)^{-1}L(r\psi) \right)
           - \Upsilon' \Upsilon^{-1}L \left((r\Upsilon)^{-1}L(r\psi)\right)\\
         &            + \conormalSpace{0}([0,1)_{\rho_{\CosmologicalHorizon}})(T, \ns)^{\le 2}\psi
            + \conormalSpace{0}([0,1)_{\rho_{\CosmologicalHorizon}})D^{\le 1}\psi.
    \end{split}
                            \end{equation} 	
\end{proposition}
\begin{proof}
  We first consider the case $ N=1$.  We multiply
  \eqref{eq:wave-eq-in-L-barL-frame} by $ \frac{1}{\Upsilon} $,
  \begin{align*}
    \underline{L}\left(\Upsilon^{-1}L(r\psi)\right)
    - \Upsilon' \frac{1}{\Upsilon} L(r\psi)
    + \left( \frac{2\Lambda}{3}
    + \frac{\Upsilon'}{r}\right)(r\psi)
    - \LaplacianAngular (r\psi)
    = r \conformalWaveOp_{\Metric}\psi.
  \end{align*}
  Then, taking an $L$-derivative, we have that
  \begin{align*}
    \Upsilon \Upsilon^{-1}L(r \conformalWaveOp_{\Metric}\psi)={}
    & L \underline{L} \left( \Upsilon^{-1}L(r\psi)\right)
      - \Upsilon' L \left(\Upsilon^{-1}L(r\psi)\right)
      - \Upsilon \left( \LaplacianAngular \Upsilon^{-1}L(r\psi) \right)\\
      & + \Upsilon \left(\frac{2\Lambda}{3} + \frac{\Upsilon'}{r}\right)\Upsilon^{-1}L(r\psi)
     -  \Upsilon  \Upsilon''\ \Upsilon^{-1}L(r\psi)
      - L \left(\frac{1}{r^{2}}\right) \LaplacianAngular (r\psi)
      + L \left(\frac{\Upsilon'}{r}\right)r\psi,
  \end{align*}
  which implies that
  \begin{equation*}
    \begin{split}
      \Upsilon^{-1}L(r \conformalWaveOp_{\Metric}\psi)
      ={}& r\conformalWaveOp_{\Metric}\left( (r\Upsilon)^{-1}L(r\psi) \right)
         - \Upsilon' \Upsilon^{-1}L \left((r\Upsilon)^{-1}L(r\psi)\right)\\
           & + \conormalSpace{0}(\Sigma)\left((r\Upsilon)^{-1}L(r\psi)\right)
           + \conormalSpace{0}(\Sigma)(T, \ns)^{\le 2}\psi
         + \conormalSpace{0}(\Sigma)D^{\le 1}\psi,
    \end{split}
  \end{equation*}
  as desired. 
\end{proof}

We now prove a higher order analogue of \zcref{prop:redshift-main}.
\begin{proposition}
  \label{prop:redshift-main:higher-order}
  Let $\psi = e^{-\ImagUnit\sigma\tau}u(x)$, where $u$ has support
  sufficiently close to the cosmological horizon. Then, for $\Im\sigma\ge 0$,
  \begin{equation}
    \label{eq:redshift-main:higher-order}
    \begin{split}
      \abs*{\sigma}\norm*{u}_{\semiclassicalSobolev{s+1, 0}{\abs*{\sigma}^{-1}}(\Sigma)}
                                        + \norm*{u}_{H^s(\Sigma\cap \CosmologicalHorizon)}      
      \lesssim{} \norm*{\widehat{\conformalWaveOp}_{\Metric}(\sigma)u}_{\bSobolev{s, 0}(\Sigma)}
                  ,
    \end{split}
  \end{equation}  
\end{proposition}
\begin{proof}
  We show how to prove \zcref{eq:redshift-main:higher-order} when
  $s=1$ for $u$ compactly supported near the horizon.  Higher-order
  estimates follow a similar argument.

  We first observe that since \eRNdS{} is stationary and spherically
  symmetric, the conformal wave operator commutes with $T$ and
  $\ns$. As a result, we immediately have that
  \begin{equation}
    \label{eq:redshift-main:higher-order:Killing-derivatives}
    \begin{split}
      & \norm*{(\sigma, \ns)^{\le 1}\ns u}_{L^2(\Sigma\cap \CosmologicalHorizon)}
      + \norm*{(\sigma, \ns)^{\le 1}u}_{L^2(\Sigma\cap \CosmologicalHorizon)}
      + \norm*{(\sigma, \ns)^{\le 1}\sigma u}_{L^2(\Sigma\cap \CosmologicalHorizon)}\\
      & + \abs*{\sigma}\norm*{(\sigma, \ns)^{\le 1}u}_{\semiclassicalSobolev{1, 0}{\abs*{\sigma}^{-1}}(\Sigma)}
      + \norm*{(\sigma, \ns)^{\le 1}u}_{L^2(\Sigma)}\\
      \lesssim{}& \norm*{(\sigma, \ns)^{\le 1}r \widehat{\conformalWaveOp}_{\Metric}(\sigma)u}_{L^2(\Sigma)},
    \end{split}
  \end{equation}
  To recover the full $s=2$ version of
  \zcref{eq:redshift-main:higher-order}, we now consider how to gain
  control of $\Upsilon^{-1}L \psi$. To this end, we can repeat the
  proof of \zcref{prop:redshift-main}, using now that
  $(r\Upsilon)^{-1}L(r\psi)$ satisfies a wave equation of the form in
  \zcref{eq:redshift:commutation}, which yields that
  \begin{equation}
    \label{eq:redshift-higher-order:X-recovery}
    \begin{split}
      &\norm*{X^2 u}_{L^2(\Sigma)} + 
        \norm*{\sigma X u}_{L^2(\Sigma)}
        + \norm*{\ns X u}_{L^2(\Sigma)}
        + \norm*{X u}_{L^2(\Sigma)}
        + \norm*{X u}_{L^2(\Sigma\cap \CosmologicalHorizon)}\\      
      \lesssim{}& \norm*{\widehat{\conformalWaveOp}_{\Metric}(\sigma)u}_{\bSobolev{1, 0}(\Sigma)}
                  + \norm*{(\sigma, \ns)^{\le 1}u}_{\bSobolev{1, 0}(\Sigma)}
                  .
    \end{split}
  \end{equation}
  Combining \zcref{eq:redshift-main:higher-order:Killing-derivatives,
    eq:redshift-higher-order:X-recovery} then yields that
  \begin{equation}
    \begin{split}
      \abs*{\sigma}^2\norm*{u}_{\semiclassicalSobolev{2, 0}{\abs*{\sigma}^{-1}}(\Sigma)}
                                        + \abs*{\sigma}\norm*{u}_{H^1(\Sigma\cap \CosmologicalHorizon)}      
      \lesssim{} \abs*{\sigma}\norm*{\widehat{\conformalWaveOp}_{\Metric}(\sigma)u}_{\bSobolev{1, 0}(\Sigma)}
                  ,
    \end{split}
  \end{equation}
  as desired.
\end{proof}

The extension to $u$ off the horizon follows similar to the proof of
\zcref{coro:redshift:horizon},

\subsection{Morawetz estimate}

We are now ready to prove our global integrated local energy decay
estimates. These are commonly known throughout the literature as
Morawetz estimates.

\subsubsection{Morawetz: bounded spherical modes $\ell \leq L$}

We begin with a proof of Morawetz estimates that holds for bounded
(although potentially large) spherical modes. 
\begin{proposition}
  \label{prop:Check-Morawetz}
                  Let $L\in \mathbb{N}$, and let us denote
  \begin{equation*}
    \check{\psi}_{\ell} = \frac{\psi_{\ell}}{\blowingupStationarySol_{\ell}}, \qquad
    \check{\psi}_{\ell\le L} =  \sum_{\ell\le L}\check{\psi}_{\ell}.
  \end{equation*}
  Then there exists $ \alpha = \alpha(L)>0 $ large enough such that
  for any solution
  $\check{\psi}= e^{-\ImagUnit\sigma\tau}\check{u}(x)$ to
  \eqref{eq:Checked-ell-wave-eq-wrt-R-vf} where $\Im\sigma\ge 0$, we
  have
                                          \begin{equation}
    \label{eq:morawetz-fixed-ell:main}
    \begin{split}
      & \norm*{\HprVF\psi_{\ell\le L}}_{\bSobolev{s, -\frac{\alpha}{2}}(\Sigma)}
        + \norm*{T \psi_{\ell\le L}}_{\bSobolev{s, -\frac{\alpha}{2}}(\Sigma)}
        + \norm*{\psi_{\ell\le L}}_{\bSobolev{s, -\frac{\alpha}{2}}(\Sigma)}\\
      \lesssim{}&  \norm*{\conformalWaveOp_{\Metric}\psi_{\ell\le L}}_{\bSobolev{s, -\frac{\alpha}{2}}(\Sigma)}
                  + \norm*{\psi_{\ell\le L}}_{H^s_{comp}(\Sigma)}
                  + \norm*{T\psi_{\ell\le L}}_{H^{s-1}(\Sigma\bigcap\CosmologicalHorizon)}
                  .
    \end{split}    
  \end{equation}
        \end{proposition}

\begin{proof}
  We prove in detail the case $s=0$. Higher-order $s$ follow a
  standard commutation argument, using commutation with the Killing
  vectorfields and $\rho\partial_{\rho}$.
  
  Since $L$ is finite, we prove the result for fixed $\ell$, and sum
  over $\ell\le L$.  We begin by multiplying
  \eqref{eq:Checked-ell-wave-eq-wrt-R-vf} by
  \(f(r)\HprVF\check{\psi}_{\ell}\) and using the Leibniz rule we
  arrive at
  \begin{align*}
    &\HprVF\left( \frac{f}{2}|\HprVF\check{\psi}_{\ell}|^2+ \frac{f}{2}|T\check{\psi}_{\ell}|^2 \right) - T\left( fT\check{\psi}_{\ell} \HprVF\check{\psi}_{\ell} \right)  \\
    &+ \left[ 2\left( \frac{w_\ell'}{w_\ell}+r^{-1} \right)f -  \frac{1}{2}\frac{df}{dr}   \right]\Upsilon |\HprVF\check{\psi}_{\ell}|^2 - \frac{\Upsilon}{2}\frac{df}{dr}|T\check{\psi}_{\ell}|^2 - f(r)\HprVF\check{\psi}_\ell  \Upsilon \frac{F_{\ell}}{w_\ell} = 0.
  \end{align*}
  We express the first boundary term in terms of the \(X-\)derivative,
  and after we divide by \(\Upsilon\) we obtain
  \begin{align}
    \label{eq: checked_Morawetz_estimate ell-low}
    \begin{aligned}
      X&\left( \frac{f}{2}|\HprVF\check{\psi}_{\ell}|^2+ \frac{f}{2}|T\check{\psi}_{\ell}|^2 \right)
         + T\left( \mp \sqrt{1-c_*^{2}\Upsilon}\frac{f}{2\Upsilon}\left( |\HprVF\check{\psi}_{\ell}|^2 + |T\check{\psi}_{\ell}|^2 \right) - fT\check{\psi}_{\ell} \frac{1}{\Upsilon}\HprVF\check{\psi}_{\ell}\right)\\
       & + \left[ \frac{(r^2w_\ell^2)'}{r^2w_\ell^2}f -  \frac{1}{2}\frac{df}{dr}   \right]|\HprVF\check{\psi}_{\ell}|^2 - \frac{1}{2}\frac{df}{dr}|T\check{\psi}_{\ell}|^2
         - f(r)\HprVF\check{\psi}_\ell \frac{F_{\ell}}{w_\ell}  = 0
         .
    \end{aligned}
  \end{align}
  Let us choose \(f(r)= -\rho^{\alpha}\), \(\alpha>0\), then
  \begin{equation}
    \label{eq:Morawetz:fixedl:aux1}
    \frac{(r^2w_\ell^2)'}{r^2w_\ell^2} f - \frac{1}{4}\frac{df}{dr}
    = \frac{1}{4}(\alpha-4\beta_\ell)\rho^{\alpha-1}
    + \conormalSpace{\alpha}(\Sigma).
      \end{equation}
  Then, choosing \(\alpha-4\beta_\ell\gg 0 \) sufficiently large such that
  \zcref{eq:Morawetz:fixedl:aux1} is positive in all
  \(r_{\EventHorizon}\leq r \leq r_{\CosmologicalHorizon}\) for all $\ell\le L$
  we observe that
  \begin{equation}
    \label{eq:Morawetz:fixed-L:bulk}
    \left[ \frac{(r^2w_\ell^2)'}{r^2w_\ell^2}f -  \frac{1}{2}\frac{df}{dr}   \right]|\HprVF\check{\psi}_{\ell}|^2 - \frac{1}{2}\frac{df}{dr}|T\check{\psi}_{\ell}|^2
    \gtrsim \rho^{\alpha-1}\left( \abs*{\HprVF\check{\psi}_{\ell}}^2 + \abs*{T\check{\psi}_{\ell}}^2 \right). 
  \end{equation}
      
  The inhomogeneity is treated using Cauchy-Schwarz for
  \begin{equation}
    \label{eq:Morawetz:fixed-L:forcing-term}
    f(r) \HprVF\check{\psi}_\ell  \frac{F_{\ell}}{w_\ell} = -   \left( \rho^{\frac{\alpha-1}{2}} \HprVF\check{\psi}_\ell \right) \left(  \rho^{\frac{\alpha+1}{2}} \frac{F_{\ell}}{w_\ell} \right).
  \end{equation}
  To handle the total $T$-derivative, we observe that
  \begin{equation}
    \label{eq:Morawetz:fixed-L:T-boundary}
    \begin{split}
      & \mp  \sqrt{1-c_*^{2}\Upsilon}\frac{f}{2\Upsilon}\left( |\HprVF\check{\psi}_{\ell}|^2 + |T\check{\psi}_{\ell}|^2 \right) - fT\check{\psi}_{\ell} \frac{1}{\Upsilon}\HprVF\check{\psi}_{\ell} \\
      = & \mp \frac{f}{2\Upsilon} \sqrt{1-c_{\star}^{2}\Upsilon} \abs*{\HprVF\check{\psi_{\ell}} + T\check{\psi_{\ell}}}^2 + \frac{f}{\Upsilon} \left( 1 - h_{\mp}  \right) T\check{\psi_{\ell}} \HprVF\check{\psi_{\ell}} 
      \\ &  \mp \frac{f}{2\Upsilon} \sqrt{1-c_{\star}^{2}\Upsilon} \abs*{\HprVF\check{\psi_{\ell}} + T\check{\psi_{\ell}}}^2 +  \frac{c_{\star}^2f}{1\mp \sqrt{1-c_{\star}^2\Upsilon}} T\check{\psi_{\ell}} \HprVF\check{\psi_{\ell}}.
    \end{split}    
  \end{equation}	 
  To handle the total $X$-derivative, we observe that
  \begin{equation*}
    \int_{r_{\EventHorizon}}^{r_{\CosmologicalHorizon}}\int_{\Sphere^2}
    X\left( \frac{f}{2}|\HprVF\check{\psi}_{\ell}|^2+ \frac{f}{2}|T\check{\psi}_{\ell}|^2 \right)
    = \int_{\Sigma\cap \EventHorizon}\left( \frac{\rho^{\alpha}}{2r^2}|\HprVF\check{\psi}_{\ell}|^2+ |T\check{\psi}_{\ell}|^2 \right)
    - \int_{\Sigma\cap \CosmologicalHorizon}\left( \frac{\rho^{\alpha}}{2r^2}|\HprVF\check{\psi}_{\ell}|^2+ |T\check{\psi}_{\ell}|^2 \right).
  \end{equation*}
  The integral over the event horizon is non-negative, while in the
  integral over the cosmological horizon, $\Upsilon$ vanishes, so we in fact have that
  \begin{equation}
    \label{eq:Morawetz:fixed-L:X-boundary}
    \int_{r_{\EventHorizon}}^{r_{\CosmologicalHorizon}}\int_{\Sphere^2}
    X\left( \frac{f}{2}|\HprVF\check{\psi}_{\ell}|^2+ \frac{f}{2}|T\check{\psi}_{\ell}|^2 \right)
    \ge - \int_{\Sigma\cap \CosmologicalHorizon}\frac{\rho^{\alpha}}{r^2}|T\check{\psi}_{\ell}|^2.
  \end{equation}
  Combining then
  \zcref{eq:Morawetz:fixed-L:bulk,eq:Morawetz:fixed-L:forcing-term,eq:Morawetz:fixed-L:T-boundary,eq:Morawetz:fixed-L:X-boundary},
  we recover that
  \begin{equation*}
    \norm*{\HprVF\check{\psi}_{\ell}}_{\bSobolev{0, -\frac{\alpha}{2}}(\Sigma)}
    + \norm*{T \check{\psi}_{\ell}}_{\bSobolev{0, -\frac{\alpha}{2}}(\Sigma)}
    \lesssim{} \norm*{w_{\ell}^{-1}\conformalWaveOp_{\Metric}\check{\psi}_{\ell}}_{\bSobolev{0, -\frac{\alpha}{2}}(\Sigma)}
    + \norm*{T\check{\psi}_{\ell}}_{L^2(\Sigma\bigcap\CosmologicalHorizon}
    .
  \end{equation*}
  We now demonstrate how to recover the $L^2$ term. To this end, we
  use the Hardy inequality in \zcref{lemma:Hardy:general}, we have
  that for any
  $r_1\in (r_{\EventHorizon}, r_{\CosmologicalHorizon})$,
  \begin{equation}
    \label{eq:Morawetz:fixed-L:L2-Hardy}
    \int_{r_{\EventHorizon}}^{r_1}\rho^{\alpha}\int_{\Sphere^2}\abs*{\check{\psi}_{\ell}}^2
    \lesssim \int_{r_{\EventHorizon}}^{r_1}\int_{\Sphere^2}\abs*{\check{\psi}_{\ell}}^2
    + r_1^{\alpha}\abs*{\check{\psi}_{\ell}(r_1)}^2.
  \end{equation}
  Then, choosing $r_1$ suitably to use the mean-value theorem to
  control $r_1^{\alpha}\abs*{\check{\psi}(r_1)}^2$, we see that we can
  combine
  \zcref{eq:Morawetz:fixed-L:L2-Hardy,eq:Morawetz:fixed-L:bulk}, to
  see that
  \begin{equation*}
    \norm*{\HprVF\check{\psi}_{\ell}}_{\bSobolev{0, -\frac{\alpha}{2}}(\Sigma)}
    + \norm*{T \check{\psi}_{\ell}}_{\bSobolev{0, -\frac{\alpha}{2}}(\Sigma)}
    + \norm*{\check{\psi}}_{\bSobolev{0, -\frac{\alpha}{2}}(\Sigma)}
    \lesssim \norm*{w_{\ell}^{-1}\conformalWaveOp_{\Metric}\psi_{\ell}}_{\bSobolev{0, -\frac{\alpha}{2}}(\Sigma)}
    + \norm*{\check{\psi}_{\ell}}_{L^2_{comp}(\Sigma)},
  \end{equation*}
  which implies the desired result after we use the fact that
  $\psi = e^{-\ImagUnit\sigma\tau}u(x)$ and summing over the
  $\ell\le L$ spherical harmonics.
                              \end{proof}

Notice, in view of \eqref{eq:Morawetz-R-def}, our estimate degenerates
in its control of $X$ near the cosmological horizon. To remove this
degeneracy we combine the redshift estimate and we arrive at
\begin{corollary}
  \label{corollary:redshift-and-morawetz:basic}
  We have that for some $\alpha < \beta_-$  sufficiently negative, 
  \begin{equation}
    \label{eq:redshift-and-morawetz:basic}
    \norm*{\psi_{\ell\le L}}_{\semiclassicalSobolev{s, \alpha}{\sigma}(\Sigma)}
    + \norm*{\psi_{\ell\le L}}_{H^{s-1}(\CosmologicalHorizon\cap \Sigma)}
      \lesssim \norm*{\conformalWaveOp_{\Metric}\psi_{\ell\le L}}_{\semiclassicalSobolev{s-1, \alpha}{\sigma}(\Sigma)}
      + \norm*{\psi_{\ell\le L}}_{\semiclassicalSobolev{s-1, \alpha-1}{\sigma}(\Sigma)}
      + \norm*{T\psi_{\ell\le L}}_{H^{s-1}(\CosmologicalHorizon\cap \Sigma)}
      . 
  \end{equation}
\end{corollary}
\begin{proof}
  The estimate in \zcref{eq:redshift-and-morawetz:basic} follows
  directly by summing \zcref{eq:redshift-main,eq:morawetz-fixed-ell:main}. 
\end{proof}

We now show how \zcref{corollary:redshift-and-morawetz:basic} reduces
in both the high-frequency regime $\sigma\gg 1$ and the low frequency
regime $\sigma\ll 1$. The former will help imply the high-frequency
spectral admissibility condition, while the latter will play an
important role in concluding the low-frequency spectral admissibility condition.
\begin{corollary}
  \label{corollary:redshift-and-morawetz:hf-lf}
  For $\alpha < \beta_-$ sufficiently negative, and any arbitrary $L\in \mathbb{N}$, we have that   
                      if $\abs*{\sigma}\ll 1$, then we have that for 
  \begin{equation}
    \label{eq:redshift-and-morawetz:lf}
    \norm*{\psi_{\ell\le L}}_{\bSobolev{s, \alpha}(\Sigma)}
    \lesssim \norm*{\conformalWaveOp_{\Metric}\psi_{\ell\le L}}_{\bSobolev{s-1, \alpha}(\Sigma)}
    + \norm*{\psi_{\ell\le L}}_{\bSobolev{s-1, \alpha+1}(\Sigma)}.
  \end{equation}
\end{corollary}
\begin{proof}
                                                
  To prove \zcref{eq:redshift-and-morawetz:lf}, we observe that by
  taking $\delta\ll1$, we can force
  \begin{equation*}
    \widetilde{C}_1\norm*{\sigma\psi_{\ell\le L}}_{H^{s-1}(\CosmologicalHorizon\cap \Sigma)} \le \frac{1}{2}\norm*{\psi_{\ell\le L}}_{H^{s-1}(\CosmologicalHorizon\cap \Sigma)},
  \end{equation*}
  where $\widetilde{C}_1$ is the implicit constant in
  \zcref{eq:redshift-and-morawetz:basic}. But then we immediately have
  that for $\abs*{\sigma}<\delta$,
  \begin{equation*}
    \norm*{\psi_{\ell\le L}}_{\bSobolev{s, \alpha}(\Sigma)}
    \lesssim \norm*{\conformalWaveOp_{\Metric}\psi_{\ell\le L}}_{\bSobolev{s-1, \alpha}(\Sigma)}
    + \norm*{\psi_{\ell\le L}}_{\bSobolev{s-1, \alpha+1}(\Sigma)},
  \end{equation*}
  as desired. 
\end{proof}

\subsubsection{Morawetz: the elliptic regime}

We now prove a Morawetz estimate for unbounded spherical harmonics,
but restricted to the low (time) frequency regime where
$\abs*{\sigma}\ll 1$.
\begin{lemma}
  \label{lemma:morawetz:higher-order-spherical-modes}
  Let $L\in \mathbb{Z}$ be sufficiently large, and let
  $\psi = e^{-\ImagUnit\sigma\tau}u(x)$ for $\abs*{\sigma}\ll1$ and
  $\Im\sigma\ge 0$, be supported on $\ell\ge L$ spherical
  harmonics. Then, for $s\ge 1$, 
  \begin{equation*}
    \norm*{u}_{\bSobolev{s, -(\bRange+1), -\frac{1}{2}}(\Sigma)}
    \lesssim \norm*{\widehat{\conformalWaveOp}_{\Metric}(\sigma)u}_{\bSobolev{s-1, -(\bRange+1)}(\Sigma)}
    + \sqrt{\Im\sigma}\norm*{\psi}_{\bSobolev{s-1, -(\bRange+1)}(\Sigma\cap \CosmologicalHorizon)}^2.
  \end{equation*}
\end{lemma}
\begin{proof}
  We prove in detail the case $s=1$. Higher-order $s$ follow a
  standard commutation argument, using commutation with the Killing
  vectorfields and $\rho\partial_{\rho}$.

  First, using the decomposition of the conformal wave operator in
  \zcref{eq:wave-operator:global-coordinate-decomposition}, we see that
  \begin{align*}
    \begin{split}
      & -\bangle*{r^2\conformalWaveOp_{\Metric}\psi, \rho^{2\alpha}\psi}_{L^2(\Sigma)}\\
      ={}& \bangle*{c_{*}^2\partial_{\tau}^2\psi, \rho^{2\alpha}\psi}_{L^2(\Sigma)}
           -\bangle*{2h_{\mp}\partial_{\tau}\partial_{\rho}\psi, \rho^{2\alpha}\psi}_{L^2(\Sigma)}
           + \bangle*{h_{\mp}\left( \frac{2}{r} - \frac{r_{*}\partial_r\Upsilon}{2(1-c_{*}^2\Upsilon} \right)\partial_{\tau}\psi, \rho^{2\alpha}\psi}_{L^2(\Sigma)}\\
      & - \bangle*{\partial_{\rho}\left( r^2\Upsilon\partial_{\rho}\psi \right), \rho^{2\alpha}\psi}_{L^2(\Sigma)}
        - \bangle*{\LaplacianAngular \psi, \rho^{2\alpha}\psi}_{L^2(\Sigma)}
        + \bangle*{r^2V\psi, \rho^{2\alpha}\psi}_{L^2(\Sigma)}.
    \end{split}  
  \end{align*}
  We first handle the second line of the \RHS, observing that
  by integration by parts,
  \begin{equation}
    \label{eq:morawetz:higher-order-spherical-modes:ellipticity:aux}
    \begin{split}
      & - \bangle*{\partial_{\rho}\left( r^2\Upsilon\partial_{\rho}\psi \right), \rho^{2\alpha}\psi}_{L^2(\Sigma)}
      - \bangle*{\LaplacianAngular \psi, \rho^{2\alpha}\psi}_{L^2(\Sigma)}\\
      ={}& -\int_{\Sigma} \partial_{\rho}\left(\rho^{2\alpha}\Upsilon r^2\psi\partial_{\rho}\psi  \right)
           + \norm*{\nabla\psi}_{\bSobolev{0,-\alpha}(\Sigma)}^2
           + \norm*{\sqrt{\renormLapse} (\rho\partial_{\rho}\psi)}_{\bSobolev{0,-\alpha}(\Sigma)}^2\\
      & + 2\alpha\bangle*{\renormLapse \rho\partial_{\rho}\psi, \rho^{2\alpha}\psi}_{L^2(\Sigma)}
        .
    \end{split}
  \end{equation}
  Then we can complete the square, using the fact that
  \begin{equation*}
    \begin{split}
      \norm*{\sqrt{\renormLapse} (\rho\partial_{\rho}\psi)}_{\bSobolev{0,-\alpha}(\Sigma)}^2
      + 2\alpha\bangle*{\renormLapse \rho\partial_{\rho}\psi, \rho^{2\alpha}\psi}_{L^2(\Sigma)}
      ={}& \norm*{\sqrt{\renormLapse}(\rho\partial_{\rho}\psi + \psi)}_{\bSobolev{0,-\alpha}(\Sigma)}^2
           - \alpha^2\norm*{\sqrt{\renormLapse}\psi}_{\bSobolev{0,-\alpha}(\Sigma)}^2.
    \end{split}  
  \end{equation*}
  But then observe that, replacing $\psi$ by $\psi_{\ell\ge L}$, 
  \begin{equation*}
    \norm*{\nabla\psi_{\ell\ge L}}_{\bSobolev{0,-\alpha}(\Sigma)}^2  
    \ge L(L+1)\norm*{\psi_{\ell\ge L}}_{\bSobolev{0,-\alpha}(\Sigma)}^2.  
  \end{equation*}
  Recalling moreover the definition of $G$ in
  \zcref{eq:stationary-operator:G-ell:def}, we have that
  \begin{equation*}
    \renormLapse(r_{\EventHorizon}) = \frac{\Lambda r_{\EventHorizon}^2}{3}\frac{2}{G}. 
  \end{equation*}
  Thus, we see that if
  \begin{equation*}
    \alpha^2< \frac{2\left( L(L+1) + \frac{\Lambda r_{\EventHorizon}^2}{3} \right)}{1-2\Lambda r_{\EventHorizon}^2}, 
  \end{equation*}
  then
  \begin{equation*}
    L(L+1)\norm*{\psi_{\ell\ge 1}}_{\bSobolev{0,-\alpha}(\Sigma)}^2  
    + \bangle*{r^2V\psi, \rho^{2\alpha}\psi}_{L^2(\Sigma)}
    - \alpha^2\norm*{\sqrt{\renormLapse}\psi}_{\bSobolev{0,-\alpha}(\Sigma)}^2
    \gtrsim \norm*{\psi}_{\bSobolev{0, -\alpha}(\Sigma)}^2.
  \end{equation*}
  Moreover, since we are restricting to the condition where
  $r_{\EventHorizon}^2\Lambda < \frac{1}{2}$, we see that for any fixed
  $\alpha$, we can choose $L(L+1)$ sufficiently large such that
  \begin{equation*}
    L(L+1)\norm*{\psi_{\ell\ge 1}}_{\bSobolev{0,-\alpha}(\Sigma)}^2  
    + \bangle*{r^2V\psi, \rho^{2\alpha}\psi}_{L^2((\Sigma)}
    - \alpha^2\norm*{\sqrt{\renormLapse}\psi}_{\bSobolev{0,-\alpha}(\Sigma)}^2
    > \frac{L(L+1)}{2} \norm*{\psi}_{\bSobolev{0, -\alpha}(\Sigma)}^2.
  \end{equation*}

  Now, we observe that
  \begin{align*}
    \Re\bangle*{2\partial_{\tau}\partial_{\rho}\psi, - \rho^{2\alpha}\psi}_{L^2(\Sigma)}
    ={}& \Re \bangle*{2\ImagUnit\sigma \partial_{\rho}\psi, \rho^{2\alpha}\psi}_{L^2(\Sigma)}\\
    ={}& -2\Im\sigma\bangle*{\partial_{\rho}\psi, \rho^{2\alpha}\psi}_{L^2(\Sigma)}\\
    ={}&  -\Im\sigma\left(\int_{\Sigma}\partial_{\rho}\left( \rho^{2\alpha}\abs*{\psi}^2 \right)
         - \int_{\Sigma}2\alpha\rho^{2\alpha-1}\abs*{\psi}^2
         \right)\\
    ={}& \Im\sigma \int_{\Sigma\cap \EventHorizon}\rho^{2\alpha}\abs*{\psi}^2
         -  \Im\sigma \int_{\Sigma\cap \CosmologicalHorizon}\rho^{2\alpha}\abs*{\psi}^2
         + 2\Im\sigma\alpha\norm*{\psi}_{\bSobolev{0, -\frac{2\alpha-1}{2}}(\Sigma)}^2.
  \end{align*}
            
  Then, observe that
  \begin{align*}
    2h_{\mp}\partial_{\tau}\partial_{\rho}
    = 2\partial_{\tau}\partial_{\rho} + \bDiff^1\partial_{\tau}, \qquad
    c_{*}^2\partial_{\tau}^2 + h_{\mp}\left( \frac{2}{r} - \frac{r_{*}\partial_r\Upsilon}{2(1-c_{*}^2\Upsilon} \right)\partial_{\tau}
    \in \bDiff^1\partial_{\tau}.
  \end{align*}
  As a result, we have that
  \begin{align*}
    & \Re\bangle*{c_{*}^2\partial_{\tau}^2\psi
      - 2h_{\mp}\partial_{\tau}\partial_{\rho}\psi
     + h_{\mp}\left( \frac{2}{r} - \frac{r_{*}\partial_r\Upsilon}{2(1-c_{*}^2\Upsilon} \right)\partial_{\tau}\psi, \rho^{2\alpha}\psi}_{L^2(\Sigma)}\\
    ={}& \Re \bangle*{2\partial_{\tau}\partial_{\rho}\psi, -\rho^{2\alpha}\psi}_{L^2(\Sigma)}
         + O(\abs*{\sigma})\norm*{\psi}_{\bSobolev{1, -\alpha}(\Sigma)}^2\\
    ={}& \Im\sigma \int_{\Sigma\cap \EventHorizon}\rho^{2\alpha}\abs*{\psi}^2
         -  \Im\sigma \int_{\Sigma\cap \CosmologicalHorizon}\rho^{2\alpha}\abs*{\psi}^2
         + 2\Im\sigma\alpha\norm*{\psi}_{\bSobolev{0, -\frac{2\alpha-1}{2}}(\Sigma)}^2
         + O(\abs*{\sigma})\norm*{\psi}_{\bSobolev{1, -\alpha}(\Sigma)}^2. 
  \end{align*}
  We can then take $\alpha = \bRange+1 > 0$, $L$ sufficiently large, and
  $\abs*{\sigma}$ sufficiently small to directly see that
  \begin{align*}
    \norm*{\psi}_{\bSobolev{1, -(\bRange+1), -\frac{1}{2}}(\Sigma)}^2
    \lesssim
    \norm*{\bangle*{r^2\conformalWaveOp_{\Metric}\psi, \rho^{2(\bRange+1)}\psi}}_{L^2(\Sigma)}
    + \Im\sigma\norm*{\psi}_{L^2(\Sigma\cap \CosmologicalHorizon)}^2.
  \end{align*}
  Applying Cauchy-Schwarz then yields that
  \begin{align*}
    \norm*{\psi}_{\bSobolev{1, -(\bRange+1), -\frac{1}{2}}(\Sigma)}^2
    \lesssim
    \norm*{\conformalWaveOp_{\Metric}\psi}_{\bSobolev{0, -(\bRange+1)}(\Sigma)}^2
    + \Im\sigma\norm*{\psi}_{L^2(\Sigma\cap \CosmologicalHorizon)}^2.
  \end{align*}
  The conclusion then follows after renormalizing by $e^{-\ImagUnit\sigma\tau}$.
\end{proof}

We can now combine the Morawetz estimates and the redshift estimate
that we proved in the low-frequency regime.
\begin{corollary}
  \label{coro:morawetz-and-redshift:low-frequency}
  Let $\abs*{\sigma}\ll1$, then
  \begin{equation}
    \label{eq:combine-redshift-morawetz:low-frequency}
    \norm*{u}_{\bSobolev{1, \alpha}(\Sigma)}
    \lesssim \norm*{\widehat{\conformalWaveOp}_{\Metric}(\sigma)u}_{\bSobolev{0,-(\bRange + 1)}(\Sigma)}.
  \end{equation}
\end{corollary}
\begin{proof}
  We first decompose $\psi$ into spherical harmonics, 
  \begin{equation*}
    \psi = \psi_{\ell\le L} + \psi_{\ell>L}. 
  \end{equation*}
  Then, applying \zcref{prop:Check-Morawetz} to $\psi_{\ell\le L}$ and
  \zcref{lemma:morawetz:higher-order-spherical-modes} to
  $\psi_{\ell> L}$, we have that for some $\alpha= \alpha(L)$, $\alpha<\beta_-$, 
  \begin{equation*}
    \norm*{u}_{\bSobolev{1, \alpha}(\Sigma)}\lesssim \norm*{\widehat{\conformalWaveOp}_{\Metric}(\sigma)u}_{\bSobolev{0,-(\bRange + 1)}(\Sigma)}
    + \sqrt{\Im\sigma}\norm*{\psi}_{L^2(\Sigma\cap \CosmologicalHorizon)}. 
  \end{equation*}
  Using also~\zcref{prop:redshift-main}, we see that
  \begin{equation}
    \label{eq:combine-redshift-morawetz:low-frequency:aux}
    \norm*{\psi}_{\bSobolev{1, \alpha}(\Sigma)}
    + \norm*{\psi}_{L^2(\Sigma\cap\CosmologicalHorizon)}
    \lesssim \norm*{\widehat{\conformalWaveOp}_{\Metric}(\sigma)\psi}_{\bSobolev{0,-(\bRange + 1)}(\Sigma)}
    + \sqrt{\Im\sigma}\norm*{\psi}_{L^2(\Sigma\cap \CosmologicalHorizon)}. 
  \end{equation}
  Then setting $\abs*{\sigma}\ll 1$ sufficiently small, we see that
  \begin{equation*}
    C\sqrt{\Im\sigma}\norm*{\psi}_{L^2(\Sigma\cap \CosmologicalHorizon)}
    < \frac{1}{2}\norm*{\psi}_{L^2(\Sigma\cap\CosmologicalHorizon)}, 
  \end{equation*}
  where $C$ is the implicit constant in
  \zcref{eq:combine-redshift-morawetz:low-frequency:aux}, and then
  \zcref{eq:combine-redshift-morawetz:low-frequency} follows
  immediately. 
\end{proof}

\subsubsection{Morawetz for high frequency}

At high frequency, we are in the region of phase space which genuinely
sees trapping and where one faces genuine derivative loss. We remark
that while the derivative loss in general can be substantially
sharpened \cite{dyatlovSpectralGapsNormally2016}, since in this paper
we are not concerned with tracking regularity, we allow ourselves a
full derivative loss.

The goal of this section will be to prove the following Morawetz estimate.
\begin{proposition}
  \label{prop:Morawetz:high-frequency:nontrapping}
  For $\Im\sigma\ge 0$, $\varepsilon_0\ll1$,
  \begin{equation*}
    \renormLapse(r_{\EventHorizon})s  > \frac{1}{2},
  \end{equation*}
  we have that
  \begin{equation}
    \label{eq:morawetz:high-frequency}
    \begin{split}
      \norm*{\sigma u}_{\semiclassicalSobolev{s, \beta_-}{\abs*{\sigma}^{-1}}(\Sigma_{\rho\le \rho(\rTrap/2)})}
      + \norm*{u}_{\semiclassicalSobolev{s, \beta_-}{\abs*{\sigma}^{-1}}(\Sigma)}
      &\lesssim \norm*{\widehat{\conformalWaveOp}_{\Metric}(\sigma)u}_{\semiclassicalSobolev{s, \beta_-}{\abs*{\sigma}^{-1}}(\Sigma)}
        + e^{\frac{C}{\rho_0}}\norm*{\HprVF u}_{\semiclassicalSobolev{s, -\bRange}{\abs*{\sigma}^{-1}}(\Sigma_{\rho\le \rho_0})}.
\end{split}      
  \end{equation}
\end{proposition}

We begin with analyzing the relevant bulk terms in the Morawetz estimate.
\begin{lemma}
  \label{lemma:nontrapping-Morawetz}
  Let $\check{\psi} = \frac{\psi}{\blowingupStationarySol_0}$, where
  $\blowingupStationarySol_0$ is as defined in
  \zcref{eq:blowingupStationarySol:def}.  Fix $C>0$. Then there exists
  a choice of $f$ and $E>0$ such that
  \begin{equation}
    \label{eq:nontrapping-Morawetz}
    \begin{split}
      \mathfrak{K}[f, h, v](\check{\psi})
      \vcentcolon={} & - r^2 \left(
                       \frac{f}{r^2} \right)'|\HprVF\check{\psi}|^2
                       + \frac{r^2}{2}\left( \frac{\Upsilon}{r^2} \right)' f \abs*{\ns\check{\psi}}^2
                       +\frac{1}{2} \left[ \frac{2\Lambda}{3} f \Upsilon' + \frac{1}{2} \frac{d}{dr} \left( \Upsilon \left(\frac{\Upsilon f'}{2r^2}\right)'  \right)   \right]  \abs*{\check{\psi}}^2  \\
                     & + h\Lagrangian[\check{\psi}]
                       - \frac{1}{2}\Box_{\Metric}h \abs*{\check{\psi}}^2
                       + ( \HprVF v +   \Upsilon' v ) \abs*{\check{\psi}}^2+ 2v \check{\psi} \HprVF \check{\psi}
      \\
      \gtrsim{}& e^{C(r-\rTrap)^2}\left( C\abs*{\HprVF \check{\psi}}^2 - H(\rho_0-\rho)\rho^{-1}\abs*{\HprVF\check{\psi}}^2
                 + (r-\rTrap)^2\left( \rho\abs{\ns\check{\psi}}^2 + \abs*{T\check{\psi}}^2 
                 - E \abs*{\check{\psi}}^2 \right)
                 \right).
    \end{split}     
  \end{equation}
\end{lemma}
\begin{proof}
  We choose $f(r) \vcentcolon= - e^{C(r-\rTrap)^2}(r-\rTrap)$, where
  $C>0$ large enough to be determined, and $h_0 = \frac{1}{2}f'(r)$.
  We first analyze the top-order bulk terms in \zcref{prop:Morawetz:IbP:unchecked}. 
  Given relation
  \zcref{eq:Trapping-relation} we compute
  \begin{align*}
    \frac{r^2}{2} \left( \frac{\Upsilon}{r^2} \right)'f = - \frac{r^2}{2} \frac{2(r-r_{\EventHorizon})}{r^5}(r-\rTrap) f = \frac{(r-r_{\EventHorizon})}{r^3}(r-\rTrap)^2 e^{C(r-\rTrap)^2} .
  \end{align*}
  Next, for the $\HprVF-$bulk coefficient we have
  \begin{align*}
    -r^2  \left( \frac{f'}{r^2} - \frac{2f}{r^3} \right)
    ={} & -f' + \frac{2f}{r^3} = e^{C(r-\rTrap)^2} \left( 2C (r-\rTrap)^2 - \frac{2}{r}(r-\rTrap) + 1  \right)\geq_{C} e^{C(r-\rTrap)^2}. 
  \end{align*}
  Notice that near $\EventHorizon$, 
  $\frac{w_0'}{w_0}\sim \rho^{-1}$ is the dominant term.
  Nevertheless, if we fix $\rho_0$, then
  observe that for $\rho >\rho_0$, we can choose $C$ sufficiently
  large so that 
  \begin{equation*}
    C(r-\rTrap)^2+1 >  -2\frac{w_0'}{w_0}(r-\rTrap).
  \end{equation*}
  In particular, this can be done by choosing $C\gg \rho_0^{-2}$.

  To recover the $T$-derivative, we consider a small Lagrangian multiplier
   \begin{equation*}
    h_1= \delta_1 (r-\rTrap)^2(r-r_{\EventHorizon})^2(r-r_{\CosmologicalHorizon})
    = - \delta_1(r-\rTrap)^2 \frac{3\Upsilon}{\Lambda(r-r_-)}.
  \end{equation*}
  Then we have that
  \begin{equation*}
    \begin{split}
      h_1\Lagrangian[\check{\psi}] ={}& \delta_1(r-\rTrap)^2 \frac{3}{\Lambda(r-r_-)}\left(
                                        \abs*{T\check{\psi}}^2 - \abs*{\HprVF\check{\psi}}^2 -\Upsilon \abs*{\ns\check{\psi}}^2 
                                        \right)      
                                ,
    \end{split}
  \end{equation*}
  and 
  \begin{equation*}
    \Box_{\Metric}h_1 \in \conormalSpace{2, 0}(\Sigma).
  \end{equation*}
  Finally, it remains to gain control of the $L^2$-term at
  trapping. To this end, we add an additional lower-order correction,
  choosing
  \begin{equation*}
    v_1 = c\chi\Upsilon^{-1}(r-\rTrap), 
  \end{equation*}
  where $\chi$ is a smooth bump function that is identically 1 in a
  neighborhood of $r=\rTrap$ and compactly supported away from the
  event and cosmological horizons, and $c\in \Real_+$.

  The conclusion in \zcref{eq:nontrapping-Morawetz} then follows by
  taking $\delta_1$ sufficiently small, $c$ and $C$ sufficiently large. 
\end{proof}

\begin{corollary}
  \label{coro:nontrapping-estimate:boundary}
  Denoting by
  \begin{equation*}
    \begin{split}
      \mathfrak{J}[f, h, v](\check{\psi})
      \vcentcolon={} \int_{\Sigma}\bigg[{}& h_{\mp}\frac{f}{2}\left(
                      \Upsilon|X\check{\psi}|^2 - c_{*}^2 |T\check{\psi}|^2 - \abs*{\ns\check{\psi}}^2 \right)
                      - c_{*}^2\Upsilon f T\check{\psi} X\check{\psi}\\
                                          &  - \frac{h}{\Upsilon}\check{\psi} T\check{\psi} \mp \sqrt{1-c_{\star}^2\Upsilon} \left( \frac{h}{\Upsilon}\check{\psi} \HprVF\check{\psi} - \frac{1}{2}  \left( \frac{h}{r^2}\right)'\abs*{\check{\psi}}^2   \right)
                                          +  h_{\mp} v \abs*{\check{\psi}}^2
                      \bigg],
    \end{split}    
  \end{equation*}
  we have that for For $f, h, v$ as chosen in
  \zcref{lemma:nontrapping-Morawetz}, and
  $\check{\psi} = e^{-\ImagUnit\sigma\tau}\check{u}(x)$, there exists
  some $C>0$ such that
  \begin{equation*}
    \begin{split}
      \mathfrak{J}[f, h,v](\check{\psi})
      \lesssim \norm*{\conformalWaveOp_{\Metric}\psi}_{\bSobolev{0, \beta_-}(\Sigma)}\norm*{(r-\rTrap)\psi}_{\bSobolev{0, \beta_-}(\Sigma)}
         + \mathfrak{K}[f, h,v](\check{\psi})
           + \norm*{(r-\rTrap)\check{\psi}}_{L^2(\Sigma)}^2.
    \end{split}    
  \end{equation*}
\end{corollary}
\begin{proof}
  Observe that the only terms that are not immediately controlled by
  $\mathfrak{K}[f,h,v]$ and the allowed lower-order term are
  \begin{equation*}
    \int_{\mathring{\Sigma}}h_{\mp}\frac{f}{2}
    \left( \Upsilon|X\check{\psi}|^2 - c_{*}^2 |T\check{\psi}|^2 - \abs*{\ns\check{\psi}}^2 \right),
  \end{equation*}
  where $\mathring{\Sigma}$ is a neighborhood of $\rTrap$. Observe
  that outside of $\mathring{\Sigma}$ and away from the horizons,
  $\mathfrak{K}[f, h, v]$ is coercive at top order, so it already controls
  \begin{equation*}
    \int_{\Sigma\backslash\mathring{\Sigma}}h_{\mp}\frac{f}{2}
    \left( \Upsilon|X\check{\psi}|^2 - c_{*}^2 |T\check{\psi}|^2 - \abs*{\ns\check{\psi}}^2 \right).
  \end{equation*}
  We then use the fact that the problematic term has integrand almost
  a Lagrangian, to write that
  \begin{equation*}
    \begin{split}
      \bangle*{\conformalWaveOp_{\Metric}\check{\psi}, h_{\mp}\frac{f}{2}\check{\psi}}_{L^2(\mathring{\Sigma})}
      ={}& \int_{\mathring{\Sigma}}h_{\mp}\frac{f}{2}
           \left( \Upsilon|X\check{\psi}|^2 - c_{*}^2 |T\check{\psi}|^2 - \abs*{\ns\check{\psi}}^2 \right)
           + O\left(\mathfrak{K}[f, h,v](\check{\psi})\right)
           + \norm*{\check{\psi}}_{L^2(\Sigma)}^2
           . 
    \end{split} 
  \end{equation*}
  On the other hand, using the equation for $\check{\psi}$ in
  \zcref{eq:wave-eqn:psi-renormalized}, we have that
  \begin{equation*}
    \conformalWaveOp_{\Metric}\check{\psi}
    = \blowingupStationarySol_0^{-1}\conformalWaveOp_{\Metric}\psi
    - \blowingupStationarySol_0^{-1}\partial_r\blowingupStationarySol_0\HprVF\check{\psi},
  \end{equation*}
  so in fact, using a cutoff, we have that 
  \begin{equation*}
    \begin{split}
      & \int_{\mathring{\Sigma}}h_{\mp}\frac{f}{2}
        \left( \Upsilon|X\check{\psi}|^2 - c_{*}^2 |T\check{\psi}|^2 - \abs*{\ns\check{\psi}}^2 \right)
        \\
      \lesssim{}& \norm*{\conformalWaveOp_{\Metric}\psi}_{\bSobolev{0, \beta_-}(\Sigma)}\norm*{f\psi}_{\bSobolev{0, \beta_-}(\Sigma)}
         + \mathfrak{K}[f, h,v](\check{\psi})
           + \norm*{(r-\rTrap)\check{\psi}}_{L^2(\Sigma)}^2
           , 
    \end{split}
  \end{equation*}
  as desired.
\end{proof}

We can now conclude the proof of \zcref{prop:Morawetz:high-frequency:nontrapping}.
\begin{proof}
  We show explicitly the proof of
  \zcref{prop:Morawetz:high-frequency:nontrapping} for $s=1$. The
  higher-order estimates follow via a standard commutation argument
  using $\rho\partial_{\rho}$ at the event horizon, the enhanced
  redshift estimates at the cosmological horizon, and the elliptic
  nature of the stationary operator in $b$-Sobolev spaces.
  
  We first observe that due to the vanishing of $\Upsilon$ on the horizons,
  \begin{align*}
    &\int_{r_{\EventHorizon}}^{r_{\CosmologicalHorizon}}\int_{\Sphere^2}X\left(
      \frac{f}{2}|\HprVF\check{\psi}|^2+ \frac{f}{2}|T\check{\psi}|^2 - \frac{1}{2} f \Upsilon \abs*{\ns\check{\psi}}^2
      + h\check{\psi} \HprVF\check{\psi}
      -  \frac{\Upsilon r^{2}}{2} \left( \frac{h}{r^2}\right)' \abs*{\check{\psi}}^2 
      \right)\\
    ={}& \frac{1}{2}\evalAt*{\int_{\Sphere^2}\abs*{\HprVF\check{\psi}}^2 + \abs*{T\check{\psi}}^2}^{r=r_{\CosmologicalHorizon}}_{r=r_{\EventHorizon}}\\
    ={}& \evalAt*{\int_{\Sphere^2} f\abs*{T\check{\psi}}^2}^{r=r_{\CosmologicalHorizon}}_{r=r_{\EventHorizon}}
    \ge{} -\evalAt*{\int_{\Sphere^2} f\abs*{T\check{\psi}}^2}_{r=r_{\EventHorizon}}.
  \end{align*}
  We now divide the proof into two cases:
  $\Im\sigma \in [0, \varepsilon_0)$, where $\varepsilon_0\ll1$, or
  $\Im\sigma \in [\varepsilon_0, 1]$.

  If $\Im\sigma \in [0, \varepsilon_0)$, then using
  \zcref{eq:Morawetz:IbP:checked}, with the choices of $f, h, v$ taken
  above and adding a large amount of
  \zcref{eq:Killing-energy-estimate:checked:horizon} (and potentially
  increasing $C$) allows us to deduce that
  \begin{equation*}
    \begin{split}
      & \int_{\Sigma}e^{C(r-\rTrap)^2}\left( C\abs*{\HprVF \check{\psi}}^2 - H(\rho_0-\rho)\rho^{-1}\abs*{\HprVF\check{\psi}}^2
                 + (r-\rTrap)^2\left( \rho\abs{\ns\check{\psi}}^2 + \abs*{T\check{\psi}}^2 
                 - E \abs*{\check{\psi}}^2 \right)
        \right) \\
      & + T\left(\mathfrak{J}{f, h, v}[\check{\psi}]\right)\\
      \lesssim{}& \int_{\Sigma}\blowingupStationarySol_0^{-1}\conformalWaveOp_{\Metric}\psi\left(-e^{C(r-\rTrap)^2}(r-\rTrap)\HprVF\check{\psi}  + C_1T\check{\psi}\right).
    \end{split}
  \end{equation*}
  Using $\psi=e^{-\ImagUnit\sigma\tau}u(x)$, $0\le \Im\sigma\ll 1$,
  $\abs*{\sigma}\gg1$, and \zcref{coro:nontrapping-estimate:boundary},
  we then have that
  \begin{equation*}
    \norm*{u}_{\semiclassicalSobolev{0, \beta_{-}}{\abs*{\sigma}^{-1}}(\Sigma)}
    \lesssim \norm*{\widehat{\conformalWaveOp}_{\Metric}(\sigma)u}_{\semiclassicalSobolev{0, \beta_{-}}{\abs*{\sigma}^{-1}}(\Sigma)}
    + e^{\frac{C}{\rho_0}}\norm*{u}_{\semiclassicalSobolev{1, -\bRange}{\abs*{\sigma}^{-1}}(\Sigma)}.
  \end{equation*}

  If on the other hand, $\Im\sigma > \varepsilon_0$, we apply
  \zcref{prop:Killing-energy-estimate:checked}, and add a small amount of \zcref{eq:redshift:horizon}, which yields that for
  $\psi=e^{-\ImagUnit\sigma\tau}u(x)$, $\Im\sigma\ge \varepsilon_0$, 
  \begin{equation*}
\norm*{u}_{\semiclassicalSobolev{1, \beta_-}{\abs*{\sigma}^{-1}}(\Sigma)}
    \lesssim \norm*{\bangle*{\widehat{\conformalWaveOp}_{\Metric}(\sigma)u, \sigma u}_{L^2(\Sigma)}}
    + \norm*{\rho^{-1}\HprVF u}_{\bSobolev{0,\beta_-}(\Sigma)}^{\frac{1}{2}}\norm*{Tu}_{\bSobolev{0,\beta_-}(\Sigma)}^{\frac{1}{2}}
    + \abs*{\sigma}^{-1}\norm*{u}_{\semiclassicalSobolev{0, \beta_-}{\abs*{\sigma}^{-1}}(\Sigma)}
    .
  \end{equation*}
  Taking $\abs*{\sigma}\gg1$ then yields the desired conclusion. 
\end{proof}

\subsection{Analysis of the zero-frequency resolvent}
\label{sec:zero-freq}
In this section, we prove estimates for the zero-frequency
resolvent. We note that while we use a different renormalization from
\cite{gajicLatetimeAsymptoticsGeometric2023}, the resulting estimates
are largely equivalent.  We also remark that these are the template for the
low-frequency resolvent estimates proven in \zcref{sec:low-freq} but
are substantially easier.

\begin{theorem}
  \label{thm:invertiblity-zero-resolvent}
  For $\ell\in (-\bRange, \bRange)$, we have that
  \begin{equation*}
    \norm*{u}_{\bSobolev{s, \ell}(\Sigma_{\rho\le \rho_0})}
    \lesssim \norm*{\widehat{\conformalWaveOp}_{\Metric}(0)u}_{\bSobolev{s, \ell}(\Sigma_{\rho\le \rho_0})}.
  \end{equation*}
\end{theorem}

In particular, using the Sobolev embedding in
\zcref{eq:Sobolev-embedding} gives
\begin{equation}
  \label{eq:inverse-conformal-wave-mapping:zero-freq}
  \widehat{\conformalWaveOp}_{\Metric}(0)^{-1}: \conormalSpace{\alpha}(\Sigma)\to \conormalSpace{\alpha-}(\Sigma), \qquad
  \alpha\in \left(\beta_-, \beta_+ \right).
\end{equation}
\begin{proof}[Proof of \zcref{thm:invertiblity-zero-resolvent}]
  Using \zcref{eq:X-T-multiplier-estimate-for-checked}, but with
  the additional assumption that $\check{\psi}$ is stationary and
   supported in $\Sigma_{\rho\le \rho_0}$, we have that
  \begin{align*}
    \Re\bangle*{\rho^{\alpha}\partial_{\rho}\check{\psi}, r^2\vanishingStationarySol_0\widehat{\conformalWaveOp}_{\Metric}(0)\psi}_{L^2(\Sigma_{\rho\le \rho_0})}
    \gtrsim{}& \int_{\Sigma_{\rho\le \rho_0}}\vanishingStationarySol_0^2\renormLapse \rho^{\alpha-1}\left( 1 + \frac{\rho\partial_{\rho}\vanishingStationarySol_0}{\vanishingStationarySol_0} - \frac{\alpha}{2} \right)\abs*{\rho\partial_{\rho}\check{\psi}}^2\\
    & + \int_{\Sigma_{\rho\le \rho_0}}\frac{r^2}{2}(\rho^{\alpha}\vanishingStationarySol_0)'\abs*{\ns \check{\psi}}^2.
  \end{align*}
  Then, for $\alpha\in (-2\bRange, 2\bRange+2)$, and $\rho_0\ll1$
  sufficiently small, we have that
  \begin{equation*}
    \norm*{\psi}_{\bSobolev{1, -\frac{\alpha-1}{2}}(\Sigma_{\rho\le \rho_0})}
    \lesssim{} \norm*{\widehat{\conformalWaveOp}_{\Metric}(0)\psi}_{\bSobolev{0, -\frac{\alpha-1}{2}}(\Sigma_{\rho\le \rho_0})}.
  \end{equation*}
  A standard approximation argument as before yields the result for
  $\psi\in \bSobolev{1, -\frac{\alpha-1}{2}}(\Sigma_{\rho\le
    \rho_0})$. A standard commutation and interpolation argument then
  extends the result to
  $\psi\in \bSobolev{s, -\frac{\alpha-1}{2}}(\Sigma_{\rho\le
    \rho_0})$, $s\ge 1$. 
\end{proof}
Observe that by the Sobolev embedding in \zcref{eq:Sobolev-embedding},
we have that
\begin{equation}
  \label{eq:stationary-operator:invertibility}
  \widehat{\conformalWaveOp}_{\Metric}(0)^{-1}:\conormalSpace{\alpha}(\Sigma) \to \conormalSpace{\alpha-}(\Sigma),\qquad \alpha\in (\beta_-, \beta_+). 
\end{equation}

\section{Analysis of the low-frequency resolvent}
\label{sec:low-freq}

In this section, we will prove the following low-frequency estimate. 

\begin{proposition}
  \label{prop:low-freq-resolvent}
  For $\Im\sigma\ge 0$, $\abs*{\sigma}\ll1$, $\rho_0\ll 1$, and for
  \begin{equation*}
        \ell < \frac{1}{2},\qquad
    \beta_+ +\ell + s\renormLapse(r_{\EventHorizon})  > - \frac{1}{2},\qquad
    \ell-\nu \in (-\bRange, \bRange), 
  \end{equation*}
  where $\bRange$ is as defined in \zcref{def:indicial-roots}, 
  \begin{equation}
    \label{eq:prop:low-freq-resolvent}
    \norm*{(\rho+\abs*{\sigma})^{\nu}u}_{\bSobolev{s, \ell}(\Sigma)}
    \lesssim
    \norm*{(\rho+\abs*{\sigma})^{\nu-1}\widehat{\conformalWaveOp}_{\Metric}(\sigma)u}_{\bSobolev{s, \ell-1}(\Sigma)}.
  \end{equation}
\end{proposition}

We first introduce a slightly weaker version of
\zcref{prop:low-freq-resolvent}.
\begin{lemma}
  \label{lemma:low-freq-resolvent:up-to-lot}
  For $\sigma, \rho_0, \ell, \nu$ as in \zcref{prop:low-freq-resolvent}
  \begin{equation*}
    \begin{split}
      \norm*{(\rho+\abs*{\sigma})^{\nu}u}_{\bSobolev{s, \ell}(\Sigma)}
            \lesssim{}& \norm*{(\rho+\abs*{\sigma})^{\nu-1}\widehat{\conformalWaveOp}_{\Metric}(\sigma)u}_{\bSobolev{s, \ell-1}(\Sigma)}
          + \norm*{(\rho+\abs*{\sigma})^{\nu}u}_{\bSobolev{s-1, \ell}(\Sigma)}.
    \end{split}    
  \end{equation*}
\end{lemma}

We show that \zcref{lemma:low-freq-resolvent:up-to-lot} implies \zcref{prop:low-freq-resolvent}.
\begin{proof}[Proof of \zcref{prop:low-freq-resolvent} given \zcref{lemma:low-freq-resolvent:up-to-lot}]
  Assume for the sake of contradiction that
  \zcref{prop:low-freq-resolvent} is not true. Then there exist some
  sequence of $(\sigma_k, u_k)$ such that  
  \begin{equation*}
    \sigma_k\to 0,\qquad
    \norm*{(\rho+\abs*{\sigma_k})^{\nu}u_k}_{\bSobolev{s, \ell}(\Sigma)}
        = 1,\qquad
    \norm*{(\rho+\abs*{\sigma_k})^{\nu-1}\widehat{\conformalWaveOp}_{\Metric}(\sigma_k)u_k}_{\bSobolev{s-1, \ell}(\Sigma)}\to 0. 
  \end{equation*}
        Then, using the fact that the inclusions
  $\bSobolev{s, \ell}(\Sigma)\to \bSobolev{s-1,\ell}(\Sigma)$ are
  compact, we can choose some subsequence $u_k$ such that for some
  $v\in \bSobolev{s, \ell}(\Sigma)$,
  \begin{equation*}
    \lim_{k\to \infty} (\rho+\abs*{\sigma_k})^{\nu}u_k = v,\qquad 
    \norm*{(\rho+\abs*{\sigma_k})^{\nu}u_k - v}_{\bSobolev{s-1,\ell}(\Sigma)} \to 0. 
  \end{equation*}
  Moreover, since  we are assuming \zcref{lemma:low-freq-resolvent:up-to-lot} holds, we see that
  \begin{equation*}
    \liminf\norm*{(\rho+\abs*{\sigma_k})^{\nu}u_k}_{\bSobolev{s-1, \ell}(\Sigma)} > 0.
  \end{equation*}
  Note that this in particular implies that $v\neq 0$.

  Next, observe that
  \begin{align*}
    & (\rho+\abs*{\sigma_k})^{\nu-1}\widehat{\conformalWaveOp}_{\Metric}(\sigma_k)u_k
    - \rho^{\nu-1}\widehat{\conformalWaveOp}_{\Metric}(0)\rho^{-\nu}v\\
    ={}& (\rho+\abs*{\sigma_k})^{\nu-1}\left( \widehat{\conformalWaveOp}_{\Metric}(\sigma_k) - \widehat{\conformalWaveOp}_{\Metric}(0) \right)\left(
         (\rho+\abs*{\sigma_k})^{-\nu}((\rho+\abs*{\sigma_k})^{\nu}u_{k})
         \right)\\
       & + (\rho+\abs*{\sigma_k})^{\nu-1}\widehat{\conformalWaveOp}_{\Metric}(0)(\rho+\abs*{\sigma_k})^{-\nu}\left( (\rho+\abs*{\sigma_k})^{\nu}u_k-v  \right)\\
       &  + (\rho+\abs*{\sigma_k})^{\nu-1}\widehat{\conformalWaveOp}_{\Metric}(0)\left((\rho+\abs*{\sigma_k})^{-\nu} - \rho^{-\nu}\right)v\\
    & +\left((\rho+\abs*{\sigma_k})^{\nu-1}-\rho^{\nu-1}\right) \widehat{\conformalWaveOp}_{\Metric}(0)\rho^{-\nu}v.
  \end{align*}

  Now we see that
  \begin{enumerate}
  \item $\widehat{\conformalWaveOp}_{\Metric}(\sigma_k) \to
    \widehat{\conformalWaveOp}_{\Metric}(0)$ in
    $\mathcal{L}(\bSobolev{s, \ell}(\Sigma), \bSobolev{s-2,
      \ell-1}(\Sigma))$
  \item $(\rho+\abs*{\sigma_k})^{\nu}u_k\to v$ in $\bSobolev{s-1, \ell}(\Sigma)$,
  \item $(\rho+\abs*{\sigma_k})^{-\nu} \to \rho^{-\nu}$ in $\mathcal{L}\left( \bSobolev{s,\ell}(\Sigma), \bSobolev{s,\ell-\nu}(\Sigma) \right)$
  \item $(\rho+\abs*{\sigma_k})^{\nu-1} \to \rho^{\nu-1}$ in $\mathcal{L}\left( \bSobolev{s-2,\ell-\nu}(\Sigma), \bSobolev{s,\ell-1}(\Sigma) \right)$
  \item $ (\rho+\abs*{\sigma_k})^{\nu-1}\widehat{\conformalWaveOp}_{\Metric}(\sigma_k)u_k\to 0$ in $\bSobolev{s-2, \ell-2}(\Sigma)$.
  \end{enumerate}
  As a result, we have, taking the limit in $\bSobolev{s-2, \ell-2}(\Sigma)$ of the equation above, that
  \begin{equation*}
    \conformalWaveOp_{\Metric}(\sigma)(\rho^{-\nu}v) = 0, \qquad \rho^{-\nu}v \in \bSobolev{s, \ell-\nu}(\Sigma),
  \end{equation*}
  which is a contradiction of \zcref{lemma:stationary-solution-properties}. 
\end{proof}

\subsection{Singular analysis near each boundary of $\resolvedSpaceTotal$}

In this section, we analyze the behavior of the resolvent in a region
close to $\bfResSpace$, a region close to $\zfResSpace$, and a region
close to $\tfResSpace$ but away from $\bfResSpace$ and
$\zfResSpace$.   
\subsubsection{Analysis at $\bfResSpace$}

The main objective of this section is to prove the following lemma.
\begin{lemma}
  \label{lemma:low-freq-resolvent:up-to-lot:bf}
  \zcref{lemma:low-freq-resolvent:up-to-lot} holds for $u$ with
  support in $\widehat{\rho}\ll1$ sufficiently small.
  \end{lemma}

We observe that the analysis of the low-frequency behavior near
$\bfResSpace$ is the most delicate. We begin by proving an specific
case of the low-frequency estimate in
\zcref{eq:prop:low-freq-resolvent} with a restricted range of
$\ell-\nu$.
We will then show that this preliminary estimate actually extends to
imply \zcref{lemma:low-freq-resolvent:up-to-lot:bf}. We note that this
process makes use of the sink-source radial point structure at the
degenerate horizon and requires that we take a (potentially) large
number of derivatives.
\begin{lemma}
  \label{lemma:low-freq:bf:commuted-estimate:gamma=0}
  Near $\bfResSpace$, for $u$ supported in
  $\abs*{\rho}+\abs*{\sigma} + \widehat{\rho}\ll1$ sufficiently small
  and for
  \begin{equation*}
    \beta_++ \ell + s\renormLapse(r_{\EventHorizon}) > -\frac{1}{2},\qquad
        \ell < \frac{1}{2},
  \end{equation*}
  we have that
  \begin{equation*}
    \norm*{u}_{\bSobolev{s+1, \ell}(\Sigma)}
    + \norm*{(\rho+\abs*{\sigma})u}_{\bSobolev{s, \ell}(\Sigma)}
    \lesssim \norm*{\widehat{\conformalWaveOp}_{\Metric}(\sigma)u}_{\bSobolev{s, \ell-1}(\Sigma)}
    + \norm*{u}_{\bSobolev{s, \ell}(\Sigma)}
    .
  \end{equation*}
\end{lemma}
Before proving \zcref{lemma:low-freq:bf:commuted-estimate:gamma=0}, we
first show how the weights in $(\rho+\abs*{\sigma})$ can be relaxed in
\zcref{lemma:low-freq:bf:commuted-estimate:gamma=0}.

\begin{corollary}
  \label{coro:low-freq:bf:commuted-estimate:final}
  If we have that for some $(\ell, \nu_{*})$ we have that
  \begin{equation*}
    \norm*{(\rho+\abs*{\sigma})^{\nu_{*}}u}_{\bSobolev{s, \ell}(\Sigma_{\rho\le \rho_0})}
    \lesssim \norm*{(\rho+\abs*{\sigma})^{\nu_{*}-1}\widehat{\conformalWaveOp}_{\Metric}(\sigma)u}_{\bSobolev{s, \ell-1}(\Sigma_{\rho\le \rho_0})}.
  \end{equation*}
  then for any $\nu  $,
  \begin{equation*}
    \norm*{(\rho+\abs*{\sigma})^{\nu}u}_{\bSobolev{s, \ell}(\Sigma_{\rho\le \rho_0})}
    \lesssim \norm*{(\rho+\abs*{\sigma})^{\nu-1}\widehat{\conformalWaveOp}_{\Metric}(\sigma)u}_{\bSobolev{s, \ell-1}(\Sigma_{\rho\le \rho_0})}.
  \end{equation*}
\end{corollary}

\begin{proof}
  Using the assumptions, we see
  that for $\gamma\in \Real  $,
  \begin{align*}
    \abs*{\sigma}^{-\gamma}\norm*{(\rho+\abs*{\sigma})^{\nu_{*}+\gamma}u}_{\bSobolev{s, \ell}(\Sigma_{\rho\le \rho_0})}
    \lesssim{} \norm*{(\rho+\abs*{\sigma})^{\nu_{*}}u}_{\bSobolev{s, \ell}(\Sigma_{\rho\le \rho_0})}
    \lesssim{} \norm*{(\rho+\abs*{\sigma})^{\nu_{*}-1}\widehat{\conformalWaveOp}_{\Metric}(\sigma)u}_{\bSobolev{s, \ell-1}(\Sigma_{\rho\le \rho_0})}.
  \end{align*}
  As a result, we have that
  \begin{align*}
    \norm*{(\rho+\abs*{\sigma})^{\nu_{*}+\gamma}u}_{\bSobolev{s, \ell}(\Sigma_{\rho\le \rho_0})}
    \lesssim{}& \norm*{\abs*{\sigma}^{\gamma}(\rho+\abs*{\sigma})^{\nu_{*}-1}\widehat{\conformalWaveOp}_{\Metric}(\sigma)u}_{\bSobolev{s, \ell-1}(\Sigma_{\rho\le \rho_0})}\\
    \lesssim{}& \norm*{\abs*{\sigma}^{\gamma}(1+\widehat{\rho})^{\gamma}(\rho+\abs*{\sigma})^{\nu_{*}-1}\widehat{\conformalWaveOp}_{\Metric}(\sigma)u}_{\bSobolev{s, \ell-1}(\Sigma_{\rho\le \rho_0})}\\
    \lesssim{}& \norm*{(\rho+\abs*{\sigma})^{\nu_{*}-1+\gamma}\widehat{\conformalWaveOp}_{\Metric}(\sigma)u}_{\bSobolev{s, \ell-1}(\Sigma_{\rho\le \rho_0})},
  \end{align*}
  where we used the fact that for $\widehat{\rho}\ll1$, we have that
  $1+\widehat{\rho}\sim1$. The conclusion then follows by letting $\nu= \nu_{*}+\gamma$. 
\end{proof}

We now focus on how to prove
\zcref{lemma:low-freq:bf:commuted-estimate:gamma=0}. We begin by
proving \zcref{lemma:low-freq:bf:commuted-estimate:gamma=0} for
$s=0$. A standard commutation argument using
\zcref{prop:rho-d-rho-commutation:general} will then suffice for the 
general argument.
\begin{lemma}
  \label{lemma:low-freq:bulk:bf}
  For 
  \begin{equation}
    \label{eq:low-freq:bulk:bf:conditions}
    -2\beta_+<\alpha < 2 + 2\beta_+, \qquad
        \gamma\in [-1,0]    ,  \qquad
    \gamma+\beta=\alpha-2, \qquad \beta >0,
  \end{equation}
  and for $\check{\psi} = e^{-\ImagUnit\sigma \tau}\check{u}(x)$, where
  \begin{equation*}
    \Im\sigma \ge 0, \qquad \abs*{\sigma}\ll 1,\qquad \vanishingStationarySol_0\in \conormalSpace{\beta_+}(\Sigma), \qquad \beta_+ > 0,   \end{equation*}
  for any fixed $c>0$ we have that for $\widehat{\rho}\ll1$ sufficiently small,    
  \begin{equation}
    \label{eq:low-freq:bf:main-bulk}
    \begin{split}
      & \int_{\Sigma_{\rho\le \rho_0}}\rho^{\alpha+1}\vanishingStationarySol_0^2\renormLapse\left( 1+\rho \frac{X\vanishingStationarySol_0}{\vanishingStationarySol_0} -\frac{\alpha}{2} \right)|X\check{\psi}|^2
        +  c\beta \abs*{\sigma}^{\gamma}\rho^{\beta-1}r^2\vanishingStationarySol_0^2|T\check{\psi}|^2\\
      & + \Re\bangle*{\left(   c\beta \abs*{\sigma}^{\gamma}\rho^{\beta+1}\vanishingStationarySol_0^2\renormLapse + \rho^{\alpha}\left( \vanishingStationarySol_0^2r^2\right)' \right) T\check{\psi}, X\check{\psi}}_{L^2(\Sigma_{\rho\le \rho_0})}
      \\
      \gtrsim{}& \int_{\Sigma_{\rho\le \rho_0}}\rho^{\alpha-1}\vanishingStationarySol_0^2\abs*{\rho\partial_{\rho}\check{\psi}}^2
                 + \rho^{\beta-1}\left(\rho+ \abs*{\sigma}\right)^{2+\gamma}\abs*{\psi}^2
                 .
    \end{split}
  \end{equation}
  Moreover, we also have that 
  \begin{equation}
    \label{eq:low-freq:bf:main-boundary}
    \Re\int_{\Sigma_{\rho\le \rho_0}}T\left(
        \left( \frac{c}{2} \abs*{\sigma}^{\gamma}\rho^{\beta+2}\vanishingStationarySol_0^2 \renormLapse
        +\rho^{\alpha}r^2\vanishingStationarySol_0^2\right) |X\check{\psi}|^2
    \right)
    \ge \Im\sigma\int_{\Sigma_{\rho\le \rho_0}}\abs*{\sigma}^{\alpha-2}\widehat{\rho}^{\alpha-2}\vanishingStationarySol_0^2\abs*{\rho\partial_{\rho}\check{\psi}}^2.
  \end{equation}
\end{lemma}
\begin{remark}
  Observe that depending on the value of $\beta_+$, it is not clear
  that there exist $\alpha, \beta, \gamma$ satisfying the conditions
  in \zcref{eq:low-freq:bulk:bf:conditions}. For instance, consider
  when $\beta_+\ll1$, and $\alpha = \beta_++\delta$. Then there exist
  no combination of $\beta, \gamma$ satisfying the conditions in
  \zcref{eq:low-freq:bulk:bf:conditions}. This is the reason we are
  restricted to considering sufficiently regular solutions.
\end{remark}

\begin{proof}
  Since we are working with $\rho\le \rho_0$ sufficiently small, we
  will estimate primarily the top-order terms in \zcref{eq:low-freq:bf:main-bulk,eq:low-freq:bf:main-boundary}. 
  Since we are only considering a region supported away from
  $\zfResSpace$, we will work with $\widehat{\rho}$ and $\sigma$ as
  boundary-defining functions for $\bfResSpace$ and $\tfResSpace$
  respectively. Using $\widehat{\rho}$ and $\sigma$ and the exact form
  of $\check{\psi}$, we write that
  \begin{align*}
    & \rho^{\alpha-1} \vanishingStationarySol_0^2\renormLapse\left(
      1 + \rho\frac{X \vanishingStationarySol_0}{ \vanishingStationarySol_0}-\frac{\alpha}{2}
      \right)|\rho\partial_{\rho}\check{\psi}|^2
      + c\beta \rho^{\beta-1}\abs*{\sigma}^{\gamma}r^2 \vanishingStationarySol_0^2 |T\check{\psi}|^2 \\
     & +\left( c\beta \abs*{\sigma}^{\gamma}\rho^{\beta} \vanishingStationarySol_0^2\renormLapse
      +\rho^{\alpha-1}\left(  \vanishingStationarySol_0^2r^2 \right)'
      \right) \Re T\check{\psi}\overline{\rho\partial_{\rho}\check{\psi}}\\
    ={}& \rho^{\alpha-1}\vanishingStationarySol_0^2\renormLapse\left(
         1 + \rho\frac{X\vanishingStationarySol_0}{\vanishingStationarySol_0}-\frac{\alpha}{2}
         \right)|\rho\partial_{\rho}\check{\psi}|^2
         + |\beta|\rho^{\beta-1}r^2\vanishingStationarySol_0^2 |\sigma\check{\psi}|^2\\
    & + \frac{\Im\sigma}{\abs*{\sigma}}\left(
      c|\beta|\rho^{\beta+1}\vanishingStationarySol_0^2r^2\renormLapse
      + 2\rho^{\alpha}r^2w_{\ell}\partial_{\rho}\vanishingStationarySol_0 + \conormalSpace{\alpha+1}(\Sigma)
      \right) \widehat{\rho}^{-1}\check{\psi} \widehat{\rho}\partial_{\widehat{\rho}}\check{\psi}.
        \end{align*}

            Recalling that
  $\frac{\partial_{\rho}\vanishingStationarySol_0}{\vanishingStationarySol_0} =\beta_+\rho^{-1}$, we can
  write that
  \begin{align*}
    & \rho^{\alpha-1} \vanishingStationarySol_0^2\renormLapse\left(
      1 + \rho\frac{X \vanishingStationarySol_0}{ \vanishingStationarySol_0}-\frac{\alpha}{2}
      \right)|\rho\partial_{\rho}\check{\psi}|^2
      + c\beta \rho^{\beta-1}\abs*{\sigma}^{\gamma}r^2 \vanishingStationarySol_0^2 |T\check{\psi}|^2 \\
    & +\left( c\beta \abs*{\sigma}^{\gamma}\rho^{\beta} \vanishingStationarySol_0^2\renormLapse
      +\rho^{\alpha-1}\left(  \vanishingStationarySol_0^2r^2 \right)'
      \right) \Re T\check{\psi}\overline{\rho\partial_{\rho}\check{\psi}}\\
    ={}& \abs*{\sigma}^{\alpha-1}\widehat{\rho}^{\alpha-1} \vanishingStationarySol_0^2\renormLapse\left(
         1 + \beta_+-\frac{\alpha}{2}
         \right)|\rho\partial_{\rho}\check{\psi}|^2
         + c\beta \abs*{\sigma}^{\alpha-1}\widehat{\rho}^{\beta-1}r^2 \vanishingStationarySol_0^2 |\check{\psi}|^2\\
    & + \frac{2\Im\sigma}{\abs*{\sigma}}\abs*{\sigma}^{\alpha-1}\widehat{\rho}^{\alpha-2} r^2\beta_+ \vanishingStationarySol_0^2 \check{\psi} \widehat{\rho}\partial_{\widehat{\rho}}\check{\psi}
      + c\beta \frac{\Im\sigma}{\abs*{\sigma}}\widehat{\rho}^{\beta}\abs*{\sigma}^{\alpha-1}\vanishingStationarySol_0^2\renormLapse\check{\psi} \widehat{\rho}\partial_{\widehat{\rho}}\check{\psi}
      + \abs*{\sigma}^{\alpha-1}O(\widehat{\rho}^{\alpha-1}) \abs*{\check{\psi}}^2
      .
  \end{align*}
  Note that the first line is positive and the second line is sign
  indefinite. To alleviate this, we use integration by parts again to rewrite
    \begin{align*}
     &\frac{2\Im\sigma}{\abs*{\sigma}}\abs*{\sigma}^{\alpha-1}\widehat{\rho}^{\alpha-2} r^2\beta_+ \vanishingStationarySol_0^2 \check{\psi} \rho\partial_{\rho}\check{\psi}\\
    ={}& \partial_{\rho}\left(
         \frac{\Im\sigma}{\abs*{\sigma}}\abs*{\sigma}^{\alpha-1}\widehat{\rho}^{\alpha-2} r^2\beta_+ \vanishingStationarySol_0^2\abs*{\check{\psi}}^2
         \right)
         - r^2\Im\sigma\left(\rho^{\alpha-2}\left( \alpha-1+2\beta_+ \right) + \conormalSpace{\alpha-1}(\Sigma)\right)\vanishingStationarySol_0^2\abs*{\check{\psi}}^2.         
  \end{align*}

  Similarly, we have that
  \begin{align*}
    &\frac{2\Im\sigma}{\abs*{\sigma}}\widehat{\rho}^{\beta}\abs*{\sigma}^{\alpha-1}w_{\ell}^2\renormLapse\check{\psi} \widehat{\rho}\partial_{\widehat{\rho}}\check{\psi}\\
    ={}& \partial_{\rho}\left(
         \frac{\Im\sigma}{\abs*{\sigma}}\widehat{\rho}^{\beta}\abs*{\sigma}^{\alpha-1}w_{\ell}^2\renormLapse \abs*{\check{\psi}}^2
         \right)
         - \frac{\Im\sigma}{\abs*{\sigma}}(\beta + 2\beta_+)\abs*{\sigma}^{\alpha-1}\left( \widehat{\rho}^{\beta} + \conormalSpace{\beta+1,\infty}(\tfResSpace) \right)w_{\ell}^2\renormLapse
         \abs*{\check{\psi}}^2
         .
  \end{align*}
  Then, if $\gamma > -1$, we have that for
  $\widehat{\rho}\ll1$ sufficiently small,
  \begin{equation*}
    \begin{split}
      \abs*{\sigma}^{\alpha-1}\widehat{\rho}^{\alpha-2}\abs*{\psi}^2
      + \abs*{\sigma}^{\alpha-1}\widehat{\rho}^{\beta}\abs*{\psi}^2
      \lesssim \abs*{\sigma}^{\alpha-1}\widehat{\rho}^{\beta-1}\abs*{\psi}^2.
    \end{split}  
  \end{equation*}
            As a result, we in particular have that for $\rho\le \rho_0$ sufficiently small,   \begin{equation*}
    \begin{split}
      & \int_{\Sigma_{\rho\le \rho_0}}\rho^{\alpha-1}\vanishingStationarySol_0^2\renormLapse\left(
        1 + \rho\frac{X\vanishingStationarySol_0}{\vanishingStationarySol_0}-\frac{\alpha}{2}
        \right)|\rho\partial_{\rho}\check{\psi}|^2
        + c\beta \abs*{\sigma}^{\gamma}\rho^{\beta-1}r^2\vanishingStationarySol_0^2 |T\check{\psi}|^2 \\
      & +\Re\bangle*{\left( c\beta \abs*{\sigma}^{\gamma}\rho^{\beta}\vanishingStationarySol_0^2\renormLapse
        +\rho^{\alpha-1}\left( \vanishingStationarySol_0^2r^2 \right)'
        \right) T\check{\psi}, \rho\partial_{\rho}\check{\psi}}_{L^2(\Sigma_{\rho\le \rho_0})}\\
      \ge{}& \int_{\Sigma_{\rho\le \rho_0}}\rho^{\alpha-1}\vanishingStationarySol_0^2r^2\renormLapse\left(
             1 + \rho\frac{X\vanishingStationarySol_0}{\vanishingStationarySol_0}-\frac{\alpha}{2}
             \right)|\rho\partial_{\rho}\check{\psi}|^2
             + \frac{\beta }{2} \sigma^{\alpha-1}\widehat{\rho}^{\beta-1}r^2w_{\ell}^2\abs*{\check{\psi}}^2.
    \end{split}  
  \end{equation*}
  In particular, we have, using Hardy, that for $\alpha\in \left( 2\beta_+, 2+2\beta_+ \right)$,
  \begin{equation*}
    \begin{split}
      & \int_{\Sigma_{\rho\le \rho_0}}\rho^{\alpha-1}\vanishingStationarySol_0^2r^2\renormLapse\left(
        1 + \rho\frac{X\vanishingStationarySol_0}{\vanishingStationarySol_0}-\frac{\alpha}{2}
        \right)|\rho\partial_{\rho}\check{\psi}|^2
        + \frac{1}{\renormLapse}\beta \rho^{\beta-1}r^2\vanishingStationarySol_0^2 |T\check{\psi}|^2 \\
      & +\Re\bangle*{\left( \beta \abs*{\sigma}^{\gamma}\rho^{\beta}\vanishingStationarySol_0^2\renormLapse
        +\rho^{\alpha-1}\left( \vanishingStationarySol_0^2r^2 \right)'
        \right) T\check{\psi}, \rho\partial_{\rho}\check{\psi}}_{L^2(\Sigma_{\rho\le \rho_0})}\\
      \ge{}& \int_{\Sigma_{\rho\le \rho_0}}\rho^{\alpha-1}\vanishingStationarySol_0^2r^2\renormLapse\left(
             1 + \rho\frac{X\vanishingStationarySol_0}{\vanishingStationarySol_0}-\frac{\alpha}{2}
             \right)|\rho\partial_{\rho}\check{\psi}|^2
             + \frac{\beta }{2} \sigma^{\alpha-1}\widehat{\rho}^{\beta -1}r^2w_{\ell}^2\abs*{\check{\psi}}^2\\
            \gtrsim{}& \int_{\Sigma_{\rho\le \rho_0}}\rho^{\beta-1}\left( \rho+\abs*{\sigma} \right)^{\alpha-\beta}\abs*{\psi}^2.
    \end{split}
  \end{equation*}
  Recalling that $\alpha - 2 = \beta+\gamma$,
  we see that  $\gamma\in [-2, 0]$ implies that
  $\alpha-2 \le \beta$. Thus,  renormalizing the $\beta$
  multiplier appropriately, 
  \begin{align*}
    & \Re\int_{\Sigma_{\rho\le \rho_0}}T\left( \frac{c}{2} \abs*{\sigma}^{\gamma}\rho^{\beta+2}\vanishingStationarySol_0^2 \renormLapse
      +\rho^{\alpha}r^2\vanishingStationarySol_0^2\right) |\partial_{\rho}\check{\psi}|^2\\
    ={}& \Im\sigma\int_{\Sigma_{\rho\le \rho_0}}\left(\frac{c}{2} \abs*{\sigma}^{\alpha-2}\widehat{\rho}^{\beta}\vanishingStationarySol_0^2 \renormLapse
         +\abs*{\sigma}^{\alpha-2}\widehat{\rho}^{\alpha-2}r^2\vanishingStationarySol_0^2\right) |\rho\partial_{\rho}\check{\psi}|^2\\
    \gtrsim{}&\Im\sigma\int_{\Sigma_{\rho\le \rho_0}}\abs*{\sigma}^{\alpha-2}\widehat{\rho}^{\alpha-2}\vanishingStationarySol_0^2\abs*{\rho\partial_{\rho}\check{\psi}}^2
  \end{align*}
  We then conclude by using the fact that $\Im\sigma\ge0$, applying
  the Hardy inequality, and taking $\rho_0$ sufficiently small.
                                   \end{proof}

We now prove \zcref{lemma:low-freq:bf:commuted-estimate:gamma=0} for $s=0$.
\begin{proof}[Proof of \zcref{lemma:low-freq:bf:commuted-estimate:gamma=0} for $s=0$]
  We begin by integrating
  \zcref{eq:X-T-multiplier-estimate-for-checked} in $\rho$. Then,
  using \zcref{lemma:low-freq:bulk:bf}, we have that
  \begin{equation*}
    \begin{split}
      \int_{\Sigma_{\rho\le \rho_0}}\rho^{\alpha-1}\vanishingStationarySol_0^2\abs*{\rho\partial_{\rho}\check{\psi}}^2
      + \rho^{\beta-1}\left(\rho+ \abs*{\sigma}\right)^{2+\gamma}\abs*{\psi}^2
      \lesssim \abs*{\Re \bangle*{-(- \rho^{\alpha} X\check{\psi} + c\abs*{\sigma}^{\gamma}\rho^{\beta}T\check{\psi}), r^2\vanishingStationarySol_0 f}_{L^2(\Sigma_{\rho\le\rho_0})}}.
    \end{split}
  \end{equation*}
  Then, using the assumptions on $\check{\psi}$, we see that
  \begin{align*}
    &\int_{\Sigma_{\rho\le \rho_0}(\tau_1,\tau_2)}\abs*{-(- \rho^{\alpha-1} \rho\partial_{\rho}\check{\psi} + c\abs*{\sigma}^{\gamma}\rho^{\beta}T\check{\psi}) \ r^2\vanishingStationarySol_0 f}\\
    \lesssim{}& \int_{\Sigma_{\rho\le \rho_0}(\tau_1,\tau_2)} \abs*{\rho^{\frac{\alpha-1}{2}}\vanishingStationarySol_0 \rho\partial_{\rho}\check{\psi}\ r^2 \rho^{\frac{\alpha-1}{2}}f}
                + \int_{\Sigma_{\rho\le \rho_0}(\tau_1,\tau_2)}\abs*{\abs*{\sigma}^{\gamma}\rho^{\beta}T\check{\psi} \ r^2\vanishingStationarySol_0 f}\\
    \lesssim{}& \int_{\Sigma_{\rho\le \rho_0}(\tau_1,\tau_2)} \abs*{\rho^{\frac{\alpha-1}{2}}\vanishingStationarySol_0 \rho\partial_{\rho}\check{\psi}\ r^2 \rho^{\frac{\beta+1}{2}}(\rho+\abs*{\sigma})^{\frac{\gamma}{2}}f}\\
    & + \int_{\Sigma_{\rho\le \rho_0}(\tau_1,\tau_2)}\abs*{(\rho+\abs*{\sigma})^{\frac{2+\gamma}{2}}\rho^{\frac{\beta-1}{2}}\psi  (\rho+\abs*{\sigma})^{\frac{\gamma}{2}}\rho^{\frac{\beta+1}{2}}f},
  \end{align*}
  where we used the fact that for $\gamma=0$,
  $\rho^{\gamma} = (\rho+\abs*{\sigma})^{\gamma} =
  \abs*{\sigma}^{\gamma}=1$.

  An application of Cauchy-Schwarz and the substitution $\gamma=0$
  concludes the proof. 
\end{proof}

We now prove \zcref{lemma:low-freq:bf:commuted-estimate:gamma=0} for general $s$.
\begin{proof}[Proof of \zcref{lemma:low-freq:bf:commuted-estimate:gamma=0} for $s>0$]
  We show how to prove
  \zcref{lemma:low-freq:bf:commuted-estimate:gamma=0} for
  $s=1$. Higher-order $s$ follow a similar proof.

  We first observe that since \eRNdS{} is spherically symmetric, we
  immediately have that for
  $\ell\in \left(-\bRange -
    \renormLapse(r_{\EventHorizon})+1, -\bRange+2\right)$,
  and any fixed $C>0$
  \begin{equation}
    \label{eq:low-freq:bf:higher-order:angular}
    \begin{split}
      & \norm*{\ns^{\le 2}u}_{\bSobolev{0, \ell-1}(\Sigma)}
    + \norm*{(\rho+\abs*{\sigma})\ns^{\le 1} u}_{\bSobolev{0, \ell}(\Sigma)}
    + C\Im\sigma\norm*{\ns^{\le 1} u}_{\bSobolev{1, \ell + \frac{1}{2}}(\Sigma)}\\
    \lesssim{}& \norm*{\widehat{\conformalWaveOp}_{\Metric}(\sigma)u}_{\bSobolev{1, \ell-1}(\Sigma)}
    + \norm*{\rho\partial_{\rho}\ns^{\le 1} u}_{\bSobolev{0, \ell - 1}(\Sigma)}
    ,
    \end{split}    
  \end{equation}
  where the appearance of
  $\norm*{\rho\partial_{\rho}\ns^{\le 1} u}_{\bSobolev{0,
      \ell}(\Sigma)}$ on the \RHS{} is due to the expansion of the
  range of $\ell$ as we increase the $b$-regularity, and the $C$ comes
  from adding a large amount of the
  $\abs*{\sigma}^{\gamma}\rho^{\beta}T$ multiplier compared to the
  $\rho^{\alpha}X$ multiplier. 

  To gain control of the $\rho\partial_{\rho}$ terms, we will repeat
  the proof of \zcref{lemma:low-freq:bf:commuted-estimate:gamma=0}
  after commuting with $\rho\partial_{\rho}$ using
  \zcref{eq:commuted-W-equation:first-commutation}.  We observe from
  \zcref{eq:commuted-W-equation:first-commutation} that, denoting $\check{\psi}_1 = \rho\partial_{\rho}\check{\psi}$,  
  \begin{equation*}
    \begin{split}
      \Re\bangle*{-\rho^{\alpha}X\check{\psi}_1, [\mathcal{W}, \rho\partial_{\rho}]\check{\psi}}_{L^2(\Sigma)}
    ={}&\Re\bangle*{-\rho^{\alpha}X\check{\psi}_1,
      \rho X(z^2F) + (1-2\beta_+ + \conormalSpace{1}(\Sigma))z^2F
    }_{L^2(\Sigma)}\\
       & + \norm*{\sqrt{\renormLapse(r_{\EventHorizon}}\vanishingStationarySol_0 (\rho\partial_{\rho})^2\psi}_{\bSobolev{0, -\frac{\alpha-1}{2}}(\Sigma)}^2
         + \Re\bangle*{\rho^{\alpha}X\check{\psi}_1, r^2\vanishingStationarySol_0^2\LaplacianAngular\check{\psi}}_{L^2(\Sigma)}\\
      & + \Re\bangle*{\rho^{\alpha}X\check{\psi}_1, \vanishingStationarySol_0\conormalSpace{0}(\Sigma) T\psi}_{L^2(\Sigma)}
         + \Re\bangle*{\rho^{\alpha}X\check{\psi}_1, \vanishingStationarySol_0\conormalSpace{0}(\Sigma) T^2\psi}_{L^2(\Sigma)}\\
         & + \Re\bangle*{\rho^{\alpha}X\check{\psi}_1, \vanishingStationarySol_0 \conormalSpace{1}(\Sigma)\bDiff^1\psi}_{L^2(\Sigma)}.
    \end{split}    
  \end{equation*}
  Observe that
  \begin{align*}
    \Re\bangle*{\rho^{\alpha}X\check{\psi}_1, z^2\LaplacianAngular\check{\psi}}_{L^2(\Sigma)}
    ={}& \Re \int_{\Sigma} \partial_{\rho}\left( r^2\vanishingStationarySol_0^2\rho^{\alpha}\abs*{\ns\check{\psi}_1}^2 \right)
         + \Re\bangle*{\rho^{\alpha}\ns \check{\psi}_1, r^2\vanishingStationarySol_0\ns\check{\psi}_1}_{L^2(\Sigma)}\\
       & - \int_{\Sigma}\partial_{\rho}\left(\rho^{\alpha}r^2\vanishingStationarySol_0^2\right)\abs*{\ns\check{\psi}}^2       
         . 
  \end{align*}
  We also have that 
  \begin{equation*}
    \begin{split}
      &\Re\bangle*{-\rho^{\alpha}X\check{\psi}_1, \vanishingStationarySol_0\conormalSpace{0}(\Sigma) T\psi}_{L^2(\Sigma)}
      + \Re\bangle*{-\rho^{\alpha}X\check{\psi}_1, \vanishingStationarySol_0\conormalSpace{0}(\Sigma) T^2\psi}_{L^2(\Sigma)}\\
      \lesssim{}& \norm*{\rho\partial_{\rho}\psi}_{\bSobolev{1, \frac{1-\alpha}{2}}(\Sigma)}
                  \norm*{(\sigma^2 + \sigma) \psi}_{\bSobolev{0, \frac{1-\alpha}{2}}(\Sigma)}. 
    \end{split}    
  \end{equation*}
  We also observe that integrating by parts, we have that
  \begin{equation*}
    \begin{split}
      - 2\Re\bangle*{\abs*{\sigma}^{\gamma}\rho^{\beta}T\check{\psi}_1, \renormLapse(r_{\EventHorizon}) \vanishingStationarySol_0^2\rho X\check{\psi}_1}_{L^2(\Sigma)}
      ={}& \Im\sigma\int_{\Sigma}\abs*{\sigma}^{\gamma}\partial_{\rho}\left( \rho^{\beta+1}\renormLapse(r_{\EventHorizon}) \vanishingStationarySol_0^2 \right)\abs*{\check{\psi}_1}^2\\
           & - \Im\sigma\int_{\Sigma}\abs*{\sigma}^{\gamma}\partial_{\rho}\left( \rho^{\beta+1}\renormLapse(r_{\EventHorizon}) \vanishingStationarySol_0^2 \abs*{\check{\psi}_1}^2\right).
    \end{split}
  \end{equation*}
  We also have that 
  \begin{equation*}
    \begin{split}
      & 2\Re\bangle*{\abs*{\sigma}^{\gamma}\rho^{\beta}T\check{\psi}_1, r^2\vanishingStationarySol_0^2\LaplacianAngular\check{\psi}}_{L^2(\Sigma)}
      + \Im\sigma\int_{\Sigma}\partial_{\rho}\left(\abs*{\sigma}^{\gamma}\partial_{\rho}\left( \rho^{\beta+1}r^2\vanishingStationarySol_0^2 \right)\abs*{\ns \check{\psi}}^2  \right)
      \lesssim{}  \Im\sigma \norm*{\abs*{\sigma}^{\gamma}\ns\psi}_{\bSobolev{0, \frac{-\beta}{2}}(\Sigma)}^2
         ,
    \end{split}    
  \end{equation*}
  and that
  \begin{equation*}
    \begin{split}
      &\Re\bangle*{\abs*{\sigma}^{\gamma}\rho^{\beta}T\check{\psi}_1, r^2\vanishingStationarySol_0\conormalSpace{0}(\Sigma)T\psi}_{L^2(\Sigma)}
      + \Re\bangle*{\abs*{\sigma}^{\gamma}\rho^{\beta}T\check{\psi}_1, r^2\vanishingStationarySol_0\conormalSpace{0}(\Sigma)T^2\psi}_{L^2(\Sigma)}\\
      \lesssim{}& \norm*{(\rho+\abs*{\sigma})^{\frac{\gamma+2}{2}}\psi}_{\bSobolev{1,\frac{1-\beta}{2}}(\Sigma)}
      \norm*{(\rho+\abs*{\sigma})^{\frac{\gamma+2}{2}}\psi}_{\bSobolev{0,-\frac{1+\beta}{2}}(\Sigma)}.
    \end{split}
  \end{equation*}
  As a result, repeating the proof of
  \zcref{lemma:low-freq:bf:commuted-estimate:gamma=0} for $s=0$,
  choosing $\gamma=0$, $\beta=\alpha-2$, and denoting $\ell = \frac{3-\alpha}{2}$, we see that
  $\ell-1 = \frac{1-\alpha}{2}$, so that
  \begin{equation}
    \label{eq:low-freq:bf:higher-order:rho-d-rho}
    \begin{split}
      &\norm*{\rho\partial_{\rho}u}_{\bSobolev{1, \ell-1}(\Sigma)}
      + \norm*{(\rho+\abs*{\sigma})\rho\partial_{\rho}u}_{\bSobolev{0, \ell}(\Sigma)}\\
      \lesssim{}&  \norm*{\widehat{\conformalWaveOp}_{\Metric}(\sigma)u}_{\bSobolev{1, \ell-1}(\Sigma)}
                  + \norm*{(\rho+\abs*{\sigma})u}_{\bSobolev{0, \ell}(\Sigma)}
                  + \norm*{u}_{\bSobolev{1, \ell-1}(\Sigma)}
                  + \sqrt{\Im\sigma}\norm*{\ns u}_{\bSobolev{0, \ell - \frac{1}{2}}(\Sigma)}.
    \end{split}
  \end{equation}
  Then adding
  \zcref{eq:low-freq:bf:higher-order:angular,eq:low-freq:bf:higher-order:rho-d-rho}
  together finishes the proof, after taking $\widehat{\rho}\ll1$ sufficiently
  small.
  \end{proof}

\subsubsection{Analysis near $\zfResSpace$}
Next, we handle the analysis near $\zfResSpace$. The main goal is the following lemma.
\begin{lemma}
  \label{lemma:low-freq-resolvent:up-to-lot:zf}
  \zcref{lemma:low-freq-resolvent:up-to-lot} holds for
  $\widehat{\sigma}\ll1$ sufficiently small.  
\end{lemma}

We begin by addressing the main bulk and boundary terms involved in
the integration by parts argument near $\zfResSpace$.
\begin{lemma}
  \label{lemma:low-freq:zf}
  For $\alpha, \beta, \gamma \in \Real$ such that 
  \begin{equation*}
    \alpha \in (-2\beta_+, 2+2\beta_+), \qquad
        \beta>0
    , \qquad
    \gamma + \beta  = \alpha - 2,
  \end{equation*}
  and $\check{\psi} = e^{-\ImagUnit \sigma \tau}\check{u}(x)$,
  we have that for $\widehat{\sigma}\ll 1$,
  \begin{equation}
    \label{eq:low-freq:zf:main-bulk}
    \begin{split}
      & \int_{\Sigma_{\rho\le \rho_0}}\rho^{\alpha+1}\vanishingStationarySol_0^2\renormLapse\left( 1+\rho \frac{X\vanishingStationarySol_0}{\vanishingStationarySol_0} -\frac{\alpha}{2} \right)|X\check{\psi}|^2
        +  c\beta \abs*{\sigma}^{\gamma}\rho^{\beta-1}r^2\vanishingStationarySol_0^2|T\check{\psi}|^2\\
      & + \Re\bangle*{\left(   c\beta \abs*{\sigma}^{\gamma}\rho^{\beta+1}\vanishingStationarySol_0^2\renormLapse + \rho^{\alpha}\left( \vanishingStationarySol_0^2r^2\right)' \right) T\check{\psi}, X\check{\psi}}_{L^2(\Sigma_{\rho\le \rho_0})}
      \\
      \gtrsim{}& \int_{\Sigma_{\rho\le \rho_0}}\rho^{\alpha-1}\vanishingStationarySol_0^2\abs*{\rho\partial_{\rho}\check{\psi}}^2
                 + \rho^{\beta-1}\left(\rho+ \abs*{\sigma}\right)^{2+\gamma}\abs*{\psi}^2
                 .
    \end{split}
  \end{equation}
  Moreover, we also have that 
  \begin{equation}
    \label{eq:low-freq:zf:main-boundary}
    \Re\int_{\Sigma_{\rho\le \rho_0}}T\left(
        \left( \frac{c}{2} \abs*{\sigma}^{\gamma}\rho^{\beta+2}\vanishingStationarySol_0^2 \renormLapse
        +\rho^{\alpha}r^2\vanishingStationarySol_0^2\right) |X\check{\psi}|^2
    \right)
    \ge \Im\sigma\int_{\Sigma_{\rho\le \rho_0}}
    \rho^{\alpha-2}\vanishingStationarySol_0^2\abs*{\rho\partial_{\rho}\check{\psi}}^2.
  \end{equation}
                            \end{lemma}
\begin{proof}
  Since we are now working away from $\bfResSpace$, we rescale and use
  $\widehat{\sigma}$ and $\rho$ as defining functions for
  $\zfResSpace$ and $\tfResSpace$ respectively. Using
  $\widehat{\sigma}$ and $\rho$, we see that for $\rho_0\ll1$,
  \begin{equation*}
    \begin{split}
      \rho^{\alpha-1}\vanishingStationarySol_0^2\renormLapse\left( 1+\rho \frac{X\vanishingStationarySol_0}{\vanishingStationarySol_0} -\frac{\alpha}{2} \right)|\rho\partial_{\rho}\check{\psi}|^2
    \gtrsim{}& \rho^{\alpha-1}(1+\widehat{\sigma}^2)\left( \abs*{\rho\partial_{\rho} \psi}^2 + \abs*{\psi}^2 \right),
    \end{split}    
  \end{equation*}
  for $\alpha\in(-2\beta_+, 2\beta_++2)$ after Hardy, using the fact
  that $\widehat{\sigma}\ll1$.

  Then, observe that for $\rho_0\ll 1$,
  \begin{align*}
    &c\beta r^2\vanishingStationarySol_0^2\beta \rho^{\alpha-1}\widehat{\sigma}^{\gamma+2}\abs*{\check{\psi}}^2
    + c \beta\renormLapse  \abs*{\sigma}^{\gamma+1}\rho^{\alpha-1}\vanishingStationarySol_0^2\check{\psi}\rho\partial_{\rho}\check{\psi}
      + \widehat{\sigma}\rho^{\alpha}(\vanishingStationarySol_0^2r^2)'\check{\psi} \rho\partial_{\rho}\check{\psi}\\
    \lesssim{}& \widehat{\sigma}\rho^{\alpha-1}(1+\widehat{\sigma}^2)\left( \abs*{\rho\partial\rho \psi}^2 + \abs*{\psi}^2 \right).
  \end{align*}
  Finally, we can check that for $\psi = e^{-\ImagUnit\sigma\tau}u(x)$, we have that 
  \begin{equation*}
    \Re\int_{\Sigma_{\rho\le \rho_0}}T\left(
            \left(\abs*{\sigma}^{\gamma+2}\rho^{\beta}+\rho^{\alpha}\right)r^2\vanishingStationarySol_0^2 |X\check{\psi}|^2
    \right)
    = \Im\sigma\int_{\Sigma_{\rho\le \rho_0}}\left(\abs*{\sigma}^{\gamma+2}\rho^{\beta}+\rho^{\alpha}\right)r^2\vanishingStationarySol_0^2 |X\check{\psi}|^2 \ge 0,
  \end{equation*}
  concluding the proof. 
\end{proof}

We are now ready to prove \zcref{lemma:low-freq-resolvent:up-to-lot:zf}.

\begin{proof}
  We show explicitly how to close the proof when $s=0$. The proof for
  higher-order $s$ follows a standard commutation procedure.
  Integrating \zcref{eq:X-T-multiplier-estimate-for-checked:X} in
  $\rho$ and applying \zcref{lemma:low-freq:zf}, we see that
  \begin{equation*}
    \begin{split}
      \int_{\Sigma_{\rho\le \rho_0}}\rho^{\alpha-1}\abs*{\rho\partial_{\rho}\check{\psi}}^2
      + \rho^{\beta-1}\left(\rho+ \abs*{\sigma}\right)^{2+\gamma}\abs*{\check{\psi}}^2
      \lesssim \Re\bangle*{( \rho^{\alpha} + \abs*{\sigma}^{\gamma+2}\rho^{\beta})X\check{\psi}, r^2\vanishingStationarySol_0 f}_{L^2(\Sigma_{\rho\le\rho_0})}.
    \end{split}
  \end{equation*}
  Then, we have that
  \begin{align*}
    &\int_{\Sigma_{\rho\le \rho_0}(\tau_1,\tau_2)}\abs*{\rho^{\beta-1}( \rho^{\gamma+2} + \abs*{\sigma}^{\gamma+2}) \rho\partial_{\rho}\check{\psi} r^2\vanishingStationarySol_0 f}\\
    \lesssim{}& \int_{\Sigma_{\rho\le \rho_0}(\tau_1,\tau_2)} \abs*{\rho^{\frac{\beta-1}{2}}(\rho+\sigma)^{\frac{\gamma+2}{2}}\vanishingStationarySol_0 \rho\partial_{\rho}\check{\psi}\ r^2 \rho^{\frac{\beta+1}{2}}(\rho+\abs*{\sigma})^{\frac{\gamma}{2}}f},
  \end{align*}
  where we use the fact that for $\widehat{\sigma}\ll1$, $\rho+\abs*{\sigma} \sim \rho$. 

  A simple Cauchy-Schwarz argument then suffices to conclude.

  Moreover, we also immediately have that 
  \begin{equation*}
    \Re\int_{\Sigma_{\rho\le \rho_0}}T\left(
        \left( \frac{c}{2} \abs*{\sigma}^{\gamma}\rho^{\beta+2}\vanishingStationarySol_0^2 \renormLapse
        +\rho^{\alpha}r^2\vanishingStationarySol_0^2\right) |X\check{\psi}|^2
    \right)
    \ge \Im\sigma\int_{\Sigma_{\rho\le \rho_0}}
    \rho^{\alpha-2}\vanishingStationarySol_0^2\abs*{\rho\partial_{\rho}\check{\psi}}^2,
  \end{equation*}
  as desired. 
\end{proof}

\subsubsection{Analysis near $\tfResSpace$}

The final region to address is the region near
$\tfResSpace$ but away from $\zfResSpace$ and $\bfResSpace$.

\begin{lemma}
  \label{lemma:low-freq-resolvent:up-to-lot:tf}
  For any fixed $\varepsilon>0$
  \zcref{lemma:low-freq-resolvent:up-to-lot} holds for
  $\varepsilon<\widehat{\rho}< \frac{1}{\varepsilon} $.
\end{lemma}

On this region, we do not have the advantage of having the smallness
parameters from being close to $\bfResSpace$ or
$\zfResSpace$. Instead, here, use the fact that we are only
considering a bounded range of $\widehat{\sigma}$ (or equivalently
$\widehat{\rho}$) to directly prove an elliptic-type estimate.
\begin{lemma}
  \label{lemma:low-freq:tf}
  For $\alpha, \beta, \gamma, \sigma, \psi$ as in
  \zcref{lemma:low-freq:zf}, we have that for
  $\widehat{\sigma}\in \left(\varepsilon,
    \frac{1}{\varepsilon}\right)$ for $\varepsilon>0$ fixed,
  \begin{equation*}
    \begin{split}
      & \int_{\Sigma_{\rho\le \rho_0}}\rho^{\alpha+1}\vanishingStationarySol_0^2\renormLapse\left( 1+\rho \frac{X\vanishingStationarySol_0}{\vanishingStationarySol_0} -\frac{\alpha}{2} \right)|X\check{\psi}|^2
        +  c\beta\abs*{\sigma}^{\gamma}\rho^{\beta-1}r^2\vanishingStationarySol_0^2|T\check{\psi}|^2\\
      & + \Re \bangle*{\left(   c\beta\abs*{\sigma}^{\gamma}\rho^{\beta+1}\vanishingStationarySol_0^2\renormLapse \mp \rho^{\alpha}\left( \vanishingStationarySol_0^2r^2\right)' \right) T\check{\psi},  X\check{\psi}}_{L^2(\Sigma_{\rho\le \rho_0})}\\
        & + \Re\int_{\Sigma_{\rho\le \rho_0}}T\left(
        \left( \frac{c}{2} \abs*{\sigma}^{\gamma}\rho^{\beta+2}\vanishingStationarySol_0^2 \renormLapse
        +\rho^{\alpha}r^2\vanishingStationarySol_0^2\right) |X\check{\psi}|^2
        \right)
      \\
      \gtrsim{}& \int_{\Sigma_{\rho\le \rho_0}}\rho^{\alpha-1}\abs*{\rho\partial_{\rho}\psi}^2
                 - C\rho^{\alpha-1}\abs*{\psi}^2
                                  .
    \end{split}
  \end{equation*}
\end{lemma}
\begin{proof}
               Recalling that
  $\vanishingStationarySol_0^{-1}\partial_{\rho}\vanishingStationarySol_0
  = \beta_+\rho^{-1}>0$ we have that
  \begin{align*}
    & \rho^{\alpha-1}\vanishingStationarySol_0^2\renormLapse\left(
      1 + \rho\frac{X\vanishingStationarySol_0}{\vanishingStationarySol_0}-\frac{\alpha}{2}
      \right)|\rho\partial_{\rho}\check{\psi}|^2
      + c\beta\abs*{\sigma}^{\gamma}\rho^{\beta-1}r^2\vanishingStationarySol_0^2 |T\check{\psi}|^2 \\
    & +\left( c\beta\abs*{\sigma}^{\gamma}\rho^{\beta}\vanishingStationarySol_0^2\renormLapse
      +\rho^{\alpha-1}\left( \vanishingStationarySol_0^2r^2 \right)'
      \right) \Re T\check{\psi}\overline{\rho\partial_{\rho}\check{\psi}}\\
    ={}& \rho^{\alpha-1}\vanishingStationarySol_0^2\renormLapse\left(
         1 + \rho\frac{X\vanishingStationarySol_0}{\vanishingStationarySol_0}-\frac{\alpha}{2}
         \right)|\rho\partial_{\rho}\check{\psi}|^2
         + c\beta\abs*{\widehat{\sigma}}^{\gamma+2}\rho^{\alpha-1}r^2\vanishingStationarySol_0^2 |\check{\psi}|^2\\
    & + \frac{\Im\sigma}{\abs*{\sigma}}\left(
      c\beta\rho^{\alpha-1}\abs*{\widehat{\sigma}}^{\gamma}\renormLapse
      + 2r^2\beta_+\rho^{\alpha-1} + \conormalSpace{\alpha-2}(\Sigma)\right)\vanishingStationarySol_0^2 \widehat{\sigma}\check{\psi} \rho\partial_{\rho}\check{\psi}.
  \end{align*}
  Note that this directly gives us that for $\widehat{\sigma}$ bounded
  (i.e. away from $\bfResSpace$ and $\tfResSpace$),
  \begin{align*}
    & \rho^{\alpha-1}\vanishingStationarySol_0^2\renormLapse\left(
      1 + \rho\frac{X\vanishingStationarySol_0}{\vanishingStationarySol_0}-\frac{\alpha}{2}
      \right)|\rho\partial_{\rho}\check{\psi}|^2
      + c\beta\abs*{\sigma}^{\gamma}\rho^{\beta-1}r^2\vanishingStationarySol_0^2 |T\check{\psi}|^2 \\
    \gtrsim{}& \rho^{\alpha-1}\vanishingStationarySol_0^2 \abs*{\rho\partial_{\rho}\check{\psi}}^2
               - C\rho^{\alpha-1}\vanishingStationarySol_0^2\abs*{\check{\psi}}^2\\
    \gtrsim{}& \rho^{\alpha-1}\abs*{\rho\partial_{\rho}\psi}^2
               - C\rho^{\alpha-1}\abs*{\psi}^2.
  \end{align*}
  We can also check that using the assumptions on $\psi$ and $\sigma$, we have that
  \begin{align*}
    &\Re\int_{\Sigma_{\rho\le \rho_0}}T\left(
        \left( \frac{c}{2} \abs*{\sigma}^{\gamma}\rho^{\beta+2}\vanishingStationarySol_0^2 \renormLapse
        +\rho^{\alpha}r^2\vanishingStationarySol_0^2\right) |X\check{\psi}|^2
    \right)\\
    ={}& \Im\sigma\int_{\Sigma_{\rho\le \rho_0}}T\left(
        \left( \frac{c}{2} \abs*{\sigma}^{\gamma}\rho^{\beta+2}\vanishingStationarySol_0^2 \renormLapse
        +\rho^{\alpha}r^2\vanishingStationarySol_0^2\right) |X\check{\psi}|^2
    \right) \ge 0,
  \end{align*}
  concluding the proof of \zcref{lemma:low-freq:tf}. 
\end{proof}

\subsection{Proof of \zcref{prop:low-freq-resolvent}}

We first prove the following restricted version of \zcref{prop:low-freq-resolvent}.
\begin{proposition}
  \label{prop:low-freq-resolvent:near-horizon}
  For $\Im\sigma\ge 0$, $\abs*{\sigma}\ll1$, $\rho_0\ll 1$, and for
  \begin{equation*}
    \ell < \frac{1}{2},\qquad
    \beta_+ +\ell + s\renormLapse(r_{\EventHorizon})  > - \frac{1}{2},\qquad
    \ell-\nu \in (-\bRange, \bRange), 
  \end{equation*}
  where $\bRange$ is as defined in \zcref{def:indicial-roots}, and
  moreover, if $\supp u\subset \{\rho\le \rho_0\}$ for $\rho_0\ll1$, 
  \begin{equation}
    \label{eq:low-freq-resolvent:near-horizon}
    \norm*{(\rho+\abs*{\sigma})^{\nu}u}_{\bSobolev{s, \ell}(\Sigma_{\rho\le \rho_0})}
    \lesssim
    \norm*{(\rho+\abs*{\sigma})^{\nu-1}\widehat{\conformalWaveOp}_{\Metric}(\sigma)u}_{\bSobolev{s, \ell-1}(\Sigma_{\rho\le \rho_0})}
    + \norm*{(\rho+\abs*{\sigma})^{\nu}u}_{\bSobolev{s-1, \ell}(\Sigma_{\rho\le \rho_0})}
    .
  \end{equation}
\end{proposition}

\begin{proof}
  To prove \zcref{prop:low-freq-resolvent:near-horizon}, we combine
  \zcref{lemma:low-freq-resolvent:up-to-lot:bf,lemma:low-freq-resolvent:up-to-lot:zf,lemma:low-freq-resolvent:up-to-lot:tf}, noting that since we have restricted
  \begin{equation*}
    \alpha \in (-2\beta_+, 2\beta_++2),
  \end{equation*}
  the angular bulk term in
  \zcref{eq:X-T-multiplier-estimate-for-checked} is also positive, as
  are the $T$-boundary terms.
\end{proof}

We are now ready to conclude the proof of
\zcref{lemma:low-freq-resolvent:up-to-lot}, and thus
\zcref{prop:low-freq-resolvent}.

\begin{proof}[Proof of Lemma \ref{lemma:low-freq-resolvent:up-to-lot}]
  \zcref{lemma:low-freq-resolvent:up-to-lot} follows directly by
  combining \zcref{eq:low-freq-resolvent:near-horizon} and
  \zcref{coro:morawetz-and-redshift:low-frequency} by applying
  \zcref{eq:low-freq-resolvent:near-horizon} to $\chi \psi$, where
  $\chi$ is a cutoff supported near the event horizon, and using
  \zcref{coro:morawetz-and-redshift:low-frequency} to control both the
  Sobolev norm of $\psi$ away from the event horizon as well as the
  error terms that come from the cutoff.
\end{proof}

\section{Analysis away from zero-frequency}
\label{sec:non-zero-resolvent}

In this section, we focus on analyzing the resolvent away $\sigma=0$,
proving the high frequency condition for spectral admissibility for
$\conformalWaveOp_{\Metric}$ and demonstrating how that leads to
control of derivatives of the resolvent away from $\sigma=0$.

\subsection{Fredholm theory}

In this section, we prove some basic Fredholm theory that we will use
to understand the decay of the solution away from $\sigma=0$. 
\begin{proposition}
  \label{prop:fredholm-theory}
  For any fixed $0<R_0<R_1<\infty$, we have that for $\Im\sigma\ge 0$, $R_0<\abs*{\sigma}<R_1$,
  \begin{equation*}
    \norm*{u}_{\bSobolev{s, 0}(\Sigma)}
    \lesssim \norm*{\widehat{\conformalWaveOp}_{\Metric}(\sigma)u}_{\bSobolev{s, 0}(\Sigma)},
  \end{equation*}
  where the implicit constant depends on $R_0, R_1,$ and $s$. 
\end{proposition}

To prove \zcref{prop:fredholm-theory}, we will apply the Fredholm
alternative, following the approach used in
\cite{warnickQuasinormalModesAsymptotically2015}, and use the mode
stability result in \zcref{lemma:mode-stability}.

\begin{proposition}
  \label{prop:fredholm:injective}
  Fix some $\Omega\subset \{\sigma\in\Complex: \Im\sigma \ge 0\}$ a
  compact domain. Then there exists some $\gamma_0$ depending on
  $\Omega$ such that
  $\widehat{\conformalWaveOp})_{\Metric}(\sigma) - \gamma$ is injective
  for any $\gamma> \gamma_0$. Moreover, for $s\ge 1$, we have the quantitative
  estimate
  \begin{equation}
    \label{eq:fredholm:injectivity}
    \norm*{u}_{\bSobolev{s, -1}(\Sigma)}
    \lesssim \norm*{\left(\widehat{\conformalWaveOp}_{\Metric}(\sigma) - \gamma\right)u}_{\bSobolev{s, 0}(\Sigma)}.
  \end{equation}
\end{proposition}
\begin{proof}
  We show in detail the proof of \zcref{eq:fredholm:injectivity} for the case
  where $s=1$. The proof for $s>1$ follows similarly.
  Repeating the
  proof of \zcref{prop:Killing-energy-estimate} we see that
  \begin{equation*}
    \begin{split}
      &\Re \int_{\Sigma}-r^2(\conformalWaveOp_{\Metric} - \gamma)\psi \overline{T\psi}\\
      ={}& \frac{1}{2}\int_{\Sigma}T\left(
           r^2\abs*{\HprVF\psi}^2
           + c_{*}r^2\abs*{T\psi}^2
           + r^2\abs*{\ns\psi}^2
           + \left(\frac{2\Lambda}{3} + \gamma\right)\abs*{\psi}^2
           \right)
           + \int_{(\EventHorizon\cup\CosmologicalHorizon)\cap\Sigma}\abs*{T\psi}^2.
    \end{split}
  \end{equation*}
  Considering $\psi = e^{-\ImagUnit(\sigma+c)\tau}u(x)$, we then see that
  \begin{equation*}
    \begin{split}
      &\Re\int_{\Sigma}-r^2(\widehat{\conformalWaveOp}_{\Metric}(\sigma) - \gamma)u (\overline{-\ImagUnit(\sigma+c) u})
        + \Re\bangle*{-r^2\left(
        \widehat{\conformalWaveOp}_{\Metric}(\sigma+c) - \widehat{\conformalWaveOp}_{\Metric}(\sigma)
        \right), -\ImagUnit(\sigma+c) u}_{L^2(\Sigma)}
      \\
      ={}& \Im(\sigma+c)\int_{\Sigma}\left(
           r^2\abs*{\HprVF u}^2
           + c_{*}r^2\abs*{(\sigma+c)u}^2
           + r^2\abs*{\ns u}^2
           + \left(\frac{2\Lambda}{3} + \gamma\right)\abs*{u}^2
           \right)
           + \int_{(\EventHorizon\cup\CosmologicalHorizon)\cap\Sigma}\abs*{(\sigma+c)u}^2.
    \end{split}
  \end{equation*}
  Observe that 
  \begin{equation*}
    \begin{split}
      &\Re\bangle*{-r^2\left(
        \widehat{\conformalWaveOp}_{\Metric}(\sigma+c) - \widehat{\conformalWaveOp}_{\Metric}(\sigma)
        \right), -\ImagUnit(\sigma+c) u}_{L^2(\Sigma)}\\
      ={}& \Re\bangle*{\mp 2(-\ImagUnit c)\sqrt{1-c_{*}^2\Upsilon}\partial_{\rho}u, -\ImagUnit(\sigma+c)u}_{L^2(\Sigma)}
           + \Re\bangle*{-c_{*}^2((c+\sigma)^2-\sigma^2)u, -\ImagUnit(\sigma+c) u}_{L^2(\Sigma)}.
    \end{split}  
  \end{equation*}
  Then observe that
  \begin{equation*}
    \begin{split}
      &\bangle*{\mp 2(-\ImagUnit c)\sqrt{1-c_{*}^2\Upsilon}\partial_{\rho}u, -\ImagUnit(\sigma+c) u}_{L^2(\Sigma)}\\
      ={}& \pm \Re(c(\overline{c+\sigma})) \int_{\Sigma}\partial_{\rho}\left(
           \sqrt{1-c_{*}^2\Upsilon}\abs*{u}^2
           \right)
           \mp \Re(c(\overline{c+\sigma})) \int_{\Sigma}\partial_{\rho}\left(
           \sqrt{1-c_{*}^2\Upsilon}\right)\abs*{u}^2. 
    \end{split}  
  \end{equation*}
  Noting that for $\Im c>0$, we have that
  \begin{equation*}
    \abs*{\sigma+c}^2 - \Re(c(\overline{c+\sigma}))\ge 0, 
  \end{equation*}
  we immediately have that choosing $c$ such that $\Im c > 0$, using the
  fact that $\Omega$ is bounded, we can apply Cauchy-Schwarz to conclude that 
  \begin{equation*}
    \begin{split}
      \norm*{u}_{\bSobolev{1,0,-\frac{1}{2}}(\Sigma)}
      + \gamma \norm*{u}_{L^2(\Sigma)}
      \lesssim \norm*{(\widehat{\conformalWaveOp}_{\Metric}(\sigma) - \gamma)u}_{L^2(\Sigma)}
      +   \norm*{u}_{L^2(\Sigma)},
    \end{split}
  \end{equation*}
  where the implicit constant depends on $\Omega$. But then choosing
  $\gamma$ sufficiently large, we can in fact conclude that
  \begin{equation}
    \label{eq:fredholm:energy}
    \begin{split}
      \norm*{u}_{\bSobolev{1,0,-\frac{1}{2}}(\Sigma)}
      + \norm*{u}_{L^2(\Sigma)}
      \lesssim \norm*{(\widehat{\conformalWaveOp}_{\Metric}(\sigma) - \gamma)u}_{L^2(\Sigma)}.
    \end{split}
  \end{equation}

  On the other hand, applying the redshift estimate in \zcref{eq:redshift-main}, we see that 
    \begin{equation}
    \label{eq:fredholm:redshift}
    \norm*{u}_{\bSobolev{1, 0}(\Sigma)}
    \lesssim{} \norm*{(\widehat{\conformalWaveOp}_{\Metric}(\sigma)-\gamma)u}_{L^2(\Sigma)}
    +  \norm*{u}_{H^{1,0,-\frac{1}{2}}(\Sigma)}. 
  \end{equation}
  We now use \zcref{eq:fredholm:energy} to control the
  $ \norm*{u}_{H^{1,0,-\frac{1}{2}}(\Sigma)}$ term on the \RHS{} of
  \zcref{eq:fredholm:redshift}.     This yields, after potentially increasing $C(\varepsilon)$, 
  \begin{equation*}
    \norm*{u}_{\bSobolev{1, 0}(\Sigma)}
    \lesssim C(\varepsilon) \norm*{(\widehat{\conformalWaveOp}_{\Metric}(\sigma)-\gamma)u}_{L^2(\Sigma)}
    +  \varepsilon \norm*{u}_{L^2(\Sigma)}. 
  \end{equation*}
  Choosing $\varepsilon$ sufficiently small, we then have that
  \begin{equation*}
    \norm*{u}_{\bSobolev{1, 0}(\Sigma)}
    \lesssim \norm*{(\widehat{\conformalWaveOp}_{\Metric}(\sigma)-\gamma)u}_{L^2(\Sigma)},
  \end{equation*}
  as desired.
\end{proof}

An application of the Fredholm alternative then yields the following proposition.
\begin{proposition}
  \label{prop:fredholm-theory:fredholm-alternative}
  For $s\ge 1$ and $\Im\sigma\ge 0$ we have that either
  $\widehat{\conformalWaveOp}_{\Metric}(\sigma)^{-1}$ exists as a
  bounded map between $\bSobolev{s-1, 0}(\Sigma)$ to $\bSobolev{s, 0}(\Sigma)$
  or that there exists a finite-dimensional family of solutions to
  $\widehat{\conformalWaveOp}_{\Metric}(\sigma)u = 0$.
\end{proposition}

\zcref{prop:fredholm-theory} then follows by applying mode stability
to eliminate the second possibility from
\zcref{prop:fredholm-theory:fredholm-alternative}.

\subsection{High-frequency analysis of the resolvent}

We now prove the high-frequency spectral admissibility property for
the conformal wave operator on \eRNdS.
\begin{proposition}
  \label{prop:hf-spectral-admissibility}
  For $\Im\sigma \ge 0$, and $\abs*{\sigma}\gg1$, we have that
  \begin{equation}
    \label{eq:hf-spectral-admissibility}
    \norm*{u}_{\semiclassicalSobolev{s,-\beta_+}{\abs*{\sigma}^{-1}}(\Sigma)}
    \lesssim \norm*{\widehat{\conformalWaveOp}_{\Metric}(\sigma)u}_{\semiclassicalSobolev{s,\beta_-}{\abs*{\sigma}^{-1}}(\Sigma)}.
  \end{equation}
\end{proposition}

We first prove an auxiliary resolvent estimate near the degenerate event horizon. 
\begin{lemma}
  \label{lemma:high-freq-resolvent:up-to-lot:bf}
  For $\rho\le \rho_0$ sufficiently small, $\abs*{\sigma}\gg1$
  sufficiently large, $\Im\sigma\ge 0$, and for
      \begin{equation*}
    \ell < \frac{1}{2}, \qquad \beta_+ + \ell + \renormLapse(r_{\EventHorizon}) s >  -\frac{1}{2}, 
  \end{equation*}
  we have that
  \begin{equation}
    \label{eq:high-freq-resolvent:up-to-lot:bf}
    \begin{split}
      & \norm*{\rho\partial_{\rho}u}_{\semiclassicalSobolev{s, \ell-1}{\abs*{\sigma}^{-1}}(\Sigma_{\rho\le \rho_0})}
        +\norm*{(\rho+\abs*{\sigma})u}_{\semiclassicalSobolev{s, \ell}{\abs*{\sigma}^{-1}}(\Sigma_{\rho\le \rho_0})}\\
      \lesssim{}& \norm*{\widehat{\conformalWaveOp}_{\Metric}(\sigma)u}_{\semiclassicalSobolev{s, \ell-1}{\abs*{\sigma}^{-1}}(\Sigma)}
                  + \abs*{\sigma}^{-1}\norm*{(\rho+\abs*{\sigma})u}_{\semiclassicalSobolev{s-1, \ell}{\abs*{\sigma}^{-1}}(\Sigma_{\rho < \rho(\rTrap)/2})}
                  .
    \end{split}    
  \end{equation}
\end{lemma}
\begin{proof}
  We observe that the proof of
  \zcref{lemma:high-freq-resolvent:up-to-lot:bf} follows exactly that
  of \zcref{lemma:low-freq-resolvent:up-to-lot:bf}, where we observe
  that in the proof of \zcref{lemma:low-freq-resolvent:up-to-lot:bf},
  we did not need the fact that $\abs*{\sigma}\ll1$, only that
  $\widehat{\rho}\ll1$, which is still true in the setting of
  \zcref{lemma:high-freq-resolvent:up-to-lot:bf}. Thus, repeating the
  proof would allow us to show that for $u$ with
  $\supp u\subset [0, \rho_0]\times \Sphere^2$,
  \begin{equation*}
    \norm*{\rho\partial_{\rho}u}_{\semiclassicalSobolev{s, \ell-\nu}{\abs*{\sigma}^{-1}}(\Sigma_{\rho\le \rho_0})}
    + \norm*{(\rho+\abs*{\sigma})^{\nu}u}_{\semiclassicalSobolev{s, \ell}{\abs*{\sigma}^{-1}}(\Sigma_{\rho\le \rho_0})}
    \lesssim
    \norm*{(\rho+\abs*{\sigma})^{\nu-1}\widehat{\conformalWaveOp}_{\Metric}(\sigma)u}_{\semiclassicalSobolev{s, \ell-1}{\abs*{\sigma}^{-1}}(\Sigma_{\rho\le \rho_0})},
      \end{equation*}
  where we note that the lower-order error term is absorbed for
  $\abs*{\sigma}$ sufficiently large. 
  
  To extend to $u$ not compactly supported near the horizon, we
  consider taking a cutoff, $\chi = \chi(r)$ such that
  $\chi([0, \rho_0])=1$, $\chi([2\rho_0, \infty))=0$.
  Then, we observe that
  \begin{equation*}
    \begin{split}
     & \Re\bangle*{[\conformalWaveOp_{\Metric}, \chi]\psi, -\rho^{\alpha}\chi X\psi}_{L^2(\Sigma)}\\
    \lesssim{}&  \norm*{\psi}_{\bSobolev{1, \frac{1-\alpha}{2}}(\Sigma_{\rho\le 2\rho_0})}\norm*{\psi}_{\bSobolev{0, \frac{1-\alpha}{2}}(\Sigma_{\rho\le 2\rho_0})}
    + \sqrt{\Im\sigma}\norm*{\rho\partial_{\rho}\psi}_{\bSobolev{0, \frac{1-\alpha}{2}}(\Sigma_{\rho\le 2\rho_0})}
                \norm*{\psi}_{\bSobolev{0, \frac{3-\alpha}{2}}(\Sigma_{\rho\le 2\rho_0})}
                                  ,
    \end{split}    
  \end{equation*}
  Note that we have that
  \begin{equation*}
    \norm*{u}_{\bSobolev{s,\ell-\nu}(\Sigma)}\lesssim \norm*{u}_{\bSobolev{s, \ell}(\Sigma)},
  \end{equation*}
  and that
  \begin{equation*}
    \begin{split}
      \Re\bangle*{[\conformalWaveOp_{\Metric}, \chi]\psi, \abs*{\sigma}^{\gamma}\rho^{\beta}\chi T\psi}_{L^2(\Sigma)}
      \lesssim{}&  \sqrt{\Im\sigma}\norm*{\rho\partial_{\rho}\psi}_{\bSobolev{0, \frac{1-\alpha}{2}}(\Sigma_{\rho\le 2\rho_0})}
                \norm*{\psi}_{\bSobolev{0, \frac{3-\alpha}{2}}(\Sigma_{\rho\le 2\rho_0})}\\
                  & + \norm*{\sigma \psi}_{\bSobolev{0, \frac{1-\beta}{2}}(\Sigma_{\rho\le 2\rho_0})}
                  \norm*{\psi}_{\bSobolev{0, \frac{1-\beta}{2}}(\Sigma_{\rho\le 2\rho_0})}
                  .
    \end{split}
  \end{equation*}
  As a result, we can write that
  \begin{equation*}
    \begin{split}
      & \norm*{\rho\partial_{\rho}u}_{\semiclassicalSobolev{s, \ell-\nu}{\abs*{\sigma}^{-1}}(\Sigma_{\rho\le \rho_0})}
        +\norm*{(\rho+\abs*{\sigma})^{\nu}u}_{\semiclassicalSobolev{s, \ell}{\abs*{\sigma}^{-1}}(\Sigma_{\rho\le \rho_0})}\\
      \lesssim{}& \norm*{(\rho+\abs*{\sigma})^{\nu-1}\widehat{\conformalWaveOp}_{\Metric}(\sigma)u}_{\semiclassicalSobolev{s, \ell-1}{\abs*{\sigma}^{-1}}(\Sigma)}
                  + \abs*{\sigma}^{-1}\norm*{(\rho+\abs*{\sigma})^{\nu}u}_{\semiclassicalSobolev{s-1, \ell-\delta}{\abs*{\sigma}^{-1}}(\Sigma_{\rho < \rho(\rTrap)/2})}\\
                  & +  \sqrt{\Im\sigma}\norm*{\rho\partial_{\rho}u}_{\semiclassicalSobolev{s, \ell-\nu}{\abs*{\sigma}^{-1}}(\Sigma_{\rho\le 2\rho_0})}
                \abs*{\sigma}^{-1}\norm*{u}_{\semiclassicalSobolev{s, \ell-\nu+1}{\abs*{\sigma}^{-1}}(\Sigma_{\rho\le 2\rho_0})}
                  .
    \end{split}    
  \end{equation*}
  Applying Cauchy-Schwarz and setting $\nu=1$ then yields the conclusion.

          \end{proof}

We now combine \zcref{lemma:high-freq-resolvent:up-to-lot:bf} with
\zcref{prop:Morawetz:high-frequency:nontrapping} to prove \zcref{prop:hf-spectral-admissibility}.
\begin{proof}[Proof of Proposition \ref{prop:hf-spectral-admissibility}]
  Starting from \zcref{prop:Morawetz:high-frequency:nontrapping}, we see that
  \begin{equation*}
    \norm*{\sigma u}_{\semiclassicalSobolev{s, \beta_-}{\abs*{\sigma}^{-1}}(\Sigma_{\rho\le \rho(\rTrap)/2})}
    + \norm*{u}_{\semiclassicalSobolev{s, \beta_-}{\abs*{\sigma}^{-1}}(\Sigma)}
    \lesssim \norm*{\widehat{\conformalWaveOp}_{\Metric}(\sigma)u}_{\semiclassicalSobolev{s, \beta_-}{\abs*{\sigma}^{-1}}(\Sigma)}
    + e^{\frac{C}{\rho_0}}\norm*{u}_{\semiclassicalSobolev{1, -\bRange}{\abs*{\sigma}^{-1}}(\Sigma_{\rho\le \rho_0})}.
  \end{equation*}
  Adding a large amount of \zcref{lemma:high-freq-resolvent:up-to-lot:bf} to absorb the last term on the \RHS, we have that 
  \begin{equation*}
    \norm*{\sigma u}_{\semiclassicalSobolev{s, -\beta_+}{\abs*{\sigma}^{-1}}(\Sigma_{\rho\le \rho(\rTrap)/2})}
    + \norm*{u}_{\semiclassicalSobolev{s, -\beta_+}{\abs*{\sigma}^{-1}}(\Sigma)}
    \lesssim \norm*{\widehat{\conformalWaveOp}_{\Metric}(\sigma)u}_{\semiclassicalSobolev{s, \beta_-}{\abs*{\sigma}^{-1}}(\Sigma)}
    + e^{\frac{C}{\rho_0}}\norm*{u}_{\semiclassicalSobolev{s-1, -\beta_++\delta}{\abs*{\sigma}^{-1}}(\Sigma_{\rho < \rho(\rTrap)/2})}
    .
  \end{equation*}
  Then, taking $\abs*{\sigma}\gg1$ sufficiently large, we can conclude
  by absorbing the last term on the \RHS{} into the first term on the
  \LHS.
\end{proof}

We now show a consequence of \zcref{prop:hf-spectral-admissibility},
which we will use to control the time-decay of the non-low-frequency
components of the solutions to the conformal wave equation.
\begin{lemma}
  \label{lemma:high-energy-resolvent-regularity}
  Let $m\in \Natural_0$, then
  $\partial_{\sigma}^m\widehat{\conformalWaveOp}_{\Metric}(\sigma)^{-1}:
  \bSobolev{s,\ell-1}(\Sigma)\to \bSobolev{s-m,\ell}(\Sigma)$ is
  bounded for $\sigma, s, \ell$ as in
  \zcref{eq:low-energy-resolvent-estimate:parameter-conditions}. Similarly,
  the operator
  \begin{equation*}
    \partial_{\sigma}^m\widehat{\conformalWaveOp}_{\Metric}(\sigma)^{-1}:
    \semiclassicalSobolev{s,\ell+1}{\abs*{\sigma}^{-1}}(\Sigma)
    \to \abs*{\sigma}^{-1+(m+1)}\semiclassicalSobolev{s-m,\ell}{\abs*{\sigma}^{-1}}(\Sigma)
  \end{equation*}
  is uniformly bounded for $s, \ell, \sigma$ as in
  \zcref{eq:low-energy-resolvent-estimate:parameter-conditions}.
\end{lemma}
\begin{proof}
        
  We first observe from \zcref[cap]{lemma:wave-operator:b-decomposition} that
  $\partial_{\sigma}\conformalWaveOp_{\Metric}(\sigma)\in
  \rho^{-1}\bDiff^1(\Sigma) + \sigma C^{\infty}(\Sigma)$. We then use that
  \begin{equation*}
    \partial_{\sigma}\widehat{\conformalWaveOp}_{\Metric}(\sigma)^{-1}
    = -\widehat{\conformalWaveOp}_{\Metric}(\sigma)^{-1}\circ \partial_{\sigma}\widehat{\conformalWaveOp}_{\Metric}(\sigma)\circ \widehat{\conformalWaveOp}_{\Metric}(\sigma)^{-1}
  \end{equation*}
  maps
  \begin{equation*}
    \semiclassicalSobolev{s,\ell-1}{\abs*{\sigma}^{-1}}(\Sigma)
    \xrightarrow{\widehat{\conformalWaveOp}_{\Metric}(\sigma)^{-1}}
    \semiclassicalSobolev{s,\ell}{\abs*{\sigma}^{-1}}(\Sigma)
    \xrightarrow{\partial_{\sigma}\widehat{\conformalWaveOp}_{\Metric}(\sigma)}
    \abs*{\sigma}\semiclassicalSobolev{s-1,\ell-1}{\abs*{\sigma}^{-1}}(\Sigma)
    \xrightarrow{\widehat{\conformalWaveOp}_{\Metric}(\sigma)^{-1}}
    \abs*{\sigma}\semiclassicalSobolev{s-1,\ell}{\abs*{\sigma}^{-1}}(\Sigma).
  \end{equation*}
  An inductive argument proves the lemma for $m\ge 1$. 
\end{proof}

\section{Sharp decay}
\label{sec:sharp-decay}

We are now ready to address the precise late-time asymptotics of
solutions to the conformal wave equation.

\subsection{Resolvent expansion}

We begin by proving a resolvent expansion for
$\widehat{\conformalWaveOp}_{\Metric}(\sigma)^{-1}f$.

\begin{theorem}
  \label{thm:resolvent-expansion}
  Let $\alpha\in (0,1)$, and let
  $f=f(x)\in \conormalSpace{\beta_++\alpha}(\Sigma)$. Define
  \begin{equation}
    \label{eq:threshold-iteration:def}
    \ThresholdIteration = \bfloor*{\beta_+-\beta_-}.
  \end{equation}
  For positive
  frequencies, the resolvent acting on $f$ is of the form
  \begin{align*}
    \widehat{\conformalWaveOp}_{\Metric}(\sigma)^{-1}f
    ={}&  u_{\sing}(\sigma) + u_{\reg}(\sigma),    
  \end{align*}
  where, denoting $\gamma = \beta_+-\beta_-\mod 1$,
  \begin{align*}
    u_{\sing}\in{}&\conormalSpace{\beta_--, ((\beta_+, 0), \beta_-+1-),((2\bRange,0),2\bRange+1-)}(\resolvedSpace),
    \\
    u_{\reg}\in{}& C^{\infty}([0,1)_{\sigma}; \conormalSpace{\beta_+ - \ThresholdIteration + 1-}(\Sigma))
                   + \conormalSpace{\beta_-+\gamma+\alpha-, \beta_++\alpha-, (\bfloor{2\bRange},0),2\bRange+\alpha-)}(\resolvedSpace),
  \end{align*}
  where the leading-order term at $\zfResSpace$ is
  $c_{\Sigma}(f)\widehat{\sigma}^{2\bRange}\blowingupStationarySol_0$, where
  \begin{equation}
    \label{eq:c-Sigma:def}
    c_{\Sigma}(f) = c_{\Sigma}\bangle*{f, u^*_{(\beta_+^{*})}}_{L^2(\Sigma)},\qquad c_{\Sigma} \in \Complex. 
  \end{equation}
\end{theorem}

The proof of \zcref{thm:resolvent-expansion} utilizes an iteration scheme, which we describe below. Define
\begin{equation*}
  f_0 = f,\qquad  u_0 = \widehat{\conformalWaveOp}_{\Metric}(0)^{-1}f_0. 
\end{equation*}
We then define iteratively,
\begin{equation}
  \label{eq:iteration-scheme:f-u:iterative-def}
  f_i = -\sigma^{-1}\left( \widehat{\conformalWaveOp}_{\Metric}(\sigma) - \widehat{\conformalWaveOp}_{\Metric}(0)\right)u_{i-1},\qquad
  u_i = \widehat{\conformalWaveOp}_{\Metric}(0)^{-1}f_i.
\end{equation}
We see that
\begin{align*}
  \widehat{\conformalWaveOp}_{\Metric}(\sigma)^{-1}f
  ={}& \widehat{\conformalWaveOp}_{\Metric}(0)^{-1}f
       + \left( \widehat{\conformalWaveOp}_{\Metric}(\sigma)^{-1}
       - \widehat{\conformalWaveOp}_{\Metric}(0)^{-1}\right)f\\
  ={}& \widehat{\conformalWaveOp}_{\Metric}(0)^{-1}f
       - \sigma \widehat{\conformalWaveOp}_{\Metric}(\sigma)^{-1}\left( \sigma^{-1}\left( \widehat{\conformalWaveOp}_{\Metric}(\sigma) - \widehat{\conformalWaveOp}_{\Metric}(0) \right) \widehat{\conformalWaveOp}_{\Metric}(0)^{-1}f\right)\\
  ={}&u_0 + \sigma\widehat{\conformalWaveOp}_{\Metric}(\sigma)^{-1}f_1. 
\end{align*}
Iterating the expansion, we see that
\begin{equation}
  \label{eq:iteration-scheme}
  \widehat{\conformalWaveOp}_{\Metric}(\sigma)^{-1}f
  ={} \sigma^k\widehat{\conformalWaveOp}_{\Metric}(\sigma)^{-1}f_{k} + \sum_{i=0}^{k-1}\sigma^iu_i.
\end{equation}
The main heuristics are as follows.
\begin{itemize}
\item
  $\widehat{\conformalWaveOp}_{\Metric}(\sigma) -
  \widehat{\conformalWaveOp}_{\Metric}(0) \in \sigma
  \rho^{-1}\bDiff^1(\Sigma)$, typically gaining one order in $\sigma$
  while losing one order of decay in $\rho$. 
\item $\widehat{\conformalWaveOp}_{\Metric}(0)^{-1}$ typically does
  not change the order.
\end{itemize}
Thus, at some point, $f_k$ will exhaust all its $\rho$-decay, and
contribute a singular term in $\sigma$, which occurs exactly at the
threshold iteration $\ThresholdIteration$.
We remark that since $\beta_+ > 1$ and $\beta_- < 0$, we know that
$\ThresholdIteration\ge1$.

\subsubsection{First iteration}

We have the following lemma, which shows us where the iteration scheme
is forced to start in the hierarchy of $\rho$-decay. The fact that the
hierarchy starts with $\rho^{\beta_+}$ decay arises out of the
properties of the stationary solutions of
$\conformalWaveOp_{\Metric}$.
\begin{lemma}
  \label{lemma:first-iteration}
  Fix $\alpha\in (0,1)$. Then for $f\in \conormalSpace{\beta_++\alpha}(\Sigma)$, we have that
  \begin{equation*}
    \widehat{\conformalWaveOp}_{\Metric}(0)^{-1}f = c_{(0)}\rho^{\beta_+} + \widetilde{u}_0, \qquad
    \widetilde{u}_0 \in \conormalSpace{\beta_++\alpha-}(\Sigma),
  \end{equation*}
  where
  \begin{align}
    \label{eq:c-0-def}
    c_{(0)}
    ={}& -\frac{1}{4\pi(2\beta_++1)\renormLapse(r_{\EventHorizon})}\bangle*{f, u_{\beta_+^{*}}^{*}}_{L^2(\Sigma)}.
  \end{align}
\end{lemma}
\begin{proof}
  Using \zcref{eq:stationary-operator:invertibility}, we have that 
   $u\vcentcolon= \widehat{\conformalWaveOp}_{\Metric}(0)^{-1}f \in
  \conormalSpace{\beta_+-}(\Sigma)$. As a result, we have that
  \begin{equation}
    \label{eq:first-iteration:L0u-eqn}
    L_0u = f - \left( \rho L_1 + \widetilde{L} \right)u
    \in
    \conormalSpace{\beta_++\alpha}(\Sigma)
    + \conormalSpace{\beta_+-}(\Sigma)
    = \conormalSpace{\beta_+-}(\Sigma).
  \end{equation}
  Let $\chi_{\partial}\in C^{\infty}(\Sigma)$ denote a cutoff which is
  identically $1$ near $\partial \Sigma$ and supported in a slightly
  larger neighborhood of $\partial \Sigma$. Then, using
  \zcref[cap]{lemma:wave-operator:b-decomposition}, we have that
  \begin{equation*}
        L_0(u_{\partial}) = f_{\partial}\in \conormalSpace{\beta_+-}(\Sigma),\qquad
    u_{\partial}\vcentcolon \chi_{\partial}u \in \conormalSpace{\beta_+-}(\Sigma).
  \end{equation*}
  We can now use this equation to establish better decay of
  $u_{\partial}$. Recall that $\widehat{u_{\partial}}(\xi)$, the
  Mellin transform of $u_{\partial}$ is given by
  \begin{equation}
    \label{eq:first-iteration:Mellin-transform-recall}
    \widehat{u_{\partial}}(\xi)\vcentcolon= \int \rho^{-\ImagUnit\xi}u_{\partial}(\rho) \frac{d\rho}{\rho},
  \end{equation}
  where we have suppressed the dependence on the spherical
  coordinates.

  Then taking the Mellin transform of
  \zcref{eq:first-iteration:L0u-eqn} and recalling the form of
  $L_0$ from \zcref[cap]{lemma:wave-operator:b-decomposition}, we
  have that
  \begin{equation*}
    \widehat{L_0}(\xi) \widehat{u_{\partial}}(\xi) = \widehat{f_{\partial}}(\xi), \qquad
    \widehat{L_0}(\xi) \vcentcolon= \renormLapse(\ImagUnit\xi)^2 + \renormLapse(\ImagUnit\xi) + \LaplacianAngular - r^2V.
  \end{equation*}
  We also decompose
  \begin{equation*}
    \frac{1}{\renormLapse}L_0 = \mathcal{L}_0 + \rho\bDiff^2(\Sigma), \qquad
    \mathcal{L}_0 = \evalAt*{\renormLapse^{-1}L_0}_{\rho=0},
  \end{equation*}
  to see that 
  \begin{equation*}
    \widehat{\mathcal{L}_0}(\xi)
    = (\ImagUnit\xi)^2 
    + (\ImagUnit\xi)
    - G_{\ell},
  \end{equation*}
  where $G_{\ell}$ is as defined in
  \zcref{eq:stationary-operator:G-ell:def}.
  
  From the definition of the Mellin transform of $u_{\partial}$ in
  \zcref{eq:first-iteration:Mellin-transform-recall} and the
  control in \zcref{eq:first-iteration:L0u-eqn}, we have that
  $\widehat{u_{\partial}}(\xi)$ is holomorphic in
  $\Im\xi > -\beta_+$. Moreover, it satisfies the
  estimates
  \begin{equation*}
    \norm*{\widehat{u_{\partial}}(\xi)}_{H^s(\Sphere^2)}
    \le C_{sN\varepsilon} \bangle*{\xi}^{-N},\qquad
    -\beta_++\varepsilon<\Im \xi < 0
  \end{equation*}
  for all $s, N\in \Real$ and small $\varepsilon>0$.
  Similarly,
  \begin{equation*}
    \norm*{\widehat{f_{\partial}}(\xi)}_{H^s(\Sphere^2)}
    \le C_{sN\varepsilon} \bangle*{\xi}^{-N},\qquad
    -\beta_++\varepsilon<\Im \xi < 0.
  \end{equation*}
            Expanding $\widehat{u_{\partial}}(\xi)$ into spherical harmonics, we see that
  \begin{equation*}
    \widehat{u_{\partial}} = \sum u_{m\ell}(\xi)Y_{m\ell},\qquad
    \widehat{f_{\partial}} = \sum f_{m\ell}(\xi) Y_{m\ell},\qquad
    \evalAt*{\widehat{L_0}(\xi)}_{\mathcal{Y}_{\ell}}
    = \renormLapse(\ImagUnit\xi)^2
    + \renormLapse(\ImagUnit\xi) 
    - \ell(\ell+1)
    - r^2V,
  \end{equation*}
  where
  \begin{equation*}
    \mathcal{Y}_{\ell} \vcentcolon= \operatorname{span}\{Y_{m\ell}\}.
  \end{equation*}
  In particular, 
  $\evalAt*{\widehat{\mathcal{L}_0}(\xi)}_{\mathcal{Y}_{\ell}}$ is
  invertible for $\ImagUnit\xi\neq \frac{-1\pm\sqrt{1+4G_{\ell}}}{2}$,
  where $G_{\ell}$ is defined in
  \zcref{eq:stationary-operator:G-ell:def}, and 
  \begin{equation*}
    \ell_1<\ell_2\implies G_{\ell_1}< G_{\ell_2}, \qquad 0<G_0.
  \end{equation*}
          Then, we see that
  $\evalAt*{\widehat{\mathcal{L}_0}(\xi)}_{\mathcal{Y}_{\ell}}^{-1}f_{m\ell}(\xi)$
  is holomorphic in $\Im \xi > -\beta_+$. 

  In particular, taking the inverse Mellin transform,
  \begin{equation*}
    u_{\partial}(\rho)
    = \frac{1}{2\pi}\int_{\Im\xi=-\beta_++\varepsilon}\rho^{\ImagUnit\xi}\widehat{\mathcal{L}_0}(\xi)^{-1}\widehat{f_{\partial}}(\xi)\,d\xi,
  \end{equation*}
  we see that we can shift the contour of integration through the pole
  at $\xi = -\ImagUnit\beta_+$ to $\Im\xi = -\beta_{1,+}+\varepsilon$,
  $\varepsilon<\alpha$. The residue theorem then gives that
  \begin{equation*}
    u_{\partial}(\rho)\in c_{(0)}\rho^{\beta_+} + \conormalSpace{\beta_{1,+}-}(\Sigma).
  \end{equation*}
  In particular, this implies that
  \begin{equation}
    \label{eq:first-iteration:partial-expansion}
    u(\rho) = c_{(0)}\rho^{\beta_+}  + \widetilde{u}_{(0)}, \qquad
    \widetilde{u}_{(0)} \in \conormalSpace{\beta_++\varepsilon}(\Sigma). 
  \end{equation}

  We now illustrate how to compute the constant $c_{(0)}$. Let
  $\chi_{\varepsilon}(\rho) = \chi(\rho\varepsilon^{-1})$, where
  $\chi\in C^{\infty}([0, \infty))$ vanishes near $0$ and is
  identically $1$ on $[1, \infty)$.
  
  We then have that
  \begin{align}
    0 ={}& \bangle*{u, \widehat{\conformalWaveOp}_{\Metric}(0)^{*}u_{(\beta_+^*)}^{*}}_{L^2(\Sigma)}\notag\\
    ={}&  \lim_{\varepsilon\to 0}\bangle*{\chi_{\varepsilon}u, \widehat{\conformalWaveOp}_{\Metric}(0)^{*}u_{(\beta_+^*)}^{*}}_{L^2(\Sigma)}\notag\\
    ={}& \lim_{\varepsilon\to 0}\bangle*{\widehat{\conformalWaveOp}_{\Metric}(0)\chi_{\varepsilon}u, u_{(\beta_+^*)}^{*}}_{L^2(\Sigma)}\notag\\
    ={}& \bangle*{f, u_{(\beta_+^*)}^{*}}_{L^2(\Sigma)}
         + \lim_{\varepsilon\to 0}\bangle*{\left[ \widehat{\conformalWaveOp}_{\Metric}(0), \chi_{\varepsilon} \right]u, u_{(\beta_+^*)}^{*}}_{L^2(\Sigma)}. \label{eq:first-iteration:constant-computation:aux0}
  \end{align}
  To see the value of $c_{(0)}$, we use
  \zcref{eq:first-iteration:partial-expansion} to write that 
  \begin{align}
    & \lim_{\varepsilon\to 0}\bangle*{\left[ \widehat{\conformalWaveOp}_{\Metric}(0), \chi_{\varepsilon} \right]u, u_{(\beta_+^*)}^{*}}_{L^2(\Sigma)}\notag\\
    ={}& \lim_{\varepsilon\to 0}\bangle*{\left[ \widehat{\conformalWaveOp}_{\Metric}(0), \chi_{\varepsilon} \right]\left( c_{(0)}\rho^{\beta_+}  + \widetilde{u}_{(0)} \right) , u_{(\beta_+^*)}^{*}}_{L^2(\Sigma)}\notag\\
    ={}& c_{(0)}\lim_{\varepsilon\to 0}\bangle*{\left[ \widehat{\conformalWaveOp}_{\Metric}(0), \chi_{\varepsilon} \right]\rho^{\beta_+}, u_{(\beta_+^*)}^{*}}_{L^2(\Sigma)}
         + \lim_{\varepsilon\to 0}\bangle*{\left[ \widehat{\conformalWaveOp}_{\Metric}(0), \chi_{\varepsilon} \right]\widetilde{u}_{(0)}, u_{(\beta_+^*)}^{*}}_{L^2(\Sigma)}.
         \label{eq:first-iteration:constant-computation:aux1}
  \end{align}
  We first consider how to handle the second term. Observe that since
  $\abs*{d\mu_{\Sigma}}$ is a smooth positive multiple of
  $drd\mu_{\Sphere^2} =
  \rho\abs*{\frac{d\rho}{\rho}d\mu_{\Sphere^2}}$,
  \begin{equation*}
    \lim_{\varepsilon\to0}X_{\varepsilon}=\lim_{\varepsilon\to0}Y_{\varepsilon}=0\implies
    \lim_{\varepsilon\to 0}\bangle*{X_{\varepsilon}, Y_{\varepsilon}}_{\rho^{-\frac{-1+\delta}{2}}L^2(\Sigma)} = 0
  \end{equation*}
  Then, we observe that
  $\left[ \widehat{\conformalWaveOp}_{\Metric}(0), \chi_{\varepsilon}
  \right] \in \bDiff^1$ converges to $0$ strongly as an operator
  $\conormalSpace{\beta}(\Sigma) \to \conormalSpace{\beta}(\Sigma)$
  for any $\beta\in \Real$. Thus,
  \begin{equation*}
    \left[ \widehat{\conformalWaveOp}_{\Metric}(0), \chi_{\varepsilon}
    \right]\widetilde{u}_{(0)}\to 0 \qquad \text{in } \conormalSpace{\beta_++1}(\Sigma),
  \end{equation*}
  and as a result,
  \begin{equation}
    \label{eq:first-iteration:constant-computation:aux2}
    \bangle*{\left[ \widehat{\conformalWaveOp}_{\Metric}(0), \chi_{\varepsilon} \right]\widetilde{u}_{(0)}, u_{(\beta_{+}^{*})}^{*}}_{L^2(\Sigma)} \to 0. 
  \end{equation}
  Similarly, recall that
  \begin{equation*}
    \widehat{\conformalWaveOp}_{\Metric}(0)
    = \renormLapse(r_{\EventHorizon})\left((\rho\partial_{\rho})^2 + \rho\partial_{\rho}  \right)
    + \LaplacianAngular
    - r_{\EventHorizon}^2V
    + \rho\bDiff^{\le 2},
  \end{equation*}
  and that
  $\left[\bDiff^{\le 2}, \chi_{\varepsilon} \right]\in \bDiff^{\le 1}$
  converges to $0$ strongly as an operator
  $\conormalSpace{\beta}(\Sigma)\to \conormalSpace{\beta}(\Sigma)$ for
  any $\beta\in \Real$. Thus,
  \begin{equation*}
    \left[\rho\bDiff^{\le 2}, \chi_{\varepsilon} \right]\rho^{\beta_+}\to 0,\qquad \text{in }\conormalSpace{\beta_++1}(\Sigma),
  \end{equation*}
  so we also have that
  \begin{equation}
    \label{eq:first-iteration:constant-computation:aux3}
    \bangle*{\left[\rho\bDiff^{\le 2}, \chi_{\varepsilon} \right]\rho^{\beta_+}, u_{(0)}^{*}}
    \to 0. 
  \end{equation}

  Recalling now that the leading-order term of $u_{(\beta_+^{*})}^{*}$
  is $\rho^{\beta_+^{*}}$, 
  \begin{align*}
    &\lim_{\varepsilon\to 0}\bangle*{\left[\widehat{\conformalWaveOp}_{\Metric}(0), \chi_{\varepsilon}  \right]\rho^{\beta_+}, \rho^{\beta_+^{*}}}\\
    ={}& \vol(\Sphere^2)\lim_{\varepsilon\to 0}\int_0^{\infty}
         \rho^{\beta_+^{*}}\left[
         \renormLapse(r_{\EventHorizon})(\rho\partial_{\rho})^2
         + \renormLapse(r_{\EventHorizon})\rho\partial_{\rho},
         \chi_{\varepsilon} 
         \right]\rho^{\beta_+}\rho\frac{d\rho}{\rho}\\
    ={}& \renormLapse(r_{\EventHorizon})\vol(\Sphere^2)
         \lim_{\varepsilon\to 0}\int_0^{\infty}
         \rho^{-1-\beta_+}\left( \rho\partial_{\rho}\left[\rho\partial_{\rho},\chi_{\varepsilon}\right]
         + \left[\rho\partial_{\rho},\chi_{\varepsilon}\right](\rho\partial_{\rho} + 1) \right)
         \rho^{\beta_+}\rho\frac{d\rho}{\rho}\\
    ={}& \renormLapse(r_{\EventHorizon})\vol(\Sphere^2)
         \lim_{\varepsilon\to 0}\int_0^{\infty}
         (-\rho\partial_{\rho}\rho^{-\beta_+}) [\rho\partial_{\rho}, \chi_{\varepsilon}]\rho^{\beta_+}
         + (\beta_++1)\rho^{-\beta_+}[\rho\partial_{\rho}, \chi_{\varepsilon}]\rho^{\beta_+}\frac{d\rho}{\rho}\\
    ={}& 4(2\beta_++1)\pi\renormLapse(r_{\EventHorizon}).
  \end{align*}
  
  Combining
  \zcref{eq:first-iteration:constant-computation:aux0,eq:first-iteration:constant-computation:aux3,eq:first-iteration:constant-computation:aux2,eq:first-iteration:constant-computation:aux1}, and noting that subleading-order terms do not contribute to the limit in \zcref{eq:first-iteration:constant-computation:aux1}, 
  we have that
  \begin{align*}
    c_{(0)}
    ={}& -\frac{1}{4\pi(2\beta_++1)\renormLapse(r_{\EventHorizon})}\bangle*{f, u_{\beta_+^{*}}^{*}}_{L^2(\Sigma)}.
  \end{align*}

  We now sharpen the asymptotics of $u$ further by plugging the
  partial expansion in \zcref{eq:first-iteration:partial-expansion}
  into \zcref{eq:first-iteration:L0u-eqn}. Using the fact that $L_0(w_0)=0$,
  \begin{align*}
    L_0\widetilde{u}
    ={}& f - \rho L_1(c_{(0)}\rho^{\beta_+}) - \rho L_1(\widetilde{u}_0) + \widetilde{L} u
         \in   - c_{(0)}\beta_+\renormLapse'(r_{\EventHorizon})\rho^{\beta_+ +1} + \conormalSpace{\beta_++\alpha}(\Sigma)
                  ,
  \end{align*}
  where we used the fact that
  $\widetilde{u}_{(0)} \in \conormalSpace{\beta_{1,+}-}(\Sigma)$. A
  basic contour deformation argument using the Mellin transform then
  yields that
  $\widetilde{u}\in \conormalSpace{\beta_++\alpha-}(\Sigma)$, as
  desired. 
\end{proof}

\subsubsection{The intermediate iterations}

Next, we detail the intermediate sequence of iterations. These adhere
to the heuristics of the iteration scheme discussed at the beginning
of \zcref{sec:sharp-decay}.

\begin{lemma}
  \label{lemma:middle-iterations}
  Let $\Metric$ be an \eRNdS{} spacetime for which
  $\bRange\not\in \frac{1}{2}\mathbb{Z}$. Then for $f_i, u_i$ defined
  as in \zcref{eq:iteration-scheme:f-u:iterative-def}, we have that
  \begin{equation*}
    \begin{split}
      f_i ={}& c_{(i)}\rho^{\beta_+-i} + \conormalSpace{\beta_+-i+\alpha-}(\Sigma),\\
      u_i ={}& c_{(i)}\rho^{\beta_+-i} + \conormalSpace{\beta_+-i+\alpha-}(\Sigma), 
    \end{split}    
  \end{equation*}
  where for $i\ge 1$,
  \begin{equation*}
    c_{(i)} = c_{(0)} (2\ImagUnit)^i\prod_{j=0}^{i-1}(\beta_+-j).
  \end{equation*}
\end{lemma}
\begin{proof}
  The proof follows inductively. We show in detail how to prove the
  result for $f_1$ and $u_1$ given $f_0$ and $u_0$. The higher-order
  cases follow similarly.  From the expression for $u_0$ in
  \zcref{lemma:first-iteration} and
  \zcref{eq:wave-operator:low-freq-approximation}, we have that
  \begin{equation*}
    \begin{split}
      f_1(\sigma) ={}& -\sigma^{-1}\left( \widehat{\conformalWaveOp}_{\Metric}(\sigma) -   \widehat{\conformalWaveOp}_{\Metric}(0)\right)u_0
                       = -2\ImagUnit\beta_+c_{(0)}\rho^{\beta_+-1} + \widetilde{f}_1(\sigma),\qquad
                       \widetilde{f}_1(\sigma) \in \conormalSpace{\beta_+-1+\alpha}(\Sigma). 
    \end{split}  
  \end{equation*}
  Then,
  \begin{equation*}
    u_1 = \widehat{\conformalWaveOp}_{\Metric}(0)^{-1}f_1(\sigma)
    = \widehat{\conformalWaveOp}_{\Metric}(0)^{-1}\left( -2\beta_+c_{(0)}\rho^{\beta_+-1} + \widetilde{f}_1(\sigma) \right).
  \end{equation*}
  We then write that
  \begin{equation*}
    L_0u_1 = -2\beta_+c_{(0)}\rho^{\beta_+-1} + \conormalSpace{\beta_+-1+\alpha-}(\Sigma). 
  \end{equation*}
  Passing to the Mellin transform, we see that there will be a simple
  pole at $\sigma = -\ImagUnit(\beta_+-1)$ from
  $\widehat{\rho^{\beta_+-1}\chi_{\partial}(\xi)}$.       
  As a result, repeating the proof of \zcref{lemma:first-iteration}
  will yield that we can solve
  \begin{equation*}
    L_0u_1' \in \conormalSpace{\beta_+-1+\alpha-}(\Sigma), \qquad
    u_1' \vcentcolon= u_1 + 2\ImagUnit\beta_+c_{(0)}\rho^{\beta_+-1},
  \end{equation*}
  to yield that
  $u_1' \in c_{(1)}\rho^{\beta_+-1} +
  \conormalSpace{\beta_+-1+\alpha-}(\Sigma)$ for
  $c_{(1)} = 2\ImagUnit\beta_+c_{{(0)}}$.
\end{proof}

\subsubsection{The final iteration}

\begin{lemma}
  \label{lemma:final-iteration}
  We have that
  $u_{\ThresholdIteration} = c_{(\ThresholdIteration)} +
  \widetilde{u}_{\ThresholdIteration}$, where $\widetilde{u}\in \conormalSpace{\beta_-+\gamma+\alpha-, \beta_++\alpha-, ((k_{*},0),k_{*}+\gamma+\alpha-)}(\resolvedSpace).$
\end{lemma}
\begin{proof}
  From \zcref{lemma:middle-iterations} and the iterative definition of
  $f_i, u_i$ in \zcref{eq:iteration-scheme:f-u:iterative-def}, we have that
  \begin{equation*}
    f_{\ThresholdIteration} = c_{\ThresholdIteration}\rho^{\beta_+-k_{*}} + \widetilde{f}_{\ThresholdIteration},
    \qquad
    \widetilde{f}_{\ThresholdIteration} \in \conormalSpace{\beta_+-k_{*}+\alpha}(\Sigma)
  \end{equation*}
  where we note that
  \begin{equation*}
    \beta_-\le \beta_+-k_{*} \le \beta_-+1.
  \end{equation*}
  Since we have that $\bRange\not\in \frac{1}{2}\mathbb{Z}$, we have that
  \begin{equation*}
    k_{*} = \lfloor\beta_+ - \beta_-\rfloor = 2\beta_{*} - \gamma,\qquad \gamma\in (0,1).
  \end{equation*}
  As a result, we see that
  $f_{k_{*}} = c_{(k_{*})}\rho^{\beta_-+\gamma} + \widetilde{f}_{k_{*}}$,
  $\widetilde{f}_{k_{*}}\in \conormalSpace{\beta_-+ \gamma +\alpha}(\Sigma)$.
  Then, via \zcref{prop:critical-inverse-wave:non-log}, we see that
  \begin{equation*}
    \widehat{\conformalWaveOp}_{\Metric}(\sigma)^{-1}\rho^{\beta_-+\gamma}
    \in \conormalSpace{\beta_--, ((\beta_--\gamma, 0), \beta_-+1-),((-\gamma,1),1-)}(\resolvedSpace),
  \end{equation*}
  where the leading-order term at $\zfResSpace$ is
  $\widehat{\sigma}^{-\gamma}\blowingupStationarySol_0$. We thus have that
  \begin{equation*}
    \sigma^{\ThresholdIteration}\widehat{\conformalWaveOp}_{\Metric}(\sigma)^{-1}\rho^{\beta_-}
    \in \conormalSpace{\beta_--, ((\beta_+,0),\beta_++1-),((2\bRange,0),2\bRange+ 1-)} (\resolvedSpace).
  \end{equation*}
  Then, combined with \zcref{lemma:middle-iterations}, we see from
  \zcref{eq:iteration-scheme} that
  \begin{align*}
    \widehat{\conformalWaveOp}_{\Metric}(\sigma)^{-1}f
    ={}& \sum_{i=1}^{k_{*}-1}\sigma^iu_i + \sigma^{k_{*}}\widehat{\conformalWaveOp}_{\Metric}(\sigma)^{-1}f_{k_{*}}\\
    ={}& \sum_{i=1}^{k_{*}-1}\sigma^iu_i
    + c_{(k_{*})}\sigma^{k_{*}}\widehat{\conformalWaveOp}_{\Metric}(\sigma)^{-1} \rho^{\beta_-+\gamma}
    + \sigma^{k_{*}}\widehat{\conformalWaveOp}_{\Metric}(\sigma)^{-1} \widetilde{f}_{k_{*}}.
  \end{align*}
  The remainder term is handled using
  \zcref{prop:low-energy-resolvent:regularity}, which yields that
  \begin{equation*}
    \sigma^{k_{*}}\widehat{\conformalWaveOp}_{\Metric}(\sigma)^{-1}\widetilde{f}_{k_{*}}
    \in \conormalSpace{\beta_-+\gamma+\alpha-, \beta_++\alpha-, ((k_{*},0),k_{*}+\gamma+\alpha-)}(\resolvedSpace).
  \end{equation*}
  This concludes the proof.
\end{proof}

\subsection{Late-time decay rates}

We now move onto proving the exact decay of $\psi$.

\subsubsection{Asymptotics away from the horizons}

We first describe the asymptotic time decay in compact spatial set
(away from the boundaries of $\Sigma$), before describing the more
general asymptotics. 
\begin{theorem}
  \label{thm:away-from-horizon-sharp-decay}
  Fix $\alpha\in (0,1)$ and
  $f= f(\tau,x)\in C_c^{\infty}(\Real_{\tau};
  \conormalSpace{\beta_++\alpha}(\Sigma))$ and let $\psi$ denote the
  unique forward solution of \zcref{eq:conformal-wave-equation}. Then,
  there exists some constant $c_M(f)$, which is a constant multiple of
  $c_{\Sigma}(f)$, as defined in \zcref{eq:c-Sigma:def} such that
  \begin{equation*}
    \abs*{\psi(\tau, x) - c_M(f)\blowingupStationarySol_0\tau^{-2\bRange-1}} \lesssim \tau^{-2\bRange-1+\alpha}.
  \end{equation*}
  \end{theorem}

\begin{proof}
  Using the Fourier transform, we express
  \begin{equation*}
    \psi(\tau, x) = \mathcal{F}^{-1}\left(\widehat{\conformalWaveOp}_{\Metric}(\sigma)^{-1}\widehat{f}\right)
    = \frac{1}{2\pi}\int_{\Real}e^{-\ImagUnit\sigma\tau}\widehat{\conformalWaveOp}_{\Metric}(\sigma)^{-1}\widehat{f}(\sigma, x)\,d\sigma. 
  \end{equation*}

  Now, let $\chi\in C^{\infty}_c(-1,1)$ be identically $1$ near
  $0$. We then split
  \begin{align*}
    \psi ={}& \psi_0 + \psi_1 + \psi_2,\\
    \widehat{\psi}_0(\sigma)\vcentcolon={}& \chi(\sigma)\widehat{\conformalWaveOp}_{\Metric}(\sigma)^{-1}\widehat{f}(0),\\
    \widehat{\psi}_1(\sigma)\vcentcolon={}& \sigma\chi(\sigma)\widehat{\conformalWaveOp}_{\Metric}(\sigma)^{-1}\left( \sigma^{-1}\left( \widehat{f}(\sigma) - \widehat{f}(0) \right) \right),\\
    \widehat{\psi}_2(\sigma)\vcentcolon={}& (1-\chi(\sigma))\widehat{\conformalWaveOp}_{\Metric}(\sigma)^{-1}\widehat{f}(\sigma). 
  \end{align*}
  We note that $\psi_2$ represents the high-energy component of $\psi$, and 
  from \zcref{lemma:high-energy-resolvent-regularity}, since we
  are assuming smoothness, $\widehat{\psi}_2(\sigma)$ is in fact
  Schwartz in $\sigma$ with values in
  $\conormalSpace{-\bRange-}(\Sigma)$.  This implies that
  $\psi_2(\tau, x)\in \mathcal{S}(\Real;
  \conormalSpace{-\bRange-}(\Sigma))$.

  We next consider $\psi_0$, the low energy piece of $\psi$. This is
  precisely the regime of \zcref{thm:resolvent-expansion}, which now yields that
  \begin{equation*}
    \widehat{\psi}_0(\sigma)\in  C^{\infty}([0,1)_{\sigma}; C^{\infty}(\Sigma^{\circ}))
    + \conormalSpace{k_{*}+\alpha-}([0,1)_{\sigma}; C^{\infty}(\Sigma^{\circ}))
    - c_{(0)}(f)\sigma^{k_{*}}\sigma^{\gamma}\left(\blowingupStationarySol_0 + \widetilde{w}\right),
\end{equation*}
where $\widetilde{w}\in C^{\infty}(\Sigma^{\circ})$.

  We also observe from the explicit expansion and the regular piece in
\zcref{thm:resolvent-expansion} that the smooth pieces for $\sigma<0$
and $\sigma>0$ can be combined (with the branch cut along
$-\ImagUnit\Real_+)$, to be
  \begin{equation*}
    \begin{split}
      \widehat{\psi}_0(\sigma)\in C^{\infty}((-1,1)_{\sigma}; C^{\infty}(\Sigma^{\circ}))
    + \sum_{\pm}\conormalSpace{k_{*}+\alpha-}(\pm[0,1)_{\sigma}; C^{\infty}(\Sigma^{\circ}))
    - c_{\Sigma}(f)\sigma^{k_{*}}(\sigma + \ImagUnit0)^{\gamma}.
    \end{split}
  \end{equation*}
  Finally, we observe that $\widehat{\psi}_1(\sigma)$ has an extra
  factor of $\sigma$ when compared to $\widehat{\psi}_0(\sigma)$ and
  therefore,
  $\widehat{\psi}_1(\sigma)\in
  \sum_{\pm}\conormalSpace{k_{*}+\alpha-}(\pm[0,1)_{\sigma};
  C^{\infty}(\Sigma^{\circ}))$.  Taking an inverse Fourier transform
  and using \zcref{lemma:final-fourier-transform} then yields the
  desired leading-order time decay.
                        \end{proof}

\subsubsection{Global asymptotics}

We now prove the global decay rates, notably now including a
neighborhood of the degenerate event horizon.
\begin{theorem}
  \label{thm:global-sharp-decay}
  Let $\alpha\in (0,1)$,
  $f\in C^{\infty}_c((0, \infty)_{\tau};
  \conormalSpace{\beta_++\alpha}(\Sigma))$, and denote by $\psi$ the
  unique forward solution to $\conformalWaveOp_{\Metric}\psi = f$. Then,
  \begin{equation*}
    \psi \in \conormalSpace{((0,0), \beta_+ + 1 + \alpha), ((\beta_++1, 0), \beta_++1-\alpha-),  ((2\bRange+1,0), 2\bRange+1+\alpha-))}(\Manifold_+), 
  \end{equation*}
  with leading-order terms given by
  \begin{enumerate}
  \item at $\mathcal{K}^+: c_M(f)\blowingupStationarySol_0\tau^{-(2\bRange+1)}$,
  \item at $I^+: c_M(f)\rho_{I^+}^{-\beta_+-1}\widetilde{\psi}_{I^+}$, where $\widetilde{\psi}_{I^+}\in \conormalSpace{((0,0),\beta_++1+\alpha-), ((2\beta_{*}+1,0),2\bRange+1+\alpha-)}(I^+)$. 
  \item at $\EventHorizon^+: \psi_{\operatorname{rad}}(\tau, \omega)$,
    where
    $\psi_{\operatorname{rad}}\in \conormalSpace{((\beta_++1,0),
      \beta_++1+\alpha-)}(\EventHorizon^+)$ satisfies
    \begin{equation*}
      \psi_{\operatorname{rad}}(\tau, \omega) - c_M'(f)\tau^{-\beta_+-1} \in \conormalSpace{\beta_++1+\alpha-}(\EventHorizon^+),\qquad \frac{c_M'(f)}{c_M(f)} \in \Real.
    \end{equation*}
  \end{enumerate}
\end{theorem}
An immediate corollary is that after a critical number of transversal
derivatives, $\psi$ blows up asymptotically along the event horizon,
even if one started with rapidly-decaying initial data.
\begin{corollary}
  \label{coro:instability}
  Under the same assumptions as \zcref{thm:global-sharp-decay}, we have that on
  $\mathcal{M}' = [0,1)_{\uptau} \times [0,1)_{\rho\tau} \times
  \partial\Sigma$  a neighborhood of
  $\EventHorizon^+\cap I^+\subset \Manifold_+$, 
  \begin{equation*}
    \partial_{\rho}^k\psi \in \conormalSpace{((0,0), \beta_++1+\alpha-k-), ((\beta+1-k, 0), \beta_++1+\alpha-k-)}(\Manifold').
  \end{equation*}
  In particular, along the horizon,
  \begin{equation*}
    \partial_{\rho}^k\psi(\rho=0, \tau, \omega) \in \conormalSpace{((\beta_++1-k, 0), \beta_++1+\alpha-k-)}(\EventHorizon^+),    
  \end{equation*}
  where $\conormalSpace{(\mathcal{E}, \alpha)}(\Sigma)$ measures the
  decay at $I^+$.
\end{corollary}
\begin{proof}
  The proof is immediate using the fact that
  \begin{equation*}
    \partial_{\rho} = \rho^{-1}\rho\partial_{\rho} = \rho_{I^+,0}^{-1}\rho_{I^+,0}\partial_{\rho_{I^+,0}}
    = (\rho\tau)^{-1}(\tau^{-1})^{-1} = \rho_{\EventHorizon, 1}^{-1}\rho_{I^+,1}^{-1}\rho_{\EventHorizon, 1}\partial_{\rho_{\EventHorizon, 1}}, 
  \end{equation*}
  on the domain of validity of each of the boundary defining pairs of $\EventHorizon^+, I^+$.
\end{proof}
\begin{remark}
  The leading order component on $\EventHorizon$ of $\psi$, referred to as
  $\psi_{\operatorname{rad}}$ in \zcref{thm:global-sharp-decay} is a renormalized radiation field
  on the degenerate event horizon (see also the definition of
  $\psi_{\operatorname{rad}}$ in \cite{hintzSharpVersionPrices2022},
  which is roughly $\tau$ times the radiation field).
\end{remark} 
We will prove \zcref{thm:global-sharp-decay} in several steps by
taking the inverse Fourier transform of the resolvent expansion we
found in \zcref{thm:resolvent-expansion}.
We first divide the resolvent expansion into high-frequency and
low-frequency components. Consider $\chi\in C^{\infty}_c((-1,1))$ be
identically $1$ near $0$ and split $\psi = \psi_0 + \psi_1 + \psi_2$,
\begin{align*}
  \psi ={}& \psi_0 + \psi_1 + \psi_2,\\
  \widehat{\psi}_0(\sigma)\vcentcolon={}& \chi(\sigma)\widehat{\conformalWaveOp}_{\Metric}(\sigma)^{-1}\widehat{f}(0),\\
  \widehat{\psi}_1(\sigma)\vcentcolon={}& \sigma\chi(\sigma)\widehat{\conformalWaveOp}_{\Metric}(\sigma)^{-1}\left( \sigma^{-1}\left( \widehat{f}(\sigma) - \widehat{f}(0) \right) \right),\\
  \widehat{\psi}_2(\sigma)\vcentcolon={}& (1-\chi(\sigma))\widehat{\conformalWaveOp}_{\Metric}(\sigma)^{-1}\widehat{f}(\sigma). 
\end{align*}
We note that $\psi_2$ represents the high-energy component of $\psi$, and 
from \zcref{lemma:high-energy-resolvent-regularity}, since we
are assuming smoothness, $\widehat{\psi}_2(\sigma)$ is in fact
Schwartz in $\sigma$ with values in
$\conormalSpace{-\bRange-}(\Sigma)$.  This implies that
$\psi_2(\tau, x)\in \mathcal{S}(\Real;
\conormalSpace{-\bRange-}(\Sigma))$. This then implies that
\begin{equation*}
  \psi_2 \in \conormalSpace{-\bRange-, \infty,\infty}(\Manifold_+).
\end{equation*}
To analyze $\widehat{\psi}_0$, we use \zcref{thm:resolvent-expansion}
to see that
\begin{align*}
  \widehat{\psi}_0(\sigma)&\in \widehat{\psi}_{0,\reg,1} + \widehat{\psi}_{0,\reg,2} + \widehat{\psi}_{0,\sing}, \\
  \widehat{\psi}_{0,\reg,1}&\in C^{\infty}([0,1)_{\sigma}; \conormalSpace{\beta_+-k_{*}+1-}(\Sigma)),\\
  \widehat{\psi}_{0,\reg,2}&\in \conormalSpace{\beta_-+\gamma+\alpha, \beta_++\alpha,((2\bRange,1),2\bRange + \alpha-)}(\resolvedSpace),\\
  \widehat{\psi}_{0,\sing}&\in - c_{(\ThresholdIteration)}(f)\sigma^{\ThresholdIteration}\left((\sigma+\ImagUnit0)^{\gamma}\blowingupStationarySol_0 + \widetilde{w}\right),
\end{align*}
where $\widetilde{w}\in  C^{\infty}(\Sigma)$.

We begin by analyzing the regular component of $\psi_0$. 
\begin{lemma}
  \label{lemma:global-sharp-decay:psi0-reg}
  Under the same assumptions as \zcref{thm:global-sharp-decay}, we have that 
              \begin{equation}
    \label{eq:global-sharp-decay:psi0-reg:non-log}
    \psi_{0,\reg}\in \conormalSpace{\beta_-+\gamma+\alpha-, \beta_++1+\alpha-, 2\bRange+1+\alpha-}(\Manifold_+). 
  \end{equation}

\end{lemma}
  
\begin{proof}

  We begin by noting that
  $\widehat{\psi}_{0,\reg,1}$ in $\pm\sigma$ can be glued together to
  give
  $$\widehat{\psi}_{0,\reg,1}\in C^{\infty}((-1,1)_{\sigma};
  \conormalSpace{\beta_+-k_{*}+1-}(\Sigma)).$$ We see therefore that
  $\psi_{0,\reg,1} = \mathcal{F}^{-1}(\widehat{\psi}_{0,\reg,1})\in
  \conormalSpace{\beta_-+1-, \infty, \infty}(\Manifold_+)$.

  On the other hand, to handle $\widehat{\psi}_{0,\reg,2}$, we let
  $\chi = \chi(\widehat{\sigma}) \in C^{\infty}_c(\Real)$ be a cutoff
  function identically $1$ near $0$, and consider gluing together the $\pm\sigma>0$
  pieces of $\widehat{\psi}_{0,\reg,2}$ to see that
  \begin{align*}
    \widehat{\psi}_{0,\reg,2}
    &= \widehat{\psi}_{0,\reg,2,0} + \sum_{\pm}\widehat{\psi}_{0,\reg,2,\pm},\\
    \widehat{\psi}_{0,\reg,2,0} &\in \conormalSpace{\beta_-+\gamma+\alpha-, \beta_++\alpha}(\resolvedSpaceTotal),\\
    \widehat{\psi}_{0,\reg,2,\pm} &\in \conormalSpace{\beta_-+\gamma+\alpha-, \beta_++\alpha, 2\bRange+\alpha-}(\resolvedSpaceTotal^{\pm}).
  \end{align*}
  We will first consider $(1-\chi)\widehat{\psi}_{0,\reg,2}$, in which
  $\widehat{\psi}_{0,\reg,2,\pm}$ play a dominant role. 
  Applying the inverse Fourier transform (recall
  \zcref{lemma:final-fourier-transform}), we see that
  \begin{equation}
    \label{eq:global-sharp-decay:psi0-reg:pm}
    \psi_{0,\reg,2,\pm} \in \conormalSpace{\beta_-+\gamma+\alpha, \beta_++\alpha+1-, 2\bRange+1+\alpha-}(\Manifold_+).
  \end{equation}

  On the other hand, we see that
  $\chi\widehat{\psi}_{0,\reg,2}\in \conormalSpace{\infty,
    \beta_++\alpha-}(\resolvedSpaceTotal)$, so in particular,
  \begin{equation}
    \label{eq:global-sharp-decay:psi0-reg:aux1}
    \chi\widehat{\psi}_{0,\reg,2}\in \conormalSpace{\beta_++\alpha-}\left( [0,1)_{\rho}; C^{\infty}_c(\Real_{\widehat{\sigma}}\times \partial\Sigma)\right). 
  \end{equation}
  We can therefore take an inverse Fourier transform and change
  variables to $\widehat{\sigma}$ to yield that
  \begin{align*}
    \frac{1}{2\pi}\int e^{-\ImagUnit\sigma\tau}\chi \widehat{\psi}_{0,\reg,2}\left( \rho, \widehat{\sigma}, \omega \right)d\sigma
    ={}& \frac{\rho}{2\pi}\int e^{-\ImagUnit\widehat{\sigma}\rho\tau}\chi \widehat{\psi}_{0,\reg,2}\left( \rho, \widehat{\sigma}, \omega \right)d\widehat{\sigma}\\
    ={}& \rho \mathcal{F}^{-1}_{\rho\tau\to \widehat{\sigma}}\left( \chi\widehat{\psi}_{0,\reg,2} \right)(\rho, \rho\tau, \omega).
  \end{align*}
  But from \zcref{eq:global-sharp-decay:psi0-reg:aux1}, this is bounded by
  $\rho\rho^{\beta_++\alpha-}\bangle*{\rho\tau}^{-N}$ for all $N>0$,
  and thus
  \begin{equation}
    \label{eq:global-sharp-decay:psi0-reg:0}
    \mathcal{F}^{-1}\left( \chi\widehat{\psi}_{0,\reg,2} \right) \in \conormalSpace{1+\beta_++\alpha-, 1+\beta_++\alpha-,
      \infty}(\Manifold_+).
  \end{equation}
  Combining
  \zcref{eq:global-sharp-decay:psi0-reg:pm,eq:global-sharp-decay:psi0-reg:0}
  directly yields \zcref{eq:global-sharp-decay:psi0-reg:non-log}.
              \end{proof}

Next we consider the singular contribution $\widehat{\psi}_{0,\sing}$,
which determines the decay rates of $\psi$ along $I^+$ and
$\mathcal{K}^+$.
\begin{lemma}
  \label{lemma:global-decay:sharp-decay-except-horizon}
   Under the same assumptions as \zcref{thm:global-sharp-decay},
  we have that 
  \begin{equation}
    \label{eq:global-decay:sharp-decay-except-horizon}
    \psi \in \conormalSpace{\beta_-, ((\beta_++1, 0),\beta_++1+\alpha-)), ((2\bRange+1,0),2\bRange+1+\alpha-)  }(\Manifold_+). 
  \end{equation}
\end{lemma}
\begin{proof}
  Note that $\sigma\partial_{\sigma} + \rho\partial_{\rho} - 2\bRange$
  annihilates the leading-order term of $u_{0,\sing}$ at
  $\tfResSpace$. Using \zcref{thm:resolvent-expansion}, we then define
  \begin{equation*}
    \widetilde{u}_{0,\sing} \vcentcolon= \left( \sigma\partial_{\sigma} + \rho\partial_{\rho} - \beta_+ \right)u_{0,\sing}
    \in \Sigma_{\pm}\conormalSpace{\beta_-+1-, \beta_++1-, ((2\bRange,0),2\bRange+1-)}(\resolvedSpaceTotal^{\pm}).
  \end{equation*}
  We note that $\widetilde{u}_{0,\sing}$ will have the same behavior
  as $u_{0,\sing}$ at $\bfResSpace$ and $\zfResSpace$. Now let $\chi$
  be a smooth cutoff that is the identity near $\zfResSpace$. We then
  have that
  \begin{equation*}    
    (1-\chi)\widetilde{u}_{0,\sing} \in \conormalSpace{\beta_-+1-, \beta_++1-, \infty}(\resolvedSpaceTotal^{\pm}) \subset \conormalSpace{\beta_++1-}\left( \pm[0,1)_\sigma; \conormalSpace{\beta_-}(\Sigma) \right).
  \end{equation*}
  We then have from \zcref{lemma:final-fourier-transform} that
  \begin{equation*}
    \mathcal{F}^{-}((1-\chi)\widetilde{u}_{0,\sing}) \in \conormalSpace{\beta_-, \beta_++2-, \beta_-+2-}(\Manifold_+). 
  \end{equation*}
  The main contribution in $\widetilde{u}_{0,\sing}$ comes from the
  portion near $\zfResSpace$. Recall that we have
  $\chi\widetilde{u}_{0,\sing}\in \Sigma_{\pm}\conormalSpace{\infty,
    \beta_++1-,
    ((2\bRange,0),2\bRange+1-)}(\resolvedSpaceTotal^{\pm})$. Observe
  that we can then write       \begin{equation}
    \label{eq:global:psi-0-sing:bf-tf:conormal-space}
    \begin{split}
      \chi\widetilde{u}_{0,\sing}
      ={}& \chi\widetilde{u}_{0,\sing,0} + \widetilde{u}_{0,\sing,1},\\
      \chi\widetilde{u}_{0,\sing,0}={}& \chi a(\rho, \omega)\widehat{\sigma}^{\bfloor{2\bRange}}(\widehat{\sigma}+ \ImagUnit0)^{\gamma},
                                        \qquad
                                        a \in \conormalSpace{\beta_-+1-}(\Sigma),\\
      \widetilde{u}_{0,\sing,1}\in{}& \conormalSpace{\infty, \beta_++1-, 2\bRange + 1-}(\resolvedSpaceTotal).
    \end{split}    
   \end{equation}
   We first consider $\widetilde{u}_{0,\sing,0}$, whose behavior at
   $\zfResSpace$ determines the leading-order behavior of $\psi$ at
   $\mathcal{K}^+$.  We can then compute that the inverse Fourier
   transform of $\widetilde{u}_{0,\sing,0}$ is
  \begin{align*}
    \frac{1}{2\pi}\int e^{-\ImagUnit\sigma\tau}\chi \widetilde{u}_{0,\sing,0}\left( \rho, \widehat{\sigma}, \omega \right)\,d\sigma
    ={}& \frac{\rho}{2\pi}\int e^{-\ImagUnit\widehat{\sigma}\rho\tau} \chi u_{0, \sing,0}(\rho, \widehat{\sigma}, \omega)\, d\widehat{\sigma}\\
    ={}& \rho\mathcal{F}^{-1}_{\rho\tau\to \widehat{\sigma}}(\chi u_{0, \sing,0})(\rho, \rho\tau, \omega).
  \end{align*}
  But then from \zcref{eq:global:psi-0-sing:bf-tf:conormal-space}, we
  see that this is bounded by
  $\rho\rho^{\beta_++1-}\bangle*{\rho\tau}^{-2\bRange-1}$, and in fact,
  \begin{equation}
    \label{eq:global:psi-0-sing:aux1}
    \mathcal{F}^{-1}(\widetilde{u}_{0,\sing,0})\in \conormalSpace{\beta_-+2-,\beta_++2-,((2\bRange+1,0),2\bRange+2)}(\Manifold_+),
  \end{equation}
  which gives the leading-order $\tau^{-2\bRange-1}$ decay rate of
  $\psi$ at $\mathcal{K}^+$.

  We now consider the contribution of $\widetilde{u}_{0,\sing,1}$,
  which will contribute the leading-order term at $I^+$. To this end,
  we observe that \zcref{eq:global:psi-0-sing:bf-tf:conormal-space} in
  fact implies that 
  \begin{equation*}
    \widetilde{u}_{0,\sing,1}\in{} \conormalSpace{2\bRange + 1-}\left( \pm[0,1)_{\sigma}; \conormalSpace{\beta_-}(\Sigma) \right)  \qquad \text{ for }\pm\sigma>0.
  \end{equation*}
  This in turn implies via \zcref{lemma:final-fourier-transform} that
  \begin{equation}
    \label{eq:global:psi-0-sing:aux2}
    \mathcal{F}^{-1}(\widetilde{u}_{0,\sing,1}) \in \conormalSpace{\beta_-, \beta_+ + 2-, 2\bRange + 2-}(\Manifold_+).
  \end{equation}
  Combining \zcref{eq:global:psi-0-sing:aux1,eq:global:psi-0-sing:aux2} yields that
  \begin{equation*}
    \widetilde{\psi}_{0,\sing} = (-\tau\partial_{\tau} + \rho\partial_{\rho} - (\beta_++1))\psi_{0,\sing}
    \in \conormalSpace{\beta_-, \beta_+ + 2-, ((2\bRange+1,0),2\bRange+2)}(\Manifold_+).
  \end{equation*}
  On the other hand, observe that
  \begin{equation*}
    -\tau\partial_{\tau} + \rho\partial_{\rho} - (\beta_++1)
    = \rho_{I^+, 0}\partial_{\rho_{I^+, 0}}
        - (\beta_++1)
    = \rho_{I^+, 1}\partial_{\rho_{I^+, 1}}
        - (\beta_++1)
    ,
  \end{equation*}
  so $-\tau\partial_{\tau} + \rho\partial_{\rho} - (\beta_++1)$
  precisely annihilates the $\rho_{I^+}^{\beta_++1}$ leading-order
  term at $I^+$. Integrating, we then see that the
  $\rho_{I^+}^{\beta_++1}$ leading-order term of $\psi_0$ at $I^+$, $\psi_{0, I^+}$ is
  equal to the inverse Fourier transform in $\sigma$ of the leading-order term of
  $u_{0,\sing}$ at $\tfResSpace$. That is, 
  \begin{equation*}
    \psi_{0, I^+} = \frac{1}{2\pi}\int_0^{\infty}e^{-\ImagUnit\sigma \tau}\sigma^{2\bRange}c_{(\Sigma)}(\widehat{f}(0))\left(\sigma_+^{\beta_-} \widetilde{u}(\widehat{\sigma}) H(\widehat{\sigma}) + \sigma_-^{\beta_-}\overline{\widetilde{u}}(-\widehat{\sigma}) H(-\widehat{\sigma}) \right),
  \end{equation*}
  where $H(\cdot)$ denotes the Heaviside function.
  We can compute this by changing variables to see that 
  \begin{align*}
    \psi_{0, I^+} ={}& \frac{1}{2\pi}c_{\Sigma}(\widehat{f}(0))\rho^{\beta_+}\int_0^{\infty}e^{-\ImagUnit\widehat{\sigma} \rho\tau}
    \widehat{\sigma}^{\beta_+}\widetilde{u}(\widehat{\sigma}) 
                       + e^{\ImagUnit\widehat{\sigma} \rho\tau}\widehat{\sigma}^{\beta_+}\overline{\widetilde{u}}(\widehat{\sigma}) \,d\widehat{\sigma}\\
    ={}& \frac{1}{\pi}c_{\Sigma}(\widehat{f}(0))\rho^{\beta_++1}\evalAt*{\Re\left(\int_0^{\infty}e^{-\ImagUnit\widehat{\sigma} \nu}
         \widehat{\sigma}^{\beta_+}\widetilde{u}(\widehat{\sigma})  \,d\widehat{\sigma}  \right)}_{\nu=\rho\tau}.
               \end{align*}
  Applying \zcref{lemma:final-fourier-transform}, we then see that
  \begin{equation*}
    \psi_{0, I^+} = c_{\Sigma}(\widehat{f}(0))\rho^{\beta_++1}\widetilde{\psi}_{0, I^+} , \qquad
    \widetilde{\psi}_{0, I^+} \lesssim (\rho\tau)^{-2\bRange-1},
  \end{equation*}
  as desired, concluding the proof of \zcref{lemma:global-decay:sharp-decay-except-horizon}.

\end{proof}

We can now improve the decay rate along the event horizon to the sharp rate.
\begin{lemma}
  
  Under the same assumptions as \zcref{thm:global-sharp-decay}, we
  have that
  \begin{equation*}
    \psi \in \conormalSpace{((0,0),\beta_++1+\alpha),((2\bRange+1,0),2\bRange+1+\alpha-)}(\Manifold'), 
  \end{equation*}
  and
  $\conormalSpace{\alpha, \beta}(\Manifold') =
  \nu^{\alpha}\uptau^{\beta}\conormalSpace{0,0}(\Manifold')$.
\end{lemma}
\begin{proof}
  We recall the notation
  \begin{equation*}
    \nu\vcentcolon= \rho_{\EventHorizon^+,1} = \rho\tau,\quad \uptau =  \rho_{I^+,1} = \tau^{-1},
  \end{equation*}
  near $\EventHorizon^+\subset \Manifold_+$. In this notation, we have that
  \begin{equation*}
    \partial_{\uptau} =  \tau\left(-\tau\partial_{\tau} + \nu\partial_{\nu} \right),\qquad
    \rho\partial_{\rho} = \nu\partial_{\nu}
  \end{equation*}
  in $\mathcal{M}'$.  We then have that
  \begin{equation*}
    \conformalWaveOp_{\Metric} = 2\nu^{-1}\left( A + R \right),\qquad
    A\vcentcolon= (\uptau\partial_{\uptau} - \nu\partial_{\nu})(\nu\partial_{\nu}) \in \bDiff^2(\Manifold'),\qquad
    R \in \nu\bDiff^2(\Manifold').
  \end{equation*}
        In fact, we actually have from
  \zcref{lemma:global-decay:sharp-decay-except-horizon} that
  $\psi\in \conormalSpace{\beta_-,
    ((\beta_++1,0),\beta_++1+\alpha-)}(\Manifold_+)$ and is a
  solution of
  \begin{equation*}
    \label{eq:global-decay:event-horizon:AR-eqn-for-psi}
    (A+R)\psi = f'\vcentcolon= \frac{1}{2}\nu f\in \conormalSpace{\beta_++1+\alpha, \infty}(\Manifold').
  \end{equation*}
  We now show how we can use the equation for $\psi$ to improve the
  regularity level of $\psi$ to
  $\psi\in \conormalSpace{\beta_- + \bceil{\beta_--1},
    ((\beta_++1,0),\beta_++1+\alpha-)}(\Manifold')$. We first
  demonstrate how to improve the regularity level to
  $\conormalSpace{\beta_- + 1,
    ((\beta_++1,0),\beta_++1+\alpha-)}(\Manifold')$. Further
  improvements follow a similar iteration.

  We rewrite \zcref{eq:global-decay:event-horizon:AR-eqn-for-psi} as
  \begin{equation*}
    A\psi = (\uptau\partial_{\uptau} - \nu\partial_{\nu})\psi'
    = f' - R\psi \in \conormalSpace{\beta_-+1, ((\beta_++1,0),\beta_++1+\alpha-)}(\Manifold').
  \end{equation*}
  In particular, this implies that if we consider
  $\psi\left(\nu = \frac{1}{2}, \uptau\right)\in
  \conormalSpace{\beta_++1}([0,1)_{\uptau})$ as initial data, and
  integrate to $\uptau\partial_{\uptau} - \nu\partial_{\nu}$ to
  $\nu=0$, we have that
  \begin{equation*}
    \psi' = \nu\partial_{\nu}\psi \in \conormalSpace{\beta_-+1, ((\beta_++1,0),\beta_++1+\alpha-)}(\Manifold'). 
  \end{equation*}
  Integrating once more and using the fact that $\beta_-+1 < 0$, we find that
  \begin{equation*}
    \psi \in \conormalSpace{\beta_-+1, ((\beta_++1,0),\beta_++1+\alpha-)}(\Manifold'). 
  \end{equation*}
  We can iterate this process $\bceil{\beta_--1}$, times until
  \begin{equation*}
    \psi \in \conormalSpace{\beta_- + \bceil{\beta_--1}, ((\beta_++1,0),\beta_++1+\alpha-)}(\Manifold').
  \end{equation*}
  Iterating the argument one more time, we find that since
  $\beta_- + \bceil{\beta_--1} + 1 \ge -1$, when we invert the regular
  singular operator $\nu\partial_{\nu}$, we pick up the $\nu^0$
  leading-order term of $\psi$ at $\EventHorizon^+$, so
  \begin{equation*}
    \psi\in \conormalSpace{((0,0),  \widetilde{\beta}_- + 1-), ((\beta_+,0),\beta_++1+\alpha-)}(\Manifold'), \qquad
    \widetilde{\beta}_- = \beta_- \mod 1,
  \end{equation*}
  so that the leading-order $\nu^0$ term of $\psi$, $\psi_{\operatorname{rad}}$ at
  $\EventHorizon^+$ itself has a leading-order term
  \begin{equation*}
    \psi_{\operatorname{rad}} - c_{\operatorname{rad}}(f)\uptau^{2\bRange+1} \in \conormalSpace{\beta_++1+\alpha-}([0,1)_{\uptau}), \qquad c_{\operatorname{rad}}(f)\in C^{\infty}(\partial\Sigma). 
  \end{equation*}
  Moreover, $c_{\operatorname{rad}}(f)$ matches the leading-order term
  of $\psi$ at $I^+$ as one approaches from
  $\EventHorizon^+$, i.e.
  \begin{equation*}
    c_{\operatorname{rad}}(f) = c_M(f)\lim_{(\rho\tau)\to 0} \widetilde{\psi}_{I^+}.
  \end{equation*}
  Finally, we see that we can now improve the decay
  of $\psi - \psi_{\operatorname{rad}}$ up to the
  $\nu^{\beta_++1+\alpha}$ decay of $f'$. This yields that
  \begin{equation*}
    \psi \in \conormalSpace{((0,0),\beta_++1+\alpha),((\beta_++1,0),\beta_++1+\alpha-)}(\Manifold') 
  \end{equation*}
  as desired. 
\end{proof}

Throughout this section, we have been focused on the forward forcing
problem. We now note that Cauchy problems can be reduced to forcing
problems.
\begin{corollary}
  \label{coro:cauchy-to-forward-forcing}
  Let $\psi_0, \psi_1\in C^{\infty}_c(\Sigma)$.\footnote{It suffices to assume that $\psi_0\in \conormalSpace{\beta_++\alpha}(\Sigma)$.} Then the solution $\psi$ of the initial value problem
  \begin{equation*}
    \conformalWaveOp_{\Metric}\psi = 0, \qquad \psi(0, \cdot) = \psi_0,\qquad \partial_{\tau}\psi(0, \cdot) = \psi_1(\cdot)
  \end{equation*}
  has the asymptotic behavior stated in \zcref{thm:global-sharp-decay} for
  $\alpha\in (0,1)$, with the constant $c_M(f)$ replaced by
  \begin{equation*}
    c_M(\psi_0,\psi_1)
    \vcentcolon=
    c_M\bangle*{-\evalAt*{\left([\conformalWaveOp_{\Metric}, \tau]\psi_0\right)}_{\tau=0} + \abs*{d\tau}^2\psi_1,  u_{(\beta_+)^{*}}^{*}}_{L^2(\Sigma)}, 
  \end{equation*}
  where $c_M\bangle*{f, u_{(\beta_+)^{*}}^{*}}_{L^2(\Sigma)} = c_M(f)$
  .
\end{corollary}
\begin{proof}
  Let $\chi_{\varepsilon}(\tau)$ be a cutoff such that $\chi((-\infty,\varepsilon])=0$ for,
  and $\chi([2\varepsilon, \infty))=1$, and let us define
  $\psi_+\vcentcolon= \chi\psi$, which vanishes in $\tau\le \varepsilon$ and satisfies
  \begin{equation*}
    \conformalWaveOp_{\Metric}\psi_+
    = [\conformalWaveOp_{\Metric}, \chi]\psi \in C^{\infty}_c(\Real_{\tau}; C^{\infty}_c(\Sigma^{\circ})). 
  \end{equation*}
  Now, we can use \zcref{thm:global-sharp-decay} to compute the decay
  as $\tau\to \infty$ of $\psi_+$. Observe that the decay rate of
  $\psi_+$ does not depend on $\varepsilon$, so
  $c_M([\conformalWaveOp_{\Metric}, \chi_{\varepsilon}]\psi)$ itself
  must also be independent of $\chi_{\varepsilon}$. We can then take
  the limit as $\varepsilon\to 0$, where $\chi_{\varepsilon}$
  converges to the Heaviside function $H(\tau)$. Using the
  decomposition of the wave operator in
  \zcref{lemma:wave-operator:b-decomposition}, we then have that
  \begin{equation*}
    [\conformalWaveOp_{\Metric}, H]\psi
    = 2\rho^{-1}Q\delta(\tau)\psi_0(x) - c_{*}^2\left( \delta(\tau)\psi_1(x) + \delta'(\tau)\psi_0(x) \right),
  \end{equation*}
  which pairs against $u_{(\beta_+)^{*}}^{*}$ to
  $\bangle*{2\rho^{-1}Q\psi_0(x) - c_{*}^2\psi_1(x),
    u_{(\beta_+)^{*}}^{*}}_{L^2(\Sigma)}$. 
\end{proof}

\appendix

\section{Fourier transform lemmas}

\begin{lemma}[Lemma 3.6 of \cite{hintzSharpVersionPrices2022}]
  Let $\beta>-1$. Let $\psi\in \mathcal{S}'(\Real_{\tau})$ with
  $\supp\widehat{\psi}\subset [0,1)$ and
  $\widehat{\psi}(\sigma)\in
  \conormalSpace{\beta}([0,1)_{\sigma})$. Then
  $\psi\in C^{\infty}(\Real)$ is a symbol of order $-1-\beta$ for all
  $j\in \mathbb{N}_0$.
\end{lemma}
\begin{proof}
  See the proof of Lemma 3.6 in \cite{hintzSharpVersionPrices2022}. 
\end{proof}
\begin{lemma}
  \label{lemma:final-fourier-transform}
  For $k\in \Natural$, we have that 
  \begin{equation*}
    \mathcal{F}^{-1}(\sigma^k\log(\sigma+\ImagUnit0))
    =
    \begin{cases}
      c(k)\tau^{-(k+1)},& \tau>0,\\
      0,& \tau<0,
    \end{cases}    
  \end{equation*}
  while for $s\in \Real_+\backslash\Integer$, we have that
  \begin{equation*}
    \mathcal{F}^{-1}(\sigma+ \ImagUnit0)^s
    =
    \begin{cases}
      c(s)\tau^{-s-1},& \tau>0,\\
      0,& \tau<0,
    \end{cases}    
  \end{equation*}
  where $c(k), c(s)$ are constants that are functions only of $k, s$ respectively. 
\end{lemma}
\begin{proof}
  Recalling that the inverse Fourier transform of
  $(\sigma+\ImagUnit0)^z$ is
  $\mathcal{F}^{-1}\left( (\sigma+\ImagUnit0)^z \right) =
  e^{\ImagUnit\pi z/2}\chi_+^{-z-1}(\tau)$, 
  where $\chi_+^z(\tau)$ is the holomorphic continuation of
  $\frac{\tau^z}{\Gamma(z+1)}$ with $\tau_+=\max(\tau,0)$ from
  $\Re z > -1$ to $z\in\Complex$.

  Then, if $z=k\in \Natural_0$, then
  \begin{equation*}
    \chi_+^{-k-1}(\tau) = \partial_{\tau}^{k+1}\chi_+^0(\tau) = \delta^k(\tau)
  \end{equation*}
  is supported at $\tau=0$. Therefore, in $\tau>0$
  \begin{equation*}
    \mathcal{F}^{-1}(\sigma^k\log(\sigma+\ImagUnit0))
    = \evalAt*{\partial_z\mathcal{F}^{-1}\left( (\sigma+\ImagUnit0)^z \right)}_{z=k}
    = -e^{\frac{\ImagUnit\pi k}{2}}\evalAt*{\partial_z\left( \chi_+^z(\tau) \right)}_{z=-k-1}. 
  \end{equation*}
  We can then evaluate
  \begin{align*}
    \evalAt*{\partial_z\chi_+^z(\tau)}_{z=-k-1}
    ={}& \evalAt*{\partial_z\left( \frac{\prod_{i=1}^{k+1}(z+\ImagUnit)}{\Gamma(z+k+2)}\tau^z\right)}_{z=-k-1}
    ={} \evalAt*{ \frac{\prod_{i=1}^k(z+\ImagUnit)}{\Gamma(z+k+2)}}_{z=-k-1}\tau^{-k-1} = (-1)^kk!\tau^{-k-1}.
  \end{align*}
  On the other hand, if $z=s\in \mathbb{Z}_+$, then we directly have
  \begin{equation*}
    \mathcal{F}^{-1}\left( (\sigma+\ImagUnit0)^s \right)
    =e^{\frac{\ImagUnit\pi s}{2}}\chi_+^{-s-1}(\tau),
  \end{equation*}
  which directly yields the desired result.
\end{proof}

\printbibliography

@article{anderssonHiddenSymmetriesDecay2015,
  title = {Hidden {{Symmetries}} and {{Decay}} for the {{Wave Equation}} on the {{Kerr Spacetime}}},
  author = {Andersson, Lars and Blue, Pieter},
  date = {2015-11-01},
  journaltitle = {Annals of Mathematics},
  shortjournal = {Ann. Math.},
  volume = {182},
  number = {3},
  eprint = {24523010},
  eprinttype = {JSTOR},
  pages = {787--853},
  issn = {0003-486X},
  doi = {10.4007/annals.2015.182.3.1}
}

@online{angelopoulosAsymptoticBlowupClass2018,
  title = {Asymptotic Blow-up for a Class of Semilinear Wave Equations on Extremal {{Reissner-Nordstr\"om}} Spacetimes},
  author = {Angelopoulos, Yannis and Aretakis, Stefanos and Gajic, Dejan},
  date = {2018-02-15},
  eprint = {1612.01562},
  eprinttype = {arXiv},
  eprintclass = {math.AP},
  doi = {10.48550/arXiv.1612.01562},
  url = {http://arxiv.org/abs/1612.01562},
  urldate = {2026-06-09},
  pubstate = {prepublished},
  version = {2}
}

@article{angelopoulosLatetimeAsymptoticsWave2020,
  title = {Late-Time Asymptotics for the Wave Equation on Extremal {{Reissner}}--{{Nordstr\"om}} Backgrounds},
  author = {Angelopoulos, Yannis and Aretakis, Stefanos and Gajic, Dejan},
  date = {2020-12-02},
  journaltitle = {Advances in Mathematics},
  shortjournal = {Adv. Math.},
  volume = {375},
  pages = {139},
  issn = {0001-8708},
  doi = {10.1016/j.aim.2020.107363},
  url = {https://www.sciencedirect.com/science/article/pii/S0001870820303911},
  urldate = {2025-05-17}
}

@article{angelopoulosLatetimeTailsMode2023,
  title = {Late-Time Tails and Mode Coupling of Linear Waves on {{Kerr}} Spacetimes},
  author = {Angelopoulos, Yannis and Aretakis, Stefanos and Gajic, Dejan},
  date = {2023-03},
  journaltitle = {Advances in Mathematics},
  shortjournal = {Adv. Math.},
  volume = {417},
  pages = {108939},
  issn = {00018708},
  doi = {10.1016/j.aim.2023.108939},
  url = {https://linkinghub.elsevier.com/retrieve/pii/S0001870823000828},
  urldate = {2026-12-03},
  langid = {english}
}

@article{angelopoulosNonlinearStabilityExtremal2026,
  title = {Nonlinear Stability of Extremal Reissner--Nordstr\"om Black Holes in Spherical Symmetry},
  author = {Angelopoulos, Yannis and Kehle, Christoph and Unger, Ryan},
  date = {2026},
  journaltitle = {Forum of Mathematics Pi},
  shortjournal = {Forum Math. Pi},
  volume = {14},
  issn = {2050-5086},
  doi = {10.1017/fmp.2025.10017},
  url = {https://www.cambridge.org/core/product/identifier/S2050508625100176/type/journal_article},
  urldate = {2026-06-01},
  langid = {english}
}

@article{angelopoulosPricesLawPrecise2023,
  title = {Price's Law and Precise Late-Time Asymptotics for Subextremal {{Reissner}}--{{Nordstr\"om}} Black Holes},
  author = {Angelopoulos, Yannis and Aretakis, Stefanos and Gajic, Dejan},
  date = {2023-09},
  journaltitle = {Annales Henri Poincar\'e},
  shortjournal = {Ann. Henri Poincar\'e},
  volume = {24},
  number = {9},
  pages = {3215--3287},
  issn = {1424-0637, 1424-0661},
  doi = {10.1007/s00023-023-01328-8},
  url = {https://link.springer.com/10.1007/s00023-023-01328-8},
  urldate = {2026-12-04},
  langid = {english}
}

@article{angelopoulosSemilinearWaveEquations2025,
  title = {Semilinear {{Wave Equations}} on {{Extremal Reissner}}--{{Nordstr\"om Black Holes Revisited}}},
  author = {Angelopoulos, Yannis and Unger, Ryan},
  date = {2025-09-01},
  journaltitle = {Communications in Mathematical Physics},
  shortjournal = {Commun. Math. Phys.},
  volume = {406},
  number = {10},
  pages = {239},
  issn = {1432-0916},
  doi = {10.1007/s00220-025-05420-4},
  url = {https://doi.org/10.1007/s00220-025-05420-4},
  urldate = {2025-12-23},
  langid = {english}
}

@article{apetroaieInstabilityGravitationalElectromagnetic2023,
  title = {Instability of {{Gravitational}} and {{Electromagnetic Perturbations}} of {{Extremal Reissner}}--{{Nordstr\"om Spacetime}}},
  author = {Apetroaie, Marios Antonios},
  date = {2023-11-17},
  journaltitle = {Annals of PDE},
  shortjournal = {Ann. PDE},
  volume = {9},
  number = {2},
  pages = {22},
  issn = {2199-2576},
  doi = {10.1007/s40818-023-00158-5},
  url = {https://doi.org/10.1007/s40818-023-00158-5},
  urldate = {2026-12-19},
  langid = {english}
}

@article{aretakisDecayAxisymmetricSolutions2012,
  title = {Decay of Axisymmetric Solutions of the Wave Equation on Extreme Kerr Backgrounds},
  author = {Aretakis, Stefanos},
  date = {2012-11-01},
  journaltitle = {Journal of Functional Analysis},
  shortjournal = {J. Funct. Anal.},
  volume = {263},
  number = {9},
  pages = {2770--2831},
  issn = {0022-1236},
  doi = {10.1016/j.jfa.2012.08.015},
  url = {https://www.sciencedirect.com/science/article/pii/S0022123612003114},
  urldate = {2026-03-09},
  langid = {english}
}

@article{aretakisHorizonInstabilityExtremal2015,
  title = {Horizon Instability of Extremal Black Holes},
  author = {Aretakis, Stefanos},
  date = {2015},
  journaltitle = {Advances in Theoretical and Mathematical Physics},
  shortjournal = {Adv. Theor. Math. Phys.},
  volume = {19},
  number = {3},
  pages = {507--530},
  issn = {10950761, 10950753},
  doi = {10.4310/ATMP.2015.v19.n3.a1},
  url = {http://www.intlpress.com/site/pub/pages/journals/items/atmp/content/vols/0019/0003/a001/},
  urldate = {2024-04-24},
  langid = {english}
}

@article{aretakisStabilityInstabilityExtreme2011,
  title = {Stability and {{Instability}} of {{Extreme Reissner-Nordstr\"om Black Hole Spacetimes}} for {{Linear Scalar Perturbations I}}},
  author = {Aretakis, Stefanos},
  date = {2011-10-01},
  journaltitle = {Communications in Mathematical Physics},
  shortjournal = {Commun. Math. Phys.},
  volume = {307},
  number = {1},
  pages = {17--63},
  issn = {1432-0916},
  doi = {10.1007/s00220-011-1254-5},
  url = {https://doi.org/10.1007/s00220-011-1254-5},
  urldate = {2025-10-10},
  langid = {english}
}

@article{aretakisStabilityInstabilityExtreme2011a,
  title = {Stability and {{Instability}} of {{Extreme Reissner}}--{{Nordstr\"om Black Hole Spacetimes}} for {{Linear Scalar Perturbations II}}},
  author = {Aretakis, Stefanos},
  date = {2011-12-01},
  journaltitle = {Annales Henri Poincar\'e},
  shortjournal = {Ann. Henri Poincar\'e},
  volume = {12},
  number = {8},
  pages = {1491--1538},
  issn = {1424-0661},
  doi = {10.1007/s00023-011-0110-7},
  url = {https://doi.org/10.1007/s00023-011-0110-7},
  urldate = {2025-10-10},
  langid = {english}
}

@article{baskinAsymptoticsRadiationFields2015,
  title = {Asymptotics of {{Radiation Fields}} in {{Asymptotically Minkowski Space}}},
  author = {Baskin, Dean and Vasy, Andr\'as and Wunsch, Jared},
  date = {2015},
  journaltitle = {American Journal of Mathematics},
  volume = {137},
  number = {5},
  eprint = {24477589},
  eprinttype = {jstor},
  pages = {1293--1364},
  publisher = {The Johns Hopkins University Press},
  issn = {0002-9327},
  url = {https://www.jstor.org/stable/24477589},
  urldate = {2026-12-16}
}

@article{baskinAsymptoticsScalarWaves2018,
  title = {Asymptotics of Scalar Waves on Long-Range Asymptotically {{Minkowski}} Spaces},
  author = {Baskin, Dean and Vasy, Andr\'as and Wunsch, Jared},
  date = {2018-04-13},
  journaltitle = {Advances in Mathematics},
  shortjournal = {Advances in Mathematics},
  volume = {328},
  pages = {160--216},
  issn = {0001-8708},
  doi = {10.1016/j.aim.2018.01.012},
  url = {https://www.sciencedirect.com/science/article/pii/S0001870818300227},
  urldate = {2026-12-16}
}

@article{blueSemilinearWaveEquations2003,
  title = {Semilinear {{Wave Equations}} on the {{Schwarzschild Manifold}}. {{I}}. {{Local Decay Estimates}}},
  author = {Blue, Pieter and Soffer, Avraham},
  date = {2003-01-01},
  journaltitle = {Advances in Differential Equations},
  shortjournal = {Adv. Differ. Equations},
  volume = {8},
  number = {5},
  pages = {595--614},
  url = {https://doi.org/}
}

@article{casalsHorizonInstabilityExtremal2016,
  title = {Horizon {{Instability}} of {{Extremal Kerr Black Holes}}: {{Nonaxisymmetric Modes}} and {{Enhanced Growth Rate}}},
  shorttitle = {Horizon {{Instability}} of {{Extremal Kerr Black Holes}}},
  author = {Casals, Marc and Gralla, Samuel E. and Zimmerman, Peter},
  date = {2016-09-01},
  journaltitle = {Physical Review D},
  shortjournal = {Phys. Rev. D},
  volume = {94},
  number = {6},
  eprint = {1606.08505},
  eprinttype = {arXiv},
  eprintclass = {gr-qc},
  issn = {2470-0010, 2470-0029},
  doi = {10.1103/PhysRevD.94.064003},
  url = {http://arxiv.org/abs/1606.08505},
  urldate = {2026-12-15}
}

@article{casalsPerturbationsExtremalKerr2019,
  title = {Perturbations of an Extremal {{Kerr}} Spacetime: {{Analytic}} Framework and Late-Time Tails},
  shorttitle = {Perturbations of an Extremal {{Kerr}} Spacetime},
  author = {Casals, Marc and Zimmerman, Peter},
  date = {2019-12-10},
  journaltitle = {Physical Review D},
  shortjournal = {Phys. Rev. D},
  volume = {100},
  number = {12},
  issn = {2470-0010, 2470-0029},
  doi = {10.1103/PhysRevD.100.124027},
  url = {https://link.aps.org/doi/10.1103/PhysRevD.100.124027},
  urldate = {2026-12-15},
  langid = {english}
}

@online{dafermosDecaySolutionsWave2010,
  title = {Decay for Solutions of the Wave Equation on {{Kerr}} Exterior Spacetimes {{I-II}}: {{The}} Cases $|a| \ll M$ or Axisymmetry},
  shorttitle = {Decay for Solutions of the Wave Equation on {{Kerr}} Exterior Spacetimes {{I-II}}},
  author = {Dafermos, Mihalis and Rodnianski, Igor},
  date = {2010-10-25},
  eprint = {1010.5132},
  eprinttype = {arXiv},
  eprintclass = {gr-qc},
  doi = {10.48550/arXiv.1010.5132},
  url = {http://arxiv.org/abs/1010.5132},
  urldate = {2026-01-06},
  pubstate = {prepublished}
}

@article{dafermosDecaySolutionsWave2016,
  title = {Decay for {{Solutions}} of the {{Wave Equation}} on {{Kerr Exterior Spacetimes III}}: {{The Full Subextremal Case}} $a < M$},
  shorttitle = {Decay for {{Solutions}} of the {{Wave Equation}} on {{Kerr Exterior Spacetimes III}}},
  author = {Dafermos, Mihalis and Rodnianski, Igor and Shlapentokh-Rothman, Yakov},
  date = {2016-05-01},
  journaltitle = {Annals of Mathematics},
  shortjournal = {Ann. Math.},
  volume = {183},
  number = {3},
  eprint = {24735177},
  eprinttype = {JSTOR},
  pages = {787--913},
  issn = {0003-486X},
  doi = {10.4007/annals.2016.183.3.2}
}

@inproceedings{dafermosNewPhysicalSpaceApproach2010,
  title = {A {{New Physical-Space Approach}} to {{Decay}} for the {{Wave Equation}} with {{Applications}} to {{Black Hole Spacetimes}}},
  booktitle = {{{XVIth International Congress}} on {{Mathematical Physics}}},
  author = {Dafermos, Mihalis and Rodnianski, Igor},
  date = {2010-03},
  pages = {421--432},
  publisher = {WORLD SCIENTIFIC},
  location = {Prague, Czech Republic},
  doi = {10.1142/9789814304634_0032},
  url = {http://www.worldscientific.com/doi/abs/10.1142/9789814304634_0032},
  urldate = {2026-01-07},
  eventtitle = {{{XVIth International Congress}} on {{Mathematical Physics}}},
  isbn = {978-981-4304-62-7 978-981-4304-63-4},
  langid = {english}
}

@article{dafermosRedshiftEffectRadiation2009,
  title = {The Redshift Effect and Radiation Decay on Black Hole Spacetimes},
  author = {Dafermos, Mihalis and Rodnianski, Igor},
  date = {2009},
  journaltitle = {Communications on Pure and Applied Mathematics},
  shortjournal = {Commun. Pure Appl. Math.},
  volume = {62},
  number = {7},
  pages = {859--919},
  issn = {1097-0312},
  doi = {10.1002/cpa.20281},
  url = {https://onlinelibrary.wiley.com/doi/abs/10.1002/cpa.20281},
  urldate = {2024-01-26},
  langid = {english}
}

@article{donningerProofPricesLaw2011,
  title = {A {{Proof}} of {{Price}}'s {{Law}} on {{Schwarzschild Black Hole Manifolds}} for {{All Angular Momenta}}},
  author = {Donninger, Roland and Schlag, Wilhelm and Soffer, Avy},
  date = {2011-01-15},
  journaltitle = {Advances in Mathematics},
  shortjournal = {Adv. Math.},
  volume = {226},
  number = {1},
  pages = {484--540},
  issn = {0001-8708},
  doi = {10.1016/j.aim.2010.06.026},
  url = {http://www.sciencedirect.com/science/article/pii/S0001870810002537},
  urldate = {2021-01-27}
}

@article{dyatlovSpectralGapsNormally2016,
  title = {Spectral {{Gaps}} for {{Normally Hyperbolic Trapping}}},
  author = {Dyatlov, Semyon},
  date = {2016},
  journaltitle = {Annales de l'institut Fourier},
  shortjournal = {Ann. inst. Fourier},
  volume = {66},
  number = {1},
  eprint = {1403.6401},
  eprinttype = {arXiv},
  pages = {55--82},
  issn = {0373-0956, 1777-5310},
  doi = {10.5802/aif.3005},
  url = {http://arxiv.org/abs/1403.6401},
  urldate = {2020-04-20}
}

@article{fangLinearStabilitySlowlyRotating2026,
  title = {Linear {{Stability}} of the {{Slowly-Rotating Kerr}}-de {{Sitter Family}}},
  author = {Fang, Allen Juntao},
  date = {2026-04-30},
  journaltitle = {Annals of PDE},
  shortjournal = {Ann. PDE},
  volume = {12},
  number = {1},
  issn = {2199-2576},
  doi = {10.1007/s40818-026-00236-4},
  url = {https://doi.org/10.1007/s40818-026-00236-4},
  urldate = {2026-07-07},
  langid = {english}
}

@online{fangTeukolskySlowlyrotatingKerrde2026,
  title = {Teukolsky on Slowly-Rotating {{Kerr}}-de {{Sitter}} in the Vanishing $\Lambda$ Limit},
  author = {Fang, Allen Juntao and Szeftel, J\'er\'emie and Touati, Arthur},
  date = {2026-01-07},
  eprint = {2601.04117},
  eprinttype = {arXiv},
  eprintclass = {math},
  doi = {10.48550/arXiv.2601.04117},
  url = {http://arxiv.org/abs/2601.04117},
  urldate = {2026-01-09},
  pubstate = {prepublished}
}

@online{fangWaveDecayHorizon2026,
  title = {Wave Decay and Horizon Instability on Strongly Charged Extremal {{Kerr-Newman}} Black Holes},
  author = {Fang, Allen Juntao and Giorgi, Elena and Wan, Jingbo},
  date = {2026-06-29},
  eprint = {2606.29956},
  eprinttype = {arXiv},
  eprintclass = {math.AP},
  doi = {10.48550/arXiv.2606.29956},
  url = {http://arxiv.org/abs/2606.29956},
  urldate = {2026-10-26},
  pubstate = {prepublished}
}

@online{gajicAzimuthalInstabilitiesExtremal2023,
  title = {Azimuthal Instabilities on Extremal {{Kerr}}},
  author = {Gajic, Dejan},
  date = {2023-04-17},
  eprint = {2302.06636},
  eprinttype = {arXiv},
  eprintclass = {gr-qc},
  doi = {10.48550/arXiv.2302.06636},
  url = {http://arxiv.org/abs/2302.06636},
  urldate = {2024-04-24},
  pubstate = {prepublished}
}

@online{gajicChargedScalarFields2026a,
  title = {Charged Scalar Fields on {{Reissner}}--{{Nordstr\"om}} Spacetimes {{II}}: Late-Time Tails and Instabilities},
  shorttitle = {Charged Scalar Fields on {{Reissner}}--{{Nordstr\"om}} Spacetimes {{II}}},
  author = {Gajic, Dejan},
  date = {2026-03-30},
  eprint = {2603.28861},
  eprinttype = {arXiv},
  eprintclass = {gr-qc},
  doi = {10.48550/arXiv.2603.28861},
  url = {http://arxiv.org/abs/2603.28861},
  urldate = {2026-12-15},
  pubstate = {prepublished}
}

@article{gajicLatetimeAsymptoticsGeometric2023,
  title = {Late-Time Asymptotics for Geometric Wave Equations with Inverse-Square Potentials},
  author = {Gajic, Dejan},
  date = {2023-10-01},
  journaltitle = {Journal of Functional Analysis},
  shortjournal = {Journal of Functional Analysis},
  volume = {285},
  number = {7},
  pages = {110058},
  issn = {0022-1236},
  doi = {10.1016/j.jfa.2023.110058},
  url = {https://www.sciencedirect.com/science/article/pii/S002212362300215X},
  urldate = {2026-10-15}
}

@article{giorgiBoundednessDecayTeukolsky2020,
  title = {Boundedness and {{Decay}} for the {{Teukolsky System}} of {{Spin}} $\pm \,2$ on {{Reissner}}--{{Nordstr\"om Spacetime}}: {{The Case}} $|Q| \ll M$},
  shorttitle = {Boundedness and {{Decay}} for the {{Teukolsky System}} of {{Spin}} \$\textbackslash pm \textbackslash,2\$ on {{Reissner}}--{{Nordstr\"om Spacetime}}},
  author = {Giorgi, Elena},
  date = {2020-08},
  journaltitle = {Annales Henri Poincar\'e},
  shortjournal = {Ann. Henri Poincar\'e},
  volume = {21},
  number = {8},
  pages = {2485--2580},
  issn = {1424-0637, 1424-0661},
  doi = {10.1007/s00023-020-00923-3},
  url = {https://link.springer.com/10.1007/s00023-020-00923-3},
  urldate = {2025-08-26},
  langid = {english}
}

@article{guillarmouResolventLowEnergy2008,
  title = {Resolvent at Low Energy and {{Riesz}} Transform for {{Schr\"odinger}} Operators on Asymptotically Conic Manifolds. {{I}}.},
  author = {Guillarmou, Colin and Hassell, Andrew},
  date = {2008-08-01},
  journaltitle = {Mathematische Annalen},
  shortjournal = {Math. Ann.},
  volume = {341},
  number = {4},
  pages = {859--896},
  issn = {1432-1807},
  doi = {10.1007/s00208-008-0216-5},
  url = {https://doi.org/10.1007/s00208-008-0216-5},
  urldate = {2026-12-16},
  langid = {english}
}

@article{guillarmouResolventLowEnergy2009,
  title = {Resolvent at Low Energy and {{Riesz}} Transform for {{Schr\"odinger}} Operators on Asymptotically Conic Manifolds. {{II}}},
  author = {Guillarmou, Colin and Hassell, Andrew},
  date = {2009},
  journaltitle = {Annales de l'Institut Fourier},
  volume = {59},
  number = {4},
  pages = {1553--1610},
  issn = {1777-5310},
  doi = {10.5802/aif.2471},
  url = {https://aif.centre-mersenne.org/articles/10.5802/aif.2471/},
  urldate = {2026-12-16},
  langid = {english}
}

@article{guillarmouResolventLowEnergy2013,
  title = {Resolvent at {{Low Energy Iii}}: {{The Spectral Measure}}},
  shorttitle = {Resolvent at {{Low Energy Iii}}},
  author = {Guillarmou, Colin and Hassell, Andrew and Sikora, Adam},
  date = {2013},
  journaltitle = {Transactions of the American Mathematical Society},
  volume = {365},
  number = {11},
  eprint = {23513565},
  eprinttype = {jstor},
  pages = {6103--6148},
  publisher = {American Mathematical Society},
  issn = {0002-9947},
  url = {https://www.jstor.org/stable/23513565},
  urldate = {2026-12-16}
}

@article{hintzGlobalAnalysisQuasilinear2016,
  title = {Global {{Analysis}} of {{Quasilinear Wave Equations}} on {{Asymptotically}} de {{Sitter Spaces}}},
  author = {Hintz, Peter},
  date = {2016},
  journaltitle = {Annales de l'Institut Fourier},
  shortjournal = {Ann. Inst. Fourier},
  volume = {66},
  number = {4},
  eprint = {1311.6859},
  eprinttype = {arXiv},
  pages = {1285--1408},
  issn = {1777-5310},
  doi = {10.5802/aif.3039},
  url = {https://aif.centre-mersenne.org/item/AIF_2016__66_4_1285_0},
  urldate = {2020-05-06}
}

@article{hintzGlobalAnalysisQuasilinear2016a,
  title = {Global {{Analysis}} of {{Quasilinear Wave Equations}} on {{Asymptotically Kerr}}-de {{Sitter Spaces}}},
  author = {Hintz, Peter and Vasy, Andr\'as},
  date = {2016},
  journaltitle = {International Mathematics Research Notices},
  shortjournal = {Int. Math. Res. Not.},
  volume = {2016},
  number = {17},
  pages = {5355--5426},
  issn = {1073-7928, 1687-0247},
  doi = {10.1093/imrn/rnv311},
  url = {https://academic.oup.com/imrn/article-lookup/doi/10.1093/imrn/rnv311},
  urldate = {2020-05-06}
}

@article{hintzGlobalNonLinearStability2018,
  title = {The {{Global Non-Linear Stability}} of the {{Kerr}}-- de {{Sitter Family}} of {{Black Holes}}},
  author = {Hintz, Peter and Vasy, Andr\'as},
  date = {2018},
  journaltitle = {Acta Mathematica},
  shortjournal = {Acta Math.},
  volume = {220},
  number = {1},
  pages = {1--206},
  issn = {00015962, 18712509},
  doi = {10.4310/ACTA.2018.v220.n1.a1},
  url = {http://www.intlpress.com/site/pub/pages/journals/items/acta/content/vols/0220/0001/a001/},
  urldate = {2020-05-12}
}

@online{hintzModeStabilityKleinGordon2026,
  title = {Mode Stability for the {{Klein-Gordon}} Equation on Subextremal {{Kerr}}-de {{Sitter}} Spacetimes},
  author = {Hintz, Peter},
  date = {2026-08-30},
  eprint = {2608.25868},
  eprinttype = {arXiv},
  eprintclass = {gr-qc},
  doi = {10.48550/arXiv.2608.25868},
  url = {http://arxiv.org/abs/2608.25868},
  urldate = {2026-09-17},
  pubstate = {prepublished}
}

@online{hintzNonlinearStabilitySubextremal2026,
  title = {Nonlinear Stability of Subextremal {{Kerr}} Black Holes},
  author = {Hintz, Peter},
  date = {2026-08-03},
  eprint = {2606.28253},
  eprinttype = {arXiv},
  eprintclass = {gr-qc},
  doi = {10.48550/arXiv.2606.28253},
  url = {http://arxiv.org/abs/2606.28253},
  urldate = {2026-10-23},
  pubstate = {prepublished}
}

@article{hintzSharpVersionPrices2022,
  title = {A {{Sharp Version}} of {{Price}}'s {{Law}} for {{Wave Decay}} on {{Asymptotically Flat Spacetimes}}},
  author = {Hintz, Peter},
  date = {2022-01-01},
  journaltitle = {Communications in Mathematical Physics},
  shortjournal = {Commun. Math. Phys.},
  volume = {389},
  number = {1},
  pages = {491--542},
  issn = {1432-0916},
  doi = {10.1007/s00220-021-04276-8},
  url = {https://doi.org/10.1007/s00220-021-04276-8},
  urldate = {2024-03-06},
  langid = {english}
}

@article{holzegelNoteIntegratedLocal2026,
  title = {A Note on Integrated Local Energy Decay Estimates for Spherically Symmetric Black Hole Spacetimes},
  author = {Holzegel, Gustav and Mavrogiannis, Georgios and Ruiz, Renato Velozo},
  date = {2026-04-30},
  journaltitle = {Mathematische Annalen},
  shortjournal = {Math. Ann.},
  volume = {395},
  number = {2},
  pages = {44},
  issn = {1432-1807},
  doi = {10.1007/s00208-026-03482-w},
  url = {https://doi.org/10.1007/s00208-026-03482-w},
  urldate = {2026-10-15},
  langid = {english}
}

@article{luciettiHorizonInstabilityExtreme2013,
  title = {On the Horizon Instability of an Extreme {{Reissner-Nordstr\"om}} Black Hole},
  author = {Lucietti, James and Murata, Keiju and Reall, Harvey S. and Tanahashi, Norihiro},
  date = {2013-03-01},
  journaltitle = {Journal of High Energy Physics},
  shortjournal = {J. High Energ. Phys.},
  volume = {2013},
  number = {3},
  pages = {35},
  publisher = {Springer-Verlag},
  issn = {1029-8479},
  doi = {10.1007/JHEP03(2013)035},
  url = {https://link.springer.com/article/10.1007/JHEP03(2013)035},
  urldate = {2026-12-16},
  langid = {english}
}

@online{lukLateTimeTail2024,
  title = {Late Time Tail of Waves on Dynamic Asymptotically Flat Spacetimes of Odd Space Dimensions},
  author = {Luk, Jonathan and Oh, Sung-Jin},
  date = {2024-04-02},
  eprint = {2404.02220},
  eprinttype = {arXiv},
  eprintclass = {gr-qc},
  doi = {10.48550/arXiv.2404.02220},
  url = {http://arxiv.org/abs/2404.02220},
  urldate = {2026-10-21},
  pubstate = {prepublished}
}

@online{lukStabilityMinkowskiSpacetime2026,
  title = {Stability of the {{Minkowski}} Spacetime in {{Newman-Unti}} Gauge},
  author = {Luk, Jonathan and Oh, Sung-Jin and Warnick, Claude},
  date = {2026-06-30},
  eprint = {2606.31090},
  eprinttype = {arXiv},
  eprintclass = {gr-qc},
  doi = {10.48550/arXiv.2606.31090},
  url = {http://arxiv.org/abs/2606.31090},
  urldate = {2026-12-17},
  langid = {english},
  pubstate = {prepublished}
}

@article{maSharpDecayTeukolsky2023,
  title = {Sharp {{Decay}} for {{Teukolsky Equation}} in {{Kerr Spacetimes}}},
  author = {Ma, Siyuan and Zhang, Lin},
  date = {2023-07-01},
  journaltitle = {Communications in Mathematical Physics},
  shortjournal = {Commun. Math. Phys.},
  volume = {401},
  number = {1},
  pages = {333--434},
  issn = {1432-0916},
  doi = {10.1007/s00220-023-04640-w},
  url = {https://doi.org/10.1007/s00220-023-04640-w},
  urldate = {2023-12-10},
  langid = {english}
}

@article{mavrogiannisQuasilinearWaveEquations2024,
  title = {Quasilinear Wave Equations on {{Schwarzschild}}--de {{Sitter}}},
  author = {Mavrogiannis, Georgios},
  date = {2024-02-01},
  journaltitle = {Communications in Partial Differential Equations},
  shortjournal = {Commun. Partial Differ. Equations},
  volume = {49},
  number = {1--2},
  pages = {38--87},
  publisher = {Taylor \& Francis},
  issn = {0360-5302},
  doi = {10.1080/03605302.2023.2295035},
  url = {https://doi.org/10.1080/03605302.2023.2295035},
  urldate = {2024-10-20}
}

@online{mavrogiannisRelativelyNondegenerateIntegrated2025,
  title = {Relatively Non-Degenerate Integrated Decay Estimates on Subextremal {{Kerr}} de {{Sitter}}},
  author = {Mavrogiannis, Georgios},
  date = {2025-03-28},
  eprint = {2503.22090},
  eprinttype = {arXiv},
  eprintclass = {math},
  doi = {10.48550/arXiv.2503.22090},
  url = {http://arxiv.org/abs/2503.22090},
  urldate = {2025-03-31},
  langid = {english},
  pubstate = {prepublished}
}

@online{milletOptimalDecaySolutions2023,
  title = {Optimal Decay for Solutions of the {{Teukolsky}} Equation on the {{Kerr}} Metric for the Full Subextremal Range $|a| < M$},
  author = {Millet, Pascal},
  date = {2023-02-14},
  eprint = {2302.06946},
  eprinttype = {arXiv},
  eprintclass = {math},
  doi = {10.48550/arXiv.2302.06946},
  url = {http://arxiv.org/abs/2302.06946},
  urldate = {2025-12-24},
  pubstate = {prepublished}
}

@article{moschidis$r^p$WeightedEnergyMethod2016,
  title = {The $r^{p}$-{{Weighted Energy Method}} of {{Dafermos}} and {{Rodnianski}} in {{General Asymptotically Flat Spacetimes}} and {{Applications}}},
  author = {Moschidis, Georgios},
  date = {2016-06},
  journaltitle = {Annals of PDE},
  shortjournal = {Ann. PDE},
  volume = {2},
  number = {1},
  pages = {6},
  issn = {2199-2576},
  doi = {10.1007/s40818-016-0011-7},
  url = {http://link.springer.com/10.1007/s40818-016-0011-7},
  urldate = {2025-08-27},
  langid = {english}
}

@article{murataWhatHappensHorizons2013,
  title = {What Happens at the Horizon(s) of an Extreme Black Hole?},
  author = {Murata, Keiju and Reall, Harvey S and Tanahashi, Norihiro},
  date = {2013-12-07},
  journaltitle = {Classical and Quantum Gravity},
  shortjournal = {Class. Quantum Grav.},
  volume = {30},
  number = {23},
  pages = {235007},
  issn = {0264-9381, 1361-6382},
  doi = {10.1088/0264-9381/30/23/235007},
  url = {https://iopscience.iop.org/article/10.1088/0264-9381/30/23/235007},
  urldate = {2026-02-25}
}

@article{petersenWaveEquationsKerrde2024,
  title = {Wave Equations in the {{Kerr}}-de {{Sitter}} Spacetime: {{The}} Full Subextremal Range},
  shorttitle = {Wave Equations in the {{Kerr}}--de {{Sitter}} Spacetime},
  author = {Petersen, Oliver and Vasy, Andr\'as},
  date = {2024-04-16},
  journaltitle = {Journal of the European Mathematical Society},
  shortjournal = {J. Eur. Math. Soc.},
  volume = {27},
  number = {8},
  pages = {3497--3526},
  issn = {1435-9855, 1435-9863},
  doi = {10.4171/jems/1448},
  url = {https://ems.press/doi/10.4171/jems/1448},
  urldate = {2025-09-03}
}

@article{priceNonsphericalPerturbationsRelativistic1972,
  title = {Nonspherical {{Perturbations}} of {{Relativistic Gravitational Collapse}}. {{I}}. {{Scalar}} and {{Gravitational Perturbations}}},
  author = {Price, Richard H.},
  date = {1972-05-15},
  journaltitle = {Physical Review D},
  shortjournal = {Phys. Rev. D},
  volume = {5},
  number = {10},
  pages = {2419--2438},
  issn = {0556-2821},
  doi = {10.1103/PhysRevD.5.2419},
  url = {https://link.aps.org/doi/10.1103/PhysRevD.5.2419},
  urldate = {2026-10-21},
  langid = {english}
}

@online{szeftelKerrStabilityFull2026,
  title = {Kerr Stability in the Full Subextremal Range},
  author = {Szeftel, J\'er\'emie},
  date = {2026-09-30},
  eprint = {2609.40068},
  eprinttype = {arXiv},
  eprintclass = {math.AP},
  doi = {10.48550/arXiv.2609.40068},
  url = {http://arxiv.org/abs/2609.40068},
  urldate = {2026-10-23},
  pubstate = {prepublished}
}

@article{tataruLocalEnergyEstimate2011,
  title = {A {{Local Energy Estimate}} on {{Kerr Black Hole Backgrounds}}},
  author = {Tataru, Daniel and Tohaneanu, Mihai},
  date = {2011-01-01},
  journaltitle = {International Mathematics Research Notices},
  shortjournal = {Int. Math. Res. Not.},
  volume = {2011},
  number = {2},
  pages = {248--292},
  issn = {1073-7928},
  doi = {10.1093/imrn/rnq069},
  url = {https://doi.org/10.1093/imrn/rnq069},
  urldate = {2023-08-22}
}

@article{vasyLimitingAbsorptionPrinciple2021,
  title = {Limiting Absorption Principle on {{Riemannian}} Scattering (Asymptotically Conic) Spaces, a {{Lagrangian}} Approach},
  author = {Vasy, Andr\'as},
  date = {2021-05-27},
  journaltitle = {Communications in Partial Differential Equations},
  volume = {46},
  number = {5},
  pages = {780--822},
  publisher = {Taylor \& Francis},
  issn = {0360-5302},
  doi = {10.1080/03605302.2020.1857400},
  url = {https://doi.org/10.1080/03605302.2020.1857400},
  urldate = {2026-10-26}
}

@article{vasyMicrolocalAnalysisAsymptotically2013,
  title = {Microlocal Analysis of Asymptotically Hyperbolic and {{Kerr}}-de {{Sitter}} Spaces (with an Appendix by {{Semyon Dyatlov}})},
  author = {Vasy, Andr\'as},
  date = {2013-11-01},
  journaltitle = {Inventiones mathematicae},
  shortjournal = {Invent. Math.},
  volume = {194},
  number = {2},
  pages = {381--513},
  issn = {1432-1297},
  doi = {10.1007/s00222-012-0446-8},
  url = {https://doi.org/10.1007/s00222-012-0446-8},
  urldate = {2023-09-25},
  langid = {english}
}

@article{vasyResolventZeroEnergy2021,
  title = {Resolvent near Zero Energy on {{Riemannian}} Scattering (Asymptotically Conic) Spaces},
  author = {Vasy, Andr\'as},
  date = {2021-05-28},
  journaltitle = {Pure and Applied Analysis},
  shortjournal = {Pure Appl. Anal.},
  volume = {3},
  number = {1},
  eprint = {1808.06123},
  eprinttype = {arXiv},
  eprintclass = {math.AP},
  pages = {1--74},
  issn = {2578-5885, 2578-5893},
  doi = {10.2140/paa.2021.3.1},
  url = {http://arxiv.org/abs/1808.06123},
  urldate = {2026-05-29}
}

@article{vasyResolventZeroEnergy2021a,
  title = {Resolvent near Zero Energy on {{Riemannian}} Scattering (Asymptotically Conic) Spaces, a {{Lagrangian}} Approach},
  author = {Vasy, Andr\'as},
  date = {2021-05-27},
  journaltitle = {Communications in Partial Differential Equations},
  shortjournal = {Commun. Partial Differ. Equations},
  volume = {46},
  number = {5},
  pages = {823--863},
  publisher = {Taylor \& Francis},
  issn = {0360-5302},
  doi = {10.1080/03605302.2020.1857401},
  url = {https://doi.org/10.1080/03605302.2020.1857401},
  urldate = {2025-05-26}
}

@thesis{vegagonzalezIntegratedLocalEnergy2024,
  title = {Integrated Local Energy Decay Estimates for Solutions to the Wave Equation in the Black Hole Exterior of Sub-Extremal {{Reissner-Nordstrom}}--de {{Sitter}} Spacetimes},
  author = {Vega Gonzalez, In\'es},
  date = {2024-11-26},
  institution = {Leipzig University},
  langid = {english}
}

@article{warnickQuasinormalModesAsymptotically2015,
  title = {On {{Quasinormal Modes}} of {{Asymptotically Anti}}-de {{Sitter Black Holes}}},
  author = {Warnick, Claude M.},
  date = {2015-01},
  journaltitle = {Communications in Mathematical Physics},
  shortjournal = {Commun. Math. Phys.},
  volume = {333},
  number = {2},
  pages = {959--1035},
  issn = {0010-3616, 1432-0916},
  doi = {10.1007/s00220-014-2171-1},
  url = {http://link.springer.com/10.1007/s00220-014-2171-1},
  urldate = {2020-05-05}
}

@article{wunschResolventEstimatesNormally2011,
  title = {Resolvent {{Estimates}} for {{Normally Hyperbolic Trapped Sets}}},
  author = {Wunsch, Jared and Zworski, Maciej},
  date = {2011-11},
  journaltitle = {Annales Henri Poincar\'e},
  shortjournal = {Ann. Henri Poincar\'e},
  volume = {12},
  number = {7},
  pages = {1349},
  issn = {1424-0637, 1424-0661},
  doi = {10.1007/s00023-011-0108-1},
  url = {http://link.springer.com/10.1007/s00023-011-0108-1},
  urldate = {2021-02-19}
}

@article{zimmermanHorizonInstabilityExtremal2017,
  title = {Horizon Instability of Extremal {{Reissner-Nordstr\"om}} Black Holes to Charged Perturbations},
  author = {Zimmerman, Peter},
  date = {2017-06-20},
  journaltitle = {Physical Review D},
  shortjournal = {Phys. Rev. D},
  volume = {95},
  number = {12},
  eprint = {1612.03172},
  eprinttype = {arXiv},
  eprintclass = {gr-qc},
  pages = {124032},
  issn = {2470-0010, 2470-0029},
  doi = {10.1103/PhysRevD.95.124032},
  url = {http://arxiv.org/abs/1612.03172},
  urldate = {2026-12-15}
}

\end{document}